\documentclass[11pt]{article}
\usepackage{schmidhuber}
\usepackage{bold-extra}

\usepackage{algorithm}
\usepackage{algpseudocode}
\usepackage[nottoc,numbib]{tocbibind}
\usepackage[normalem]{ulem}
\usepackage{tikz}
\usetikzlibrary{arrows.meta,positioning}
\crefname{appendix}{Appendix}{Appendices}
\Crefname{appendix}{Appendix}{Appendices}

\usepackage[affil-it]{authblk}

\usepackage{microtype}

\title{Quantum Fourier Transforms over Unitary Groups}
\author{Alexander Schmidhuber}
\author{Aram W. Harrow}
\affil{Center for Theoretical Physics -- a Leinweber Institute, MIT}
\date{December 22, 2026}

\begin{document}
\maketitle
\vspace{-1.5em}
\begin{abstract}

Efficient implementations of the quantum Fourier transform are known almost exclusively for
finite or abelian groups, yet most fundamental symmetry groups of
physics, such as $SU(2)$ and $SO(3)$, are neither. In this work, we
construct efficient quantum Fourier transforms over all unitary groups
$U(d)$ and $SU(d)$. On the irreducible representations whose highest
weights have entries bounded by a bandlimit $B$, our circuits implement the
transform up to error $\eps$ with $\poly(d,\log B,\log(1/\eps))$ gates.
 Our construction is based on an efficient \emph{quantum Howe
transform}, which generalizes the Schur transform from qudits to
bosonic modes. Building on the structure theory of Lie groups, we further extend
our techniques to every compact Lie group, including the
orthogonal, symplectic, and exceptional groups.

As consequences, we obtain efficient circuits for Clebsch--Gordan
transforms with symmetric powers, for the Jacobi, Hahn and Racah transforms with real parameters,
and for spherical harmonic transforms in every dimension. We give two
main applications. First, we generalize phase estimation from $U(1)$ to
all unitary groups, and use it to obtain an efficient algorithm that learns an
unknown unitary or isometry from a number of queries that is optimal in all parameters. Second, we use the
transform to switch between the electric and the magnetic basis of a
lattice gauge theory. This gives a simulation of $SU(N)$ gauge theories
for all $N$, at a cost that is polynomial in $N$ and in the logarithm of
the electric cutoff. Finally, we discuss the hidden subgroup problem over $SU(2)$.

\end{abstract}
\tableofcontents

\section{Introduction}
The quantum Fourier transform~\cite{coppersmith1994approximate} is one of the central primitives of quantum algorithms. Over abelian groups, it underlies Shor's algorithms for factoring and discrete logarithms~\cite{shor1997factoring}, quantum phase estimation and the efficient solution of the abelian hidden subgroup problem~\cite{kitaev1995stabilizer,cleve1998revisited}, and (over the continuous group $\R^n$) the computation of unit groups of number fields~\cite{eisentrager2014unitgroup}. Beyond abelian groups, efficient transforms are known for several families of finite groups, most notably the symmetric groups~\cite{beals1997symmetric,puschel1999nonabelian,moore2006generic}. 

Most fundamental symmetry groups of physics, however, are neither abelian nor finite. Rotations in space are described by $SO(3)$, spin by $SU(2)$, the strong interaction by $SU(3)$, and changes of basis of a $d$-dimensional quantum system by $U(d)$. For such a group, the Fourier transform maps between group elements and irreducible representations. For $SO(3)$, it relates the orientation of a rigid body to its angular momentum, just as the ordinary Fourier transform relates position to momentum. In lattice gauge theory, it relates the magnetic basis, in which the interactions are diagonal, to the electric basis, in which the kinetic energy is diagonal~\cite{kogut1975hamiltonian}. An efficient quantum Fourier transform lets us work in whichever basis is more convenient, and is therefore a natural primitive for simulating~\cite{lamm2019general} and measuring systems with these symmetries. Already in 2007, Low and Harrow aimed to construct an efficient transform over $SU(2)$ by adapting classical algorithms~\cite{low2007su2}, but the problem remained open.

The notion of efficiency requires some care for continuous groups, since in contrast to a finite group, a continuous group has infinitely many irreducible representations. We restrict the transform to those representations whose highest weights are bounded by a cutoff $B$, the \emph{bandlimit}. For $U(1)$, the irreducible representations are the characters $\ee^{\ii k\theta}$, and those with $\abs{k}\le B$ are determined by their values on $N=2B+1$ equally spaced points on the unit circle. The bandlimited transform over $U(1)$ is therefore  the familiar quantum Fourier transform over the cyclic group $\Z_N$, which requires only $\poly(\log N)=\poly(\log B)$ gates. For $SU(2)$, the bandlimit is a cutoff on the spin. For $U(d)$, a basis function is labelled by $d^2$ integers of absolute value at most $B$, instead of a single one, and hence by $O(d^2\log B)$ qubits. An efficient transform over $U(d)$ should thus have a cost that is polynomial in both $d$ and $\log B$.

In this work, we give quantum Fourier transforms with this scaling over all unitary groups $U(d)$ and $SU(d)$. We first construct the transform over $SU(2)$, by relating its Fourier basis functions to the eigenstates of a harmonic oscillator in four dimensions. We then extend it to all unitary groups by means of the \emph{quantum Howe transform}, a generalization of the Schur transform~\cite{bacon2006schur} that we expect to be of independent interest. Just as the Schur transform decomposes a system of $n$ qudits under the actions of the unitary and the symmetric group, the Howe transform decomposes a rectangular array of bosonic modes under the two unitary groups that act on its rows and on its columns. Finally, we go beyond the unitary groups and obtain a transform over every fixed compact Lie group, with a cost that is polylogarithmic in the bandlimit.

These constructions yield efficient circuits for several related transforms, including Clebsch--Gordan transforms that couple an arbitrary representation of $U(d)$ to a symmetric power, transforms for the Jacobi, Hahn and Racah polynomials, and transforms for the spherical harmonics on higher-dimensional spheres. As applications, we show how to learn unknown unitaries and isometries with an optimal number of queries and simulate lattice gauge theories with gauge group $SU(N)$ at a cost that is polynomial in $N$ and in the logarithm of the electric cutoff. We also discuss the hidden subgroup problem for the example of an unknown rotation axis in $SU(2)$.

\subsection{Main results}\label{sec:intro-results}

We begin with $SU(2)$. Its irreducible representations are labelled by an integer $n\ge0$, where $n/2$ is the spin, and have dimension $n+1$. We write $D^{(n)}_{rs}(g)$ with $0\le r,s\le n$ for the matrix elements of the representation in the standard basis, which are known as Wigner functions~\cite{varshalovich1988angularmomentum}. By the Peter--Weyl theorem~\cite{hall2015lie,folland2016harmonicanalysis}, the functions $\sqrt{n+1}\,D^{(n)}_{rs}$ form an orthonormal basis of $L^2(SU(2))$, and the quantum Fourier transform is the corresponding change of basis
\begin{equation}\label{eq:intro-su2}
\ket{n,r,s}\;\longmapsto\;\sqrt{n+1}\;D^{(n)}_{rs}\ \in L^2(SU(2)).
\end{equation}
To implement this map on a quantum computer, both sides have to be made finite. On the side of the labels, we impose the bandlimit $n\le B$. On the side of the group, we store a function by its values on a grid of $\Theta(B^3)$ points, multiplied by the square roots of suitable weights. We choose a grid that integrates the product of any two functions of bandlimit $B$ exactly, such that the bandlimited transform is still an isometry.

\begin{theorem}[Quantum Fourier transform over $SU(2)$, informal version of \cref{prop:finite-su2}]\label{thm:su2-informal}
For every bandlimit $B\ge1$ and every $\eps>0$, there is a quantum circuit with $\poly(\log B,\log(1/\eps))$ gates that implements the quantum Fourier transform over $SU(2)$ at bandlimit $B$ up to error $\eps$ in operator norm.
\end{theorem}

Restricted to integer spin, this also gives an efficient QFT over
the rotation group $SO(3)=SU(2)/\{\pm I\}$ (\cref{rem:so3}). The main idea of the construction is to identify $SU(2)$ with the
unit sphere in $\R^4$, on which the functions $D^{(n)}_{rs}$ are
restrictions of homogeneous polynomials. We show that in this larger
space, each of these polynomials becomes an eigenstate of a
four-dimensional harmonic oscillator when it is multiplied by a
Gaussian. This state is easy to prepare as a superposition of
products of simpler oscillator states, and in polar coordinates it
factorizes into the desired function on the sphere and a radial
state. The main difficulty is to remove (``uncompute'') the radial
state, which depends on $n$. For different values of $n$, the radial
states are not orthogonal, hence they carry partial information about
$n$, which has to be erased coherently. We show that this can be done
with only $O(\log B)$ reflections about low-energy subspaces of the
oscillator.

Beyond the simplest case of $SU(2)$, the superpositions of oscillator states that represent
the Fourier basis functions need not have a simple explicit
description. To extend our results to all unitary groups, we introduce
a second transform. Consider
$d\cdot s$ bosonic modes that are arranged in an array with $d$ rows
and $s$ columns, and let $\calF_{d,s}$ denote their Fock space. The
group $U(d)$ acts on this space by mixing the rows of the array, and
the group $U(s)$ acts by mixing its columns.
These two actions commute, and Howe duality~\cite{howe1989invariant,goodman2009symmetry}
states that they decompose the Fock space as
\begin{equation}\label{eq:intro-howe}
\calF_{d,s}\;=\;\bigoplus_\lambda\,
V^{(d)}_\lambda\otimes V^{(s)}_\lambda ,
\end{equation}
where $V^{(d)}_\lambda$ denotes the irreducible representation of
$U(d)$ with highest weight $\lambda$. The \emph{quantum Howe
transform} is the corresponding change of basis, from the occupation
numbers of the modes to the labels $\ket{\lambda,a,b}$, where $a$ and
$b$ label the vectors of the standard (Gelfand--Tsetlin) bases~\cite{molev2006gelfandtsetlin} of
$V^{(d)}_\lambda$ and $V^{(s)}_\lambda$.

\begin{theorem}[Quantum Howe transform, informal version of
\cref{thm:schur}]\label{thm:schur-informal}
For all $d,s\ge1$, every $L\ge1$ and every $\eps>0$, there is a
quantum circuit with $\poly(d,s,\log L,\log(1/\eps))$ gates that
implements the quantum Howe transform on all states of the array with
at most $L$ bosons up to error $\eps$ in operator norm.
\end{theorem}

Whether Howe duality has an efficient quantum transform was raised as an
open question in~\cite{berg2012schurweyl}. If every column contains exactly one boson, then the columns are
qudits, and the Howe transform reduces to the Schur
transform~\cite{bacon2006schur}. In general, a column that contains
$m$ bosons carries the symmetric power $\Sym^m(\C^d)$, and
\cref{thm:schur-informal} decomposes a product of $s$ such
representations at a cost that is only polylogarithmic in $m$. For
example, an array with two rows and two columns yields an efficient
Clebsch--Gordan transform for two arbitrarily large spins
(\cref{cor:sch-cg}). 

The main idea of the construction is to reduce everything to $SU(2)$.
We build the basis vectors of \eqref{eq:intro-howe} row by row, such
that every step commutes with the action of a unitary group. By
Schur's lemma, such a step is determined by its action on highest
weight vectors, where it has a simple explicit form. It therefore
suffices to move an arbitrary vector to a highest weight vector, apply
the step there, and move the result back. To this end, we use that any
two rows of the array form a collection of spins, one for each column,
which are rotated simultaneously by a copy of $SU(2)$. The quantum
Fourier transform over $SU(2)$ allows us to coherently raise a state
to the highest weight of this copy, while recording how far it was
moved. We show that repeating this for random pairs of rows quickly
brings every vector close to a highest weight vector.

Building on the quantum Howe transform, we develop efficient quantum Fourier transforms over all unitary groups $G=U(d)$ and $G=SU(d)$. Let
$D^\lambda_{ab}(g)$ denote the matrix elements of the irreducible
representation with highest weight $\lambda$ in the Gelfand--Tsetlin
basis, and let $d_\lambda$ be its dimension. The quantum Fourier
transform over $G$ is the change of basis
\begin{equation}\label{eq:intro-ud}
\ket{\lambda,a,b}\;\longmapsto\;\sqrt{d_\lambda}\;D^\lambda_{ab}
\ \in L^2(G),
\end{equation}
which reduces to \eqref{eq:intro-su2} for $G=SU(2)$. The bandlimit now
restricts the entries of the highest weight to $\abs{\lambda_i}\le B$.
As before, we store functions on the group by their weighted values on
a grid for which the bandlimited transform is an isometry.

\begin{theorem}[Quantum Fourier transforms over unitary groups,
informal version of \cref{thm:main-ud}]\label{thm:ud-informal}
Let $G=U(d)$ or $G=SU(d)$. For every $d\ge2$, every bandlimit $B\ge1$
and every $\eps>0$, there is a quantum circuit with
$\poly(d,\log B,\log(1/\eps))$ gates that implements the quantum
Fourier transform over $G$ at bandlimit $B$ up to error $\eps$ in
operator norm.
\end{theorem}

Whether there is an efficient transform over $SU(d)$ was raised as an
open question in~\cite{iyer2026sun}. Our construction follows the same
strategy as for $SU(2)$, where the
space $\C^{d\times d}$ of all matrices takes the place of $\R^4$. Up to a power of the determinant, every function $D^\lambda_{ab}$
extends to a polynomial on this space. We show that this polynomial
is, up to normalization, the basis vector $\ket{\lambda,a,b}$ of the
Howe transform for an array of size $d\times d$. The inverse Howe transform therefore prepares it as a
state of $d^2$ bosonic modes. It remains to restrict the polynomial to
the group. To this end, we use the QR decomposition $Z=RT$ in place of
polar coordinates, where $R$ is a product of rotations of two
coordinates and $T$ is upper triangular. The rotations can be sampled
on the grid one at a time, by the transform over $SU(2)$.

The new difficulty is that, in contrast to the radius, the triangular
factor $T$ does not separate from the function on the group. Only the
component of the state in which the entries of $T$ above the diagonal
are in their vacuum state yields the desired function, and the
amplitude of this component can be exponentially small. We resolve
this by multiplying the polynomial by a large power of the
determinant. On the group, this is only a phase, which is easily
undone. On the space of all matrices, however, it makes the diagonal
entries of $T$ much larger than the entries above the diagonal, so
that $T$ is effectively diagonal and the amplitude is close to one.
The required power is polynomial in $d$, $B$ and $1/\eps$. Since the
cost of the Howe transform is polylogarithmic in the number of bosons,
this only contributes logarithmic factors to the total cost.

Finally, we go beyond the unitary groups. The quantum Fourier
transform is defined in the same way for every compact Lie group, for
example for the orthogonal, the symplectic, and the exceptional groups,
and the bandlimit $B$ again bounds the highest weights of the
representations.

\begin{theorem}[Quantum Fourier transforms over compact Lie groups,
informal version of \cref{thm:lie-fixed}]\label{thm:lie-informal}
Let $G$ be a fixed compact Lie group. For every bandlimit $B\ge1$ and
every $\eps>0$, there is a quantum circuit with
$\poly(\log B,\log(1/\eps))$ gates that implements the quantum Fourier
transform over $G$ at bandlimit $B$, in suitable bases of its
irreducible representations, up to error $\eps$ in operator norm.
\end{theorem}

Note that \cref{thm:lie-informal} does not supersede
\cref{thm:ud-informal}, since the group is fixed and we do not control
how the cost depends on its rank.  Moreover, for general groups we do not
know of an analogue of the Gelfand--Tsetlin basis that is easy to
prepare. We therefore construct suitable bases of the representations
together with the circuit.

The proof is again a reduction to $SU(2)$, which carries over to every connected group $G$,
where the pairs of rows are replaced by a finite set of homomorphisms
from $SU(2)$ to $G$, one for each positive root. It remains to prepare
the functions $D^\lambda_{ab}$ for which $b$ is the highest weight
vector. By the Borel--Weil theorem~\cite{sepanski2007compact}, these functions span the space of
holomorphic sections of a line bundle on the flag manifold of $G$. For
$SU(2)$, these are simply the polynomials of bounded degree in one
complex variable, and the monomials form a basis. In general, we
construct a basis recursively, by splitting the sections according to
the order to which they vanish on a hypersurface. The main difficulty
is to implement this splitting by a well-conditioned map. To this end,
we show that close to the hypersurface, the sections behave like the
states of a harmonic oscillator, whose occupation number plays the
role of the order of vanishing. See \cref{sec:lie} for a more detailed explanation, including pointers to the relevant background and terminology. 
\subsection{Consequences and applications}
\label{sec:intro-applications}
Our transforms have two kinds of consequences. First, they yield
efficient circuits for several related transforms. Second, they are a
tool for estimating, learning and simulating systems with a continuous
symmetry. Here the quantum Fourier transform is used in two ways: as a
measurement of an unknown group element, which generalizes phase
estimation, and as a change of basis in which an interaction becomes
diagonal.
\paragraph{Further transforms.}
The Howe transform and the transform over $SU(2)$ yield the transforms
of \cref{tab:transforms}. We first consider the coupling of
representations. If a representation $V_\lambda$ of $U(d)$ is realized
on the rows of an array of bosonic modes, then appending a column with
$m$ bosons yields the tensor product $V_\lambda\otimes\Sym^m(\C^d)$,
which the Howe transform of the larger array decomposes. The
corresponding Clebsch--Gordan transform is therefore a composition of
two Howe transforms, with a cost that is polylogarithmic in $m$ and in
the entries of $\lambda$. The previously known
circuits~\cite{bacon2006schur,harrow2005thesis} couple one qudit at a
time. Moreover, a group element acts on the array simply by rotating
its rows. This yields efficient circuits for the representation
matrices $\pi_\lambda(g)$ of all irreducible representations, whose
dimension can be exponential in the number of qubits. Previously, such
circuits were known for the symmetric
representations~\cite{iyer2026sun}, and for general representations at
a cost that is polynomial in the entries of the highest
weight~\cite{jordan2008irreps}. For $SU(2)$, the problem goes back to
Zalka~\cite{zalka2004su2}, who sketched a circuit with polylogarithmic
cost.

The transform over $SU(2)$ further leads to transforms for orthogonal
polynomials, which map $\ket k$ to a state whose amplitudes are the
values of the polynomial of degree $k$ on a grid, multiplied by the
square roots of suitable weights. Three classical families arise from
the representations of $SU(2)$: the matrix elements are Jacobi
polynomials~\cite{varshalovich1988angularmomentum}, the Clebsch--Gordan coefficients are Hahn polynomials~\cite{koornwinder1981hahn},
and the recoupling coefficients of three spins are Racah polynomials~\cite{askey1979racah}.
In this way, one only obtains integer parameters. However, varying the
parameters of the Hahn transform can be described as a time evolution,
and by simulating this evolution, we extend all three transforms to
real parameters. Finally, for the spherical harmonics on the sphere
$S^2$, an efficient transform was constructed by a direct method in
recent joint work with Iyer, Jain, Mele and
Schatzki~\cite{harrow2026qsht}. The transform over
$SU(2)$ allows us to extend this result to spheres of every dimension,
on which the spherical harmonics are, in suitable coordinates,
products of Fourier modes and Jacobi polynomials with integer
parameters~\cite{vilenkin1993representation,meremianin2008hyperspherical}.

\begin{table}[t]
\centering
\small
\begin{tabular}{@{}llll@{}}
\toprule
Transform & Previously known & This work & \\
\midrule
Clebsch--Gordan, $V_\lambda\otimes\Sym^m(\C^d)$
& $\poly(d,B)$~\cite{bacon2006schur}
& $\poly(d,\log B)$ & \cref{thm:pieri}\\
& $m=1$: $\poly(d,\log B)$~\cite{bacon2006schur}\\
\addlinespace
Representation matrices $\pi_\lambda(g)$
& $\poly(d,B)$~\cite{jordan2008irreps}
& $\poly(d,\log B)$ & \cref{cor:rep}\\
& symmetric $\lambda$: $\poly(d,\log B)$~\cite{iyer2026sun}\\
\addlinespace
Jacobi, real $\alpha,\beta>-1$
& $\poly(B)$, trivial
& $\poly(\log B)$ & \cref{thm:opt-real}\\
& some fixed $\alpha=\beta$: $\poly(\log B)$~\cite{duong2026ultraspherical}\\
\addlinespace
Hahn, real $\alpha,\beta>-1$
& integer $\alpha,\beta$: $\widetilde O(B)$~\cite{prakash2026opt}
& $\poly(\log B)$ & \cref{thm:opt-real}\\
\addlinespace
Racah, real parameters & $\poly(B)$, trivial
& $\poly(\log B)$ & \cref{cor:racah}\\
\addlinespace
Spherical harmonics on $S^r$
& $\poly(r,B)$~\cite{herman2026riemannian}
& $\poly(r,\log B)$ & \cref{cor:spheres}\\
& $r=2$: $\poly(\log B)$~\cite{harrow2026qsht}\\
\bottomrule
\end{tabular}
\caption{Transforms that follow from our constructions, compared with
the circuits that were known before. The entries are numbers of
gates, where $B$ bounds the entries of $\lambda$, the number $m$ and
the degree of the polynomials, whose parameters have $\poly(\log B)$
bits. The trivial circuit decomposes the matrix of the transform into
rotations of two basis states. Our transforms are implemented up to
error $\eps$ in operator norm, with a further factor that is
polynomial in $\log(1/\eps)$. Some of them were also obtained in
concurrent work (\cref{sec:intro-concurrent}).}
\label{tab:transforms}
\end{table}

\paragraph{Phase estimation.}
In phase estimation~\cite{kitaev1995stabilizer,cleve1998revisited}, an unknown phase $\ee^{\ii\theta}$ acts on a
superposition of the labels $\ket k$ of the characters of $U(1)$. This
superposition describes a function on the circle, which the phase
shifts by $\theta$. We thus estimate $\theta$ by applying a Fourier
transform and measuring the position on the circle. The same picture
holds for the unitary groups. An unknown $g\in U(d)$ that acts on the
register $\ket a$ of a superposition of the labels
$\ket{\lambda,a,b}$ translates a function on the group, and we
estimate $g$ by applying the quantum Fourier transform over $U(d)$ and
measuring the position on the grid. The state of the register $\ket b$
is not affected by $g$ and can be chosen freely. We show that, with a
suitable choice, every \emph{covariant} measurement takes this form,
that is, every measurement for which rotating the state by $g$ also
rotates the outcome by $g$ (\cref{thm:covariant}). Many estimation
problems with a symmetry have an optimal measurement of this
kind~\cite{holevo1982probabilistic,chiribella2005estimation}. Although the outcome is
restricted to the grid, its moments up to any chosen degree agree
exactly with those of the ideal continuous measurement.

\paragraph{Tomography.}
Our main application of these measurements is to learn an unknown
unitary, or more generally an unknown isometry $V\colon\C^r\to\C^d$,
from queries. We apply the queries in parallel to an entangled probe
state and perform a covariant measurement~\cite{acin2001dynamics,chiribella2005estimation}. As in phase estimation, the
Fourier transform is always the same, and the accuracy is determined
by the weights of the different representations in the probe. We
construct weights for which the measurement learns $V$ to diamond
distance $\eps$ with probability at least $1-\delta$ from
\begin{equation}\label{eq:intro-tomography}
O\Bigl(\frac{d\,(d+\log(1/\delta))}{\eps}\Bigr)
\ \text{ queries if }r=d,
\qquad
O\Bigl(\frac{r\,(d+\log(1/\delta))}{\eps^2}\Bigr)
\ \text{ queries if }r<d
\end{equation}
(\cref{thm:tomography}). We prove that both numbers are optimal in all
parameters, also among sequential procedures, as long as only $V$
itself is queried, and neither its inverse nor a controlled version
(\cref{thm:tomography-lower}).
In particular, a failure probability as small as $\ee^{-d}$ only costs
a constant factor. For constant $\delta$, the optimal numbers of
queries were
known~\cite{haah2023query,mele2025diamond,chen2026channel,chen2026boundary},
and for unitaries, they were recently achieved by a covariant
measurement after parallel queries~\cite{he2026parallel}. For $r<d$,
the upper bound was obtained for all $\delta$
in~\cite{yoshida2026covariant}. Our
transform moreover provides an efficient circuit for the measurement.
Apart from two Schur transforms on the queried systems, the procedure
only requires $\poly(d,\log(1/\eps),\log(1/\delta))$ gates. We
further extend these results to channels of bounded Kraus rank
(\cref{cor:channel-confidence}).

\paragraph{Lattice gauge theory.}
A quantum particle in a potential can be simulated by using the
Fourier transform to switch between momentum space, where the kinetic
energy is diagonal, and position space, where the potential is
diagonal~\cite{zalka1998simulating,wiesner1996simulations}. A lattice gauge theory has the same structure. In the
Hamiltonian formulation of Kogut and
Susskind~\cite{kogut1975hamiltonian}, every link of the lattice
carries a particle that moves on the gauge group. Its kinetic energy
is diagonal in the basis of the irreducible representations, whereas
the interactions are diagonal in the basis of the group elements. The
quantum Fourier transform over $SU(N)$ connects the two bases. It
allows us to implement the interactions as functions of the group
elements, which are computed by simple arithmetic, instead of
expressing them by Clebsch--Gordan
coefficients~\cite{byrnes2006lattice,rhodes2024exponential} or
replacing the gauge group by a finite
subgroup~\cite{alexandru2019gluon,gustafson2022primitive}.
Moreover,
since our grid integrates bandlimited functions exactly, the
discretization of the group does not introduce any error. Combined
with the algorithm of~\cite{tong2022provably}, which was worked out
for $U(1)$ and $SU(2)$, this gives a simulation of $SU(N)$ lattice
gauge theories for all $N$. Up to logarithmic factors, the number of
gates is linear in the volume and in the evolution time, and it is
polynomial in $N$ and in the logarithm of the electric cutoff
(\cref{thm:lgt-sim}).

\paragraph{The hidden subgroup problem.}
Many of the transforms over finite groups were developed for the
hidden subgroup problem~\cite{beals1997symmetric,moore2006generic,childs2010algebraic}. We
study what the transform over $SU(2)$ contributes to this problem for
the simplest example, the group of all rotations about an unknown
axis. Two copies of the corresponding hidden subgroup state determine
the axis up to the optimal accuracy of order $1/B$ with constant
probability, by a joint measurement with $\poly(\log B)$ gates. If instead only a
classical record passes from the first copy to the second, the optimal
probability of reaching this accuracy is of order $B^{-1/2}$, and with a
single copy it is of order $B^{-1}$ (\cref{thm:hsp-axis}). We do not obtain
a quantum advantage outside the oracle setting, since for a continuous group, evaluating a
function that hides the subgroup on a grid does not produce these
states. Whether there is a natural problem for which the transform
yields a superpolynomial speedup remains open.

\subsection{Related work}\label{sec:intro-related}
Classical fast Fourier transforms, which were the starting point
of~\cite{low2007su2}, are known for the
sphere~\cite{driscoll1994sphere,healy2003ffts}, for $SO(3)$ and
$SU(2)$~\cite{kostelec2008rotation,delgado2026su2fft}, and for compact
Lie groups in general~\cite{maslen1998compact}. They separate the
variables, which reduces the problem to transforms for orthogonal
polynomials. Our construction for $SU(2)$ does not follow this route,
and instead yields these transforms as a consequence. The quantum
Fourier transforms over finite
groups~\cite{beals1997symmetric,moore2006generic,kawano2016symmetric,bruinsma2026symmetric,rajakumar2026symmetric}
proceed along a chain of subgroups and sum over the cosets of each
subgroup in the next one, which are no longer finite in number for a
continuous group.

Efficient quantum transforms for orthogonal polynomials are known for
the Hermite polynomials~\cite{jain2025hermite}, for the Laguerre,
Charlier, Meixner and Krawtchouk
polynomials~\cite{prakash2026opt,guan2026kravchuk}, and for the
ultraspherical polynomials with a fixed integer
parameter~\cite{duong2026ultraspherical}. For the Jacobi and Hahn
polynomials, a transform with polylogarithmic cost was left open
in~\cite{prakash2026opt}. For the spherical harmonics on the sphere $S^2$, a direct and efficient
transform was constructed in~\cite{harrow2026qsht}. For spheres of higher
dimension, a circuit whose cost is polynomial in the dimension and in
the bandlimit was given in~\cite{herman2026riemannian}. The work that is
related to our applications is discussed in
\cref{sec:phase,sec:applications}.

\paragraph{Concurrent work.}\label{sec:intro-concurrent}
While we were preparing this manuscript for publication, independent work by
Prakash, Sureshbabu, Buts, and Chakrabarti~\cite{prakash2026su2}
appeared, which developed a different proof of an efficient quantum
Fourier transform over $SU(2)$. Their proof also maps the Fourier
basis functions to states of a harmonic oscillator in four
dimensions, but it passes through the bound states of the hydrogen
atom. From this transform, they obtain the Jacobi and Hahn transforms
with integer parameters, the Clebsch--Gordan transform for two spins,
a Schur transform for qubits with polylogarithmic depth, and
transforms for the spherical harmonics on spheres of every dimension.
Slightly earlier, Sethi and Bao~\cite{sethi2026hahn} obtained an efficient
Hahn transform for real parameters in a fixed bounded range.

Besides the transform over $SU(2)$, our work considers the quantum
Howe transform and quantum Fourier transforms over arbitrary unitary groups $U(d)$, $SU(d)$
and general compact Lie groups, the Jacobi, Hahn and Racah transforms
with real parameters, and applications to
tomography and lattice gauge theory.

\paragraph{AI disclosure.}
 An efficient quantum Fourier transform over $SU(2)$ was first obtained in this project by GPT 5.6 Sol. The authors subsequently developed a different and simpler proof, presented here, which also inspired the quantum Howe transform and the resulting extension to arbitrary unitary groups. Several of the technical challenges in making the quantum Howe transform efficient were solved by GPT 5.6 Sol or GPT 6 Astra and later simplified by the authors.  Finally, GPT 6 Astra was used to develop the efficient quantum Fourier transform over all compact Lie groups. We used a combination of Fable 5.2 and a fine-tuned local model to assist with writing. The authors  take full responsibility for the content of this paper.

\paragraph{Acknowledgments.}
A.S.\ is supported by a Google PhD Fellowship and the Simons Foundation
(MP-SIP-00001553, AWH). A.W.H.\ is supported by
the Simons Foundation (MP-SIP-00001553, AWH) and NSF grant PHY-2325080.

\section{Quantum Fourier transform over \texorpdfstring{$SU(2)$}{SU(2)}}\label{sec:su2}

In this section, we construct the quantum Fourier transform over $SU(2)$. We first define the transform (\cref{sec:su2-problem}) and outline our strategy (\cref{sec:su2-strategy}). The following subsections carry out the construction on continuous registers and culminate in \cref{thm:continuum}, which expresses the transform as an exact composition of $O(\log B)$ elementary operations, where $B$ is the bandlimit. Their implementation as a finite quantum circuit is the subject of \cref{sec:finite}, where we prove our main result for $SU(2)$ (\cref{prop:finite-su2}).

%======================================================================
\subsection{Preliminaries}\label{sec:su2-problem}

The group $SU(2)$ consists of the $2\times2$ unitary matrices of unit determinant. Its irreducible representations are labelled by an integer $n\ge0$, which corresponds to the spin $j=n/2$ of the physics literature~\cite{varshalovich1988angularmomentum,sakurai2020modernqm}. We realize them on the symmetric subspace $V_n=\Sym^n(\C^2)\subseteq(\C^2)^{\otimes n}$, on which a group element $g$ acts by $\Sym^n(g)=g^{\otimes n}|_{V_n}$. An orthonormal basis of $V_n$ is given by the Dicke states $\ket{n,r}$ for $0\le r\le n$, where $\ket{n,r}$ is the normalized symmetrization of $e_1^{\otimes r}\otimes e_2^{\otimes(n-r)}$. In the physics convention, $\ket{n,r}$ is the state $\ket{j,m}$ with $m=r-j$. We write $D^{(n)}_{rs}(g)=\bra{n,r}\Sym^n(g)\ket{n,s}$ for the matrix coefficients of $V_n$, which are the Wigner functions of angular momentum theory up to convention-dependent signs. Expanding the tensor power yields the explicit formula
\begin{equation}\label{eq:D-explicit}
D^{(n)}_{rs}(A)=\sum_{k}\frac{\sqrt{r!\,(n-r)!\,s!\,(n-s)!}}{k!\,(r-k)!\,(s-k)!\,(n-r-s+k)!}\;A_{11}^{\,k}A_{12}^{\,r-k}A_{21}^{\,s-k}A_{22}^{\,n-r-s+k},
\end{equation}
where $k$ runs over $\max(0,r+s-n)\le k\le\min(r,s)$.
Note that the right-hand side is defined for every complex $2\times2$ matrix $A$ and is a homogeneous polynomial of degree $n$ in its entries. This extension of the matrix coefficients beyond the group is the starting point of our construction.

By the Peter--Weyl theorem and Schur orthogonality~\cite{hall2015lie,folland2016harmonicanalysis}, the functions $\sqrt{n+1}\,D^{(n)}_{rs}$ form an orthonormal basis of $L^2(SU(2))$ with respect to the normalized Haar measure $\dd{g}$. The quantum Fourier transform over $SU(2)$ is the unitary map that sends a representation label to the corresponding basis function,
\begin{equation}\label{eq:qft-su2}
\mathrm{QFT}_{SU(2)}\ket{n,r,s}=\sqrt{n+1}\;D^{(n)}_{rs}\ \in L^2(SU(2)).
\end{equation}
We construct the circuit in this ``Fourier synthesis'' direction; the QFT is sometimes also defined as the inverse of this operation (``Fourier analysis'').

To implement the transform on a quantum computer, both its input and its output have to be made finite. On the input side, we fix a bandlimit $B\ge1$ and restrict to the space $\calH_B=\operatorname{span}\{\ket{n,r,s}:0\le r,s\le n\le B\}$, which has dimension $d_B=\sum_{n=0}^{B}(n+1)^2=\Theta(B^3)$, and whose labels fit in $O(\log B)$ qubits. We write $\calB_B=\mathrm{QFT}_{SU(2)}\,\calH_B$ for the corresponding space of bandlimited functions and $\calV_n$ for the span of the coefficients $D^{(n)}_{rs}$ of degree $n$, so that $\calB_B=\bigoplus_{n\le B}\calV_n$.

On the output side, we represent a function on the group by its weighted values on a grid of $\Theta(B^3)$ points, which discretize $\mathrm{SU(2)}$. The grid is defined in \cref{sec:grid}, where we show that weighted sampling is an isometry on $\calB_B$ (\cref{prop:su2-exact}). Its composition with Fourier synthesis on $\calH_B$ is the map $\mathrm{QFT}^{\mu}_{SU(2),B}$, given in \eqref{eq:qft-su2-grid}, which our circuit implements. Our goal is a circuit whose size is polynomial in $\log B$ and in the logarithm of the inverse accuracy, in analogy with the quantum Fourier transform over $\Z_N$.

Throughout, we parametrize $SU(2)$ by the Hopf coordinates $\chi\in[0,\pi/2]$ and $\theta,\varphi\in\R/2\pi\Z$,
\begin{equation}\label{eq:hopf}
g(\chi,\theta,\varphi)=\begin{pmatrix}\cos\chi\,\ee^{\ii\theta}&\sin\chi\,\ee^{\ii\varphi}\\-\sin\chi\,\ee^{-\ii\varphi}&\cos\chi\,\ee^{-\ii\theta}\end{pmatrix},
\qquad
\dd{g}=\frac{\dd{x}}{2}\,\frac{\dd{\theta}}{2\pi}\,\frac{\dd{\varphi}}{2\pi}\quad\text{with }x=\cos2\chi,
\end{equation}
in which the Haar measure takes a simple form\footnote{The points $(\cos\chi\,\ee^{\ii\theta},\sin\chi\,\ee^{\ii\varphi})$ parametrize the unit sphere $S^3\subset\C^2$, whose volume element is $\sin\chi\cos\chi\,\dd\chi\,\dd\theta\,\dd\varphi$ and whose volume is $2\pi^2$. The identification of $SU(2)$ with this sphere is recalled in \cref{sec:su2-strategy}.}.  The remainder of this section constructs the continuum transform \eqref{eq:qft-su2} on $\calH_B$. The passage from the continuum to the grid is part of the finite implementation in \cref{sec:finite}.

%======================================================================
\subsection{Proof strategy}\label{sec:su2-strategy}

Before describing our construction, let us explain why the transform \eqref{eq:qft-su2} is difficult to implement directly. The form of $\mathrm{SU(2)}$ already gives a natural starting point. By \eqref{eq:D-explicit}, the two angles $\theta$ and $\varphi$ enter the matrix coefficients only through phases,
\begin{equation}\label{eq:D-coords}
D^{(n)}_{rs}\bigl(g(\chi,\theta,\varphi)\bigr)=d^{(n)}_{rs}(\chi)\;\ee^{\ii(r+s-n)\theta}\,\ee^{\ii(r-s)\varphi},
\end{equation}
where $d^{(n)}_{rs}$ is a real linear combination of the products $\cos^{n-r-s+2k}\!\chi\,\sin^{r+s-2k}\!\chi$. The two angular exponentials are Fourier modes, which ordinary quantum Fourier transforms produce. The difficulty lies in the latitude factor $d^{(n)}_{rs}(\chi)$. Writing $a=r+s-n$ and $b=r-s$ for the two angular frequencies, one finds from \eqref{eq:D-explicit} that
\[
d^{(n)}_{rs}(\chi)\;\propto\;\cos^{\abs{a}}\!\chi\,\sin^{\abs{b}}\!\chi\;P^{(\abs{b},\abs{a})}_k(\cos2\chi),\qquad k=\tfrac12\bigl(n-\abs{a}-\abs{b}\bigr),
\]
where $P^{(\alpha,\beta)}_k$ denotes the Jacobi polynomial of degree $k$~\cite{szego1975orthogonalpolynomials}. Separating the variables thus reduces the transform over $SU(2)$ to a family of Jacobi transforms, controlled on the parameters $(a,b)$. This is the route taken by classical fast algorithms~\cite{driscoll1994sphere,kostelec2008rotation}, but an efficient quantum Jacobi transform for general parameters was not known: efficient circuits are known for the Hermite transform~\cite{jain2025hermite}, for the Laguerre transform~\cite{prakash2026opt} and for the ultraspherical polynomials with a fixed integer parameter~\cite{duong2026ultraspherical}, while the Jacobi transform for general parameters was left open in~\cite{prakash2026opt}. Nor can the latitude factor be prepared term by term from the explicit formula \eqref{eq:D-explicit}. On the group, its monomials are far from orthogonal, and they can be exponentially larger in $n$ than their sum.

We take a different route, which avoids the latitude coordinate altogether by working in a larger space in which the group is embedded. As we explain below, each monomial of \eqref{eq:D-explicit} corresponds to an eigenstate of a harmonic oscillator there. These eigenstates are orthonormal, and the sum \eqref{eq:D-explicit} becomes an ordinary superposition. In particular, our construction also yields efficient Jacobi transforms for all nonnegative integer parameters (\cref{cor:jacobi}), which we extend to real parameters in \cref{sec:opt-real}. To this end, identify $\R^4$ with $\C^2$ and associate to $(z,w)\in\C^2$ the matrix
\begin{equation}\label{eq:Q}
Q(z,w)=\begin{pmatrix}z&w\\-\ol w&\ol z\end{pmatrix}=R\,g,\qquad R=\sqrt{\abs{z}^2+\abs{w}^2},\quad g\in SU(2).
\end{equation}
Since $Q^\dagger Q=(\abs{z}^2+\abs{w}^2)I$, every nonzero $(z,w)$ factors uniquely in this way, which identifies $SU(2)$ with the unit sphere $S^3\subset\R^4$. In the coordinates \eqref{eq:hopf} we have $z=R\cos\chi\,\ee^{\ii\theta}$ and $w=R\sin\chi\,\ee^{\ii\varphi}$. Left and right multiplication by elements of $SU(2)$ preserve this form and $\det Q=R^2$. They hence act on $\R^4$ by rotations, and by uniqueness of the Haar measure, $\dd{g}$ is the normalized surface measure on $S^3$. Moreover, the homogeneity of \eqref{eq:D-explicit} gives $D^{(n)}_{rs}(Q)=R^n\,D^{(n)}_{rs}(g)$, so each matrix coefficient is the restriction to $S^3$ of a homogeneous polynomial on $\R^4$.

The advantage of flat space is that it admits a basis of wavefunctions which are cheap to prepare, namely the eigenstates of the harmonic oscillator, which are built from functions of only one or two coordinates. Our plan is therefore to prepare a state on $\R^4$ that factors, in polar coordinates, into a radial profile depending only on $n$ and the desired function $\sqrt{n+1}\,D^{(n)}_{rs}$ on the sphere, and to subsequently remove the radial profile. For the first part, we choose a Gaussian radial weight and consider the state
\begin{equation}\label{eq:target-state}
\frac{\ee^{-R^2/2}}{\pi\sqrt{n!}}\;D^{(n)}_{rs}(Q)\qquad\xmapsto{\ \text{polar coordinates}\ }\qquad\gamma_{n+1}(R)\otimes\sqrt{n+1}\,D^{(n)}_{rs}(g),
\end{equation}
where $\gamma_p(R)=\sqrt{2/p!}\,R^{p+1/2}\ee^{-R^2/2}$ is a normalized radial state and the volume element of $\R^4$ has been absorbed into the radial factor. Note that the Peter--Weyl normalization $\sqrt{n+1}$ arises automatically from the radial integral. We will show that \eqref{eq:target-state} is an eigenstate of the four-dimensional isotropic harmonic oscillator with exactly $n$ quanta and no radial excitation.

\begin{remark}\label{rem:symmetry}
The product form in \eqref{eq:target-state} is a consequence of symmetry alone. Suppose that a family of functions $\psi_{rs}$ on $\R^4$, $0\le r,s\le n$, transforms under left and right multiplication like the matrix coefficients, i.e.\ $\psi(aXb^{-1})=\Sym^n(a)\,\psi(X)\,\Sym^n(b)^{-1}$ for all $a,b\in SU(2)$. On each sphere, such a family spans a copy of $V_n\otimes V_n^*$, which occurs in $L^2(S^3)$ exactly once by the Peter--Weyl theorem, so Schur's lemma yields $\psi_{rs}(Rg)=\rho(R)\,D^{(n)}_{rs}(g)$ for a single radial function $\rho$. The oscillator singles out one such family in each of its levels: the level with $N$ quanta decomposes as $\bigoplus_{0\le j\le N/2}V_{N-2j}\otimes V_{N-2j}^*$, where $j$ counts the radial excitations and is the power of the determinant of $Q$ (\cref{rem:levels}), and \eqref{eq:target-state} is the state with weights $(r,s)$ in the summand $j=0$ of the level $N=n$. The symmetry argument itself is not used in the proofs below.
\end{remark}

It remains to prepare the state \eqref{eq:target-state}, for which we use the explicit formula \eqref{eq:D-explicit}. It expresses $D^{(n)}_{rs}(Q)$ as a sum of monomials $Q^{\mathbf m}=\prod_{ij}Q_{ij}^{m_{ij}}$, indexed by $2\times2$ tables $\mathbf m=(m_{ij})$ of nonnegative integers with row sums $(r,n-r)$ and column sums $(s,n-s)$. On the other hand, the oscillator has an orthonormal basis of eigenstates labelled by such tables, with $m_{ij}$ quanta in a mode associated with the entry $Q_{ij}$, and the eigenstate with table $\mathbf m$ is a Gaussian times $Q^{\mathbf m}/\sqrt{\mathbf m!}$, up to corrections of lower degree. These corrections have a simple generating function, in which they are governed by the determinant of a $2\times2$ matrix of auxiliary variables. The matrix coefficients of a symmetric power are generated by matrices of rank one, for which this determinant vanishes, and hence the corrections cancel in the sum. Equivalently, $D^{(n)}_{rs}(Q)$ is a harmonic polynomial (\cref{rem:harmonic}). The state \eqref{eq:target-state} is therefore a superposition of oscillator eigenstates whose amplitudes are the coefficients of \eqref{eq:D-explicit}, rescaled by $\sqrt{\mathbf m!}$. These amplitudes have a simple meaning. The $n$ tensor factors of $\bra{n,r}g^{\otimes n}\ket{n,s}$ each carry a row and a column index, and a table records how many factors carry each pair of indices. The squared amplitude of a table is the probability $P_{nrs}(k)$ that a random arrangement of $r$ ones among the row indices and a random arrangement of $s$ ones among the column indices have $k$ ones in common, which is a hypergeometric distribution. Altogether, the construction is the composition of three maps:
\begin{equation}\label{eq:pipeline}
\begin{aligned}
\ket{n,r,s}\ &\xmapsto{\ \calL\ }\ \sum_k\sqrt{P_{nrs}(k)}\,\ket{\mathbf m(k)}\ \xmapsto{\ \calG\ }\ \frac{\ee^{-R^2/2}}{\pi\sqrt{n!}}\,D^{(n)}_{rs}(Q)\;=\;\gamma_{n+1}\otimes\sqrt{n+1}\,D^{(n)}_{rs}\\
&\xmapsto{\ \text{uncompute }\gamma_{n+1}\ }\ \sqrt{n+1}\,D^{(n)}_{rs},
\end{aligned}
\end{equation}
where the equality is the passage to polar coordinates in \eqref{eq:target-state}. The \emph{encoder} $\calG$ maps each occupation table to the corresponding oscillator eigenstate, and it is assembled from one-dimensional state preparations, ordinary Fourier transforms and changes of coordinates (\cref{sec:su2-encoder}). The \emph{loader} $\calL$ prepares the superposition of occupation tables described above, which the encoder maps to the state \eqref{eq:target-state}, as we show in \cref{sec:su2-loader}. The last map removes the radial profile (\cref{sec:su2-eraser}), and this is where the nonabelian nature of the problem enters. The radial states $\gamma_{n+1}$ for different $n$ are not orthogonal, so removing the radial profile amounts to reading the degree $n$ coherently from the angular state. We accomplish this with reflections about low-energy subspaces of the oscillator, which compare $n$ to a threshold without disturbing the state. Their analysis rests on a description of the polynomials of bounded degree in polar coordinates (\cref{prop:filtration}).

%======================================================================
\subsection{The oscillator encoder}\label{sec:su2-encoder}

We construct a unitary $\calG$ that maps occupation tables to wavefunctions on $\R^4$, and show that the image of a table $\mathbf m$ is a Gaussian times the monomial $Q^{\mathbf m}$, up to corrections of lower degree, which we determine through a generating function. The circuit for $\calG$ only uses one-dimensional radial states, ordinary Fourier transforms and linear changes of coordinates.

We first construct the encoder for a single plane $\C=\R^2$. The eigenstates of the planar harmonic oscillator $\tfrac12(-\Delta+\abs{z}^2)$ are Gaussians times polynomials in $z$ and $\ol z$. A convenient basis is given by the \emph{complex Hermite functions} $h_{pq}$ with $p,q\in\N$~\cite{ito1952complexwiener,ghanmi2013complexhermite}, which carry $p$ quanta in one circular mode of the oscillator and $q$ quanta in the other. We define them by their generating function
\begin{equation}\label{eq:hpq-gen}
\sum_{p,q\ge0}h_{pq}(z)\,\frac{a^pb^q}{\sqrt{p!\,q!}}=\frac1{\sqrt\pi}\exp\Bigl(-\frac{\abs{z}^2}2+az+b\ol z-ab\Bigr).
\end{equation}
Expanding the right-hand side in powers of $a$ and $b$ shows that
\begin{equation}\label{eq:hpq}
h_{pq}(z)=\frac{\ee^{-\abs{z}^2/2}}{\sqrt{\pi\,p!\,q!}}\Bigl(z^p\ol z^{\,q}+\text{terms of lower degree}\Bigr),
\end{equation}
where the terms of lower degree stem from the factor $\ee^{-ab}$ and are real multiples of $z^{p-l}\ol z^{\,q-l}$ with $1\le l\le\min(p,q)$.
The functions with $q=0$ have no such terms. They are the \emph{vortices} $\Phi_p=h_{p0}=z^p\ee^{-\abs{z}^2/2}/\sqrt{\pi\,p!}$. Vortices are easy to prepare. In polar coordinates $z=\rho\,\ee^{\ii\alpha}$, we have $\Phi_p=\rho^{-1/2}\gamma_p(\rho)\cdot\ee^{\ii p\alpha}/\sqrt{2\pi}$ with the radial states $\gamma_p$ of \eqref{eq:target-state}, where the factor $\rho^{-1/2}$ is the square root of the Jacobian of the change of variables. The map $\ket p\mapsto\Phi_p$ is thus implemented by preparing $\gamma_p$ controlled on $p$, applying a Fourier transform on the circle that maps the label $\ket p$ to the mode $\ee^{\ii p\alpha}/\sqrt{2\pi}$, and changing from polar to Cartesian coordinates. A general $h_{pq}$ is obtained from two vortices. The main idea is that a Fourier transform of one coordinate converts the two circular modes of a plane into its two Cartesian modes.

\begin{lemma}[Circular and Cartesian modes]\label{lem:pairing}
Let $W$ be the unitary on $L^2(\R^2)$ that Fourier transforms the variable $y$ of $z=x+\ii y$, with the new variable $\wh y$, and then makes the orthogonal change of coordinates to $X=(x+\wh y)/\sqrt2$ and $Y=(x-\wh y)/\sqrt2$. Then, for all $p,q\in\N$,
\[
W\,h_{pq}=\psi_p(X)\,\psi_q(Y),
\]
where $\psi_n(t)=(2^nn!\sqrt\pi)^{-1/2}H_n(t)\,\ee^{-t^2/2}$ are the Hermite functions. In particular, a vortex is mapped to $W\Phi_p=\psi_p(X)\,\phi_0(Y)$ with the Gaussian vacuum $\phi_0(t)=\pi^{-1/4}\ee^{-t^2/2}$.
\end{lemma}
\begin{proof}
In \eqref{eq:hpq-gen}, the linear part of the exponent is $az+b\ol z=(a+b)x+\ii(a-b)y$. With the convention $\calF f(k)=(2\pi)^{-1/2}\int\ee^{-\ii kt}f(t)\dd t$, we have $\calF[\ee^{-t^2/2+ct}](k)=\ee^{(c-\ii k)^2/2}$. The Fourier transform of $y$ therefore preserves the Gaussian, turns the linear part into $(a+b)x+(a-b)\wh y=\sqrt2\,(aX+bY)$, and changes the constant from $-ab$ to $-ab-\tfrac12(a-b)^2=-\tfrac12(a^2+b^2)$. Hence $W$ maps the right-hand side of \eqref{eq:hpq-gen} to
\[
\pi^{-1/2}\exp\bigl(-\tfrac12X^2+\sqrt2\,aX-\tfrac12a^2\bigr)\,\exp\bigl(-\tfrac12Y^2+\sqrt2\,bY-\tfrac12b^2\bigr).
\]
By the generating function $\ee^{2ts-s^2}=\sum_nH_n(t)\,s^n/n!$ of the Hermite polynomials, the first exponential is $\pi^{1/4}\sum_p\psi_p(X)\,a^p/\sqrt{p!}$, and similarly for the second. Comparing coefficients of $a^pb^q$ proves the claim, which is legitimate because both sides are entire functions of $(a,b)$ with values in $L^2$.
\end{proof}

The Hermite functions form an orthonormal basis of $L^2(\R)$ and $W$ is unitary, so the functions $h_{pq}$ form an orthonormal basis of $L^2(\R^2)$. Moreover, the lemma shows how to obtain $h_{pq}$ from two vortices. Take two planes that hold the vortices $\Phi_p$ and $\Phi_q$. Applying $W$ to each of them yields $\psi_p(X_1)\,\phi_0(Y_1)\,\psi_q(X_2)\,\phi_0(Y_2)$, so that each vortex has become a Hermite function in one coordinate and the vacuum in the other. Applying $W^\dagger$ to the plane of the two occupied coordinates $(X_1,X_2)$ then yields $h_{pq}$ on this plane, while $Y_1$ and $Y_2$ remain in the vacuum. We call this sequence of operations the \emph{pairing} of the two vortices. It maps $\Phi_p\otimes\Phi_q$ to $h_{pq}\otimes\phi_0\otimes\phi_0$, and it consists of three Fourier transforms of single coordinates and three orthogonal changes of coordinates in the plane.

\begin{remark}[Hermite functions]\label{rem:hermite}
By \cref{lem:pairing}, preparing the vortex $\Phi_n$, applying $W$ and unpreparing the vacuum $\phi_0(Y)$ implements the quantum Hermite transform $\ket n\mapsto\psi_n$, on finite registers with $\poly(\log(K+2),\log(1/\eta))$ gates for the degrees $n\le K$ and error $\eta$ (steps (1) and (2) in the proof of \cref{prop:finite-encoder}). The circuit of~\cite{jain2025hermite} already achieves this scaling, and the steps above only illustrate that it can be achieved without fast-forwarding and quantum phase estimation.
\end{remark}

We now turn to $\R^4=\C^2$. An \emph{occupation table} is a matrix $\mathbf m=(m_{ij})\in\N^{2\times2}$, for which we write $\abs{\mathbf m}=\sum_{ij}m_{ij}$, $\mathbf m!=\prod_{ij}m_{ij}!$ and $Q^{\mathbf m}=\prod_{ij}Q_{ij}^{m_{ij}}$. We define the encoder $\calG\colon\ell^2(\N^{2\times2})\to L^2(\R^4)$ by
\begin{equation}\label{eq:encoder}
\calG\ket{\mathbf m}=(-1)^{m_{21}}\,h_{m_{11},m_{22}}(z)\,h_{m_{12},m_{21}}(w).
\end{equation}
Each entry of $Q$ is paired with its complex conjugate, that is, $z$ with $\ol z$ and $w$ with $-\ol w$, and the sign accounts for the minus sign in $Q_{21}=-\ol w$.
Recall that the four entries $Q_{11}=z$, $Q_{12}=w$, $Q_{21}=-\ol w$ and $Q_{22}=\ol z$ of the matrix \eqref{eq:Q} are linearly independent linear functions on $\R^4$, so that the monomials $Q^{\mathbf m}$ form a basis of the polynomials on $\R^4$. For a $2\times2$ matrix $T$ of complex numbers, we write $T^{\mathbf m}=\prod_{ij}T_{ij}^{m_{ij}}$ and $T\cdot Q=\sum_{ij}T_{ij}Q_{ij}$.

\begin{proposition}[Oscillator encoder]\label{prop:encoder}
The map $\calG$ is unitary, and for every $2\times2$ matrix $T$ of complex numbers,
\begin{equation}\label{eq:encoder-gen}
\sum_{\mathbf m}\calG\ket{\mathbf m}\,\frac{T^{\mathbf m}}{\sqrt{\mathbf m!}}=\frac1\pi\exp\Bigl(-\frac{R^2}2+T\cdot Q-\det T\Bigr).
\end{equation}
In particular, for every occupation table $\mathbf m$,
\begin{equation}\label{eq:encoder-formula}
\calG\ket{\mathbf m}=\frac{\ee^{-R^2/2}}{\pi\sqrt{\mathbf m!}}\Bigl(Q^{\mathbf m}+\text{terms of lower degree}\Bigr),
\end{equation}
and consequently, for every $K\ge0$,
\begin{equation}\label{eq:number-degree}
\calG\,\operatorname{span}\{\ket{\mathbf m}:\abs{\mathbf m}\le K\}=\ee^{-R^2/2}\,\mathrm{Pol}_{\le K},
\end{equation}
where $\mathrm{Pol}_{\le K}$ denotes the space of polynomials of degree at most $K$ on $\R^4$.
The map $\calG$ is implemented by four vortex preparations, two pairings, the unpreparation of four Gaussian vacua, and the sign $(-1)^{m_{21}}$. It consumes the table register.
\end{proposition}
\begin{proof}
Unitarity follows from the fact that the $h_{pq}$ form an orthonormal basis of $L^2(\R^2)$. For \eqref{eq:encoder-gen}, we insert \eqref{eq:encoder} and sum over the two planes separately. By \eqref{eq:hpq-gen} with $(a,b)=(T_{11},T_{22})$, the sum over $m_{11}$ and $m_{22}$ is $\pi^{-1/2}\exp(-\abs{z}^2/2+T_{11}z+T_{22}\ol z-T_{11}T_{22})$. The sign $(-1)^{m_{21}}$ replaces $T_{21}$ by $-T_{21}$, so the sum over $m_{12}$ and $m_{21}$ is \eqref{eq:hpq-gen} with $(a,b)=(T_{12},-T_{21})$, that is, $\pi^{-1/2}\exp(-\abs{w}^2/2+T_{12}w-T_{21}\ol w+T_{12}T_{21})$. The product of the two is the right-hand side of \eqref{eq:encoder-gen}, since $T\cdot Q=T_{11}z+T_{12}w-T_{21}\ol w+T_{22}\ol z$. Both sides of \eqref{eq:encoder-gen} are entire functions of $T$ with values in $L^2(\R^4)$, so we may compare coefficients. The coefficient of $T^{\mathbf m}$ in $\exp(T\cdot Q)$ is $Q^{\mathbf m}/\mathbf m!$, and every factor $\det T$ contributes two of the variables $T_{ij}$ and no entry of $Q$, which gives \eqref{eq:encoder-formula}. Finally, by \eqref{eq:encoder-formula} the functions $\calG\ket{\mathbf m}$ with $\abs{\mathbf m}\le K$ lie in $\ee^{-R^2/2}\,\mathrm{Pol}_{\le K}$. They are linearly independent, and their number is the number of monomials $Q^{\mathbf m}$ of degree at most $K$, which is the dimension of $\mathrm{Pol}_{\le K}$. This proves \eqref{eq:number-degree}. The implementation is given by the pairing of \cref{lem:pairing}, applied once to the vortices with the labels $(m_{11},m_{22})$ and once to those with the labels $(m_{12},m_{21})$.
\end{proof}

By \eqref{eq:encoder-formula}, $\calG\ket{\mathbf m}$ is a Gaussian times a polynomial of degree $\abs{\mathbf m}$, and it is an oscillator eigenstate with $\abs{\mathbf m}$ quanta. The identity \eqref{eq:number-degree} thus equates the number of quanta of an oscillator state with the degree of its polynomial, which is the property we use in \cref{sec:su2-eraser}.

%======================================================================
\subsection{Matrix coefficients as oscillator states}\label{sec:su2-loader}

By \eqref{eq:encoder-formula}, the encoder maps a single occupation table to a Gaussian times a monomial, up to corrections of lower degree. The main idea of this subsection is that these corrections cancel in the superposition of tables that represents a matrix coefficient, because this superposition is generated by a matrix of rank one. We first exhibit this matrix in the generating function of the matrix coefficients, from which we also derive the explicit formula \eqref{eq:D-explicit}. We then load the corresponding superposition of tables, which the encoder maps to a Gaussian times the matrix coefficient (\cref{thm:core}). In polar coordinates, the angular register then holds the desired Fourier basis function (\cref{prop:polar}).

The generating function is due to Schwinger~\cite{schwinger1952angularmomentum,bargmann1962rotationgroup}. For column vectors $u,v\in\C^2$ and a $2\times2$ matrix $A$, we have $(u^{\mathsf T}Av)^n=\bra{\ol u^{\otimes n}}A^{\otimes n}\ket{v^{\otimes n}}$. Expanding $v^{\otimes n}=\sum_s\binom ns^{1/2}v_1^sv_2^{n-s}\ket{n,s}$, and similarly for $u$, gives
\begin{equation}\label{eq:D-gen}
\frac{(u^{\mathsf T}Av)^n}{n!}=\sum_{r,s=0}^n D^{(n)}_{rs}(A)\,\frac{u_1^ru_2^{n-r}v_1^sv_2^{n-s}}{\sqrt{r!\,(n-r)!\,s!\,(n-s)!}}.
\end{equation}
Summed over $n$, the left-hand side becomes $\exp(u^{\mathsf T}Av)=\prod_{i,j}\exp(u_iA_{ij}v_j)$. Expanding each factor as $\sum_{m_{ij}}(u_iA_{ij}v_j)^{m_{ij}}/m_{ij}!$ and comparing coefficients yields \eqref{eq:D-explicit}. Indeed, the only tables $\mathbf m=(m_{ij})$ that contribute to the coefficient of $u_1^ru_2^{n-r}v_1^sv_2^{n-s}$ are those with row sums $(r,n-r)$ and column sums $(s,n-s)$, which are precisely
\begin{equation}\label{eq:tables}
\mathbf m(k)=\begin{pmatrix}k&r-k\\ s-k&n-r-s+k\end{pmatrix},\qquad \max(0,r+s-n)\le k\le\min(r,s).
\end{equation}

Note that the auxiliary variables only enter \eqref{eq:D-gen} through the matrix $T=uv^{\mathsf T}$ with the entries $T_{ij}=u_iv_j$, since $u^{\mathsf T}Av=\sum_{i,j}T_{ij}A_{ij}$. This matrix has rank at most one, so that $\det T=0$. As we show below, the corrections of lower degree therefore cancel, and it suffices to load the expansion \eqref{eq:D-explicit} into monomials. To this end, we define the loader
\begin{equation}\label{eq:loader}
\calL\ket{n,r,s}=\sum_k\sqrt{P_{nrs}(k)}\,\ket{\mathbf m(k)},
\qquad
P_{nrs}(k)=\frac{\binom rk\binom{n-r}{s-k}}{\binom ns},
\end{equation}
with the tables $\mathbf m(k)$ of \eqref{eq:tables}. The weights $P_{nrs}$ form the hypergeometric distribution: if $s$ balls are drawn without replacement from an urn of $n$ balls, $r$ of which are white, then $P_{nrs}(k)$ is the probability of drawing $k$ white balls. In particular, the weights sum to one. Moreover, a table determines its margins and hence the label $(n,r,s)$, so different labels are mapped to states with disjoint supports and $\calL$ is an isometry.

\begin{theorem}\label{thm:core}
For all $n\ge0$ and $0\le r,s\le n$,
\[
\calG\calL\ket{n,r,s}=\frac{\ee^{-R^2/2}}{\pi\sqrt{n!}}\;D^{(n)}_{rs}(Q).
\]
\end{theorem}
\begin{proof}
Let $u,v\in\C^2$ and $T=uv^{\mathsf T}$. Then $T\cdot Q=u^{\mathsf T}Qv$ and $\det T=0$, so \eqref{eq:encoder-gen} reads
\[
\sum_{\mathbf m}\calG\ket{\mathbf m}\,\frac{T^{\mathbf m}}{\sqrt{\mathbf m!}}=\frac{\ee^{-R^2/2}}\pi\,\exp\bigl(u^{\mathsf T}Qv\bigr).
\]
We compare the coefficients of $u_1^ru_2^{n-r}v_1^sv_2^{n-s}$ on both sides. On the left-hand side, $T^{\mathbf m}$ is the monomial in $u$ and $v$ whose exponents are the row sums and the column sums of $\mathbf m$, so the tables that contribute are the tables $\mathbf m(k)$ of \eqref{eq:tables}. On the right-hand side, the coefficient is given by \eqref{eq:D-gen}. Hence
\[
\sum_k\frac{\calG\ket{\mathbf m(k)}}{\sqrt{\mathbf m(k)!}}=\frac{\ee^{-R^2/2}}\pi\;\frac{D^{(n)}_{rs}(Q)}{\sqrt{r!\,(n-r)!\,s!\,(n-s)!}}\,.
\]
Multiplying by $\sqrt{r!\,(n-r)!\,s!\,(n-s)!/n!}$ and using $r!\,(n-r)!\,s!\,(n-s)!/(n!\,\mathbf m(k)!)=P_{nrs}(k)$ proves the claim.
\end{proof}

Thus all corrections of lower degree in \eqref{eq:encoder-formula} are generated by the single term $-\det T$, and they are absent for the matrices of rank one that generate a symmetric power. This has the following interpretation.

\begin{remark}[Harmonic polynomials]\label{rem:harmonic}
Treat $z,\ol z,w,\ol w$ as independent variables with the Wirtinger derivatives $\partial_z=\tfrac12(\partial_{x_1}-\ii\partial_{x_2})$ and $\partial_{\ol z}=\tfrac12(\partial_{x_1}+\ii\partial_{x_2})$ for $z=x_1+\ii x_2$, and similarly for $w$, and let $\partial_Q$ denote the $2\times2$ matrix of derivatives with respect to the entries of $Q$. Since $\partial_{Q_{21}}=-\partial_{\ol w}$, the Laplacian of $\R^4$ is $\Delta=4(\partial_z\partial_{\ol z}+\partial_w\partial_{\ol w})=4\det\partial_Q$, and $\det\partial_Q$ acts on $\exp(T\cdot Q)$ as the multiplication by $\det T$. The identity \eqref{eq:encoder-gen} therefore states that
\[
\calG\ket{\mathbf m}=\frac{\ee^{-R^2/2}}{\pi\sqrt{\mathbf m!}}\;\ee^{-\Delta/4}\,Q^{\mathbf m},
\]
where $\ee^{-\Delta/4}=\sum_l(-\Delta/4)^l/l!$ is a finite sum on polynomials. The operator $\ee^{-\Delta/4}$ adds the corrections of lower degree that are familiar from the Hermite polynomials, and it leaves harmonic polynomials unchanged. In this language, the vanishing of $\det T$ states that the polynomials $D^{(n)}_{rs}(Q)$ are harmonic: by \eqref{eq:D-gen} they are the coefficients of $(u^{\mathsf T}Qv)^n$, and $\det\partial_Q\,(u^{\mathsf T}Qv)^n=n(n-1)\det(uv^{\mathsf T})\,(u^{\mathsf T}Qv)^{n-2}=0$. Their restrictions to $S^3$ are thus spherical harmonics of degree $n$, so the Fourier basis of $SU(2)$ consists of the spherical harmonics of $S^3$, and \cref{thm:core} is the familiar fact that a Gaussian times a homogeneous harmonic polynomial is an eigenstate of the oscillator without radial excitations. We do not use this remark in the proofs.
\end{remark}

The matrix coefficient is never evaluated: the encoder acts on each table separately, and the lower-degree corrections of the individual tables cancel in the superposition. The loader itself is a one-dimensional state preparation. The hypergeometric distribution is log-concave, as the ratio $P_{nrs}(k+1)/P_{nrs}(k)=(r-k)(s-k)/[(k+1)(n-r-s+k+1)]$ decreases in $k$, and its logarithm is a signed sum of log-factorials. Such distributions can be prepared coherently, controlled on $(n,r,s)$, without summing over their support; we describe the corresponding circuit in \cref{app:logconcave}. After preparing $\ket k$, we compute the table $\mathbf m(k)$ and uncompute $k=m_{11}$, $r=m_{11}+m_{12}$ and $s=m_{11}+m_{21}$ from it. Although the table also determines $n=\abs{\mathbf m}$, the circuit retains the register $\ket n$, which is used and erased in \cref{sec:su2-eraser}.

Finally, we pass to polar coordinates, in which the volume element of $\R^4$ is $\dd^4X=2\pi^2R^3\,\dd R\,\dd g$, where $2\pi^2$ is the volume of $S^3$. Hence the change of variables
\begin{equation}\label{eq:Tpol}
\calT_{\mathrm{pol}}\colon L^2(\R^4)\to L^2\bigl((0,\infty),\dd R\bigr)\otimes L^2\bigl(SU(2)\bigr),\qquad
(\calT_{\mathrm{pol}}F)(R,g)=\sqrt{2\pi^2}\,R^{3/2}\,F(Rg),
\end{equation}
which includes the square root of the Jacobian, is unitary. From now on, we identify $L^2(\R^4)$ with $L^2((0,\infty),\dd R)\otimes L^2(SU(2))$ by means of $\calT_{\mathrm{pol}}$, and regard the encoder $\calG$ as a map into either space. Recall the radial states $\gamma_p(R)=\sqrt{2/p!}\,R^{p+1/2}\ee^{-R^2/2}$, which are normalized in $L^2((0,\infty),\dd R)$, as one verifies by substituting $t=R^2$.

\begin{proposition}[Radial separation]\label{prop:polar}
For all $n\ge0$ and $0\le r,s\le n$, we have $\calG\calL\ket{n,r,s}=\gamma_{n+1}\otimes\mathrm{QFT}_{SU(2)}\ket{n,r,s}$.
\end{proposition}
\begin{proof}
By \cref{thm:core} and the homogeneity of $D^{(n)}_{rs}$, the wavefunction of $\calG\calL\ket{n,r,s}$ in polar coordinates is
\[
\sqrt{2\pi^2}\,R^{3/2}\cdot\frac{\ee^{-R^2/2}}{\pi\sqrt{n!}}\,R^n D^{(n)}_{rs}(g)=\sqrt{\tfrac{2}{n!}}\,R^{n+3/2}\ee^{-R^2/2}\,D^{(n)}_{rs}(g)=\gamma_{n+1}(R)\cdot\sqrt{n+1}\,D^{(n)}_{rs}(g).\qedhere
\]
\end{proof}

At this point, the angular register holds exactly the desired Fourier basis function. As for the implementation, $\calT_{\mathrm{pol}}$ is a composition of three planar polar maps. We first pass to polar coordinates in each plane, $z=\rho_z\,\ee^{\ii\theta}$ and $w=\rho_w\,\ee^{\ii\varphi}$, and then to polar coordinates in the quadrant of the two radii, $(\rho_z,\rho_w)=(R\cos\chi,R\sin\chi)$. The angular coordinates obtained in this way are precisely the Hopf coordinates $(\chi,\theta,\varphi)$ of \eqref{eq:hopf}.

%======================================================================
\subsection{Erasing the degree}\label{sec:su2-eraser}

After applying the loader (which retains the register $\ket n$) and the encoder $\calG$, we hold the state $\ket n\ket{\gamma_{n+1}}\ket f$ with $f=\mathrm{QFT}_{SU(2)}\ket{n,r,s}$. It remains to remove the radial state and the copy of $n$. Note that the radial state cannot be removed by a unitary acting on the radial register alone: such a unitary preserves the overlaps $\langle\gamma_{n+1},\gamma_{n'+1}\rangle$, which lie strictly between $0$ and $1$ for $n\ne n'$, and hence cannot map all $\gamma_{n+1}$ to the same state. This is the reason for retaining a copy of $n$. Controlled on it, we unprepare the radial state and obtain $\ket n\ket0\ket f$. We are left with the task of implementing the map $\ket n\ket f\mapsto\ket0\ket f$ for $f\in\calV_n$, using only the angular state. The degree $n$ is not a coordinate of the group, so it cannot be read off a position register. The main idea is to instead use unitaries that act on each $\calV_n$ as a sign depending on $n$. If a unitary $V$ satisfies $V\psi=(-1)^\beta\psi$, then a Hadamard test of $V$, that is, an application of $V$ controlled on a qubit between two Hadamard gates on that qubit, maps $\ket c\ket\psi$ to $\ket{c\oplus\beta}\ket\psi$, and thus copies the sign into a qubit without disturbing $\psi$. We use two unitaries of this kind.

The first is the \emph{parity} $(\calP f)(g)=f(-g)$. Since $D^{(n)}_{rs}$ is homogeneous of degree $n$, $\calP$ acts on $\calV_n$ as $(-1)^n$. In the coordinates \eqref{eq:hopf}, it shifts both $\theta$ and $\varphi$ by $\pi$. The second is a family of \emph{threshold reflections}. For $K\in\N$, let $P_K$ be the projector onto the occupation tables with $\abs{\mathbf m}\le K$, and define
\begin{equation}\label{eq:reflection}
\calR_K=\calG\,(2P_K-I)\,\calG^\dagger .
\end{equation}
By \eqref{eq:number-degree}, $\calR_K$ is the reflection about the subspace $\ee^{-R^2/2}\,\mathrm{Pol}_{\le K}$. The loader only reaches the superpositions of tables whose images have no radial excitation, whereas this subspace contains the images of all tables of size at most $K$. We now describe it in polar coordinates. Since $\det Q=\abs{z}^2+\abs{w}^2=R^2$, the polynomials
\begin{equation}\label{eq:level-poly}
\det(Q)^j\,D^{(n)}_{rs}(Q)=R^{\,n+2j}\,D^{(n)}_{rs}(g),\qquad n,j\ge0,\quad0\le r,s\le n,
\end{equation}
are homogeneous of degree $n+2j$ and have the same angular dependence as the matrix coefficients.

\begin{proposition}[Polynomials in polar coordinates]\label{prop:filtration}
\begin{enumerate}[label=(\alph*)]
\item For all $N\ge0$, the polynomials \eqref{eq:level-poly} with $n+2j=N$ form a basis of the homogeneous polynomials of degree $N$ on $\R^4$.
\item For every $K\ge0$,
\begin{equation}\label{eq:filtration}
\calG\,\operatorname{span}\{\ket{\mathbf m}:\abs{\mathbf m}\le K\}=\bigoplus_{n\le K}\operatorname{span}\bigl\{\gamma_{n+2j+1}:0\le2j\le K-n\bigr\}\otimes\calV_n .
\end{equation}
\end{enumerate}
\end{proposition}
\begin{proof}
For (a), the restrictions of the polynomials \eqref{eq:level-poly} with $n+2j=N$ to the unit sphere are the matrix coefficients $D^{(n)}_{rs}$ with $n\le N$ and $n\equiv N\pmod2$, which are linearly independent by Schur orthogonality. Their number is $\sum_{n+2j=N}(n+1)^2=\binom{N+3}3$, as one verifies by induction on $N$ in steps of two, and this is the dimension of the space of homogeneous polynomials of degree $N$ in four variables.

For (b), part (a) shows that $\mathrm{Pol}_{\le K}$ is spanned by the polynomials \eqref{eq:level-poly} with $n+2j\le K$. In polar coordinates, $\ee^{-R^2/2}R^{\,n+2j}D^{(n)}_{rs}(g)$ is a multiple of $\gamma_{n+2j+1}\otimes D^{(n)}_{rs}$ by \eqref{eq:Tpol}, and the claim follows from \eqref{eq:number-degree}.
\end{proof}

By the proposition, $\calR_K$ is the reflection about the subspace \eqref{eq:filtration}. Note that the proposition only describes the image of the tables of bounded size as a subspace, which is all that is needed in this section. The image of each of the polynomials \eqref{eq:level-poly} is described in \cref{rem:levels}.

To compare the degree of an angular state $f\in\calV_n$ with $K$, we attach the radial state $\gamma_{K+1}$ to it. If $n\le K$ and $K-n$ is even, then $\gamma_{K+1}$ is one of the radial states of \eqref{eq:filtration} for the degree $n$, and the attached state lies in the subspace. If $n>K$, on the other hand, it is orthogonal to the subspace, which only contains angular functions of degree at most $K$.

\begin{lemma}[Threshold test]\label{lem:threshold}
Let $f\in\calV_n$ and suppose that $K\equiv n\pmod 2$. Then
\[
\calR_K\bigl(\gamma_{K+1}\otimes f\bigr)=(-1)^{\ind{n>K}}\,\gamma_{K+1}\otimes f.
\]
\end{lemma}
\begin{proof}
If $n\le K$, then $K=n+2j$ with $j=(K-n)/2\ge0$, so $\gamma_{K+1}\otimes f$ lies in the subspace \eqref{eq:filtration} and is fixed by $\calR_K$. If $n>K$, then $f$ is orthogonal to $\calV_\ell$ for all $\ell\le K$ by Schur orthogonality. Hence $\gamma_{K+1}\otimes f$ is orthogonal to the subspace \eqref{eq:filtration}, and $\calR_K$ acts on it as $-1$.
\end{proof}

The parity assumption is necessary: if $K-n$ is odd and $n<K$, then $\gamma_{K+1}$ does not lie in the span of the states $\gamma_{n+2j+1}$, and the attached state is neither contained in nor orthogonal to the subspace. Moreover, above the threshold the attached state has components of arbitrarily large occupation number, and the proof only uses its orthogonality to the low-occupation subspace. Accordingly, \cref{lem:reflection} will let us implement the reflection with an encoder that is accurate only on the range of $P_K$.

Applying a Hadamard test of $\calR_K$ to $\gamma_{K+1}\otimes f$ and subsequently unpreparing $\gamma_{K+1}$ yields the \emph{comparator}
\begin{equation}\label{eq:comparator}
\calC_K\colon\ket c\ket f\longmapsto\ket{c\oplus\ind{n>K}}\ket f,\qquad f\in\calV_n,\ n\equiv K\pmod 2.
\end{equation}
Only the middle phase $2P_K-I$ of $\calR_K$ needs to be controlled, so a comparator uses one call to $\calG$ and one to $\calG^\dagger$. The threshold $K$ may itself be held in a register, since both the radial preparation and the phase can be controlled on it.

We now erase the degree register by a binary search with comparators. Write $n=2m+\epsilon$ with $\epsilon\in\{0,1\}$, so that $\epsilon$ is the lowest bit of the degree register and $m$ is formed by the remaining $b=\ceil{\log_2(\floor{B/2}+1)}$ bits $m_0,\dots,m_{b-1}$. We keep $\epsilon$ until the end, since it allows us to choose thresholds of the correct parity: for an integer $k$, the threshold $2k+\epsilon$ has the parity of $n$, and the comparator $\calC_{2k+\epsilon}$ tests $\ind{n>2k+\epsilon}=\ind{m>k}$. Moreover, since $n\le B$, the outcome of a comparison does not change if a threshold that exceeds $B$ is replaced by the largest integer $B_\epsilon\le B$ with the parity of $n$, so that all thresholds are at most $B$. We clear the bits of $m$ in increasing order. Before step $j$, the register holds an integer $m'$ which agrees with $m$ in the bits $j,\dots,b-1$ and is zero in the bits below $j$. We compute
\[
k_j=2^{j+1}\floor{m'/2^{j+1}}+2^j-1,
\]
which consists of the bits of $m$ above position $j$, followed by a zero at position $j$ and ones below. Hence $m>k_j$ if and only if $m_j=1$, regardless of the lower bits of $m$. Running the comparator with the threshold $\min(2k_j+\epsilon,B_\epsilon)$ and with bit $j$ as its target thus clears this bit. Afterwards we uncompute $k_j$, which is possible because it only depends on the bits above $j$, and these are unchanged. After $b$ steps the register holds only $\epsilon$. A final Hadamard test of the parity $\calP$ with $\epsilon$ as its target clears it, since $\calP f=(-1)^\epsilon f$.

\begin{theorem}[Continuum synthesis]\label{thm:continuum}
The composition of the loader $\calL$ (retaining $\ket n$), the encoder $\calG$, the unpreparation of $\gamma_{n+1}$ controlled on $n$, and the binary search maps
\[
\ket{0}_{\mathrm{work}} \otimes \ket{n,r,s} \longmapsto\ket{0}_{\mathrm{work}}\otimes\mathrm{QFT}_{SU(2)}\ket{n,r,s}
\]
for every label in $\calH_B$. It thus implements $\mathrm{QFT}_{SU(2)}$ on $\calH_B$ exactly. It uses $1+2b=O(\log B)$ calls to $\calG$ and its inverse. The loader produces only tables with $\abs{\mathbf m}\le B$, and every threshold satisfies $K\le B$.
\end{theorem}
\begin{proof}
The first three steps produce $\ket n\ket0\ket f$ with $f=\mathrm{QFT}_{SU(2)}\ket{n,r,s}$ by \cref{prop:polar}, and the binary search clears $\ket n$ by \cref{lem:threshold} and the discussion above. Every step is linear, so the identity extends to all of $\calH_B$ and to inputs entangled with a reference system. The synthesis calls $\calG$ once, and each of the $b$ comparators calls $\calG$ and its inverse once. Finally, the loader produces tables with $\abs{\mathbf m}=n\le B$, and every threshold is at most $B$ by construction.
\end{proof}

The construction of \cref{thm:continuum} is exact, but it acts on continuous registers such as $L^2(\R^4)$ and $L^2(SU(2))$. For later reference, we record the four kinds of elementary operations it is composed of: (1) controlled preparations of the hypergeometric loader \eqref{eq:loader}, the radial states $\gamma_p$ and the Gaussian vacua $\phi_0$, all of which are square roots of one-dimensional log-concave distributions; (2) abelian Fourier transforms on the circle and on the line; (3) orthogonal and polar changes of coordinates in the plane; and (4) reversible arithmetic and diagonal phases. Each call to $\calG$ uses a fixed number of these operations, and there are $O(\log B)$ such calls. In \cref{sec:finite}, we implement each operation on finite registers at a cost that is polylogarithmic in $B$ and in the inverse accuracy, and convert the resulting wavefunction into the samples \eqref{eq:qft-su2-grid} on the grid.

%======================================================================
\subsection{Finite implementation}\label{sec:finite}

We describe how the construction of \cref{thm:continuum} is implemented on finite registers and how its output is converted into samples on a grid, which proves our main result for $SU(2)$ (\cref{prop:finite-su2}). We first define the grid (\cref{sec:grid}) and fix how finite registers represent continuous ones and how errors are measured (\cref{sec:framework}). We then describe the circuit (\cref{sec:complete}), where we only discuss the three points of the analysis that are not routine. The complete proofs are given in \cref{app:finite}, and the elementary operations are implemented in \cref{app:elementary}.

\subsubsection{The equiangular grid}\label{sec:grid}

The output of the transform is sampled on a grid that is equispaced in all three Hopf coordinates \eqref{eq:hopf}. Let $M>B$ and $N>2B$ be powers of two. Unless stated otherwise, we choose the smallest such powers. The grid points are $g_{jk\ell}=g(\chi_j,\theta_k,\varphi_\ell)$ for $0\le j<M$ and $k,\ell\in\Z_N$, with
\begin{equation}\label{eq:grid}
\chi_j=\frac{(2j+1)\pi}{4M},\qquad \theta_k=\frac{2\pi k}{N},\qquad \varphi_\ell=\frac{2\pi \ell}{N},
\end{equation}
and each point carries the weight $\mu_{jk\ell}=\lambda_j/N^2$, where
\begin{equation}\label{eq:fejer}
\lambda_j=\frac1M\Bigl(1-2\sum_{t=1}^{M/2-1}\frac{\cos(4t\chi_j)}{4t^2-1}\Bigr)
\end{equation}
are the weights of Fej\'er's first quadrature rule~\cite{fejer1933mechanische,waldvogel2006fejer} for the measure $\dd{x}/2$ at the nodes $x_j=\cos2\chi_j$. We say that nodes $g_v$ with weights $\mu_v>0$ form an \emph{exact quadrature} for $\calB_B$ if
\[
\sum_v\mu_v\,\ol{f(g_v)}\,h(g_v)=\int_{SU(2)}\ol{f(g)}\,h(g)\dd{g}\qquad\text{for all }f,h\in\calB_B.
\]

The weights \eqref{eq:fejer} have a simple description, which is also the basis of our circuit. Consider the vector $P(\chi)=(P_1(\chi),\dots,P_{M/2}(\chi))$ of trigonometric polynomials
\begin{equation}\label{eq:Pvec}
P_t(\chi)=\frac{2\sin(2t\chi)}{\sqrt{4t^2-1}}\quad(1\le t<M/2),\qquad P_{M/2}(\chi)=\sqrt{\frac2{M-1}}\,\sin(M\chi).
\end{equation}
Let $g_{\mathrm{ext}}(\chi,\theta,\varphi)$ be defined by the matrix in \eqref{eq:hopf} for all $\chi\in\T$. The signs of $\cos\chi$ and $\sin\chi$ outside the first quadrant can be absorbed into the two angles: for $\chi'\in[0,\pi/2)$,
\begin{equation}\label{eq:unfold-quads}
\begin{aligned}
g_{\mathrm{ext}}(\pi-\chi',\theta,\varphi)&=g(\chi',\theta+\pi,\varphi),\\
g_{\mathrm{ext}}(\pi+\chi',\theta,\varphi)&=g(\chi',\theta+\pi,\varphi+\pi),\\
g_{\mathrm{ext}}(2\pi-\chi',\theta,\varphi)&=g(\chi',\theta,\varphi+\pi).
\end{aligned}
\end{equation}
so that $g_{\mathrm{ext}}$ covers the group four times almost everywhere.

\begin{proposition}[Exact quadrature]\label{prop:su2-exact}
\begin{enumerate}[label=(\alph*)]
\item The functions $\norm{P(\chi)}^2$ and $\tfrac\pi2\abs{\sin2\chi}$ on $\T$ have the same Fourier coefficients at all frequencies of absolute value less than $2M$.
\item At the latitudes of the grid, $\norm{P(\chi_j)}^2=M\lambda_j\ge\tfrac\pi4\sin2\chi_j$. In particular, $\lambda_j>0$.
\item The nodes $g_{jk\ell}$ with the weights $\mu_{jk\ell}$ form an exact quadrature for $\calB_B$.
\end{enumerate}
\end{proposition}
\begin{proof}
For (a), the identity $2\sin^2x=1-\cos2x$ and the telescoping sum $\sum_{t=1}^{M/2-1}2/(4t^2-1)=1-\tfrac1{M-1}$ give
\begin{equation}\label{eq:Pnorm}
\norm{P(\chi)}^2=1-2\sum_{t=1}^{M/2-1}\frac{\cos(4t\chi)}{4t^2-1}-\frac{\cos(2M\chi)}{M-1}.
\end{equation}
On the other hand, the Fourier series of the second function is $\tfrac\pi2\abs{\sin2\chi}=1-2\sum_{t\ge1}\cos(4t\chi)/(4t^2-1)$. The two expressions agree in all terms of frequency less than $2M$.

For (b), note that $\cos(2M\chi_j)=0$, so \eqref{eq:Pnorm} at $\chi=\chi_j$ is $M$ times \eqref{eq:fejer}. For the lower bound, we have $\norm{P(\chi_j)}^2\ge P_{M/2}(\chi_j)^2=\tfrac1{M-1}$, since $\sin^2(M\chi_j)=\tfrac12$. Moreover, by the two series in the proof of (a),
\[
\norm{P(\chi_j)}^2-\tfrac\pi2\sin2\chi_j=2\sum_{t\ge M/2}\frac{\cos(4t\chi_j)}{4t^2-1}\ge-\sum_{t\ge M/2}\frac2{4t^2-1}=-\frac1{M-1}.
\]
Hence $M\lambda_j\ge\max\bigl\{\tfrac1{M-1},\,\tfrac\pi2\sin2\chi_j-\tfrac1{M-1}\bigr\}\ge\tfrac\pi4\sin2\chi_j$.

For (c), let $f,h\in\calB_B$, and let $F=f\circ g_{\mathrm{ext}}$ and $H=h\circ g_{\mathrm{ext}}$. Every entry of $g_{\mathrm{ext}}$ is a trigonometric polynomial of degree one in each coordinate, so $F$ and $H$ are trigonometric polynomials of degree at most $B$ in each of $\chi,\theta,\varphi$. Since $g_{\mathrm{ext}}$ covers the group four times almost everywhere, \eqref{eq:hopf} gives
\[
\int_{SU(2)}\ol{f}\,h\dd{g}=\int_{\T^3}\tfrac\pi2\abs{\sin2\chi}\;\ol F\,H\;\frac{\dd\chi\,\dd\theta\,\dd\varphi}{(2\pi)^3}=\int_{\T^3}\norm{P(\chi)}^2\;\ol F\,H\;\frac{\dd\chi\,\dd\theta\,\dd\varphi}{(2\pi)^3},
\]
where the second step is (a), because $\ol FH$ only contains frequencies of absolute value at most $2B<2M$ in $\chi$. The integrand on the right-hand side is a trigonometric polynomial with frequencies smaller than $4M$ in $\chi$ and smaller than $N$ in $\theta$ and $\varphi$. Its integral is therefore equal to its average over the $4M\cdot N^2$ points $(\chi_a,\theta_k,\varphi_\ell)$, where $\chi_a=(2a+1)\pi/(4M)$ for $0\le a<4M$. The four indices $a\in\{j,\,2M-1-j,\,2M+j,\,4M-1-j\}$ with $0\le j<M$ correspond to the latitudes $\chi_j$, $\pi-\chi_j$, $\pi+\chi_j$ and $2\pi-\chi_j$. At these latitudes, $\norm{P}^2$ takes the value $M\lambda_j$ by (b), and by \eqref{eq:unfold-quads} the points $g_{\mathrm{ext}}(\chi_a,\theta_k,\varphi_\ell)$ run over the nodes $g_{jk\ell}$, because a shift of an angle by $\pi$ permutes its $N$ grid values. The average is therefore $\sum_{j,k,\ell}\tfrac{\lambda_j}{N^2}\,\ol{f(g_{jk\ell})}\,h(g_{jk\ell})$, as claimed.
\end{proof}

As a consequence of \cref{prop:su2-exact}, the map
\begin{equation}\label{eq:qft-su2-grid}
\mathrm{QFT}^{\mu}_{SU(2),B}\ket{n,r,s}=\sum_{j,k,\ell}\sqrt{(n+1)\,\mu_{jk\ell}}\;D^{(n)}_{rs}(g_{jk\ell})\ket{j,k,\ell}
\end{equation}
is an isometry on $\calH_B$, and this is the transform that our circuit implements. The grid has $MN^2=\Theta(B^3)$ points, and since $M$ and $N$ are powers of two, every bitstring of $\log_2(MN^2)$ qubits is a valid grid address.

\subsubsection{Finite registers and clean errors}\label{sec:framework}

We now fix how finite registers represent continuous ones, and how errors are measured. A continuous register is a space $L^2(\Omega)$, where $\Omega$ is a region of $\R^k$ with Lebesgue measure. To treat the group register in the same way, we identify a function $f\in L^2(SU(2))$ with the flat wavefunction
\begin{equation}\label{eq:flat}
(\chi,\theta,\varphi)\;\longmapsto\;\frac{\sqrt{\sin2\chi}}{2\pi}\;f\bigl(g(\chi,\theta,\varphi)\bigr)\qquad\text{on }\Omega_H=[0,\pi/2]\times\T^2,
\end{equation}
where $\T=\R/2\pi\Z$. By \eqref{eq:hopf}, this identification preserves the norm, and we use it without further mention. A finite register represents a continuous one through a \emph{cell code}. Let $\{C_j\}$ be a finite family of disjoint coordinate boxes in $\Omega$. The associated cell code is the isometry
\[
J\ket j=\abs{C_j}^{-1/2}\,\bbone_{C_j},\qquad P=JJ^\dagger .
\]
A state of the finite register thus represents a piecewise constant wavefunction, and the projector $P$ replaces a function by its cell averages on the covered region and by zero elsewhere. If the boxes have side lengths $h_1,\dots,h_k$, the Poincar\'e inequality on each box~\cite{payne1960poincareconvex} gives
\begin{equation}\label{eq:poincare}
\norm{(I-P)f}^2\le\sum_{i=1}^k\frac{h_i^2}{\pi^2}\,\norm{\partial_if}^2_{\cup C_j}+\norm{\bbone_{\Omega\setminus\cup C_j}f}^2 .
\end{equation}
All discretization errors of our construction are controlled by this single estimate: a wavefunction is well represented on a grid provided that its derivatives are bounded and that little of its mass lies outside the grid. Moreover, every estimate below is an operator-norm estimate and holds verbatim for wavefunctions with values in an auxiliary Hilbert space $\calR$, that is, in the presence of an arbitrary reference system.

\begin{definition}[Clean implementation]\label{def:module}
Let $\Phi\colon\calX\to\calY$ be an isometry between registers, each continuous or finite, and let $\calX_0\subseteq\calX$ be a subspace of \emph{reference states}. Let $J_{\mathrm{in}}$ and $J_{\mathrm{out}}$ be codes for $\calX$ and $\calY$, where the code of a finite register is the identity. A unitary $U$ acting on the finite input register and a work register $\mathsf W$ \emph{implements $\Phi$ on $\calX_0$ with clean error $\eta$} if, for all $f\in\calX_0\otimes\calR$,
\[
\norm{(J_{\mathrm{out}}\otimes I)\,U\bigl(J_{\mathrm{in}}^\dagger f\otimes\ket0_{\mathsf W}\bigr)-\Phi f\otimes\ket0_{\mathsf W}}\le\eta\,\norm{f}.
\]
\end{definition}

Note that the input is projected onto the code before the module acts, so the definition includes the loss from this projection. Since the work register appears on both sides, a clean implementation leaves no entanglement with its workspace beyond the stated error. Clean errors add under composition (\cref{lem:compose}(a)). A clean implementation can also be run backwards on its image, in the following sense: for $f\in\calX_0$, the adjoint circuit maps the code $J_{\mathrm{out}}^\dagger\Phi f$ of the output to the code $J_{\mathrm{in}}^\dagger f$ of the input, up to the same error (\cref{lem:compose}(b)). This is a statement about finite registers. We use inverses only in this form, where the result either is a register of labels or is passed on to the next module as a finite state, and we never assume that an approximate inverse acts correctly on arbitrary erroneous states. The use of inverses in reflections about the image of the encoder is discussed separately in \cref{sec:complete}.

The four kinds of elementary operations listed at the end of \cref{sec:su2-eraser} all have clean implementations on cell codes, which we construct in \cref{app:elementary}. In each case, the cost is polynomial in the bit lengths of the parameters and in $\log(1/\eta)$, on grids whose extents and reciprocal meshes are polynomial in the parameters and in $1/\eta$. Some modules succeed only with a constant amplitude, which is indicated by flag qubits. For a unitary $U$ with a projector $\Pi_0$ onto valid inputs and a projector $\Pi_1$ onto success, we call $\Pi_1U\Pi_0$ the \emph{successful block} of $U$. Such blocks are turned into clean implementations by amplitude amplification, which we use in two forms (\cref{app:amplification}). If the successful block is within $\xi\le\tfrac14$ of one half of an isometry, a single round of amplification yields a clean implementation of this isometry with an error of at most $7\xi$ (\cref{lem:amplify-one}). If a state preparation succeeds with an amplitude that is bounded from below but not known, a short recursion of such rounds normalizes the prepared state (\cref{lem:normalize}).

\subsubsection{The circuit}\label{sec:complete}

We now describe the circuit. Its first part implements the continuum synthesis of \cref{thm:continuum} on finite registers, where the group register is stored in a cell code $J_H$ on $\Omega_H$, the \emph{angular code}. Its second part converts the resulting wavefunction into the samples \eqref{eq:qft-su2-grid}. Given the elementary operations, most of the analysis is bookkeeping: every module is implemented with a clean error $\eta$ on its reference states, and the errors add by \cref{lem:compose}. Three points require an argument.

\emph{Regularity.} By \eqref{eq:poincare}, we need to bound the derivatives and the tails of all intermediate states. The main observation is that both are controlled by the energy of the oscillator, so that no matrix coefficient ever has to be differentiated. By \cref{thm:continuum}, both the loader output and the ranges of the projectors $P_K$ are supported on tables with $\abs{\mathbf m}\le B$. For inputs supported on these tables, every state $f$ at a Cartesian stage of the encoder satisfies $\norm{\nabla f}^2+\norm{\abs{X}f}^2\le(2B+8)\norm{f}^2$. This yields a circuit $\wh\calG$ with $\poly(\log B,\log(1/\eta))$ gates that implements the encoder $\calG$ with clean error $\eta$, on grids whose extents and reciprocal meshes are polynomial in $B$ and $1/\eta$ (\cref{prop:finite-encoder}). This is the only property of the encoder that the analysis uses. In particular, we do not have to show that the angular code represents the bandlimited functions accurately, whose flat wavefunctions \eqref{eq:flat} have a square-root singularity at the poles $\chi\in\{0,\pi/2\}$. Instead, we compare the state of the finite registers with the \emph{code} $J^\dagger f$ of the ideal wavefunction $f$, that is, with the vector of its averages over the cells.

\emph{Reflections.} The threshold reflections require more care. Recall from \cref{sec:su2-eraser} that above the threshold, the probe state $\gamma_{K+1}\otimes f$ has components of arbitrarily large occupation number, whereas the finite encoder is only accurate on tables with $\abs{\mathbf m}\le B$. Fortunately, this does not matter, because a reflection about a subspace is determined by any isometry onto that subspace: if a circuit $\wh G_K$ encodes the tables with $\abs{\mathbf m}\le K$ with clean error $\eta$, then the compiled reflection $\wh\calR_K=2\wh G_K\wh G_K^\dagger-I$ maps the code of every wavefunction to the code of its reflection, up to an error of $4\eta$ and whatever its occupation number (\cref{lem:reflection}). Each threshold comparison then acts correctly up to an error of $6\eta$ (\cref{lem:finite-comparator}). Consequently, the finite version $\wh V$ of the circuit of \cref{thm:continuum} maps every $\psi\in\calH_B$ to the code $J_H^\dagger\,\mathrm{QFT}_{SU(2)}\psi$ of its image, up to an error of $O((1+b)\,\eta)$, where $b=O(\log B)$ is the number of comparisons (\cref{prop:finite-synthesis}).

\emph{From wavefunctions to samples.} At this point, the angular register holds the code of the wavefunction $\mathrm{QFT}_{SU(2)}\psi$ on a fine grid, up to the error of the synthesis, and it remains to convert it into the weighted samples \eqref{eq:qft-su2-grid}. This cannot be done by simply reading off values at the grid points: point evaluation is not bounded on $L^2$, so an error of small norm in the wavefunction may be large at a single node. Instead, we use that bandlimited functions are trigonometric polynomials in the Hopf coordinates, which ordinary Fourier transforms can resample exactly. There are two obstacles. First, the latitude $\chi$ only ranges over a quarter of a circle. We extend it to a full circle by an \emph{unfolding}, which places a reflected and shifted copy of the wavefunction in each of the four quadrants of $\chi$ according to \eqref{eq:unfold-quads}, and which is exact on cell codes. Second, the flat wavefunction \eqref{eq:flat} carries the factor $\sqrt{\sin2\chi}$, which is not a trigonometric polynomial, and dividing by it would amplify errors near the poles. The main idea is to replace it by the vector $P$ of \eqref{eq:Pvec}. We multiply the unfolded wavefunction by the vector
\begin{equation}\label{eq:Avec}
A(\chi)=\frac{P(\chi)}{2\sqrt{\abs{\sin2\chi}}},
\end{equation}
whose entries become the amplitudes of an auxiliary register $\ket t$ with $1\le t\le M/2$, and whose norm is at most one. Up to a constant, the result is the vector $P\cdot(f\circ g_{\mathrm{ext}})$ of trigonometric polynomials. By \cref{prop:su2-exact}(a), its norm is $\sqrt{\pi/8}$ times the norm of $f$ for every bandlimited function $f$, so the multiplication succeeds with the same amplitude on all inputs. The \emph{Fourier bridge} applies this multiplication, resamples the polynomials at the $4M$ latitudes $(2a+1)\pi/(4M)$ by ordinary quantum Fourier transforms, and folds the four quadrants back onto the first, in which these latitudes are the latitudes $\chi_j$ of the grid. At the node $j$, the auxiliary register then holds the vector $P(\chi_j)$, whose norm is $\sqrt{M\lambda_j}$ by \cref{prop:su2-exact}(b). Unpreparing the normalized vector therefore leaves the weight $\sqrt{\lambda_j}$ of the grid in the amplitude. Note that the weight is never computed: the circuit that prepares the normalized vector only evaluates the entries of $A(\chi_j)$, and its norm is corrected by \cref{lem:normalize}. The successful block $\mathsf B$ of the bridge is a linear map from the angular register to the grid register with two properties (\cref{prop:bridge}). On bandlimited wavefunctions, it agrees with $c_*\,\mathrm{QFT}^\mu_{SU(2),B}\,\mathrm{QFT}_{SU(2)}^\dagger$ up to the discretization error of the angular code, with the constant $c_*=\sqrt{\pi/8}$. On the entire register, $\norm{\mathsf B}\le1$. As a consequence, the bridge does not amplify the error of the continuum synthesis, which is the property that point evaluation lacks.

\begin{theorem}[Quantum Fourier transform over $SU(2)$]\label{prop:finite-su2}
For every bandlimit $B\ge1$ and every $\eps\in(0,\tfrac1{10})$, there is a quantum circuit $U$ over a fixed universal gate set, with $\poly(\log B,\log(1/\eps))$ gates and qubits, such that
\[
\norm{U\bigl(\psi\otimes\ket0\bigr)-\bigl(\mathrm{QFT}^\mu_{SU(2),B}\,\psi\bigr)\otimes\ket0}\le\eps\,\norm{\psi}\qquad\text{for all }\psi\in\calH_B\otimes\calR,
\]
where $\ket0$ denotes the work register and $\calR$ is an arbitrary reference system. The circuit is generated by a classical algorithm in time $\poly(\log B,\log(1/\eps))$. Moreover, $U^\dagger$ implements the adjoint of $\mathrm{QFT}^\mu_{SU(2),B}$ on its range with the same error.
\end{theorem}
\begin{proof}
We compose the circuit $\wh V$ with the Fourier bridge on a common angular code, with an error allowance $\eta$ for every module. By \cref{prop:finite-synthesis,prop:bridge}, the successful block of the composition is within $O((1+b)\,\eta)$ of $c_*\,\mathrm{QFT}^\mu_{SU(2),B}$. Since the amplitude $c_*>\tfrac12$ is known, we attenuate the block to the amplitude $\tfrac12$ by one rotation of a flag qubit, and a single round of amplification (\cref{lem:amplify-one}) yields a circuit $U$ with clean error $O((1+b)\,\eta)$. We choose $\eta$ as a small multiple of $\eps/(1+b)$. All registers have $O(\log B+\log(1/\eps))$ qubits, and the circuit consists of $O(\log B)$ calls to modules with $\poly(\log B,\log(1/\eps))$ gates each. The statement about $U^\dagger$ is \cref{lem:compose}(b), since the input of $U$ is a register of labels. The details are given in \cref{app:finite-proofs}.
\end{proof}

In summary, the circuit never evaluates a matrix coefficient, an orthogonal polynomial or a quadrature weight: it consists of one-dimensional state preparations, ordinary quantum Fourier transforms, planar changes of coordinates and reversible arithmetic.

\begin{remark}[The rotation group]\label{rem:so3}
The transform over the rotation group $SO(3)=SU(2)/\{\pm I\}$ is the restriction of $\mathrm{QFT}_{SU(2)}$ to the labels with even $n$, that is, to integer spin. Indeed, the functions on $SO(3)$, with its Haar measure, are the functions on $SU(2)$ that are invariant under $g\mapsto-g$, and $D^{(n)}_{rs}(-g)=(-1)^nD^{(n)}_{rs}(g)$ by \eqref{eq:D-explicit}. On the grid, we have $-g(\chi,\theta,\varphi)=g(\chi,\theta+\pi,\varphi+\pi)$ by \eqref{eq:hopf}, and hence $-g_{jk\ell}=g_{j,k+N/2,\ell+N/2}$. For even $n$, the amplitudes of \eqref{eq:qft-su2-grid} at these two addresses are therefore equal. The pairs of addresses are the points of a grid on $SO(3)$, which we label by the addresses with $k<N/2$ and to which we assign the weights $2\mu_{jk\ell}$. The transform on this grid is
\[
\mathrm{QFT}^{\mu}_{SO(3),B}\ket{n,r,s}=\sum_{j,\ell}\,\sum_{k<N/2}\sqrt{2(n+1)\,\mu_{jk\ell}}\;D^{(n)}_{rs}(g_{jk\ell})\ket{j,k,\ell}\qquad\text{for even }n\le B .
\]
It is obtained from the output of the circuit of \cref{prop:finite-su2} by two gates. Flipping the most significant bit of $\ell$, controlled on the most significant bit of $k$, subtracts $N/2$ from $\ell$ if $k\ge N/2$. Afterwards the most significant bit of $k$ is in the state $\ket+$, and a Hadamard gate returns it to $\ket0$. In particular, $\mathrm{QFT}^{\mu}_{SO(3),B}$ is an isometry, and it is implemented with the error and the cost of \cref{prop:finite-su2}.
\end{remark}

The circuits of this section are used as subroutines in the following sections. The Howe transform of \cref{sec:schur} uses \cref{prop:finite-su2} and the preparation of vortices on finite registers (\cref{app:two-modes}), and the transforms over the unitary groups in \cref{sec:unitary} and the Jacobi transform in \cref{sec:cg} use \cref{prop:finite-su2}.

%======================================================================
\section{The quantum Howe transform}\label{sec:schur}

In this section, we construct the change of basis that decomposes a rectangular array of bosonic modes under the two unitary groups that act on its rows and on its columns. We call it the Howe transform, after the duality of Howe between these two groups~\cite{howe1989invariant,goodman2009symmetry}, in the same way in which the Schur transform~\cite{bacon2006schur} is named after the duality of Schur and Weyl. The Schur transform is the special case in which every column holds a single boson: the columns are then qudits, and the symmetric group acts by permuting them. The main result of this section is that the transform has an efficient circuit for arrays of arbitrary size (\cref{thm:schur}). The circuit is built from two operations of \cref{sec:su2}, the Fourier transform over $SU(2)$ and the preparation of vortices, and from arithmetic on registers of integers. It contains the coupling of two arbitrary spins as a special case (\cref{cor:sch-cg}), and it is the main ingredient of the transforms over the unitary groups in \cref{sec:unitary}. We first define the transform (\cref{sec:sch-def}) and outline the proof (\cref{sec:sch-strategy}). We then reduce the construction to highest vectors (\cref{sec:sch-resets}), prepare these vectors as products of minors (\cref{sec:sch-qr}), assemble the circuit (\cref{sec:sch-circuit}), and specialize to the array of size $2\times2$, which couples two spins (\cref{sec:sch-two}).

%======================================================================
\subsection{Arrays of bosons and the transform}\label{sec:sch-def}

Let $d,s\ge1$, and consider $d\cdot s$ bosonic modes that are arranged in an array with $d$ rows and $s$ columns. Their Fock states $\ket{\mathbf M}$ are labelled by \emph{occupation tables} $\mathbf M\in\N^{d\times s}$, for which we write $\abs{\mathbf M}=\sum_{ic}M_{ic}$ and $\mathbf M!=\prod_{ic}M_{ic}!$ as in \cref{sec:su2-encoder}. Let $\calF_{d,s}$ denote the space spanned by all Fock states, and $\calF^{\le L}_{d,s}$ the subspace of the tables with $\abs{\mathbf M}\le L$. We label the vectors of this space by polynomials. For a matrix $Z\in\C^{d\times s}$ of variables and a polynomial $P(Z)=\sum_{\mathbf M}p_{\mathbf M}Z^{\mathbf M}$ with $Z^{\mathbf M}=\prod_{ic}Z_{ic}^{M_{ic}}$, let
\begin{equation}\label{eq:sch-fock}
\ket P=\sum_{\mathbf M}p_{\mathbf M}\sqrt{\mathbf M!}\;\ket{\mathbf M},\qquad\norm{P}_{\mathrm F}^2=\sum_{\mathbf M}\abs{p_{\mathbf M}}^2\,\mathbf M!\,.
\end{equation}
Two groups act on this space. The group $U(d)$ acts on the rows and the group $U(s)$ on the columns of the array,
\begin{equation}\label{eq:sch-actions}
(\rho_{\mathrm{row}}(g)P)(Z)=P(g^{\mathsf T}Z),\qquad(\rho_{\mathrm{col}}(h)P)(Z)=P(Zh).
\end{equation}
Both actions are unitary, since $\norm{P}_{\mathrm F}$ is the norm of $P$ in $L^2$ of the Gaussian measure on $\C^{d\times s}$, which is invariant under unitary changes of variables. They commute with each other and preserve the degree. Their generators are the operators
\begin{equation}\label{eq:sch-generators}
E_{ij}=\sum_{c=1}^sZ_{ic}\,\partial_{Z_{jc}}\quad(1\le i,j\le d),\qquad E'_{ab}=\sum_{i=1}^dZ_{ia}\,\partial_{Z_{ib}}\quad(1\le a,b\le s),
\end{equation}
which satisfy $E_{ij}^\dagger=E_{ji}$. The operator $E_{ij}$ moves a boson from the row $j$ to the row $i$, and $E_{ii}$ counts the bosons in the row $i$. We call the operators with $i<j$ the raising operators.

We now recall the representations of the unitary groups. The irreducible representations of $U(d)$ are labelled by \emph{dominant weights}, which are integer tuples $\lambda=(\lambda_1\ge\lambda_2\ge\dots\ge\lambda_d)$~\cite{hall2015lie,fulton1991representationtheory}, and we write $V^{(d)}_\lambda$ for the representation with the highest weight $\lambda$. Only weights with $\lambda_d\ge0$ occur in this section. We call them \emph{shapes}, write $\abs{\lambda}=\sum_i\lambda_i$, and identify shapes that only differ by zeros at the end. More generally, we write $\abs{r}=\sum_ir_i$ for every vector of integers $r$. For $SU(2)$, a basis of each representation was given by the Dicke states. For $U(d)$, this role is played by the Gelfand--Tsetlin basis~\cite{molev2006gelfandtsetlin}, which is adapted to the chain of subgroups $U(1)\subset U(2)\subset\dots\subset U(d)$, where $U(k)$ acts on the first $k$ coordinates. The restriction of $V^{(d)}_\lambda$ to $U(d-1)$ is multiplicity free, and the representations $\mu$ of $U(d-1)$ that occur are exactly those that \emph{interlace} with $\lambda$,
\[
\lambda_1\ge\mu_1\ge\lambda_2\ge\mu_2\ge\dots\ge\mu_{d-1}\ge\lambda_d,\qquad\text{written }\mu\prec\lambda .
\]
Iterating along the chain, a sequence of interlacing rows $a^{(1)}\prec a^{(2)}\prec\dots\prec a^{(d-1)}\prec\lambda$ with $a^{(k)}\in\Z^k$ specifies a one-dimensional subspace of $V^{(d)}_\lambda$. Such a sequence is a \emph{Gelfand--Tsetlin pattern} $a$, and $e_{\lambda,a}$ denotes a unit vector in the corresponding subspace. The diagonal matrices act on $e_{\lambda,a}$ by a phase with the integer \emph{weight} $w_i(a)=\abs{a^{(i)}}-\abs{a^{(i-1)}}$, where $a^{(d)}=\lambda$ and $\abs{a^{(0)}}=0$. We write $h_\lambda$ for the \emph{highest pattern}, whose rows are $(\lambda_1,\dots,\lambda_k)$ and whose weight is $\lambda$, and for $\mu\prec\lambda$ we write $(\mu,h_\mu)$ for the pattern with the row $a^{(d-1)}=\mu$ and all lower rows highest. We fix the phases of the basis by the standard convention that all matrix elements of the raising operators $E_{j,j+1}$ are nonnegative~\cite[Theorem~2.3]{molev2006gelfandtsetlin}, which determines the basis up to a common phase (\cref{app:gt}). For $d=2$, the shape $(n+j,j)$ is the representation $V_n$ of \cref{sec:su2-problem}, multiplied by the power $\det^j$ of the determinant, and the vector with the pattern $a^{(1)}=(r+j)$ is the Dicke state $\ket{n,r}$.

The decomposition of the Fock space under the two groups is the duality of Howe~\cite{goodman2009symmetry},
\begin{equation}\label{eq:sch-howe}
\calF_{d,s}=\bigoplus_\lambda V^{(d)}_\lambda\otimes V^{(s)}_\lambda ,
\end{equation}
where the sum runs over the shapes with at most $\min(d,s)$ nonzero entries, and the summand of $\lambda$ consists of polynomials of degree $\abs{\lambda}$. Its joint highest vector is the polynomial
\begin{equation}\label{eq:sch-top}
p_\lambda(Z)=\prod_{i=1}^{\min(d,s)}\Delta_i(Z)^{\lambda_i-\lambda_{i+1}},
\end{equation}
where $\Delta_i$ is the leading principal minor of size $i$ and the entries of $\lambda$ beyond $\min(d,s)$ are zero. Indeed, a leading minor does not change if a multiple of a row is added to a later row or a multiple of a column to a later column, so $p_\lambda$ is annihilated by all raising operators of both groups, and both tori act on it with the weight $\lambda$.

For each shape $\lambda$, let $\Omega_\lambda\colon V^{(d)}_\lambda\otimes V^{(s)}_\lambda\to\calF_{d,s}$ be the isometry that intertwines the actions of both groups and maps the product of the two highest vectors to $\ket{p_\lambda}/\norm{p_\lambda}_{\mathrm F}$. It is unique by Schur's lemma. The \emph{Howe transform} is the unitary map that expresses a state of the array in the resulting basis,
\begin{equation}\label{eq:sch-def}
\mathrm{How}_{d,s}\;\Omega_\lambda\bigl(e_{\lambda,a}\otimes e_{\lambda,b}\bigr)=\ket{\lambda,a,b},
\end{equation}
where $a$ is a pattern of $U(d)$ and $b$ is a pattern of $U(s)$. On $\calF^{\le L}_{d,s}$, the labels fit in $O((d^2+s^2)\log L)$ qubits.

Two special cases are familiar. For a single column, the transform is a relabelling: $\calF_{d,1}$ is the sum of the symmetric powers $\Sym^m(\C^d)$, and the Fock state with the occupations $(m_1,\dots,m_d)$ is the basis vector whose pattern has the rows $a^{(k)}=(m_1+\dots+m_k,0,\dots,0)$. For several columns, the columns are $s$ registers of bosons in $d$ modes. The transform then decomposes the product of the symmetric powers $\Sym^{m_c}(\C^d)$ into irreducible representations of $U(d)$, where the pattern $b$, whose weight is the vector of the occupations $(m_1,\dots,m_s)$ of the columns, labels the multiplicities. If every column holds a single boson, the columns are qudits and this is the Schur transform~\cite{bacon2006schur,harrow2005thesis}: the patterns of weight $(1,\dots,1)$ are the standard tableaux, and the symmetric group acts by permuting the columns. For $d=2$ and general occupations, the columns are spins of arbitrary size. For fermions with spin, the corresponding transform for the pair $U(d)$ and $SU(2)$ was constructed in~\cite{burkat2025paldus}.

In view of the second special case, the transform could also be called a bosonic Schur transform, and \cref{cor:boson-schur} describes it in this way. We do not use this as its name, since it suggests the Schur transform of qudits restricted to the symmetric subspace, which is the case of a single column. Whether the duality of Howe has an efficient transform was raised as an open question in~\cite{berg2012schurweyl}.

\begin{theorem}[Howe transform]\label{thm:schur}
For all $d,s\ge1$, every $L\ge1$ and every $\eps\in(0,\tfrac1{10})$, there is a quantum circuit $U$ over a fixed universal gate set, with $\poly(d,s,\log L,\log(1/\eps))$ gates and qubits, such that
\[
\norm{U\bigl(\psi\otimes\ket0\bigr)-\bigl(\mathrm{How}_{d,s}\,\psi\bigr)\otimes\ket0}\le\eps\,\norm{\psi}\qquad\text{for all }\psi\in\calF^{\le L}_{d,s}\otimes\calR,
\]
where $\ket0$ denotes the work register and $\calR$ is an arbitrary reference system. The circuit is generated by a classical algorithm in time $\poly(d,s,\log L,\log(1/\eps))$.
\end{theorem}

Note that the cost is polynomial in the logarithm of the number of bosons. Both the input and the output of the transform are registers of integers, so the adjoint circuit $U^\dagger$ implements $\mathrm{How}_{d,s}^\dagger$ on the labels with the same error.

%======================================================================
\subsection{Proof strategy}\label{sec:sch-strategy}

The circuit implements the inverse transform, which maps the labels $\ket{\lambda,a,b}$ to the corresponding state of the array. The main idea is that every step can be reduced to the group $SU(2)$ and to arithmetic on registers of integers, because two rows of the array, or two columns, form a collection of spins. By Schwinger's construction~\cite{schwinger1952angularmomentum}, the two modes of a column in these rows carry spin $q/2$ when they hold $q$ bosons, and a copy of $SU(2)$ that acts on the two rows rotates all of these spins at once. The rotation of such a spin by a group element that is held in a register is implemented with the vortices of \cref{sec:su2-encoder} (\cref{lem:two-modes}).

The first step is the \emph{reset} (\cref{sec:sch-resets}). We rotate two rows by all elements of $SU(2)$ in superposition and apply the Fourier transform over $SU(2)$ to the register of the group element. This exposes the position of the state in its representation of the corresponding copy of $SU(2)$, which we then move to the top while recording the distance. Repeating this for random pairs of rows brings every vector of an irreducible representation of $U(k)$ arbitrarily close to its highest vector. Since the record only depends on the vector as an element of its representation, a map that commutes with the action of $U(k)$ only has to be implemented on highest vectors: we reset the input, apply the map, and undo the reset on the output, which consumes the record.

On highest vectors, the maps that we need replace one explicit polynomial by another. These polynomials are the \emph{seeds}, which are products of powers of minors of a square array and are built by multiplying one determinant at a time (\cref{sec:sch-qr}). In the QR decomposition $Z=RT$ of a square matrix into a product $R$ of rotations of two coordinates and a triangular matrix $T$, the determinant is the product of the diagonal entries of $T$, and the multiplication by a power of the determinant is a shift of their occupations. We show that the QR decomposition has an exact counterpart for the modes of the array, in which the rotations are sampled on a grid, one at a time, by the transform over $SU(2)$. The same operation is used in the transform over $U(d)$, where it relates the polynomials on matrices to the functions on the group (\cref{sec:ud-fock}).

With these steps, the two patterns are built one row at a time (\cref{sec:sch-circuit}). Appending a row to a pattern of $U(k-1)$ is a map that commutes with $U(k-1)$, and on the highest vector it replaces one seed by another. After $d$ rounds, the array holds the vector of the pattern $a$, with the columns in their highest vector. The pattern $b$ is then inserted by the same principle, applied to the group $U(d)$ of the rows: on a highest vector of the rows, this is the construction of the first pattern on the transposed array. Finally, for the array of size $2\times2$ the transform contains the coupling of two arbitrary spins (\cref{sec:sch-two}).

%======================================================================
\subsection{Reduction to highest vectors}\label{sec:sch-resets}

In this subsection, we show that a map that commutes with the group only has to be implemented on highest vectors. The main tool is the rotation of two modes by a group element that is held in a register, which we construct first.

Consider two bosonic modes with the variables $z=(z_1,z_2)$, such as the two modes of a column in two rows of the array. As in \eqref{eq:sch-actions}, the group $U(2)$ acts on their Fock space by $(\rho(g)P)(z)=P(g^{\mathsf T}z)$. Let $\ket{q,b}$ denote the Fock state with the occupations $(b,q-b)$, that is, the polynomial $\phi_{q,b}(z)=z_1^bz_2^{q-b}/\sqrt{b!\,(q-b)!}$. These states transform like the Dicke states of spin $q/2$,
\begin{equation}\label{eq:two-modes}
\rho(g)\ket{q,b}=\sum_{a=0}^qD^{(q)}_{ab}(g)\ket{q,a},
\end{equation}
since by \eqref{eq:D-gen} both $\sum_b\phi_{q,b}(g^{\mathsf T}z)\,\phi_{q,b}(v)$ and $\sum_{a,b}D^{(q)}_{ab}(g)\,\phi_{q,a}(z)\,\phi_{q,b}(v)$ are equal to $(z^{\mathsf T}gv)^q/q!$. We need this action for group elements that are held in a register.

\begin{lemma}[Rotations of two modes]\label{lem:two-modes}
Let $L\ge1$, $t\ge2$ and $\eta\in(0,\tfrac1{10})$. Consider the unitary map that applies $\rho(g(\chi,\theta,\varphi))$ to the two modes, where the Hopf coordinates \eqref{eq:hopf} of the group element are held in registers as integer multiples of $2\pi/2^t$. On all states of the two modes with at most $L$ bosons, this map is implemented up to error $\eta$, in the sense of \cref{thm:schur}, by a quantum circuit with $\poly(t,\log L,\log(1/\eta))$ gates and qubits.
\end{lemma}
\begin{proof}
The main idea is that the vortices of \cref{sec:su2-encoder} turn a rotation of the two modes into a rotation of space. Let $\calE$ be the isometry that maps the Fock state with the occupations $(m_1,m_2)$ to the product $\Phi_{m_1}(z_1)\,\Phi_{m_2}(z_2)$ of two vortices, so that $\calE\ket P=\pi^{-1}P(z)\,\ee^{-\abs{z}^2/2}$ with $\abs{z}^2=\abs{z_1}^2+\abs{z_2}^2$. For a unitary matrix $u$, the substitution of $uz$ for $z$ is a unitary change of coordinates on $L^2(\C^2)$ that preserves the Gaussian, and therefore acts on the image of $\calE$ as $\calE\rho(u^{\mathsf T})\calE^\dagger$. We only use this for the real matrix $O=2^{-1/2}\bigl(\begin{smallmatrix}1&-1\\1&1\end{smallmatrix}\bigr)$ and its transpose, for which the substitution rotates the real parts of $(z_1,z_2)$ and their imaginary parts by the angle $\pi/4$, as in \cref{lem:pairing}. Thus $\rho(O)$ and $\rho(O^{\mathsf T})$ are implemented by preparing the two vortices, rotating two coordinate planes, and unpreparing the vortices. The remaining factors of a group element are diagonal: a direct computation shows that
\begin{equation}\label{eq:two-modes-factor}
g(\chi,\theta,\varphi)=\diag\bigl(1,\ii\,\ee^{-\ii(\theta+\varphi)}\bigr)\;O\;\diag\bigl(\ee^{\ii\chi},\ee^{-\ii\chi}\bigr)\;O^{\mathsf T}\;\diag\bigl(\ee^{\ii\theta},-\ii\,\ee^{\ii\varphi}\bigr),
\end{equation}
and a diagonal matrix $\diag(c_1,c_2)$ multiplies the Fock state with the occupations $(m_1,m_2)$ by $c_1^{m_1}c_2^{m_2}$. For the three diagonal factors, this is a phase $\exp(2\pi\ii\,x/2^t)$ with an integer $x$ that is computed by reversible arithmetic. Since $\rho$ is a representation, $\rho(g)$ is the product of these five operators. The errors on finite registers are bounded in \cref{app:two-modes}.
\end{proof}

We now turn to the resets. In the remainder of this section, the \emph{target} is an array with at least $k$ rows, on which $U(k)$ acts through the first $k$ rows by \eqref{eq:sch-actions}. For the columns we use the same construction on the transposed array. Only rotations of two rows are ever applied, and the full group only enters the analysis.

For $i<j\le k$, let $\iota_{ij}\colon SU(2)\to U(k)$ embed a matrix into the coordinates $i,j$. Restricted to the \emph{root subgroup} $\iota_{ij}(SU(2))$, the Fock space of the target decomposes as $\bigoplus_nV_n\otimes M_n$, where $V_n$ carries the Dicke basis $\ket{n,a}$ and $M_n$ is a multiplicity space. We write $\ket{n,a,\xi}=\ket{n,a}\otimes\xi$ for $\xi\in M_n$. The state $\ket{n,n,\xi}$ is the \emph{top} of its representation. A \emph{root reset} moves a state to the top and records the distance,
\begin{equation}\label{eq:sch-root-reset}
\mathsf R_{ij}\colon\ \ket{n,a,\xi}\ket0_{\mathrm{hist}}\longmapsto\ket{n,n,\xi}\ket{n-a}_{\mathrm{hist}},
\end{equation}
where the second register is a fresh \emph{history} register. This map is injective, since $a$ is recovered from the degree $n$ and the distance, and thus extends to a unitary.

The root reset is implemented by a Fourier analysis over $SU(2)$. Let the target hold at most $L$ bosons, so that only degrees $n\le L$ occur, and let $g_v$ and $\mu_v$ denote the points and the weights of the grid of \cref{sec:grid} for the bandlimit $L$. We prepare the state $\sum_v\sqrt{\mu_v}\,\ket v$ in a fresh grid register, which is the transform \eqref{eq:qft-su2-grid} of the constant function, then apply $\iota_{ij}(g_v)$ to the target, controlled on the grid point, and finally apply the inverse of the transform to the grid register. The second step is the rotation $\rho(g_v)$ of \cref{lem:two-modes} on the two modes of every column in the rows $i$ and $j$. By \eqref{eq:two-modes}, the element $\iota_{ij}(g_v)$ acts on each $V_n$ as $\Sym^n(g_v)$, so this step maps $\ket{n,a,\xi}$ to the state $\sum_c\sum_v\sqrt{\mu_v}\,D^{(n)}_{ca}(g_v)\ket v\otimes\ket{n,c,\xi}$, in which the grid register holds the transform of the label $\ket{n,c,a}$, up to the factor $(n+1)^{-1/2}$. The three steps therefore implement the isometry
\begin{equation}\label{eq:sch-analysis}
\mathsf Y_{ij}\colon\ \ket{n,a,\xi}\longmapsto\frac1{\sqrt{n+1}}\sum_{c=0}^n\ket{n,c,a}\otimes\ket{n,c,\xi},
\end{equation}
after which the position $a$ is held in a register. We replace it by $n$ and write the distance $n-a$ into the history, which is a reversible operation $\mathsf S$ on the labels and yields the image of the top $\ket{n,n,\xi}$ under $\mathsf Y_{ij}$. Undoing the three steps completes the root reset, which thus uses four circuits of \cref{prop:finite-su2} and $2s$ rotations of two modes on a target with $s$ columns. Note that $\mathsf S\,\mathsf Y_{ij}=\mathsf Y_{ij}\,\mathsf R_{ij}$, so the three steps are only undone on a state in their range.

A single root reset only moves a vector to the top with respect to one root subgroup. A \emph{reset} $W$ consists of a number of rounds, each of which applies the root reset along a root $i<j\le k$ that is chosen uniformly at random. In the circuit, the random root is a uniform superposition in a fresh register, which is kept as part of the history, so that no register is ever discarded. Controlled on this register, we exchange the rows $i$ and $j$ with the first two rows, apply the root reset to these, and undo the exchange. The reset is thus a unitary on the target and the history. We call the vectors of a unitary representation of $U(k)$ that are annihilated by all raising operators its \emph{highest vectors}, and write $P$ for the projector onto them. Applied to an empty history, the reset moves every vector close to the highest vectors (\cref{thm:sch-reset}), and it satisfies $W(Tx\otimes\ket0)=(T\otimes I)\,W(x\otimes\ket0)$ for every map $T$ that commutes with the group. The latter allows us to extend a map from the highest vectors to all vectors. In the following lemma, $\calX$ and $\calY$ are spaces of states of a target and of registers of labels that are invariant under $U(k)$, where the group acts trivially on the labels.

\begin{lemma}[Extension from highest vectors]\label{lem:sch-realization}
Let $T\colon\calX\to\calY$ be an isometry that intertwines the actions of $U(k)$, and let $W$ be a reset with $\norm{((I-P)\otimes I)\,W(x\otimes\ket0)}\le\delta\norm{x}$ for all $x\in\calX$, where $\ket0$ denotes the empty history. If a unitary $A$ on the target and the labels satisfies $\norm{(A-T)\,Px}\le\zeta\norm{x}$ for all $x\in\calX$, then
\[
\norm{W^\dagger(A\otimes I)\,W\bigl(x\otimes\ket0\bigr)-Tx\otimes\ket0}\le(2\delta+\zeta)\norm{x}\qquad\text{for all }x\in\calX .
\]
If $A$ uses a work register, the same holds with $x$ and $Tx$ tensored with the empty state of this register.
\end{lemma}
\begin{proof}
On empty histories, \eqref{eq:sch-root-reset} states that $\mathsf R_{ij}=\sum_{n,a}\bigl(\ket{n,n}\bra{n,a}\otimes I_{M_n}\bigr)\otimes\ket{n-a}_{\mathrm{hist}}$. The operators $\ket{n,n}\bra{n,a}\otimes I_{M_n}$ are combinations of the operators of the root subgroup, so they preserve $\calX$ and $\calY$, and $T$, which acts on each summand $V_n\otimes M_n$ as $I\otimes\tau_n$ by Schur's lemma, commutes with them. Hence $W(Tx\otimes\ket0)=(T\otimes I)\,W(x\otimes\ket0)$, and by the unitarity of $W$, the left-hand side of the claim is the norm of $((A-T)\otimes I)\,W(x\otimes\ket0)$. The component of $W(x\otimes\ket0)$ in the range of $P\otimes I$ contributes at most $\zeta\norm{x}$, and the remaining component at most $2\delta\norm{x}$, since $\norm{A-T}\le2$.
\end{proof}

Thus a circuit that implements $T$ on the highest vectors is turned into a circuit for $T$ by a reset and an inverse reset, and nothing is assumed about its action on other vectors. Note that the proof only uses the reset in the forward direction, on the states $x$ and $Tx$. If the circuit of the reset is accurate up to an error $\eta$ on $\calX$ and $\calY$, the bound therefore becomes $2\delta+\zeta+2\eta$, and the inverse reset is never required to act correctly on states that are not close to an image of the reset. It remains to bound $\delta$, for which we call $\lambda_1-\lambda_k$ the \emph{spread} of $\lambda$.

\begin{theorem}[Uniform reset]\label{thm:sch-reset}
For $k\ge2$, $K\ge1$ and $\delta\in(0,1)$, let $W=W_{k,K,\delta}$ be the reset with $\ceil{\tfrac12k(k-1)\log(k^2(K+1)^2/\delta^2)}$ rounds, or with a single round for $k=2$. Then $\norm{((I-P)\otimes I)\,W(v\otimes\ket0)}\le\delta\,\norm{v}$ for all vectors $v$ of a direct sum of irreducible representations of $U(k)$ whose highest weights have spread at most $K$.
\end{theorem}
\begin{proof}
All inequalities below are operator inequalities, so it suffices to consider a single irreducible representation $V_\lambda$, with the generators $E_{ij}$. The progress of the reset is measured by the quadratic Casimir operator $\sum_{i,j}E_{ij}E_{ji}$, which acts on $V_\lambda$ as the scalar $c(\lambda)=\sum_i\lambda_i(\lambda_i+k+1-2i)$. Collecting the diagonal terms and using the commutation relations $[E_{ij},E_{ji}]=E_{ii}-E_{jj}$, we define the \emph{deficit}
\begin{equation}\label{eq:deficit}
S=c(\lambda)-\sum_iE_{ii}^2-\sum_i(k+1-2i)E_{ii}=2\sum_{i<j}E_{ji}E_{ij}\ \ge0.
\end{equation}
By the first expression, $S$ is the integer $c(\lambda)-c(w)$ on every vector of weight $w$, and by the second, its kernel is the span of the highest vector. Hence $I-P\le S$.

Now fix a root $i<j$. The operators $E_{ii}+E_{jj}$ and $E_{ll}$ with $l\ne i,j$ commute with the root subgroup, so we may choose the vectors $\ket{n,a,\xi}$ as weight vectors. On such a vector of weight $w$, we have $w_i-w_j=2a-n$, and $E_{ji}E_{ij}$ acts as the number $N(a+1)$, where $N=n-a$ is the distance to the top. Every weight of $V_\lambda$ has entries in $[\lambda_k,\lambda_1]$, so the weight of the top shows that $n\le K$. Hence $E_{ji}E_{ij}\le\tfrac14(K+1)^2$ for every root, and $S\le\tfrac14k(k-1)(K+1)^2$. The root reset changes the weight to $w+N(e_i-e_j)$, and a direct computation gives
\[
c\bigl(w+N(e_i-e_j)\bigr)-c(w)=2N(N+w_i-w_j+1)+2(j-i-1)N=2N(a+1)+2(j-i-1)N .
\]
The right-hand side is at least $2N(a+1)$. Since the root reset maps the vectors $\ket{n,a,\xi}$ to orthonormal weight vectors with a record of the distance, this shows that $\mathsf R_{ij}^\dagger(S\otimes I)\mathsf R_{ij}\le S-2E_{ji}E_{ij}$ on empty histories. For a root that is chosen uniformly at random among the $\binom k2$ pairs $i<j$, a single round $W_1$ thus satisfies
\begin{equation}\label{eq:contraction}
W_1^\dagger(S\otimes I)\,W_1\le S-\frac{2}{k(k-1)}\;2\sum_{i<j}E_{ji}E_{ij}=\Bigl(1-\frac{2}{k(k-1)}\Bigr)S .
\end{equation}
After $m$ rounds, the three inequalities for $S$ give $\norm{((I-P)\otimes I)\,W(v\otimes\ket0)}^2\le\tfrac14k(k-1)(K+1)^2\,(1-\tfrac{2}{k(k-1)})^m\norm{v}^2$, which is at most $\delta^2\norm{v}^2$ for the stated number of rounds. For $k=2$ there is only one root, and a single root reset moves every vector to the top.
\end{proof}

%======================================================================
\subsection{Products of minors}\label{sec:sch-qr}

In this subsection, we prepare the highest vectors on which the maps of the circuit are implemented. They are products of powers of minors, and we build them by multiplying by one determinant at a time. For this, we construct the counterpart of the QR decomposition for the modes of a square array, which is also used in \cref{sec:unitary}. A matrix is brought to triangular form by rotations of two coordinates, and the circuit samples these rotations on a grid, one at a time, by the transform over $SU(2)$. For $\chi\in[0,\pi/2]$ and an angle $\phi$, let
\[
K(\chi,\phi)=\begin{pmatrix}\cos\chi&-\ee^{-\ii\phi}\sin\chi\\\ee^{\ii\phi}\sin\chi&\cos\chi\end{pmatrix},
\]
and for $i<j\le k$ let $K_{ij}(\chi,\phi)$ denote the matrix of size $k$ that acts as $K(\chi,\phi)$ on the coordinates $i,j$ and as the identity on the others. We consider the products
\begin{equation}\label{eq:sch-R}
R=\prod_{i<j}K_{ij}(\chi_{ij},\phi_{ij})=K_{12}\,K_{13}\cdots K_{1k}\,K_{23}\cdots K_{k-1,k},
\end{equation}
which are taken in the lexicographic order of the pairs and have the determinant one. Writing a matrix as $Z=RT$ with such a product $R$ and an upper triangular matrix $T$ is the QR decomposition, in which the phases of the unitary factor are moved to the diagonal of the triangular factor.

We sample the rotations on a grid. Let $C\ge1$ be a cutoff, let $M>C$ and $N>2C$ be the smallest such powers of two, and let $\chi_l$ and $\sigma_l:=\lambda_l$ for $l\in\Z_M$ denote the nodes \eqref{eq:grid} and the weights \eqref{eq:fejer}. The \emph{grid of rotations} for the cutoff $C$ consists of the matrices $R$ with the angles
\begin{equation}\label{eq:sch-R-grid}
\chi_{ij}=\chi_{l_{ij}},\qquad\phi_{ij}=\pi+\frac{2\pi v_{ij}}{N},\qquad\text{where }l_{ij}\in\Z_M\text{ and }v_{ij}\in\Z_N,
\end{equation}
and such a matrix carries the weight
\begin{equation}\label{eq:sch-nu}
\nu(R)=\prod_{i<j}\frac{(j-i)\,\sigma_{l_{ij}}}{N}\,\cos^{2(j-i-1)}\!\chi_{l_{ij}}.
\end{equation}
The integers $l_{ij}$ and $v_{ij}$ are held in the \emph{grid register}, whose basis states we denote by $\ket R$.

Now let $T$ be an upper triangular matrix of variables, with the diagonal entries $t=(t_1,\dots,t_k)$ and the entries $y=(y_{ab})_{a<b}$ above the diagonal. Polynomials in these variables are stored in $k$ registers of integers for the diagonal and in $\binom k2$ modes for the entries above it: for $b\in\N^k$ and an occupation table $J$ of the entries above the diagonal, the state $\ket b\ket J$ stands for the monomial
\begin{equation}\label{eq:sch-T}
\frac{t^b\,y^J}{\sqrt{C_k(b)\,J!}},\qquad C_k(b)=\prod_{i=1}^k(k-i+1)_{b_i},
\end{equation}
where $(x)_b=x(x+1)\cdots(x+b-1)$. Thus the entries above the diagonal are ordinary modes as in \eqref{eq:sch-fock}, whereas the powers $t_i^m$ of a diagonal entry have the squared norm $(k-i+1)_m$ in place of $m!$. For a polynomial $P$ on $\C^{k\times k}$, we write $\ket{P(RT)}$ for the vector that represents the polynomial $P(RT)$ in the entries of $T$ in this way, and define
\begin{equation}\label{eq:sch-qr}
\mathsf A_k\ket P=\sum_R\sqrt{\nu(R)}\;\ket R\otimes\ket{P(RT)},
\end{equation}
where the sum runs over the grid of rotations. The map $\mathsf A_k$ has the following interpretation, which we do not use in the proofs. The norm \eqref{eq:sch-fock} is the norm of $L^2$ of the Gaussian measure on matrices. Under the decomposition $Z=RT$, a Gaussian matrix splits into independent factors. The angles of $R$ are independent, where $\phi_{ij}$ is uniform and $\cos^2\chi_{ij}$ has the density $(j-i)\,x^{j-i-1}$ on $[0,1]$, which is the origin of the weights \eqref{eq:sch-nu} (\cref{rem:givens}). The entries of $T$ above the diagonal are again Gaussian, which gives ordinary modes, and a diagonal entry $t_i$ has a uniform phase and a squared modulus with the moments $(k-i+1)_m$, which gives the norms of \eqref{eq:sch-T}.

\begin{proposition}[QR decomposition]\label{prop:sch-qr}
Let $k\ge1$ and $L\ge1$, and let the grid of rotations be defined with a cutoff $C\ge L+k$. Then $\mathsf A_k$ is an isometry on $\calF^{\le L}_{k,k}$. It is implemented by reversible arithmetic, by $\binom k2$ transforms \eqref{eq:qft-su2-grid} for the bandlimit $C$, by $O(k^3)$ rotations of \cref{lem:two-modes}, each of which is controlled on a grid point, and by $\binom k2$ phases that are controlled on registers of integers.
\end{proposition}
\begin{proof}
The circuit processes the pairs $i<j$ in the lexicographic order. The step of the pair $(i,j)$ removes the entry in the row $j$ of the column $i$ and adds the factor $K_{ij}$ to the grid register. To make this precise, let $R'$ denote the product of the factors of the earlier pairs and $\nu'(R')$ the product of their weights. We show that before the step, the state is
\begin{equation}\label{eq:sch-qr-step}
\sum_{R'}\sqrt{\nu'(R')}\;\ket{R'}\otimes\ket{P(R'X)},
\end{equation}
where $X$ is a matrix of variables whose entries $X_{ba}$ vanish for all earlier pairs $(a,b)$. Its remaining entries are stored as ordinary modes, with two exceptions: the diagonal entries of the rows before $i$ have the norms of \eqref{eq:sch-T}, and the powers $X_{ii}^m$ of the \emph{pivot} have the squared norm $(\tau+1)_m$, where $\tau=j-i-1$. For the first pair, this is the Fock vector $\ket P$. After the step of the last pair, $X$ is upper triangular with the norms of \eqref{eq:sch-T}, and the state is $\mathsf A_k\ket P$.

The step substitutes $\iota_{ij}(h)X$ for $X$ with a matrix $h\in SU(2)$, where the new matrix $X$ has the entry $X_{ji}=0$, and it consists of three operations. Let $(a,c)$ denote the first column of $h$. The first operation concerns the column $i$, in which the substitution replaces $X_{ii}$ by $aX_{ii}$ and $X_{ji}$ by $cX_{ii}$. A basis state with the occupations $m$ and $n$ of these two entries stands for the monomial $X_{ii}^mX_{ji}^n/\sqrt{(\tau+1)_m\,n!}$, which becomes
\begin{equation}\label{eq:sch-pivot}
\frac{a^mc^n\,X_{ii}^{q}}{\sqrt{(\tau+1)_m\,n!}}=\frac{f^{q+\tau}_{m+\tau,\,q+\tau}(h)}{\sqrt{\tau+1}\;a^\tau}\cdot\frac{X_{ii}^{q}}{\sqrt{(\tau+2)_q}}\qquad\text{with }q=m+n .
\end{equation}
Indeed, $f^n_{pn}(h)=\bigl((n+1)\tbinom np\bigr)^{1/2}a^pc^{n-p}$ by \eqref{eq:D-explicit}, and $(q+\tau+1)\tbinom{q+\tau}{m+\tau}=(\tau+1)\,(\tau+2)_q/\bigl((\tau+1)_m\,n!\bigr)$. The last factor of \eqref{eq:sch-pivot} is the basis state of the pivot with the occupation $q$ and with the norm that is required for the next pair. Accordingly, we replace the occupations $(m,n)$ by the occupation $q$ of the pivot and by the label $(q+\tau,m+\tau,q+\tau)$ in a fresh register, which is a reversible change of integers, and apply the transform \eqref{eq:qft-su2-grid} for the bandlimit $C$ to this register, where $q+\tau\le L+k-2$. Afterwards, the register holds a grid point $h$ of $SU(2)$ with the amplitude $\sqrt{\mu_h}\,f^{q+\tau}_{m+\tau,\,q+\tau}(h)$, where $\mu_h$ denotes its weight.

The second operation performs the substitution in the other columns. In the columns before $i$, the entries in the rows $i$ and $j$ are zero. In a column after $i$, these two entries are ordinary modes, and substituting $hz$ for the pair $z$ of their variables is the rotation $\rho(h^{\mathsf T})$ of \cref{lem:two-modes}. We apply it controlled on the grid point, where the transpose of $g(\chi,\theta,\varphi)$ is $g(\chi,\theta,\pi-\varphi)$. By \eqref{eq:sch-pivot}, the state after these $k-i$ rotations is
\begin{equation}\label{eq:sch-qr-mid}
\sum_{R'}\sum_h\sqrt{\nu'(R')\,\mu_h}\;\sqrt{\tau+1}\;a^\tau\;\ket{R'}\ket h\otimes\ket{P\bigl(R'\iota_{ij}(h)X\bigr)},
\end{equation}
where $X$ now has the entry $X_{ji}=0$ and the pivot has the new norm.

The third operation removes one of the three angles. In the Hopf coordinates $h=g(\chi,\theta,\varphi)$, we have $a=\cos\chi\,\ee^{\ii\theta}$ and
\[
h=K(\chi,\phi)\,\diag\bigl(\ee^{\ii\theta},\ee^{-\ii\theta}\bigr)\qquad\text{with }\phi=\pi-\theta-\varphi .
\]
The diagonal factor multiplies the row $i$ of $X$ by $\ee^{\ii\theta}$ and the row $j$ by $\ee^{-\ii\theta}$. On a basis state of the array in which these two rows hold $N_i$ and $N_j$ bosons, the amplitude in \eqref{eq:sch-qr-mid} is therefore the product of the phase $\ee^{\ii\theta(\tau+N_i-N_j)}$ and of a number that only depends on $\chi$ and $\phi$. We remove this phase, which is $\exp(2\pi\ii\,x/N)$ for an integer $x$ that is computed from the occupations and the index of $\theta$ by reversible arithmetic, and replace the index of $\varphi$ by the index $v$ of $\phi=\pi+2\pi v/N$. The register of $\theta$ is then in the uniform superposition over $\Z_N$, and Hadamard gates return it to $\ket0$. Since $\mu_h=\sigma_l/N^2$ at the latitude $\chi_l$, this leaves the state \eqref{eq:sch-qr-step} for the next pair, with the factor $K_{ij}(\chi_l,\phi)$ and its weight $(\tau+1)\,\sigma_l\cos^{2\tau}\!\chi_l/N$ of \eqref{eq:sch-nu}.

The three operations are isometries on the states that occur: the transform is an isometry on the labels of at most $C$ (\cref{prop:su2-exact}), and the rotations, the phases and the changes of integers are unitary. Hence $\mathsf A_k$ is an isometry on $\calF^{\le L}_{k,k}$. The circuit uses one transform and one controlled phase for every pair, and $\sum_{i<j}(k-i)=O(k^3)$ rotations of two modes, which act on states with at most $L$ bosons.
\end{proof}

Note that the step is the counterpart of the root reset of \cref{sec:sch-resets}. There a register of the group element was analyzed after the rotation, and here it is synthesized before it. The same construction applies to a square block $X$ of size $k$ of a larger array, whose remaining entries are spectators. The map $\mathsf A_k$ then acts on the modes of the block, and $L$ bounds the number of bosons of the block. We use it on polynomials with a symmetry, for which it takes a simple form. We call a polynomial $P$ on $\C^{k\times k}$ \emph{right-covariant of weight $\sigma\in\N^k$} if $P(ZT)=\prod_it_i^{\sigma_i}\,P(Z)$ for all upper triangular matrices $T$ with the diagonal entries $t_i$, and we use the same definition for a block.

\begin{lemma}[Determinant shift]\label{lem:sch-shift}
Let $X$ be a square block of size $k$ of an array, and let $P$ be right-covariant of weight $\sigma$ on $X$. Then $\mathsf A_k\ket P$ is the state $\sqrt{C_k(\sigma)}\,\sum_R\sqrt{\nu(R)}\,\ket R\otimes\ket{P(R)}$, with the diagonal registers in the state $\ket\sigma$ and the modes above the diagonal in the vacuum. Here $\ket{P(R)}$ is the value of $P$ at $X=R$, which is a number or, if there are spectators, a Fock vector of the spectators. Consequently, for every integer $m\ge0$, the following operation maps $\ket P/\norm{P}_{\mathrm F}$ to $\ket{P'}/\norm{P'}_{\mathrm F}$ with $P'=\det(X)^mP$: apply $\mathsf A_k$ to the block, add $m$ to each of the $k$ diagonal registers, and apply $\mathsf A_k^\dagger$. Here the cutoff of the grid is chosen as in \cref{prop:sch-qr} for a bound $L$ on the degree of $P'$. Conjugating with the transpose of $X$ gives the same statement for polynomials that are left-covariant under lower triangular matrices.
\end{lemma}
\begin{proof}
For a right-covariant polynomial, we have $P(RT)=t^\sigma P(R)$, and the monomial $t^\sigma$ is stored as $\sqrt{C_k(\sigma)}\,\ket\sigma\ket0$ by \eqref{eq:sch-T}, which gives the first claim. Since $\det R=1$, we have $\det(RT)=\prod_it_i$. Hence $P'$ is right-covariant of weight $\sigma+m\mathbf 1$ and satisfies $P'(R)=P(R)$, so that $\mathsf A_k\ket{P'}$ is obtained from $\mathsf A_k\ket P$ by the shift of the diagonal registers and by the positive factor $(C_k(\sigma+m\mathbf 1)/C_k(\sigma))^{1/2}$. Since $\mathsf A_k$ is an isometry and the shift is unitary, this factor is the ratio of the norms.
\end{proof}

The shift is exact and deterministic, since $P$ transforms with a single character of the triangular group. A polynomial that only has a weight under the diagonal matrices also has components in which the modes above the diagonal are occupied, and the lemma does not apply to it.

We now use the determinant shift to construct these highest vectors. Let $k\ge2$, let $\mu\prec\nu$ be shapes with at most $k-1$ and at most $k$ rows, which we regard as highest weights of $U(k-1)$ and $U(k)$, and let $v_{\nu,\mu}=e_{\nu,(\mu,h_\mu)}$ be the highest vector of the component of $U(k-1)$ with the highest weight $\mu$ in $V^{(k)}_\nu$. We realize this vector in the Fock space of a square array of size $k$. Let
\[
p_i=\mu_i-\nu_{i+1}\ge0,\qquad q_i=\nu_i-\mu_i\ge0\qquad(1\le i\le k-1)
\]
be the gaps of the interlacing rows, and let $\Xi_i(Z)$ be the minor on the rows $1,\dots,i-1,k$ and the columns $1,\dots,i$. The \emph{seed polynomial} is
\begin{equation}\label{eq:sch-seed}
P_{\nu,\mu}(Z)=\Delta_k(Z)^{\nu_k}\,\prod_{i=1}^{k-1}\Delta_i(Z)^{p_i}\,\Xi_i(Z)^{q_i},
\end{equation}
and the \emph{seed} $\psi_{\nu,\mu}=\ket{P_{\nu,\mu}}/\norm{P_{\nu,\mu}}_{\mathrm F}$ is its normalized Fock vector. The polynomial has degree $\abs{\nu}$, and for $\mu=\nu^\uparrow:=(\nu_1,\dots,\nu_{k-1})$ it reduces to the joint highest vector $p_\nu$ of \eqref{eq:sch-top}.

\begin{proposition}[Seeds]\label{prop:sch-seeds}
Let $\mu\prec\nu$ be as above.
\begin{enumerate}[label=(\alph*)]
\item In the decomposition \eqref{eq:sch-howe} of $\calF_{k,k}$, the seed is the standard branch vector of the rows and the highest vector of the columns, $\psi_{\nu,\mu}=\Omega_\nu\bigl(v_{\nu,\mu}\otimes e_{\nu,h_\nu}\bigr)$. The occupations of its first $k-1$ rows are $\mu$.
\item The seed is prepared from the vacuum by $2k-1$ determinant shifts of \cref{lem:sch-shift}, controlled on $(\nu,\mu)$.
\end{enumerate}
\end{proposition}
\begin{proof}
For (b), we multiply the factors of \eqref{eq:sch-seed} one after the other. For $j=1,\dots,k-1$, we first apply the determinant shift with the exponent $q_j$ to the block with the rows $1,\dots,j-1,k$ and the columns $1,\dots,j$, whose determinant is $\Xi_j$, and then the shift with the exponent $p_j$ to the block with the rows and columns $1,\dots,j$, whose determinant is $\Delta_j$. The first shift is of the right-covariant kind and the second of the left-covariant kind. Indeed, the product of the previous factors does not depend on the column $j$ and transforms with a character under upper triangular operations on the columns before it, and the product including $\Xi_j^{q_j}$ does not depend on the row $j$ and transforms with a character under lower triangular operations on the rows before it. Finally, the product of all factors with $i<k$ is right-covariant on the entire array, and the last shift multiplies it by $\Delta_k^{\nu_k}$.

For (a), note first that $\Delta_i$ and $\Xi_i$ are multiplied by $\prod_{c\le i}t_c$ under $Z\mapsto ZT$. Hence $P_{\nu,\mu}$ is right-covariant of weight $\nu$, that is, a highest vector of weight $\nu$ for the columns. Row operations that add a multiple of a row to a later one among the first $k-1$ rows change neither the leading minors nor the minors $\Xi_i$, and counting the powers of the diagonal entries shows that the first $k-1$ rows have the weight $\mu$. Thus $\psi_{\nu,\mu}$ is a highest vector of weight $\mu$ for the subgroup $U(k-1)$ of the rows. Since the restriction to $U(k-1)$ is multiplicity free, it is a multiple of $\Omega_\nu(v_{\nu,\mu}\otimes e_{\nu,h_\nu})$ by a phase $\zeta$.

It remains to show that $\zeta=1$. Let $Q$ be the polynomial with $\ket Q=\Omega_\nu(v_{\nu,\mu}\otimes e_{\nu,h_\nu})$, and let $A$ be the matrix of size $k$ whose entries on and below the diagonal are one and whose other entries are zero. All minors $\Delta_i$ and $\Xi_i$ are equal to one at $A$, so that $P_{\nu,\mu}(A)=1$. On the other hand, the matrix $AZ$ is obtained from $Z$ by adding the first row to the second, then the second row to the third, and so on. By \eqref{eq:sch-generators}, adding the row $i$ to the row $i+1$ acts on polynomials as $\exp(E_{i,i+1})$, and the matrix elements of this operator in the standard basis are nonnegative. Hence $Q(AZ)$ is a combination with nonnegative coefficients of the polynomials $Q_a$ of the vectors $\Omega_\nu(e_{\nu,a}\otimes e_{\nu,h_\nu})$. At the identity matrix, $Q_a$ vanishes unless $a=h_\nu$: its weights for the rows and for the columns are $w(a)$ and $\nu$, so that $Q_a(D)=D^{w(a)}Q_a(I)=D^{\nu}Q_a(I)$ for every diagonal matrix $D$, with $D^w=\prod_iD_{ii}^{w_i}$, and $\nu$ is the weight of the highest pattern only. Since $Q_{h_\nu}$ is a positive multiple of $p_\nu$ and $p_\nu(I)=1$, we obtain $Q(A)\ge0$. As $P_{\nu,\mu}$ is a positive multiple of $\zeta Q$ and $P_{\nu,\mu}(A)>0$, this shows that $\zeta=1$.
\end{proof}

%======================================================================
\subsection{The circuit}\label{sec:sch-circuit}

We now assemble the circuit. It implements the inverse transform $\mathrm{How}_{d,s}^\dagger$, which maps the labels $\ket{\lambda,a,b}$ to the state $\Omega_\lambda(e_{\lambda,a}\otimes e_{\lambda,b})$ of the array. It is convenient to pad the array with empty rows or columns to a square array of size $m=\max(d,s)$, whose additional modes remain in the vacuum. For $k\le m$ and a shape $\nu$ with at most $k$ rows, let
\begin{equation}\label{eq:sch-F}
F_\nu(v)=\Omega_\nu\bigl(v\otimes e_{\nu,h_\nu}\bigr)\qquad\text{for }v\in V^{(k)}_\nu,
\end{equation}
where $\Omega_\nu$ is the intertwiner of the leading square of size $k$. The map $F_\nu$ thus realizes the representation $V^{(k)}_\nu$ of the first $k$ rows in the array, with the columns in their highest vector, and it maps the highest vector to $\wh p_\nu=\ket{p_\nu}/\norm{p_\nu}_{\mathrm F}$. Note that $F_\nu(v)$ does not change if the square is replaced by another array with $k$ rows that contains the minors of $p_\nu$, since these vectors are obtained from $\wh p_\nu$ by the action of $U(k)$ on the rows.

The first pattern is built one row at a time. For $k\ge2$, the \emph{growth step} of rank $k$ is the map
\begin{equation}\label{eq:sch-grow}
\mathsf G_k\colon\ \ket\nu\ket\mu\otimes F_\mu(v)\ \longmapsto\ \ket\nu\otimes F_\nu\bigl(\iota_{\nu,\mu}v\bigr)\qquad\text{for }\mu\prec\nu\text{ and }v\in V^{(k-1)}_\mu,
\end{equation}
where $\nu$ and $\mu$ are shapes with at most $k$ and $k-1$ rows, and where $\iota_{\nu,\mu}\colon V^{(k-1)}_\mu\to V^{(k)}_\nu$ appends the row $\nu$ to a pattern: it maps $e_{\mu,a'}$ to $e_{\nu,(\mu,a')}$, where $(\mu,a')$ denotes the pattern with the row $a^{(k-1)}=\mu$ and the lower rows of $a'$.

\begin{lemma}[Growth step]\label{lem:sch-grow}
The map $\mathsf G_k$ is an isometry that intertwines the action of $U(k-1)$ on the first $k-1$ rows, and it maps the highest vectors $\ket\nu\ket\mu\otimes\wh p_\mu$ to $\ket\nu\otimes\psi_{\nu,\mu}$. For shapes with $\abs{\nu}\le L$, the following circuit implements it up to an error of $2\delta$, in addition to the errors of its components on finite registers: apply the reset $W=W_{k-1,L,\delta}$ to the first $k-1$ rows; controlled on $(\nu,\mu)$, unprepare the seed $\wh p_\mu=\psi_{\mu,\mu^\uparrow}$ and prepare the seed $\psi_{\nu,\mu}$ (\cref{prop:sch-seeds}); subtract the occupations of the first $k-1$ rows from the register of $\mu$; apply $W^{-1}$. For $k=2$, the resets are omitted, and $\wh p_\mu$ is the Fock state with $\mu_1$ bosons in the first mode.
\end{lemma}
\begin{proof}
For a fixed $\mu$, the vectors $e_{\nu,(\mu,a')}$ form a standard basis of the component of $U(k-1)$ with the highest weight $\mu$ in $V^{(k)}_\nu$, since the basis is adapted to the chain of subgroups and its phases are standard. A standard basis is unique up to a common phase (\cref{lem:standard}), so $\iota_{\nu,\mu}$ is an isometry that intertwines the action of $U(k-1)$. Since $F_\mu$ and $F_\nu$ intertwine the actions on the rows, so does $\mathsf G_k$, where the group acts trivially on the registers. It is an isometry, because the components of different $\mu$ are orthogonal for a fixed $\nu$ and the register of $\nu$ is retained. For $v=e_{\mu,h_\mu}$, we have $\iota_{\nu,\mu}v=v_{\nu,\mu}$ and $F_\nu(v_{\nu,\mu})=\psi_{\nu,\mu}$ by \cref{prop:sch-seeds}(a).

The highest vectors of the domain of $\mathsf G_k$ are the combinations of the vectors $\ket\nu\ket\mu\otimes\wh p_\mu$. On these, the steps between the two resets act as $\mathsf G_k$: they return the array to the vacuum, prepare the seed, and clear the register of $\mu$, since the first $k-1$ rows of the seed have the occupations $\mu$. All weights of the domain have entries in $[0,L]$, so the reset reaches the highest vectors up to $\delta$ by \cref{thm:sch-reset}, and for $k=2$ every vector is a highest vector of $U(1)$. The claim is now \cref{lem:sch-realization} with $\zeta=0$.
\end{proof}

For example, for $k=2$ with $\nu=(n+j,j)$ and $\mu=(r+j)$, the growth step replaces the Fock state with $r+j$ bosons in the first mode by the normalized Fock vector of the polynomial $Z_{11}^{\,r}Z_{21}^{\,n-r}\det(Z)^j$. For larger $k$, the resets extend such a replacement from the highest vector to all vectors of the component.

We now apply the growth steps to the labels $\ket\lambda\ket a$. We first copy the row $a^{(1)}$ into the occupation of the first mode, and then apply $\mathsf G_k$ with $\mu=a^{(k-1)}$ and $\nu=a^{(k)}$ for $k=2,\dots,d$. By induction, the array holds $F_\nu(e_{\nu,a'})$ after the step of rank $k$, where $a'$ consists of the first $k-1$ rows of $a$, and each step consumes the register of the row $a^{(k-1)}$. Altogether,
\begin{equation}\label{eq:sch-first}
\ket\lambda\ket a\ \longmapsto\ \ket\lambda\otimes F_\lambda(e_{\lambda,a}),\qquad F_\lambda(e_{\lambda,a})=\Omega_\lambda\bigl(e_{\lambda,a}\otimes e_{\lambda,h_\lambda}\bigr),
\end{equation}
where $\Omega_\lambda$ is now the intertwiner of the array with $d$ rows and $s$ columns, by the remark following \eqref{eq:sch-F}. It remains to insert the pattern of the columns. Consider the map
\begin{equation}\label{eq:sch-grow-col}
\mathsf G'\colon\ \ket\lambda\ket b\otimes\Omega_\lambda\bigl(v\otimes e_{\lambda,h_\lambda}\bigr)\ \longmapsto\ \Omega_\lambda\bigl(v\otimes e_{\lambda,b}\bigr)\qquad\text{for }v\in V^{(d)}_\lambda .
\end{equation}
It is an isometry that intertwines the action of $U(d)$ on the rows, and it maps the highest vectors $\ket\lambda\ket b\otimes\wh p_\lambda$ to $\Omega_\lambda(e_{\lambda,h_\lambda}\otimes e_{\lambda,b})$. The transposition of the array exchanges the two groups and fixes the polynomial $p_\lambda$, so the latter vector is the vector $F_\lambda(e_{\lambda,b})$ of the transposed array. On the highest vectors, $\mathsf G'$ is therefore implemented as follows: controlled on $\lambda$, we unprepare $\wh p_\lambda$, we apply the construction \eqref{eq:sch-first} to the labels $\ket\lambda\ket b$ on the transposed array, and we clear the register of $\lambda$ by subtracting the occupations of the rows, which are the weight $\lambda$ of the highest vector of the rows. By \cref{lem:sch-realization}, this circuit implements $\mathsf G'$ on all vectors if it is preceded by the reset $W_{d,L,\delta}$ of the rows and followed by its inverse, where no reset is needed for $d=1$. Applied after \eqref{eq:sch-first}, it yields the state $\Omega_\lambda(e_{\lambda,a}\otimes e_{\lambda,b})=\mathrm{How}_{d,s}^\dagger\ket{\lambda,a,b}$.

\begin{proof}[Proof of \cref{thm:schur}]
The circuit uses \cref{lem:sch-realization} at most $d+s$ times: in the growth steps of the rows, in those of the columns, and for $\mathsf G'$, where the growth steps of the columns are part of the circuit between the two resets. All ideal states of the array have at most $L$ bosons, so their weights have entries in $[0,L]$ and the resets $W_{k,L,\delta}$ apply. By the remark following \cref{lem:sch-realization}, each use of the lemma contributes the error $2\delta$, the errors of the two resets in the forward direction, and the error of the circuit between them on the highest vectors. Nothing is required of this circuit on the component that the reset leaves outside the highest vectors, which is accounted for by the term $2\delta$. We choose $\delta=\eps/(4(d+s))$, so that these terms add to at most $\eps/2$, also on superpositions.

A reset of rank $k$ has $O(k^2\log(kL/\delta))$ rounds, each of which uses four circuits of \cref{prop:finite-su2} for the bandlimit $L$, at most $2m$ rotations of two modes, controlled exchanges of rows, and the preparation of the superposition over the roots. A seed uses $O(k)$ determinant shifts, and a determinant shift uses the map $\mathsf A_k$ and its inverse on polynomials of degree at most $L$, which consist of $\binom k2$ transforms over $SU(2)$ for the bandlimit $L+k$, of $O(k^3)$ rotations of two modes and of $\binom k2$ controlled phases by \cref{prop:sch-qr}. Altogether, the circuit consists of reversible arithmetic and of a number $N_{\mathrm c}=\poly(d,s,\log(L/\eps))$ of circuits of \cref{prop:finite-su2,lem:two-modes} with bandlimits of at most $L+m$, of controlled phases and of preparations of a superposition over the roots. 

We implement each of these $N_{\mathrm c}$ circuits with the error $\eps/(2N_{\mathrm c})$. In the forward resets and on the highest vectors, each of these circuits is applied to a valid input, or it is the inverse of such a circuit and is applied to the image of a valid input, so that it has the same error (\cref{lem:compose}(b)). This is the case for the inverse transforms in the maps $\mathsf Y_{ij}$, for the inverses of the maps $\mathsf Y_{ij}$, since $\mathsf S\,\mathsf Y_{ij}=\mathsf Y_{ij}\,\mathsf R_{ij}$, for the inverse of $\mathsf A_k$ in a determinant shift, because the bound $L$ covers the polynomial before and after the shift, and for the unpreparation of the seeds. On all other inputs, the circuits are only required to be unitary. Here the arithmetic on the labels is made reversible in the usual way: for each injective relabelling, we compute the new labels into a fresh register, exchange the two registers, and clear the old labels by the inverse relabelling, which is defined on the image of the valid labels. Both computations are extended to all other values in an arbitrary way. Since all registers of the circuit hold integers, these errors add by unitarity to at most $\eps/2$, and the total error is at most $\eps$. The histories of the resets, the array and the grid registers hold $\poly(d,s,\log(L/\eps))$ integers of $O(\log(L+m))$ qubits each, and the work registers of the transforms and of the rotations are restored and reused. The number of gates and the time to generate the circuit are therefore polynomial in $d$, $s$, $\log L$ and $\log(1/\eps)$.

Finally, let $V$ denote this circuit, and let $U=V^\dagger$. For $\psi\in\calF^{\le L}_{d,s}\otimes\calR$, the vector $\mathrm{How}_{d,s}\,\psi$ is a combination of labels with $\abs{\lambda}\le L$ and thus a valid input of $V$, so the unitarity of $V$ gives $\norm{U(\psi\otimes\ket0)-(\mathrm{How}_{d,s}\,\psi)\otimes\ket0}=\norm{\psi\otimes\ket0-V((\mathrm{How}_{d,s}\,\psi)\otimes\ket0)}\le\eps\norm{\psi}$.
\end{proof}

Note that the only grids of this construction are those of $SU(2)$: a unitary matrix of higher rank is sampled one rotation of two coordinates at a time.

%======================================================================
\subsection{Coupling two spins}\label{sec:sch-two}

For the array of size $2\times2$, the basis of the transform consists of the polynomials of \cref{sec:su2}, with $Z$ in place of $Q$.

\begin{corollary}[The array of size $2\times2$]\label{thm:sch-two}
Let $\lambda=(n+j,j)$ with $n,j\ge0$, and let $a$ and $b$ be the patterns with the rows $(r+j)$ and $(s+j)$, where $0\le r,s\le n$. Then
\begin{equation}\label{eq:sch-two}
\mathrm{How}_{2,2}^\dagger\ket{\lambda,a,b}=\frac{\ket P}{\norm{P}_{\mathrm F}}\qquad\text{with }P=\det(Z)^jD^{(n)}_{rs}(Z).
\end{equation}
\end{corollary}
\begin{proof}
Since $D^{(n)}(g^{\mathsf T}Zh)=D^{(n)}(g)^{\mathsf T}D^{(n)}(Z)\,D^{(n)}(h)$, the row action transforms the index $r$ of the polynomials $D^{(n)}_{rs}(Z)$ like the Dicke states $\ket{n,r}$, and the column action transforms the index $s$ like the Dicke states $\ket{n,s}$. The factor $\det(Z)^j$ multiplies both actions by the power $\det^j$. The polynomials $\det(Z)^jD^{(n)}_{rs}(Z)$ with fixed $n$ and $j$ therefore span the summand of $\lambda=(n+j,j)$ in \eqref{eq:sch-howe}, and they all have the same norm by Schur's lemma. The raising operators have positive matrix elements in the Dicke bases, and for $r=s=n$ the polynomial is $\det(Z)^jZ_{11}^n=p_\lambda$. By \eqref{eq:sch-def}, the normalized Fock vectors of these polynomials are thus the vectors $\Omega_\lambda(e_{\lambda,a}\otimes e_{\lambda,b})$.
\end{proof}

Note that for $j=0$, the identity \eqref{eq:sch-two} states that $\mathrm{How}_{2,2}^\dagger$ acts on the labels as the loader $\calL$ of \cref{sec:su2-loader}. Indeed, $\calL\ket{n,r,s}=\ket*{D^{(n)}_{rs}}/\sqrt{n!}$, since the coefficient of $Q^{\mathbf m(k)}$ in \eqref{eq:D-explicit} is $\sqrt{n!\,P_{nrs}(k)/\mathbf m(k)!}$. For $j\ge1$, the encoder identifies the power of the determinant with the number of radial excitations.

\begin{remark}[Radial excitations]\label{rem:levels}
For $p,j\ge0$, let $\gamma^{(j)}_p$ be the radial part of the complex Hermite function $h_{p+j,j}$, that is, $h_{p+j,j}(R\,\ee^{\ii\alpha})=R^{-1/2}\,\gamma^{(j)}_p(R)\,\ee^{\ii p\alpha}/\sqrt{2\pi}$, so that $\gamma^{(0)}_p=\gamma_p$. In the polar coordinates of \cref{sec:su2-loader}, the encoder maps the vector \eqref{eq:sch-two} to $\gamma^{(j)}_{n+1}\otimes\mathrm{QFT}_{SU(2)}\ket{n,r,s}$, which is \cref{prop:polar} for $j=0$ and follows in the same way from \cref{prop:filtration}, Schur orthogonality and the orthogonality of the functions $h_{pq}$, where the positive leading coefficient of $h_{p+j,j}$ in \eqref{eq:hpq} fixes the sign. Thus the polynomials \eqref{eq:level-poly} with $n+2j=N$ span the level of the oscillator with $N$ quanta, which is the decomposition of \cref{rem:symmetry}, and multiplying a polynomial by $\det Q$ adds a node to its radial state. We do not use this identity.
\end{remark}

We now specialize to the coupling of two spins. For integers $n_1,n_2\ge0$, the tensor product $V_{n_1}\otimes V_{n_2}$ contains each representation $V_n$ with $\abs{n_1-n_2}\le n\le n_1+n_2$ and $n\equiv n_1+n_2\pmod2$ exactly once~\cite{varshalovich1988angularmomentum}. We call these values of $n$ \emph{admissible} and write $t=(n_1+n_2-n)/2$. The Clebsch--Gordan transform $\mathrm{CG}_{n_1,n_2}\colon V_{n_1}\otimes V_{n_2}\to\bigoplus_nV_n$ is the unitary map that intertwines $\Sym^{n_1}(g)\otimes\Sym^{n_2}(g)$ with $\bigoplus_n\Sym^n(g)$. By Schur's lemma, it is unique up to a phase for each $n$, which we fix by the convention of Condon and Shortley: the coefficients
\begin{equation}\label{eq:sch-cg-def}
C^{n,r}_{n_1r_1;\,n_2r_2}=\bra{n_1,r_1}\bra{n_2,r_2}\,\mathrm{CG}_{n_1,n_2}^\dagger\ket{n,r}
\end{equation}
are real, and the coefficient with $r=n$, $r_1=n_1$ and $r_2=n_2-t$ is positive. In the physics notation of \cref{sec:su2-problem}, these are the coefficients $\langle j_1m_1\,j_2m_2|jm\rangle$. We write $\mathrm{CG}$ for the unitary that maps the uncoupled labels $\ket{n_1,n_2}\ket{r_1,r_2}$ to the coupled labels $\ket{n_1,n_2}\ket{n,r}$, and say that it has the bandlimit $L$ if $n_1+n_2\le L$.

\begin{corollary}[Coupling of two spins]\label{cor:sch-cg}
For every $L\ge1$ and $\eps\in(0,\tfrac1{10})$, the Clebsch--Gordan transform $\mathrm{CG}$ of $SU(2)$ with the bandlimit $L$ and its inverse are implemented up to error $\eps$, in the sense of \cref{thm:schur}, by quantum circuits with $\poly(\log L,\log(1/\eps))$ gates and qubits.
\end{corollary}
\begin{proof}
We store the two spins in the two columns of a $2\times2$ array, where the Dicke state $\ket{n_c,r_c}$ is the Fock state of the column $c$ with the occupations $(r_c,n_c-r_c)$. By \eqref{eq:D-gen}, this identification intertwines $\Sym^{n_c}(g)$ with the row action \eqref{eq:sch-actions} on the column. The row action on the array is thus the action of $g$ on both spins. On the tables with the column sums $(n_1,n_2)$, the transform $\mathrm{How}_{2,2}$ therefore decomposes $V_{n_1}\otimes V_{n_2}$ into irreducible representations. The pattern $b$ is determined by the column sums, since its weight is $(n_1,n_2)$, and an admissible $n$ corresponds to the shape $(n+t,t)$. By \cref{thm:sch-two}, the vector with the labels $(n,r)$ is a positive multiple of $\det(Z)^tD^{(n)}_{rs}(Z)$ with $s=n_1-t$, which has real coefficients. For $r=n$ this polynomial is a positive multiple of $Z_{11}^{\,n_1-t}Z_{12}^{\,n_2-t}(Z_{11}Z_{22}-Z_{12}Z_{21})^t$, in which the monomial $Z_{11}^{\,n_1}Z_{12}^{\,n_2-t}Z_{22}^{\,t}$ of the uncoupled state with $r_1=n_1$ and $r_2=n_2-t$ has the coefficient one. Hence the transform has the phases of Condon and Shortley. The circuit computes the table from the uncoupled labels, applies the circuit of \cref{thm:schur} for the array of size $2\times2$, and converts the labels $(\lambda,a,b)$ to $(n_1,n_2,n,r)$.
\end{proof}

The Clebsch--Gordan transform of~\cite{bacon2006schur,harrow2005thesis} couples a representation to a single spin $\tfrac12$, so that the spin $L/2$ is only reached after $L$ steps.

%======================================================================
\section{Quantum Fourier transforms over \texorpdfstring{$U(d)$ and $SU(d)$}{U(d) and SU(d)}}\label{sec:unitary}

In this section, we construct the quantum Fourier transforms over the unitary groups $U(d)$ and $SU(d)$ for all $d\ge2$, with a cost that is polynomial in $d$, $\log B$ and $\log(1/\eps)$ (\cref{thm:main-ud}). The construction combines the two previous sections. We show that, up to a power of the determinant, the Fourier basis functions of $U(d)$ are the restrictions to the group of the basis vectors of the Howe transform for an array of size $d\times d$, which are polynomials on the space of all matrices. The QR decomposition of \cref{sec:sch-qr} restricts such a polynomial to the group and samples it on a grid, one rotation of two coordinates at a time, by the transform over $SU(2)$ of \cref{sec:su2}. We first define the transform (\cref{sec:ud-reps}) and outline the proof (\cref{sec:ud-strategy}). We then define the grid (\cref{sec:ud-grid}) and derive the transform from the Howe transform (\cref{sec:ud-fock}), where we prove our main result for unitary groups. Finally, we show that the grid also represents multiplication operators exactly (\cref{sec:ud-mult}).

%======================================================================
\subsection{Representations and the transform}\label{sec:ud-reps}

Recall from \cref{sec:sch-def} that the irreducible representations of $U(d)$ are labelled by the dominant weights $\lambda=(\lambda_1\ge\lambda_2\ge\dots\ge\lambda_d)$, that a basis of each representation is labelled by the Gelfand--Tsetlin patterns $a$, and that $w(a)$ denotes the weight of a pattern and $h_\lambda$ the highest pattern. We write $\pi_\lambda$ for the representation on the space $V_\lambda=V^{(d)}_\lambda$, whose dimension is given by Weyl's formula
\begin{equation}\label{eq:weyl-dim}
D_d(\lambda)=\prod_{1\le i<j\le d}\frac{\lambda_i-\lambda_j+j-i}{j-i}.
\end{equation}
In \cref{sec:schur}, only the shapes occurred, that is, the weights with $\lambda_d\ge0$. The remaining representations are obtained from these by negative powers of the determinant. For an integer $z$, let $\lambda+z$ and $a+z$ denote the weight and the pattern in which $z$ is added to all entries. Then $V_{\lambda+z}$ is the space $V_\lambda$ with the representation
\begin{equation}\label{eq:ud-twist}
\pi_{\lambda+z}(g)=\det(g)^z\,\pi_\lambda(g),\qquad\text{and}\qquad e_{\lambda+z,\,a+z}=e_{\lambda,a}
\end{equation}
for the standard bases of \cref{sec:sch-def}. Indeed, the power of the determinant adds $z$ to the highest weights of all subgroups of the chain, and it does not change the raising operators. We call the passage from $\lambda$ to $\lambda+z$ a \emph{twist}.

With the matrix coefficients $D^\lambda_{ab}(g)=\bra{e_{\lambda,a}}\pi_\lambda(g)\ket{e_{\lambda,b}}$, the Peter--Weyl theorem states that the functions $f^\lambda_{ab}=\sqrt{D_d(\lambda)}\,D^\lambda_{ab}$ form an orthonormal basis of $L^2(U(d))$. The quantum Fourier transform over $U(d)$ is the unitary map
\begin{equation}\label{eq:qft-ud}
\mathrm{QFT}_{U(d)}\ket{\lambda,a,b}=f^\lambda_{ab}\ \in L^2(U(d)).
\end{equation}
By \eqref{eq:ud-twist}, a twist multiplies the basis functions by a power of the determinant, $f^{\lambda+z}_{a+z,\,b+z}=\det^z f^\lambda_{ab}$. As before, we fix a bandlimit $B\ge1$ and restrict to the labels with $\abs{\lambda_i}\le B$ for all $i$. These labels fit in $O(d^2\log B)$ qubits and span a space $\calH_{U(d),B}$ of dimension $\Theta_d(B^{d^2})$, and we write $\calB_{U(d),B}$ for the corresponding space of bandlimited functions. Two properties of this space will be used repeatedly. First, it is invariant under left and right translations. Second, every weight of $V_\lambda$ has entries in $[\lambda_d,\lambda_1]$. A copy of $SU(2)$ that acts on two coordinates therefore only sees the representations $V_n$ with $n\le\lambda_1-\lambda_d\le2B$, because the largest weight of $V_n$ is a difference of two weight entries. As in \cref{sec:sch-resets}, we call $\lambda_1-\lambda_d$ the spread of $\lambda$.

The irreducible representations of $SU(d)$ are the restrictions of the $\pi_\lambda$ with $\lambda_d=0$. We define $\mathrm{QFT}_{SU(d)}$ and the spaces $\calH_{SU(d),B}$ and $\calB_{SU(d),B}$ in the same way, with the bandlimit $\lambda_1\le B$. For $d=2$, these definitions reduce to those of \cref{sec:su2-problem}: the label with $\lambda=(n,0)$ and the patterns $(r)$ and $(s)$ is the label $\ket{n,r,s}$. On the output side, a function is again represented by its weighted values on a grid. For $G\in\{U(d),SU(d)\}$, the grid and the resulting isometry $\mathrm{QFT}^\mu_{G,B}$ are defined in \cref{sec:ud-grid}.

%======================================================================
\subsection{Proof strategy}\label{sec:ud-strategy}

Recall that the construction for $SU(2)$ relied on the identification of the group with a sphere in $\R^4$, on which the matrix coefficients are restrictions of homogeneous polynomials. The natural analogue for $U(d)$ is the space $\C^{d\times d}$ of all matrices, in which the QR decomposition plays the role of polar coordinates, with an upper triangular matrix $T$ in place of the radius. Our starting point is that the matrix coefficients of a shape $\lambda$ extend to polynomials $D^\lambda_{ab}(Z)$ on this space, and that the Fock vectors of these polynomials are, up to their norm, the basis vectors of the Howe transform for an array of size $d\times d$ (\cref{prop:ud-fock}). This generalizes \cref{thm:sch-two}. The inverse of the Howe transform thus prepares every matrix coefficient as a state of $d^2$ bosonic modes, and it remains to restrict a polynomial to the group.

This is the task of the map $\mathsf A_d$ of \cref{sec:sch-qr}. It writes a matrix as $Z=RT$ with a product $R$ of rotations of two coordinates and an upper triangular matrix $T$, samples $R$ on a grid, and stores the entries of $T$. A unitary matrix is the product of such a matrix $R$ and a diagonal matrix, so a polynomial is restricted to the group by restricting $T$ to the diagonal matrices. For $SU(2)$, a homogeneous polynomial is the product of a power of the radius and a function on the group. The QR decomposition does not have this property. The polynomial $D^\lambda_{ab}(RT)$ is the product of a function of $R$ and a function of $T$ if $b$ is the highest pattern, but in general it also contains the entries of $T$ above the diagonal. For instance, the second column of the matrix itself has the entries $(RT)_{a2}=R_{a1}\,y_{12}+R_{a2}\,t_2$. The restriction to the group is the component in which the modes of these entries are in the vacuum. Its amplitude $\kappa$ can be exponentially small in the bandlimit (\cref{prop:ud-vacuum}).

The main idea is to bring this amplitude close to one by a twist, which at the same time turns every dominant weight into a shape. Since $\det(RT)=\prod_it_i$, where $t_i$ are the diagonal entries of $T$, multiplying a polynomial by $\det^z$ multiplies the Gaussian weight of the diagonal entries by $\prod_i\abs{t_i}^{2z}$, so that these entries are of the order $\sqrt z$, whereas the entries above the diagonal remain of order one. For large $z$, the triangular factor is therefore close to a diagonal matrix, and a diagonal matrix acts on $D^\lambda_{ab}$ by a scalar. We show that $1-\kappa$ is at most of the order $dB(B+d)/z$ for all labels of bandlimit $B$ (\cref{lem:ud-alpha}). Since the twist only enters the cost of the circuit through the logarithm of the number of bosons, we can choose $z$ of the order $dB(B+d)/\eps^2$, for which the component outside the vacuum is smaller than the error of the circuit. On the group, the twist multiplies the function by a power of the determinant, and it is undone by subtracting $z$ from the occupations of the columns of $T$. Up to this component, the circuit is the composition
\begin{equation}\label{eq:ud-plan}
\begin{aligned}
\ket{\lambda,a,b}\ &\xmapsto{\ \text{twist}\ }\ \ket{\lambda+z,\,a+z,\,b+z}\ \xmapsto{\ \mathrm{How}_{d,d}^\dagger\ }\ \text{the polynomial }D^{\lambda+z}_{a+z,\,b+z}(Z)\\
&\xmapsto{\ \mathsf A_d,\ \text{shift}\ }\ \text{samples of }f^\lambda_{ab}\text{ on the rotations}\ \xmapsto{\ \text{diagonal}\ }\ \text{samples of }f^\lambda_{ab}\text{ on the group}.
\end{aligned}
\end{equation}
In the last step, the total occupations of the columns of $T$ are the entries of the weight of the pattern $b$, shifted by $z$, and cyclic Fourier transforms of these $d$ integers yield the diagonal factor of the group element. The twist plays the role of the erasure of the degree in \cref{sec:su2-eraser}. There the radial state had to be removed, and here the triangular factor is made trivial.

The grid of $U(d)$ thus consists of the grid of rotations and of cyclic grids for the diagonal factor (\cref{sec:ud-grid}). Its exactness is a consequence of the construction. The circuit is an isometry, because each step of $\mathsf A_d$ is exact for $SU(2)$, so its component in the vacuum is a contraction for every twist. For large twists, this component converges to the sampling of the functions on the grid, which does not depend on the twist, and the unitarity of the representation matrices at the grid points shows that such a contraction is an isometry (\cref{prop:ud-exact}).

%======================================================================
\subsection{The grid}\label{sec:ud-grid}

We define the coordinates and the grids on which the functions on the unitary groups are sampled. Recall the matrices $K_{ij}(\chi,\phi)$ of \cref{sec:sch-qr} for $k=d$, and let $n_d=\binom d2$ denote the number of pairs $e=(i,j)$ with $i<j\le d$. We describe a unitary matrix by the angles of a product \eqref{eq:sch-R} of rotations and by the phases of a diagonal matrix,
\begin{equation}\label{eq:givens}
u=\Bigl(\prod_{i<j}K_{ij}(\chi_{ij},\phi_{ij})\Bigr)\,\diag(\ee^{\ii\theta_1},\dots,\ee^{\ii\theta_d}),
\end{equation}
where the product is taken in the lexicographic order of the pairs. Up to a set of measure zero, every $u\in U(d)$ factors uniquely in this way. Indeed, let $v=ue_1$ be the first column of $u$ and $R_c^2=\sum_{m\le c}\abs{v_m}^2$. The angles $\theta_1=\arg v_1$, $\cos^2\chi_{1c}=R_{c-1}^2/R_c^2$ and $\phi_{1c}=\arg v_c-\theta_1$ for $c\ge2$ are iterated polar coordinates of $v$, for which $K_{12}\cdots K_{1d}\,\ee^{\ii\theta_1}e_1=v$. Hence $u=K_{12}\cdots K_{1d}\,\diag(\ee^{\ii\theta_1},u')$ with $u'\in U(d-1)$, and the claim follows by induction, because the matrix $\diag(\ee^{\ii\theta_1},1,\dots,1)$ commutes with all later factors. We call the angles of \eqref{eq:givens} the \emph{Givens coordinates} of $u$. They are coordinates on $SU(d)$ if we set $\theta_d=-\sum_{i<d}\theta_i$.

We now define the grids. For a cutoff $C\ge1$, let $M$, $N$, $\chi_l$ and $\sigma_l$ be as in \cref{sec:sch-qr}. The grid of $SU(d)$ for the bandlimit $B$ is defined with $C=B+d-2$. An address $x=(l,v,z)\in\Z_M^{n_d}\times\Z_N^{n_d}\times\Z_N^{d-1}$ labels the point $g_x\in SU(d)$ with the Givens coordinates
\begin{equation}\label{eq:ud-grid}
\chi_e=\chi_{l_e},\qquad\phi_e=\pi+\frac{2\pi v_e}{N},\qquad\theta_i=\frac{2\pi z_i}{N}\quad(i<d),
\end{equation}
and it carries the weight
\[
\nu_x=N^{-(n_d+d-1)}\prod_{i<j}(j-i)\,\sigma_{l_{ij}}\cos^{2(j-i-1)}\!\chi_{l_{ij}} .
\]
Thus $g_x$ is the product of a matrix $R$ of the grid of rotations \eqref{eq:sch-R-grid} and of a diagonal matrix, and $\nu_x=\nu(R)\,N^{-(d-1)}$ by \eqref{eq:sch-nu}. The grid of $U(d)$ for the bandlimit $B$ consists of the points $g_x\,\diag(1,\dots,1,\ee^{2\pi\ii z_0/N'})$ with the weights $\nu_x/N'$, where $N'>2B$ is the smallest such power of two, $z_0\in\Z_{N'}$, and $g_x$ runs over the grid of $SU(d)$ for the bandlimit $2B$, that is, with $C=2B+d-2$. In both cases, we define
\begin{equation}\label{eq:qft-ud-grid}
\mathrm{QFT}^\mu_{G,B}\ket{\lambda,a,b}=\sum_x\sqrt{\nu_x}\;f^\lambda_{ab}(g_x)\ket x ,
\end{equation}
where for $U(d)$ the address $x$ includes $z_0$ and the weight $\nu_x$ includes the factor $1/N'$. An address consists of $O(d^2)$ integers with $O(\log(B+d))$ bits each. For $d=2$, the grid of $SU(2)$ is the grid of \cref{sec:grid} with relabelled addresses, since $K(\chi,\phi)\,\diag(\ee^{\ii\theta},\ee^{-\ii\theta})=g(\chi,\theta,\pi-\theta-\phi)$. We show in \cref{prop:ud-exact} that these nodes and weights form an exact quadrature for $\calB_{G,B}$, so that $\mathrm{QFT}^\mu_{G,B}$ is an isometry on $\calH_{G,B}$.

\begin{remark}[Haar measure]\label{rem:givens}
In the Givens coordinates, the normalized Haar measure of $U(d)$ is the product measure
\begin{equation}\label{eq:givens-haar}
\dd u=\prod_{i<j}2(j-i)\cos^{2(j-i)-1}\!\chi_{ij}\,\sin\chi_{ij}\,\dd\chi_{ij}\ \prod_{i<j}\frac{\dd\phi_{ij}}{2\pi}\ \prod_{i}\frac{\dd\theta_i}{2\pi}.
\end{equation}
Indeed, the first column $v$ of a Haar distributed matrix is uniform on the sphere $S^{2d-1}$, so that the numbers $\abs{v_m}^2$ are uniform on the simplex. Consequently the ratios $\cos^2\chi_{1c}$ are independent with the densities $(c-1)\,t^{c-2}$ on $[0,1]$, the phases are independent and uniform, and the matrix $u'$ is independent of $v$ and Haar distributed. The weights $\nu_x$ are the values of this density, with the measure $\sin2\chi\,\dd\chi$ replaced by the weights $\sigma_l$. We do not use \eqref{eq:givens-haar} in the proofs, since the exactness of the grids is derived from the circuit.
\end{remark}

%======================================================================
\subsection{Restriction to the group}\label{sec:ud-fock}

We derive the transform from the Howe transform of an array of size $d\times d$ and from the QR decomposition of \cref{sec:sch-qr}. The first step is to identify the basis vectors of the Howe transform. Recall the joint highest vector $p_\lambda$ of \eqref{eq:sch-top}.

\begin{proposition}[Matrix coefficients as Fock vectors]\label{prop:ud-fock}
Let $\lambda$ be a shape with at most $d$ rows. For all patterns $a$ and $b$, the matrix coefficient $D^\lambda_{ab}$ is the restriction to $U(d)$ of a homogeneous polynomial $D^\lambda_{ab}(Z)$ of degree $\abs{\lambda}$ on $\C^{d\times d}$, with $D^\lambda_{h_\lambda h_\lambda}=p_\lambda$. Moreover,
\begin{equation}\label{eq:ud-fock}
\mathrm{How}_{d,d}^\dagger\ket{\lambda,a,b}=\frac{\ket{D^\lambda_{ab}}}{\norm{p_\lambda}_{\mathrm F}} .
\end{equation}
\end{proposition}
\begin{proof}
Let $P_{ab}$ be the polynomial whose Fock vector is $\mathrm{How}_{d,d}^\dagger\ket{\lambda,a,b}=\Omega_\lambda(e_{\lambda,a}\otimes e_{\lambda,b})$. It is homogeneous of degree $\abs{\lambda}$. Since $\Omega_\lambda$ intertwines the two actions \eqref{eq:sch-actions}, and since $\pi_\lambda(g)e_{\lambda,b}=\sum_{b'}D^\lambda_{b'b}(g)\,e_{\lambda,b'}$, we have
\[
P_{ab}(g^{\mathsf T}Z)=\sum_{a'}D^\lambda_{a'a}(g)\,P_{a'b}(Z)\qquad\text{and}\qquad P_{ab}(Zh)=\sum_{b'}D^\lambda_{b'b}(h)\,P_{ab'}(Z)
\]
for all $g,h\in U(d)$. Let $P(Z)$ denote the matrix with the entries $P_{ab}(Z)$, and let $N=P(I)$. At the identity matrix, the two relations read $P(g^{\mathsf T})=D^\lambda(g)^{\mathsf T}N$ and $P(h)=N\,D^\lambda(h)$. In the standard basis, $D^\lambda(g^{\mathsf T})=D^\lambda(g)^{\mathsf T}$. Indeed, the generators $E_{ij}$ and $E_{ji}$ are represented by real matrices that are transposes of each other (\cref{lem:standard}), so the transpose of a matrix $X$ is represented by the transpose of the matrix that represents $X$, and every unitary matrix is an exponential $g=\ee^X$. For $h=g^{\mathsf T}$, we thus obtain $D^\lambda(h)\,N=N\,D^\lambda(h)$ for all $h\in U(d)$, and hence $N=c\,I$ for a number $c$ by Schur's lemma. Consequently, $P_{ab}=c\,D^\lambda_{ab}$ on $U(d)$. By the definition of $\Omega_\lambda$, the polynomial with $a=b=h_\lambda$ is $p_\lambda/\norm{p_\lambda}_{\mathrm F}$, and $p_\lambda(I)=1$. Hence $c=1/\norm{p_\lambda}_{\mathrm F}$, and the polynomials $D^\lambda_{ab}(Z)=\norm{p_\lambda}_{\mathrm F}\,P_{ab}(Z)$ have the stated properties.
\end{proof}

For $d=2$ and $\lambda=(n+j,j)$, the polynomial $D^\lambda_{ab}$ is $\det(Z)^jD^{(n)}_{rs}(Z)$ for the patterns $(r+j)$ and $(s+j)$, and the proposition is the identity \eqref{eq:sch-two}. Note that the proposition only concerns the shapes, since the matrix coefficients of the remaining representations are not polynomials. This is the first reason for the twist.

We now apply the QR decomposition to these polynomials. In \cref{prop:sch-qr}, the cutoff of the grid exceeds the degree of the polynomial. After a twist, the polynomials of \cref{prop:ud-fock} have a large degree, but as functions on the group they have a small bandlimit, and we need them on the grid of \cref{sec:ud-grid}, which does not depend on the twist. The following lemma shows that the smaller grid suffices if the grid is changed within each step.

\begin{lemma}[QR decomposition on the grid of the group]\label{lem:ud-qr}
Let $K\ge1$ and $L\ge1$, and let $\calF_{K,L}\subseteq\calF^{\le L}_{d,d}$ be the span of the Fock vectors $\ket{D^\lambda_{ab}}$ for all patterns $a$ and $b$ and all shapes $\lambda$ with at most $d$ rows, with $\abs{\lambda}\le L$ and with $\lambda_1-\lambda_d\le K$. Then the map $\mathsf A_d$ for the grid of rotations with the cutoff $C=K+d-2$ is an isometry on $\calF_{K,L}$. It is implemented by the circuit of \cref{prop:sch-qr} for the cutoff $L+d$, with two additional transforms over $SU(2)$ in the step of every pair.
\end{lemma}
\begin{proof}
Consider the step of a pair $(i,j)$ in the proof of \cref{prop:sch-qr} on the grid with the cutoff $L+d$, and let $\tau=j-i-1$. By \eqref{eq:sch-qr-mid}, after the second operation the register of the pair holds, for every value $R'$ of the earlier rotations, the weighted samples of the function
\[
h\ \longmapsto\ \sqrt{\tau+1}\;a^\tau\;\ket{P\bigl(R'\iota_{ij}(h)X\bigr)}
\]
on $SU(2)$, whose values are states of the array. We claim that its bandlimit is at most $\min(K,L)+d-2$, which is at most $C$ and less than $L+d$. By \eqref{eq:sch-actions}, $P(R'\iota_{ij}(h)X)$ is the polynomial $\rho_{\mathrm{row}}(\iota_{ij}(h^{\mathsf T}))\,\rho_{\mathrm{row}}(R'^{\mathsf T})P$, evaluated at the matrix $X$. The space $\calF_{K,L}$ is invariant under the action of $U(d)$ on the rows, and under the root subgroup $\iota_{ij}(SU(2))$ it only contains the representations $V_n$ with $n\le K$ (\cref{sec:ud-reps}) and $n\le L$, since the array holds at most $L$ bosons. On $V_n$, the element $h^{\mathsf T}$ acts by the matrix $D^{(n)}(h^{\mathsf T})$, which is the transpose of $D^{(n)}(h)$ by \eqref{eq:D-explicit}. Hence the vector $\ket{P(R'\iota_{ij}(h)X)}$, which depends linearly on this polynomial, has a bandlimit of at most $\min(K,L)$ as a function of $h$. The factor $a^\tau=D^{(\tau)}_{\tau\tau}(h)$ is a matrix coefficient of $V_\tau$, and the product of a matrix coefficient of $V_n$ and one of $V_\tau$ is a combination of matrix coefficients of the summands of $V_n\otimes V_\tau$, whose degrees are at most $n+\tau$. Since $\tau\le d-2$, this proves the claim.

Consequently, the state \eqref{eq:sch-qr-mid} is the image of a state with labels of at most $C$ under the transform for the bandlimit $L+d$, which was applied to the register of the pair in the first operation. We apply the inverse of this transform, which returns these labels, and then the transform \eqref{eq:qft-su2-grid} for the bandlimit $C$, which yields the weighted samples of the same function on the grid of $SU(2)$ for the bandlimit $C$. The third operation of the step is then applied as before, on the grid for the bandlimit $C$. By induction over the pairs, the state before every step is \eqref{eq:sch-qr-step} with the rotations $R'$ on the grid of the cutoff $C$, so the modified circuit implements $\mathsf A_d$ for this grid, and all of its operations are isometries on the states that occur. Note that the grid has to be changed at this point of the step. Before the rotations, a single term of the state has a label as large as its degree, and after the third operation the register no longer holds a function on $SU(2)$.
\end{proof}

In the state $\mathsf A_d\ket P$, the entries of $T$ are stored in the $d$ diagonal registers and in $n_d$ modes above the diagonal. We write $\bra{0}_y$ for the projection of these modes onto the vacuum.

\begin{proposition}[The vacuum component]\label{prop:ud-vacuum}
Let $K\ge1$, let $\lambda$ be a shape with at most $d$ rows and with $\lambda_1-\lambda_d\le K$, and let $\mathsf A_d$ be defined with the cutoff $C=K+d-2$. For all patterns $a$ and $b$,
\begin{equation}\label{eq:ud-alpha}
\bigl(I\otimes\bra{0}_y\bigr)\,\mathsf A_d\,\mathrm{How}_{d,d}^\dagger\ket{\lambda,a,b}=\kappa_\lambda(b)\,\sum_R\sqrt{\nu(R)}\;f^\lambda_{ab}(R)\,\ket R\otimes\ket{w(b)},
\end{equation}
where $\ket{w(b)}$ is the state of the diagonal registers and $\kappa_\lambda(b)>0$ is given by
\[
\kappa_\lambda(b)^2=\frac{C_d(w(b))}{C_d(\lambda)}=\prod_{i=1}^d\frac{(d-i+w_i(b))!}{(d-i+\lambda_i)!} .
\]
Moreover, $\norm{p_\lambda}_{\mathrm F}^2=C_d(\lambda)/D_d(\lambda)$.
\end{proposition}
\begin{proof}
By \cref{prop:ud-fock}, the state $\mathrm{How}_{d,d}^\dagger\ket{\lambda,a,b}$ is the Fock vector of $P=D^\lambda_{ab}/\norm{p_\lambda}_{\mathrm F}$, which lies in the space $\calF_{K,L}$ of \cref{lem:ud-qr} with $L=\max(1,\abs{\lambda})$. The column action of a diagonal matrix with the entries $t_i$ multiplies $P$ by $\prod_it_i^{w_i(b)}$, since $\Omega_\lambda$ intertwines the action on the columns and $e_{\lambda,b}$ has the weight $w(b)$. This holds for phases $t_i$, and hence for all $t_i$, because both sides are polynomials. The terms of $P(RT)$ in which the entries above the diagonal do not occur are the terms of $P(RT)$ for a diagonal matrix $T$, and thus consist of the single term $t^{w(b)}P(R)$. This monomial is stored as $\sqrt{C_d(w(b))}\,\ket{w(b)}$ by \eqref{eq:sch-T}. The left-hand side of \eqref{eq:ud-alpha} is therefore
\begin{equation}\label{eq:ud-vac}
\frac{\sqrt{C_d(w(b))}}{\norm{p_\lambda}_{\mathrm F}}\,\sum_R\sqrt{\nu(R)}\;D^\lambda_{ab}(R)\,\ket R\otimes\ket{w(b)},
\end{equation}
and it remains to compute the norm of $p_\lambda$. For $b=h_\lambda$, the polynomial $D^\lambda_{ab}$ is right-covariant of weight $\lambda$. This holds for $p_\lambda=D^\lambda_{h_\lambda h_\lambda}$, since a leading minor $\Delta_i$ is multiplied by $\prod_{c\le i}t_c$ under $Z\mapsto ZT$, and it carries over to the polynomials $p_\lambda(g^{\mathsf T}Z)$ with $g\in U(d)$, which span the polynomials $D^\lambda_{ah_\lambda}$, because the action on the rows is irreducible on the vectors $\Omega_\lambda(e_{\lambda,a}\otimes e_{\lambda,h_\lambda})$. By \cref{lem:sch-shift}, the vector \eqref{eq:ud-vac} is then equal to $\mathsf A_d\ket P$, and it has the norm one by \cref{lem:ud-qr}. That is,
\[
\sum_R\nu(R)\,\abs{D^\lambda_{ah_\lambda}(R)}^2=\frac{\norm{p_\lambda}_{\mathrm F}^2}{C_d(\lambda)}\qquad\text{for every pattern }a .
\]
We sum over the $D_d(\lambda)$ patterns $a$. Since the matrix $D^\lambda(R)$ is unitary, the left-hand side becomes $\sum_R\nu(R)$, which is equal to one, because $\mathsf A_d$ is an isometry on the constant polynomial. Hence $\norm{p_\lambda}_{\mathrm F}^2=C_d(\lambda)/D_d(\lambda)$, and \eqref{eq:ud-alpha} follows from \eqref{eq:ud-vac} with $f^\lambda_{ab}=\sqrt{D_d(\lambda)}\,D^\lambda_{ab}$.
\end{proof}

Note that $\kappa_\lambda(h_\lambda)=1$, in accordance with \cref{lem:sch-shift}. In general, the amplitude is small. For $d=2$ and $\lambda=(n,0)$, we have $\kappa_\lambda(b)^2=\binom{n+1}{s+1}^{-1}$ for the pattern $b=(s)$, which is exponentially small in $n$ for most patterns. The following lemma shows that a twist removes this problem. Recall that $\kappa_{\lambda+z}(b+z)$ is the amplitude of the label $(\lambda,a,b)$ after a twist by $z$.

\begin{lemma}[The amplitude after a twist]\label{lem:ud-alpha}
Let $\lambda$ be a dominant weight of $U(d)$ with the spread $K=\lambda_1-\lambda_d$, let $b$ be a pattern, and let $z$ be an integer with $m=\lambda_d+z\ge1$. Then
\[
\kappa_{\lambda+z}(b+z)^2\ \ge\ \Bigl(1+\frac{K+d-1}{m}\Bigr)^{-dK/2}\ \ge\ \exp\Bigl(-\frac{dK(K+d)}{2m}\Bigr).
\]
\end{lemma}
\begin{proof}
Let $w=w(b)$. By \eqref{eq:ud-alpha}, the number $\kappa_{\lambda+z}(b+z)^2$ is the product of the ratios $(d-i+w_i+z)!/(d-i+\lambda_i+z)!$ over $i$. Recall that the entries of $w$ lie in $[\lambda_d,\lambda_1]$ and that $\sum_iw_i=\sum_i\lambda_i$. If $w_i\ge\lambda_i$, the ratio is a product of $w_i-\lambda_i$ integers that are larger than $m$. Otherwise, it is the reciprocal of a product of $\lambda_i-w_i$ integers that are at most $m+K+d-1$. Since the two sums agree, each of the two kinds of integers occurs $\tfrac12\sum_i\abs{w_i-\lambda_i}\le\tfrac12dK$ times in total, so that $\kappa_{\lambda+z}(b+z)^2\ge\bigl(m/(m+K+d-1)\bigr)^{dK/2}$. The second inequality follows from $\log(1+x)\le x$.
\end{proof}

We can now describe the circuit for $U(d)$. Let $z\ge B$ be an integer and $L=d(B+z)$, so that every label of $\calH_{U(d),B}$ becomes a shape with at most $L$ boxes after the twist by $z$. Starting from a label $\ket{\lambda,a,b}$, we proceed as follows.
\begin{enumerate}[label=(\arabic*)]
\item Add $z$ to all entries of $\lambda$, $a$ and $b$.
\item Apply $\mathrm{How}_{d,d}^\dagger$, which maps the labels to a state of an array of size $d\times d$ with at most $L$ bosons.
\item Apply $\mathsf A_d$ for the cutoff $C=2B+d-2$ (\cref{lem:ud-qr}), which maps the array to the grid register of the rotations, the $d$ diagonal registers and the $n_d$ modes above the diagonal.
\item Add to each diagonal register the occupations of the modes above the diagonal in the same column, and subtract $z$. The diagonal registers then hold integers $p_1,\dots,p_d$. Replace them by $p_i-p_d$ modulo $N$ for $i<d$ and by $p_d$ modulo $N'$.
\item Apply the quantum Fourier transform over $\Z_N$ to each of the first $d-1$ of these registers and the transform over $\Z_{N'}$ to the last one.
\end{enumerate}
Here the transform over $\Z_N$ maps $\ket p$ to $N^{-1/2}\sum_{z'}\ee^{2\pi\ii pz'/N}\ket{z'}$. Note that in step (4), the registers hold the weight of the pattern, $p=w(b)$, on the entire state and not only on its component in the vacuum. Indeed, multiplying the column $i$ of $T$ by a number $s_i$ multiplies the column $i$ of $RT$ by the same number, and the polynomial $P$ of the twisted label is multiplied by $\prod_is_i^{w_i(b)+z}$ under this action on the columns, as in the proof of \cref{prop:ud-vacuum}. Every monomial $t^ny^J$ of $P(RT)$ therefore satisfies
\[
n_i+\sum_{a<i}J_{ai}=w_i(b)+z\qquad\text{for all }i .
\]
The entries of $w(b)$ lie in $[-B,B]$ and differ by at most $2B$, so the residues determine $p$, since $N>4B$ and $N'>2B$, and step (4) is reversible, because the modes are kept. With exact operations, the five steps thus define an isometry $V_z$ from $\calH_{U(d),B}$ to the product of the grid register of $U(d)$, which holds an address $x$ of \cref{sec:ud-grid}, and of the $n_d$ modes. On the component in which the modes are in the vacuum, the grid register holds the transform on the grid. More precisely,
\begin{equation}\label{eq:ud-block}
\bigl(I\otimes\bra{0}\bigr)\,V_z=\mathrm{QFT}^\mu_{U(d),B}\;D_z,\qquad\text{where }D_z\ket{\lambda,a,b}=\kappa_{\lambda+z}(b+z)\,\ket{\lambda,a,b}
\end{equation}
and $\bra{0}$ denotes the projection of the modes onto the vacuum. Indeed, a label of $\calH_{U(d),B}$ has a spread of at most $2B$, so \cref{prop:ud-vacuum} applies to the twisted label with $K=2B$. By \eqref{eq:ud-twist}, this label stands for the function $\det^zf^\lambda_{ab}$, which agrees with $f^\lambda_{ab}$ on the matrices $R$. After step (3), the component with the modes in the vacuum is therefore $\kappa_{\lambda+z}(b+z)\sum_R\sqrt{\nu(R)}\,f^\lambda_{ab}(R)\ket R\otimes\ket{w(b)+z}$. Step (4) replaces $w(b)+z$ by the residues of $p=w(b)$, and step (5) then yields the amplitudes
\[
(N^{d-1}N')^{-1/2}\,\exp\Bigl(\ii\sum_{i<d}(w_i-w_d)\,\theta_i+\ii\,w_d\,\vartheta\Bigr)\qquad\text{at the angles }\theta_i=\frac{2\pi z_i}{N},\ \vartheta=\frac{2\pi z_0}{N'} .
\]
This phase is the factor by which the diagonal matrix $\delta=\diag(\ee^{\ii\theta_1},\dots,\ee^{\ii\theta_{d-1}},\ee^{\ii(\vartheta-\theta_1-\dots-\theta_{d-1})})$ multiplies the vector $e_{\lambda,b}$ of weight $w=w(b)$, so the amplitude of the address $x$ is the product of $\kappa_{\lambda+z}(b+z)$, of $(\nu(R)/(N^{d-1}N'))^{1/2}$ and of $f^\lambda_{ab}(R\delta)$. Since $R\delta$ is the point of the grid of $U(d)$ with this address and $\nu(R)/(N^{d-1}N')$ is its weight, this is \eqref{eq:ud-block}.

For $SU(d)$, the circuit is preceded by a change of the labels.

\begin{lemma}[From $U(d)$ to $SU(d)$]\label{lem:sud}
Let $(\lambda,a,b)$ be a label with $\lambda_d=0$, and let $q=w_d(b)$. Then the weight of the pattern $b-q$ has the last entry zero, and the restriction of $f^{\lambda-q}_{a-q,\,b-q}$ to $SU(d)$ is $f^\lambda_{ab}$.
\end{lemma}
\begin{proof}
By \eqref{eq:ud-twist}, the function is $\det^{-q}f^\lambda_{ab}$, which agrees with $f^\lambda_{ab}$ on $SU(d)$, and the twist subtracts $q$ from all entries of the weight.
\end{proof}

Note that $0\le q\le B$ for a label of bandlimit $B$, so the new label lies in $\calH_{U(d),B}$ and has a spread of at most $B$. The relabelling is reversible, since $q$ is the negative of the last entry of the new highest weight. For $SU(d)$, we apply this relabelling to a label of $\calH_{SU(d),B}$ and then the steps (1)--(5) with the cutoff $C=B+d-2$. Here the last diagonal register is empty after step (4), since $p_d=0$ on the entire state by \cref{lem:sud}, and it is not transformed. This defines an isometry $V_z$ on $\calH_{SU(d),B}$, and \eqref{eq:ud-block} holds for $\mathrm{QFT}^\mu_{SU(d),B}$ in the same way, where the entries of $D_z$ are the amplitudes of the new labels. Indeed, the entries of $p$ now differ by at most $B<N/2$, and the matrix $\delta$ with $\vartheta=0$ has the determinant one, so that $f^{\lambda-q}_{a-q,\,b-q}(R\delta)=f^\lambda_{ab}(R\delta)$.

\begin{proposition}[Exact grids]\label{prop:ud-exact}
For $G\in\{U(d),SU(d)\}$ and every bandlimit $B\ge1$, the nodes and weights of \cref{sec:ud-grid} form an exact quadrature for $\calB_{G,B}$, so that $\mathrm{QFT}^\mu_{G,B}$ is an isometry on $\calH_{G,B}$.
\end{proposition}
\begin{proof}
Let $Q=\mathrm{QFT}^\mu_{G,B}$. For every $z>B$, the map $V_z$ is an isometry, as a composition of isometries (\cref{lem:ud-qr}), so \eqref{eq:ud-block} shows that $\norm{QD_z\psi}\le\norm{\psi}$ for all $\psi\in\calH_{G,B}$. Since $D_z$ is diagonal, this gives $\norm{Q\psi}\le\norm{\psi}/\kappa_z$, where $\kappa_z$ is the smallest entry of $D_z$. Every entry belongs to a dominant weight with a spread of $K\le2B$ and with $m\ge z-B$, so that $\kappa_z^2\ge\exp(-dB(2B+d)/(z-B))$ by \cref{lem:ud-alpha}, which tends to one as $z\to\infty$. Hence $Q$ is a contraction. On the other hand, the matrices $D^\lambda(g_x)$ are unitary and the weights add up to one, as shown in the proof of \cref{prop:ud-vacuum}, so that
\[
\sum_{\lambda,a,b}\norm{Q\ket{\lambda,a,b}}^2=\sum_x\nu_x\sum_\lambda D_d(\lambda)\sum_{a,b}\abs{D^\lambda_{ab}(g_x)}^2=\sum_\lambda D_d(\lambda)^2=\dim\calH_{G,B} .
\]
Thus $I-Q^\dagger Q$ is a positive semidefinite operator with the trace zero, and therefore $Q^\dagger Q=I$. The matrix elements of this identity between two labels state that the quadrature is exact for the product of a basis function of $\calB_{G,B}$ and the complex conjugate of another, which is the claim.
\end{proof}

We can now state and prove our main result for unitary groups.

\begin{theorem}[Quantum Fourier transforms over $U(d)$ and $SU(d)$]\label{thm:main-ud}
For every $d\ge2$, $G\in\{U(d),SU(d)\}$, every bandlimit $B\ge1$ and every $\eps\in(0,\tfrac1{10})$, there is a quantum circuit $U$ over a fixed universal gate set, with $\poly(d,\log B,\log(1/\eps))$ gates and qubits, such that
\[
\norm{U\bigl(\psi\otimes\ket0\bigr)-\bigl(\mathrm{QFT}^\mu_{G,B}\,\psi\bigr)\otimes\ket0}\le\eps\,\norm{\psi}\qquad\text{for all }\psi\in\calH_{G,B}\otimes\calR,
\]
where $\ket0$ denotes the work register and $\calR$ is an arbitrary reference system. The circuit is generated by a classical algorithm in time $\poly(d,\log B,\log(1/\eps))$. Moreover, $U^\dagger$ implements the adjoint of $\mathrm{QFT}^\mu_{G,B}$ on its range with the same error.
\end{theorem}
\begin{proof}
Let $Q=\mathrm{QFT}^\mu_{G,B}$ and $z=B+\ceil{4dB(2B+d)/\eps^2}$. We first consider the isometry $V_z$. By \eqref{eq:ud-block} and \cref{prop:ud-exact}, we have $(Q^\dagger\otimes\bra{0})\,V_z=Q^\dagger Q\,D_z=D_z$. For all $\psi\in\calH_{G,B}\otimes\calR$, this gives
\[
\norm{V_z\psi-Q\psi\otimes\ket0}^2=2\,\norm{\psi}^2-2\,\langle\psi,D_z\psi\rangle\le2\,(1-\kappa_z)\,\norm{\psi}^2,
\]
where $\kappa_z$ is the smallest entry of $D_z$. As in the proof of \cref{prop:ud-exact}, \cref{lem:ud-alpha} and the inequality $1-\kappa\le-\log\kappa$ give
\[
2\,(1-\kappa_z)\le-\log\kappa_z^2\le\frac{dB(2B+d)}{z-B}\le\frac{\eps^2}4 .
\]
Hence $\norm{V_z\psi-Q\psi\otimes\ket0}\le\tfrac12\eps\norm{\psi}$.

On finite registers, step (2) is the adjoint of the circuit of \cref{thm:schur} for the bound $L=d(B+z)$. By \cref{lem:ud-qr}, step (3) consists of $3n_d$ circuits of \cref{prop:finite-su2} for the bandlimits $L+d$ and $C$, one third of which are applied in the inverse direction, and of $O(d^3)$ rotations of \cref{lem:two-modes} on states with at most $L$ bosons. The remaining operations are arithmetic, the $n_d$ controlled phases of \cref{prop:sch-qr} and cyclic Fourier transforms, on $O(d^2)$ registers with $O(\log(L+d))$ qubits each. We implement these circuits with a total error of $\eps/2$. The errors add by unitarity, since all registers hold integers and every circuit is applied to a valid input, or is the inverse of such a circuit and is applied to the image of a valid input (\cref{lem:compose}(b)). The latter is the case for the inverse transforms of \cref{lem:ud-qr}. The resulting circuit $U$ is thus within $\eps/2$ of $V_z$ on $\calH_{G,B}\otimes\calR$, and within $\eps$ of the transform. Since $L$ is polynomial in $d$, $B$ and $1/\eps$, all of these circuits have $\poly(d,\log B,\log(1/\eps))$ gates and qubits, and the same bounds hold for the time to generate them. The work registers of the transforms and of the rotations are restored and reused. Finally, the input and the output of $U$ are registers of integers, so the statement on $U^\dagger$ follows from the unitarity of $U$.
\end{proof}

The twist is only a device of the circuit. It affects neither the input nor the output of the transform, and it enters the cost only through the logarithm of the number of bosons $L$. Alternatively, a twist of the order $dB(B+d)$ suffices, for which $\kappa>\tfrac12$. Since the amplitude $\kappa$ is known in closed form, a flag qubit that is rotated to the amplitude $1/(2\kappa)$, controlled on the label, attenuates the component in the vacuum to one half of the transform. With exact operations, a single round of amplitude amplification (\cref{lem:amplify-one}) then removes the triangular factor exactly, as in the proof of \cref{prop:finite-su2}, at the cost of three applications of the circuit. On finite registers, we evaluate $\log\kappa$ by the arithmetic of \cref{app:logconcave}, and the error of the rotation of the flag is part of the error of the circuit.

The dependence on $d$ is polynomial because the circuit handles one rotation of two coordinates at a time. Each rotation is sampled by the transform over $SU(2)$, while the remaining variables are held as integers. In particular, no bound on the supremum of a bandlimited function, which would be exponential in $d^2$, enters the analysis. Note that the circuit consists of one application of the Howe transform and of the QR decomposition, and that the Howe transform dominates its cost.

%======================================================================
\subsection{Multiplication operators on the grid}\label{sec:ud-mult}

The grids have a further property, which is used in \cref{sec:covariant,sec:lgt}. There, bandlimited functions are multiplied by polynomials in the entries of the group element, and the main point is that the grid still evaluates the matrix elements of such a multiplication operator exactly, provided that its bandlimit is raised by half the degree of the polynomial. We first note how the bandlimit behaves under products. For $SU(d)$, recall that adding a multiple of $(1,\dots,1)$ to $\lambda$ multiplies the matrix coefficients of $\pi_\lambda$ by a power of the determinant. Hence $\calB_{SU(d),B}$ is spanned by the restrictions to $SU(d)$ of the matrix coefficients of all representations $\pi_\lambda$ of $U(d)$ with spread $\lambda_1-\lambda_d\le B$.

\begin{lemma}[Products of bandlimited functions]\label{lem:products}
Let $G\in\{U(d),SU(d)\}$ and $B_1,B_2\ge1$. Then $\calB_{G,B_1}$ is closed under complex conjugation, and $\calB_{G,B_1}\cdot\calB_{G,B_2}\subseteq\calB_{G,B_1+B_2}$. In particular, multiplication by an entry $g_{cc'}$ of the group element or by its complex conjugate maps $\calB_{G,B_1}$ into $\calB_{G,B_1+1}$.
\end{lemma}
\begin{proof}
The complex conjugates of the matrix coefficients of $\pi_\lambda$ are, up to signs, the matrix coefficients of $\pi_{\lambda^*}$ with $\lambda^*=(-\lambda_d,\dots,-\lambda_1)$ (\cref{lem:dual}), which satisfies the same bandlimit and has the same spread. The product of a matrix coefficient of $\pi_\lambda$ and one of $\pi_{\lambda'}$ is a matrix coefficient of $\pi_\lambda\otimes\pi_{\lambda'}$, and hence a combination of matrix coefficients of its irreducible constituents $\pi_\mu$. The highest weight $\mu$ is a weight of the tensor product, that is, the sum of a weight of $V_\lambda$ and a weight of $V_{\lambda'}$. Since the weights of $V_\lambda$ have entries in $[\lambda_d,\lambda_1]$, the entries of $\mu$ lie in $[\lambda_d+\lambda'_d,\lambda_1+\lambda'_1]$. For $U(d)$ this interval is contained in $[-B_1-B_2,B_1+B_2]$, and for $SU(d)$ the spread of $\mu$ is at most the sum of the two spreads. Finally, the entries $g_{cc'}$ are the matrix coefficients of the defining representation $\C^d$, whose weights are the unit vectors, so they lie in $\calB_{G,1}$.
\end{proof}

Now consider $m$ copies of the group, with the product grid of the points $g_x=(g_{x_1},\dots,g_{x_m})$ and the weights $\nu_x=\prod_i\nu_{x_i}$. It is an exact quadrature for $\calB_{G,B}^{\otimes m}$, also for functions with values in an auxiliary Hilbert space $\calK$. We say that a function $\varphi$ on $G^m$ has \emph{degree at most $j$} in the variable $g_i$ if it is a polynomial of total degree at most $j$ in the entries of $g_i$ and their complex conjugates, whose coefficients are functions of the other variables. The values of $\varphi$ may be bounded operators on $\calK$. We write $M_\varphi$ for the operator on $L^2(G^m)\otimes\calK$ that multiplies a function by $\varphi$, and $\wh M_\varphi=\sum_x\ket x\bra x\otimes\varphi(g_x)$ for the corresponding diagonal operator on the grid. Moreover, let $\Pi_B$ denote the projector onto the labels of bandlimit $B$ in each of the $m$ copies.

\begin{lemma}[Multiplication operators on the grid]\label{lem:compression}
Let $G\in\{U(d),SU(d)\}$, let $m\ge1$, $B\ge1$ and $k\ge0$ be integers, and let $\varphi$ have degree at most $2k$ in each of its $m$ variables. Then, as operators on $\calH_{G,B}^{\otimes m}\otimes\calK$,
\begin{equation}\label{eq:compression}
\Pi_B\,\bigl(\mathrm{QFT}_G^{\otimes m}\bigr)^\dagger\,M_\varphi\;\mathrm{QFT}_G^{\otimes m}\,\Pi_B
=\Pi_B\,\bigl(\mathrm{QFT}^\mu_{G,B+k}\bigr)^{\dagger\otimes m}\;\wh M_\varphi\;\bigl(\mathrm{QFT}^\mu_{G,B+k}\bigr)^{\otimes m}\,\Pi_B .
\end{equation}
In other words, on the grid of bandlimit $B+k$,
\[
\sum_x\nu_x\,\bigl\langle f(g_x),\varphi(g_x)\,h(g_x)\bigr\rangle=\int_{G^m}\bigl\langle f(g),\varphi(g)\,h(g)\bigr\rangle\dd{g}\qquad\text{for all }f,h\in\calB_{G,B}^{\otimes m}\otimes\calK .
\]
\end{lemma}
\begin{proof}
The matrix elements of the two sides of \eqref{eq:compression} between labels of bandlimit $B$ are the integral and the sum of the second formulation, so it suffices to prove the latter. We first consider a single variable $g_i$ and fix the others. As functions of $g_i$, the functions $f$ and $h$ then lie in $\calB_{G,B}\otimes\calK$, and $\varphi$ is a polynomial of total degree at most $2k$ in the entries of $g_i$ and their conjugates, whose coefficients are operators on $\calK$. By linearity, we may assume that $\varphi=c\,\mathfrak m$ with an operator $c$ on $\calK$ and a monomial $\mathfrak m$. The monomial is split between the two functions: we write $\mathfrak m=\mathfrak m'\mathfrak m''$ with two monomials of total degree at most $k$. Then, at every point,
\[
\langle f,\varphi\,h\rangle=\bigl\langle\,\ol{\mathfrak m'}f,\;c\,\mathfrak m''h\,\bigr\rangle ,
\]
and both $\ol{\mathfrak m'}f$ and $c\,\mathfrak m''h$ lie in $\calB_{G,B+k}\otimes\calK$ as functions of $g_i$: the complex conjugate $\ol{\mathfrak m'}$ is again a monomial of total degree at most $k$, and by \cref{lem:products} each of its factors raises the bandlimit by at most one. By the exactness of the quadrature for the bandlimit $B+k$ (\cref{prop:ud-exact}), the integral over $g_i$ is therefore equal to the weighted sum over the grid points of this variable, for all values of the other variables. Replacing the integrals by sums in this way, one variable after the other, proves the claim.
\end{proof}

Note that the function $\varphi h$ itself only lies in the space of bandlimit $B+2k$, so the vector $\wh M_\varphi\,(\mathrm{QFT}^\mu_{G,B+k})^{\otimes m}\ket h$ is in general not in the range of the transform. The identity \eqref{eq:compression} does not require this.

%======================================================================
\section{Clebsch--Gordan transforms and orthogonal polynomials}\label{sec:cg}

In this section, we use the Howe transform to couple representations of large weight and to construct transforms for orthogonal polynomials. A Clebsch--Gordan transform is the change of basis that decomposes the tensor product of two irreducible representations into irreducible representations. The known circuits~\cite{bacon2006schur,harrow2005thesis,burchardt2025schur} treat the case in which one of the two factors is the defining representation $\C^d$, so that a representation of large weight can only be coupled one box at a time. For two spins of $SU(2)$, this restriction was removed in \cref{cor:sch-cg}. For $U(d)$, we obtain a circuit with $\poly(d,\log B,\log(1/\eps))$ gates if one of the two factors is a symmetric power $\Sym^m(\C^d)$ with $m\le B$, that is, a register of $m$ bosons in $d$ modes (\cref{thm:pieri}). The main idea is that adding a column to an array of bosons couples the representation of its rows to a symmetric power, so that the transform is a composition of two Howe transforms (\cref{lem:column}). As a consequence, we obtain a Schur transform for several registers of bosons (\cref{cor:boson-schur}). The Howe transform also yields a circuit for the representation matrices $\pi_\lambda(g)$ themselves (\cref{cor:rep}).

We then obtain efficient quantum transforms for three families of orthogonal polynomials, one for each layer of the representation theory of $SU(2)$:
\begin{center}
\begin{tabular}{lll}
\toprule
Coefficients of $SU(2)$ & Polynomials & Transform\\
\midrule
matrix coefficients $D^{(n)}_{rs}$ & Jacobi & \cref{cor:jacobi,thm:opt-real}\\
Clebsch--Gordan coefficients & Hahn and dual Hahn & \cref{cor:hahn,thm:opt-real}\\
recoupling coefficients ($6j$ symbols) & Racah & \cref{cor:recoupling,cor:racah}\\
\bottomrule
\end{tabular}
\end{center}
The first two rows are two readings of a single polynomial on the $2\times2$ matrices, in which the parameters are nonnegative integers (\cref{sec:opt}). As a first consequence of the Jacobi transform, we obtain an efficient transform for the spherical harmonics on spheres of all dimensions (\cref{sec:spheres}). The Jacobi and the Hahn transforms extend to all real parameters greater than $-1$ (\cref{sec:opt-real}), and the Racah transform for real parameters is a composition of four such Hahn transforms (\cref{sec:racah}).

%======================================================================
\subsection{Symmetric powers and representation matrices}\label{sec:pieri}

The tensor product of two irreducible representations of $U(d)$ is in general not multiplicity free. We return to this in \cref{rem:multiplicity}. It is multiplicity free if one of the factors is a symmetric power $\Sym^m(\C^d)\subseteq(\C^d)^{\otimes m}$, on which $g$ acts by $\Sym^m(g)=g^{\otimes m}$. This is the space of $m$ bosons in $d$ modes. Its Fock states $\ket{\mathbf m}$, where $\mathbf m\in\N^d$ with $\abs{\mathbf m}=\sum_im_i=m$, are the normalized symmetrizations of $e_1^{\otimes m_1}\otimes\dots\otimes e_d^{\otimes m_d}$, in analogy with the Dicke states. By Pieri's rule~\cite{fulton1991representationtheory,goodman2009symmetry},
\begin{equation}\label{eq:pieri}
V_\lambda\otimes\Sym^m(\C^d)\;\cong\;\bigoplus_\nu V_\nu,
\end{equation}
where the sum runs over the dominant weights $\nu$ with $\abs{\nu}=\abs{\lambda}+m$ and
\begin{equation}\label{eq:pieri-interlace}
\nu_1\ge\lambda_1\ge\nu_2\ge\lambda_2\ge\dots\ge\nu_d\ge\lambda_d .
\end{equation}
We call these weights \emph{admissible}. The transform $\mathrm{CG}_{\lambda,m}\colon V_\lambda\otimes\Sym^m(\C^d)\to\bigoplus_\nu V_\nu$ is the unitary map that intertwines the two actions of $U(d)$, where $V_\lambda$ and $V_\nu$ carry the standard bases of \cref{sec:sch-def,sec:ud-reps}. It is unique up to a phase for each $\nu$, which we fix by requiring that $\bra{e_{\lambda,h_\lambda}}\bra{\nu-\lambda}\,\mathrm{CG}_{\lambda,m}^\dagger\ket{e_{\nu,h_\nu}}>0$, where $\ket{\nu-\lambda}$ is the Fock state with the occupations $\nu_i-\lambda_i$. For $d=2$, this is the convention of Condon and Shortley of \cref{sec:sch-two}. For a bandlimit $B\ge1$, let $\calH^{\mathrm u}_{d,B}$ be the space spanned by the uncoupled labels $\ket{\lambda,m}\ket{a,\mathbf m}$, where $\abs{\lambda_i}\le B$ for all $i$, $0\le m\le B$, $a$ is a pattern of $V_\lambda$ and $\abs{\mathbf m}=m$, and let $\calH^{\mathrm c}_{d,B}$ be the space spanned by the coupled labels $\ket{\lambda,m}\ket{\nu,c}$, where $\nu$ is admissible and $c$ is a pattern of $V_\nu$. We write $\mathrm{CG}\colon\calH^{\mathrm u}_{d,B}\to\calH^{\mathrm c}_{d,B}$ for the unitary that acts as $\mathrm{CG}_{\lambda,m}$ for each pair $(\lambda,m)$.

Now consider an array of bosons with $d$ rows and $s\ge2$ columns. Its Fock space is the product of the Fock space $\calF_{d,s-1}$ of the first $s-1$ columns and of the Fock space of the last column. As in the proof of \cref{cor:sch-cg}, the Fock states of the last column with $m$ bosons are the Fock states $\ket{\mathbf m}$ of $\Sym^m(\C^d)$, and the row action \eqref{eq:sch-actions} on this column is $\Sym^m(g)$. For a pattern $b$ of $U(s-1)$ with the top row $\lambda$ and an admissible weight $\nu$, we write $(\lambda,b)$ for the pattern of $U(s)$ with the top row $\nu$, the row $\lambda$ below it, and the lower rows of $b$. Here and below, shapes are padded with zeros.

\begin{lemma}[Adding a column]\label{lem:column}
Let $\lambda$ be a shape with at most $\min(d,s-1)$ rows, and let $m\ge0$. For all patterns $a$ of $U(d)$ and $b$ of $U(s-1)$ and all $\mathbf m$ with $\abs{\mathbf m}=m$,
\begin{equation}\label{eq:column-step}
\mathrm{How}_{d,s}\Bigl(\mathrm{How}_{d,s-1}^\dagger\ket{\lambda,a,b}\otimes\ket{\mathbf m}\Bigr)=\sum_{\nu,c}\bra{\nu,c}\,\mathrm{CG}_{\lambda,m}\ket{a,\mathbf m}\;\ket{\nu,c,(\lambda,b)},
\end{equation}
where the sum runs over the admissible weights $\nu$ and the patterns $c$ of $V_\nu$.
\end{lemma}
\begin{proof}
By \eqref{eq:sch-def}, the vectors $\mathrm{How}_{d,s-1}^\dagger\ket{\lambda,a,b}=\Omega_\lambda(e_{\lambda,a}\otimes e_{\lambda,b})$ transform under the rows like $e_{\lambda,a}$ and under the columns like $e_{\lambda,b}$. The row action on the array with $s$ columns is the product of the row actions on the first $s-1$ columns and on the last column. For a fixed pattern $b$, the vectors in the brackets of \eqref{eq:column-step} therefore span a copy of $V_\lambda\otimes\Sym^m(\C^d)$. We now consider the columns. The subgroup $U(s-1)$ of $U(s)$ acts on the first $s-1$ columns, and under this subgroup the vectors transform like $e_{\lambda,b}$. In the basis of $\mathrm{How}_{d,s}$, they are thus combinations of the vectors with the labels $(\nu,c,b')$ for which the row $s-1$ of the pattern $b'$ is $\lambda$. For a fixed $\nu$, the vectors $e_{\nu,(\lambda,b)}$ form a standard basis of the component of $U(s-1)$ with the highest weight $\lambda$, and a standard basis is unique up to a common phase (\cref{lem:standard}). By Schur's lemma, the coefficient of $\ket{\nu,c,b'}$ therefore vanishes unless $b'=(\lambda,b)$, and the coefficient of $\ket{\nu,c,(\lambda,b)}$ does not depend on $b$. These coefficients form a unitary map from $V_\lambda\otimes\Sym^m(\C^d)$ to $\bigoplus_\nu V_\nu$, because both Howe transforms are unitary, and this map intertwines the actions of $U(d)$, because both Howe transforms intertwine the row actions. Hence it agrees with $\mathrm{CG}_{\lambda,m}$ up to a phase $\zeta_\nu$ for each $\nu$.

It remains to show that $\zeta_\nu=1$. We determine the phase from the vector with the labels $(\nu,h_\nu,(\lambda,h_\lambda))$. Let $r=\min(d,s)$, and let $\Theta_i$ be the minor on the rows $1,\dots,i$ and the columns $1,\dots,i-1,s$. We claim that this vector is the normalized Fock vector of the polynomial
\[
\prod_{i=1}^{r}\Delta_i(Z)^{\lambda_i-\nu_{i+1}}\;\Theta_i(Z)^{\nu_i-\lambda_i} .
\]
For $d=s$, this is the transpose of the seed polynomial \eqref{eq:sch-seed}, and the claim is \cref{prop:sch-seeds}(a) with the roles of the rows and the columns exchanged. For $d\ne s$, we compare the array with the square array of size $s$, one of which contains the other. In both arrays, the vectors with the highest pattern for the rows are obtained from $p_\nu$ by the action of $U(s)$ on the columns, as in the remark following \eqref{eq:sch-F}, and $p_\nu$ only involves the first $r$ rows. The two arrays therefore share these vectors, and the factors of the seed polynomial that do not fit into the smaller array have the exponent zero. We now expand the polynomial in the entries $v_1,\dots,v_r$ of the last column, and let $q$ denote the coefficient of the monomial $v^{\nu-\lambda}$, which is a polynomial on the first $s-1$ columns. The group $U(s-1)$ does not act on the last column, so $q$ is a highest vector of weight $\lambda$ for the columns, like the vector itself, and its weight for the rows is $\nu-(\nu-\lambda)=\lambda$. By \eqref{eq:sch-howe} for the array of these columns, the highest vectors of weight $\lambda$ for the columns form a copy of $V^{(d)}_\lambda$, in which the weight $\lambda$ has multiplicity one. Hence $q$ is a multiple of the joint highest vector $p_\lambda$ of the first $s-1$ columns. To determine the factor, we evaluate at the point where these columns are the columns of the identity matrix, $Z_{ic}=\delta_{ic}$. There $p_\lambda=1$, every leading minor with a nonzero exponent is equal to one, and $\Theta_i=v_i$. The polynomial is thus equal to $v^{\nu-\lambda}$ at this point, so that $q=p_\lambda$. Since the monomials are orthogonal in the Fock space, the vector thus has a positive inner product with the Fock vector of $p_\lambda(Z)\,v^{\nu-\lambda}$, which is a positive multiple of $\mathrm{How}_{d,s-1}^\dagger\ket{\lambda,h_\lambda,h_\lambda}\otimes\ket{\nu-\lambda}$. By the convention for the phase of $\mathrm{CG}_{\lambda,m}$, this means that $\zeta_\nu=1$.
\end{proof}

\begin{theorem}[Clebsch--Gordan transform for symmetric powers]\label{thm:pieri}
For every $d\ge2$, every bandlimit $B\ge1$ and every $\eps\in(0,\tfrac1{10})$, there is a quantum circuit $W$ with $\poly(d,\log B,\log(1/\eps))$ gates and qubits that implements $\mathrm{CG}$ on $\calH^{\mathrm u}_{d,B}$ up to error $\eps$, in the sense of \cref{thm:schur}. It is generated by a classical algorithm in time $\poly(d,\log B,\log(1/\eps))$, and $W^\dagger$ implements $\mathrm{CG}^\dagger$ on $\calH^{\mathrm c}_{d,B}$ with the same error.
\end{theorem}
\begin{proof}
We first subtract $\lambda_d$ from all entries of $\lambda$ and of the pattern $a$, and keep $\lambda_d$ in a register. By \eqref{eq:ud-twist}, this twist does not change the matrix of $\mathrm{CG}_{\lambda,m}$ if the same number is subtracted from the output labels, and afterwards $\lambda$ is a shape with at most $d-1$ rows whose entries are at most $2B$. We now use \cref{lem:column} with $s=d$. We append the highest pattern $h_\lambda$ of $U(d-1)$, which is computed from $\lambda$, and apply $\mathrm{How}_{d,d-1}^\dagger$ to the labels $\ket{\lambda,a,h_\lambda}$. To the resulting array with $d-1$ columns, we append the register $\ket{\mathbf m}$ as its $d$-th column. We then apply $\mathrm{How}_{d,d}$. By \eqref{eq:column-step}, the labels are now $\ket{\nu,c,(\lambda,h_\lambda)}$ with the amplitudes of $\mathrm{CG}_{\lambda,m}$. The column pattern consists of the row $\lambda$, which we keep, and of the lower rows of $h_\lambda$, which we uncompute from $\lambda$. Finally, we add the stored number back to all entries of $\lambda$, $\nu$ and $c$, and clear its register by subtracting the restored entry $\lambda_d$.

The array holds at most $(2d-1)B$ bosons. We implement the two Howe transforms by \cref{thm:schur} with the error $\eps/2$, which gives the stated cost. Since the input and the output are registers of integers, the statement on $W^\dagger$ follows from the unitarity of $W$.
\end{proof}

The proof does not use the group register of \cref{sec:unitary}. The transform is a consequence of the Howe transform alone.

\Cref{lem:column} also describes the Schur transform of several registers of bosons. For occupations $m^{(1)},\dots,m^{(s)}$ with $\sum_rm^{(r)}\le B$, iterating \eqref{eq:pieri} gives
\begin{equation}\label{eq:boson-schur}
\Sym^{m^{(1)}}(\C^d)\otimes\dots\otimes\Sym^{m^{(s)}}(\C^d)\;\cong\;\bigoplus_\lambda V_\lambda\otimes M_\lambda,
\end{equation}
where the multiplicity space $M_\lambda$ has an orthonormal basis labelled by the chains of shapes $\lambda^{(0)},\lambda^{(1)},\dots,\lambda^{(s)}$ with $\lambda^{(0)}=0$ and $\lambda^{(s)}=\lambda$ in which $\lambda^{(r)}$ is admissible for the pair $(\lambda^{(r-1)},m^{(r)})$. The $s$ registers form an array with $d$ rows and $s$ columns, whose Fock states are the products $\ket*{\mathbf m^{(1)},\dots,\mathbf m^{(s)}}$ of the Fock states of the registers.

\begin{corollary}[Schur transform for bosons]\label{cor:boson-schur}
For all $d,s\ge2$, $B\ge1$ and $\eps\in(0,\tfrac1{10})$, the unitary change of basis \eqref{eq:boson-schur}, which maps the Fock states $\ket*{\mathbf m^{(1)},\dots,\mathbf m^{(s)}}$ to the labels $\ket*{\lambda^{(1)},\dots,\lambda^{(s-1)}}\ket{\lambda,c}$, is implemented up to error $\eps$ by a quantum circuit with $\poly(s,d,\log B,\log(1/\eps))$ gates and qubits. This circuit is the Howe transform $\mathrm{How}_{d,s}$, and the chain consists of the rows of the column pattern.
\end{corollary}
\begin{proof}
We apply \cref{lem:column} to the first $r$ columns for $r=2,\dots,s$. It shows that $\mathrm{How}_{d,s}$ is the cascade of the transforms $\mathrm{CG}_{\lambda^{(r-1)},m^{(r)}}$ that couple one register after the other, and that the row $r$ of the column pattern $b$ is the shape $\lambda^{(r)}$ of the first $r$ registers. The occupations are the differences $m^{(r)}=\abs*{\lambda^{(r)}}-\abs*{\lambda^{(r-1)}}$, so the labels $(\lambda,c,b)$ of \cref{thm:schur} and the labels of the corollary determine each other.
\end{proof}

For $m^{(r)}=1$, this is the Schur transform on $s$ qudits~\cite{bacon2006schur}, for which circuits of size $\poly(s,\log d)$ are known~\cite{krovi2019schur,burchardt2025schur}, and \cref{cor:boson-schur} offers no improvement. Its cost is however only polylogarithmic in the occupations, whereas a cascade of single boxes requires $\sum_rm^{(r)}$ steps.

By complex conjugation, the same circuit also couples a representation to the dual $\Sym^m(\ol{\C^d})$ of a symmetric power, on which $g$ acts by the complex conjugate of $\Sym^m(g)$, at the same cost. Indeed, the matrix of $\mathrm{CG}$ is real, since the generators are represented by real matrices (\cref{lem:standard}) and complex conjugation preserves the convention for its phases, and the complex conjugate of $\pi_\lambda$ is $\pi_{\lambda^*}$ up to a relabelling of the patterns and signs (\cref{lem:dual}).

We now turn to the representations $\pi_\lambda$ themselves, whose dimensions are exponential in the number of qubits of the labels. Here the Howe transform is used directly. It realizes $V_\lambda$ in the Fock space of an array, on which a group element acts by rotations of two rows.

\begin{corollary}[Representation matrices]\label{cor:rep}
Let $d\ge2$, $B\ge1$ and $\eps\in(0,\tfrac1{10})$, and let $g\in U(d)$ be given by its coordinates \eqref{eq:givens}, either classically or in a register. Then there is a quantum circuit with $\poly(d,\log B,\log(1/\eps))$ gates and qubits that implements the map
\[
\ket{\lambda,a}\;\longmapsto\;\sum_c\pi_\lambda(g)_{ca}\,\ket{\lambda,c}
\]
up to error $\eps$, for all dominant weights with $\abs{\lambda_i}\le B$.
\end{corollary}
\begin{proof}
As in the proof of \cref{thm:pieri}, we subtract $t=\lambda_d$ from all entries of $\lambda$ and of the pattern $a$, and keep $t$ in a register. Let $\mu=\lambda-t$, which is a shape with at most $d-1$ rows whose entries are at most $2B$. By \eqref{eq:ud-twist}, we have $\pi_\lambda(g)=\det(g)^{t}\,\pi_\mu(g)$ and $e_{\lambda,a}=e_{\mu,a-t}$. We append the highest pattern $h_\mu$ of $U(d-1)$ and apply $\mathrm{How}_{d,d-1}^\dagger$, which yields the state $\Omega_\mu(e_{\mu,a-t}\otimes e_{\mu,h_\mu})$ of an array with $d$ rows and $d-1$ columns. Since $\Omega_\mu$ intertwines the action of $U(d)$ on the rows, the operator $\rho_{\mathrm{row}}(g)$ of \eqref{eq:sch-actions} maps this state to $\Omega_\mu(\pi_\mu(g)\,e_{\mu,a-t}\otimes e_{\mu,h_\mu})$, and the Howe transform returns the labels $\sum_c\pi_\mu(g)_{c-t,\,a-t}\ket{\mu,c-t,h_\mu}$. We erase the second pattern, apply the phase $\det(g)^{t}=\ee^{\ii t\sum_i\theta_i}$, add $t$ back to the entries of the labels, and clear its register by subtracting the restored entry $\lambda_d$.

It remains to implement $\rho_{\mathrm{row}}(g)$. Since $\rho_{\mathrm{row}}$ is a representation, it is the product of the operators of the factors of \eqref{eq:givens}. The diagonal factor multiplies a Fock state by the phase $\ee^{\ii\sum_i\theta_iN_i}$, where $N_i$ is the number of bosons in the row $i$. A factor $K_{ij}(\chi,\phi)$ acts on the two modes of every column in the rows $i$ and $j$ by the rotation $\rho(K(\chi,\phi))$ of \cref{lem:two-modes}, where $K(\chi,\phi)=g(\chi,0,\pi-\phi)$ in the Hopf coordinates \eqref{eq:hopf}. The circuit thus consists of two Howe transforms for the bound $2(d-1)B$ (\cref{thm:schur}), of $(d-1)\,n_d$ rotations of two modes on states with at most $2(d-1)B$ bosons, and of arithmetic, and we divide the error $\eps$ among these circuits. If $g$ is held in a register, the rotations and the phases are controlled on its coordinates. Since the generators of $\pi_\mu$ have norm at most $2B$, it suffices to specify the angles to $O(\log(dB/\eps))$ bits.
\end{proof}

Note that the group element only enters through rotations of two rows of the array, so that the cost is dominated by the two Howe transforms. In this proof and in the proof of \cref{thm:pieri}, the transform $\mathrm{How}_{d,d-1}^\dagger$ is applied to labels whose second pattern is the highest one. On these labels, its circuit reduces to the first part \eqref{eq:sch-first}, which keeps the register of the shape, and the insertion of the second pattern can be omitted. Here, the inverse of this part is applied after the rotations, and returns the shape together with the new pattern. In the proof of \cref{thm:pieri}, the copy of the shape is erased against the row of length $d-1$ of the column pattern of the output. For the symmetric representations $\lambda=(m,0,\dots,0)$, circuits for $\pi_\lambda$ were constructed in~\cite{iyer2026sun} from the quantum Hermite transform, and the case of general representations was left open there. For a symmetric representation, only one column of the array is occupied, the Howe transform is a relabelling, and our circuit simplifies to rotations of pairs of modes. This is the realization used in~\cite{iyer2026sun}, with a different implementation of the rotations, and their circuit has an explicit gate count, whereas we made no attempt to optimize ours. The Howe transform is what allows general highest weights: the representation $V_\lambda$ is then realized on $d-1$ columns, on which a group element still acts by rotating rows. For highest weights that are polynomially bounded, circuits for $\pi_\lambda$ were constructed in~\cite{jordan2008irreps}, where a cost that is polynomial in the number of digits of the weight was posed as an open problem. For $SU(2)$, a circuit whose cost is polylogarithmic in the spin was already proposed in~\cite{zalka2004su2}, by rotating spherical harmonics on a grid, although the efficient preparation of these functions was not proven there. For $d=2$ and $g\in SU(2)$, the matrices $\pi_\lambda(g)$ are the Wigner matrices $D^{(n)}(g)$, and \cref{cor:rep} is a circuit for the Krawtchouk transform~\cite{guan2026kravchuk,prakash2026opt}.

\begin{remark}[Multiplicities]\label{rem:multiplicity}
For two general representations of $U(d)$ with $d\ge3$, the summands of $V_\lambda\otimes V_\mu$ occur with multiplicities, and a Clebsch--Gordan transform additionally requires a basis of each multiplicity space. Realizing the two factors in two blocks of $s$ and $t$ columns and applying $\mathrm{How}_{d,s+t}\bigl(\mathrm{How}_{d,s}^\dagger\otimes\mathrm{How}_{d,t}^\dagger\bigr)$ yields these spaces as subspaces of the span of the column patterns, as in \cref{lem:column}, but we do not know an efficient circuit that maps a basis of them to a contiguous range of integers, which is already open for $SU(3)$.
\end{remark}

%======================================================================
\subsection{Jacobi and Hahn polynomials}\label{sec:opt}

We now turn to orthogonal polynomials. A quantum transform for a family of orthogonal polynomials maps the degree $\ket k$ of an orthonormal polynomial to a state whose amplitudes are its values on a grid, multiplied by the square roots of the weights~\cite{prakash2026opt}. Efficient circuits were known for the Hermite transform~\cite{jain2025hermite}, and for the Laguerre, Charlier, Meixner and Krawtchouk transforms~\cite{prakash2026opt,guan2026kravchuk}. For the Hahn transform with nonnegative integer parameters, the circuit of~\cite[Theorem~1.3]{prakash2026opt} couples one spin $\tfrac12$ at a time, with a cost that is linear in the size of the grid up to logarithmic factors, and a transform with polylogarithmic cost was identified there as a bottleneck for an efficient Jacobi transform. Concurrently with this work, an efficient Hahn transform was given in~\cite[Theorem~1]{sethi2026hahn} for rational parameters in a fixed compact rectangle in $(-\tfrac12,\infty)^2$ that contains the point $(\tfrac12,\tfrac12)$, and efficient Jacobi and Hahn transforms were given in~\cite[Theorems~7.2 and~7.6]{prakash2026su2} for nonnegative integer parameters. For the ultraspherical polynomials with a fixed integer parameter, an efficient transform was recently constructed in~\cite{duong2026ultraspherical}.

We first fix the notation. Let $\alpha,\beta>-1$. We write $P_k(t)=P^{(\alpha,\beta)}_k(1-2t)$ for the Jacobi polynomial of degree $k$ in the variable $t\in[0,1]$~\cite{szego1975orthogonalpolynomials}, which satisfies $P_k(0)>0$. These polynomials are orthogonal with respect to the weight $t^\alpha(1-t)^\beta$, and we let
\begin{equation}\label{eq:opt-jacobi}
H_k=\int_0^1t^\alpha(1-t)^\beta\,P_k(t)^2\dd t,\qquad\dd\mu_{\alpha\beta}(t)=\frac{t^\alpha(1-t)^\beta}{H_0}\dd t,\qquad\wh P_k=\sqrt{H_0/H_k}\;P_k ,
\end{equation}
so that $\mu_{\alpha\beta}$ is the beta distribution and the polynomials $\wh P_k$ are orthonormal in $L^2(\mu_{\alpha\beta})$. For nodes $t_j\in[0,1]$ with weights $\omega_j>0$, the \emph{Jacobi transform} on this grid is the map
\begin{equation}\label{eq:jacobi-transform}
\ket k\;\longmapsto\;\sum_j\sqrt{\omega_j}\;\wh P_k(t_j)\,\ket j,\qquad0\le k\le K,
\end{equation}
which is an isometry if the grid integrates all polynomials of degree at most $2K$ exactly with respect to $\mu_{\alpha\beta}$. Next, let $L\ge0$ be an integer. The Hahn polynomials are defined for $0\le k,x\le L$ by~\cite{koekoek2010hypergeometric}
\begin{equation}\label{eq:hahn}
Q_k(x)={}_3F_2\biggl(\begin{matrix}-k,\;k+\alpha+\beta+1,\;-x\\\alpha+1,\;-L\end{matrix}\,;1\biggr)=\sum_{i=0}^k\frac{(-k)_i\,(k+\alpha+\beta+1)_i\,(-x)_i}{(\alpha+1)_i\,(-L)_i\;i!},
\end{equation}
where $(z)_i=z(z+1)\cdots(z+i-1)$. The polynomial $Q_k$ has degree $k$, and these polynomials are orthogonal on the grid $\{0,\dots,L\}$ with respect to the weight $w(x)=(\alpha+1)_x\,(\beta+1)_{L-x}/(x!\,(L-x)!)$. With $h_k=\sum_xw(x)\,Q_k(x)^2$, the \emph{Hahn transform} is the real orthogonal matrix
\begin{equation}\label{eq:hahn-transform}
\mathrm{Hahn}^{\alpha,\beta}_L\ket k=\sum_{x=0}^{L}\sqrt{w(x)/h_k}\;Q_k(x)\,\ket x,\qquad0\le k\le L.
\end{equation}
Its inverse is the transform for the dual Hahn polynomials, which are obtained by exchanging the roles of $k$ and $x$~\cite{koekoek2010hypergeometric}.

The two families are related by the Bernstein polynomials $b_x(t)=\binom Lx\,t^x(1-t)^{L-x}$: the Hahn polynomials are the coefficients of the Jacobi polynomials in this basis~\cite{ciesielski1987bernstein},
\begin{equation}\label{eq:opt-bern}
\frac{P_k(t)}{P_k(0)}=\sum_{x=0}^Lb_x(t)\,Q_k(x)\qquad\text{for }0\le k\le L.
\end{equation}
Indeed, the right-hand side is the expectation of $Q_k(X)$ for a binomial random variable $X$ with $L$ trials and success probability $t$. Since $\mathbf E\,(-X)_i=(-L)_i\,t^i$, the sum \eqref{eq:hahn} becomes ${}_2F_1(-k,k+\alpha+\beta+1;\alpha+1;t)$, which is the left-hand side~\cite{szego1975orthogonalpolynomials}.

Now let $\alpha$ and $\beta$ be nonnegative integers. Recall from \cref{sec:su2-strategy} that the matrix coefficients with fixed angular frequencies are Jacobi polynomials in the latitude. The following lemma states this in the form that we need. It concerns a polynomial on the $2\times2$ matrices, and its two parts are the two readings of this polynomial.

\begin{lemma}[One polynomial]\label{lem:opt-poly}
Let $\alpha,\beta,k\ge0$ be integers, and let $n=2k+\alpha+\beta$, $r=k+\alpha+\beta$ and $s=k+\beta$.
\begin{enumerate}[label=(\alph*)]
\item On the group, with $t=\sin^2\chi$,
\[
\sqrt{n+1}\;D^{(n)}_{rs}\bigl(g(\chi,\theta,\varphi)\bigr)=\sqrt{t^\alpha(1-t)^\beta/H_k}\;P_k(t)\;\ee^{\ii\beta\theta}\,\ee^{\ii\alpha\varphi}.
\]
\item For every $L\ge k$ and all $Z\in\C^{2\times2}$,
\[
\sqrt{n+1}\;\det(Z)^{L-k}\,D^{(n)}_{rs}(Z)=\frac{P_k(0)}{\sqrt{H_k}}\;Z_{11}^{\,\beta}Z_{12}^{\,\alpha}\sum_{x=0}^L\binom Lx\,(-Z_{12}Z_{21})^x\,(Z_{11}Z_{22})^{L-x}\;Q_k(x).
\]
\end{enumerate}
\end{lemma}
\begin{proof}
In \eqref{eq:D-explicit}, the term with the summation index $\beta+k-i$, where $0\le i\le k$, is a positive multiple of the monomial $Z_{11}^{\,\beta}Z_{12}^{\,\alpha}\,(Z_{11}Z_{22})^{k-i}(Z_{12}Z_{21})^i$. Hence
\[
\sqrt{n+1}\;D^{(n)}_{rs}(Z)=Z_{11}^{\,\beta}Z_{12}^{\,\alpha}\;F\bigl(Z_{11}Z_{22},\,-Z_{12}Z_{21}\bigr)
\]
for a homogeneous polynomial $F$ of degree $k$ in two variables. On the group, we have $Z_{11}Z_{22}=1-t$ and $-Z_{12}Z_{21}=t$, and the first two factors are $(1-t)^{\beta/2}t^{\alpha/2}$ times the two phases. The polynomial $q_k(t)=F(1-t,t)$ has degree at most $k$ and satisfies $q_k(0)>0$. By Schur orthogonality and \eqref{eq:hopf}, in which $\dd x/2=\dd t$, the polynomials $q_k$ are orthonormal with respect to $t^\alpha(1-t)^\beta\dd t$. Hence $q_k=P_k/\sqrt{H_k}$, which is (a). For (b), note that $F(1-t,t)=P_k(0)\,H_k^{-1/2}\sum_xb_x(t)\,Q_k(x)$ by \eqref{eq:opt-bern}. Both sides are values of homogeneous polynomials of degree $k$ and $L$ at the point $(1-t,t)$, so that $(y_1+y_2)^{L-k}F(y_1,y_2)=P_k(0)\,H_k^{-1/2}\sum_x\binom Lx\,y_2^{\,x}y_1^{\,L-x}\,Q_k(x)$ for all $y_1,y_2$. With $y_1=Z_{11}Z_{22}$ and $y_2=-Z_{12}Z_{21}$, we have $y_1+y_2=\det Z$, which gives (b).
\end{proof}

The first reading is the Jacobi transform. We use the grid of \cref{sec:grid}, with the nodes $t_j=\sin^2\chi_j$ and the Fej\'er weights $\lambda_j$.

\begin{corollary}[Quantum Jacobi transform]\label{cor:jacobi}
Let $\alpha,\beta\ge0$ and $K\ge0$ be integers, let $B=\max(1,2K+\alpha+\beta)$, and let $M>B$ be a power of two. Then the Jacobi transform \eqref{eq:jacobi-transform} on the grid with the nodes $t_j=\sin^2\chi_j$ and the weights $\omega_j=\lambda_j\,t_j^{\,\alpha}(1-t_j)^\beta/H_0$ for $0\le j<M$ is an isometry, and for every $\eps\in(0,\tfrac1{10})$ it is implemented up to error $\eps$, in the sense of \cref{prop:finite-su2}, by a quantum circuit with $\poly(\log M,\log(1/\eps))$ gates and qubits. The same holds if $\alpha$ and $\beta$ are held in registers: for every $B\ge1$ and every power of two $M>B$, a single circuit implements the transforms for all integers $k,\alpha,\beta\ge0$ with $2k+\alpha+\beta\le B$.
\end{corollary}
\begin{proof}
Let $n$, $r$ and $s$ be as in \cref{lem:opt-poly}. The grid of \cref{sec:grid} for the bandlimit $M-1$ has $M$ latitudes and $N=2M$. By part (a) of the lemma and \eqref{eq:qft-su2-grid},
\[
\mathrm{QFT}^\mu_{SU(2),M-1}\ket{n,r,s}=\Bigl(\sum_{j}\sqrt{\omega_j}\;\wh P_k(t_j)\,\ket j\Bigr)\otimes\mathrm{QFT}_N\ket\beta\otimes\mathrm{QFT}_N\ket\alpha,
\]
with the quantum Fourier transform $\mathrm{QFT}_N$ over $\Z_N$ of \cref{sec:bridge}. The circuit computes $\ket{n,r,s}$ from $\ket k$, applies the circuit of \cref{prop:finite-su2}, and applies $\mathrm{QFT}_N^\dagger$ to the last two registers. Since $\alpha,\beta<N$, this returns $\ket\beta\ket\alpha$, which we erase. The map is an isometry because $\mathrm{QFT}^\mu_{SU(2),M-1}$ is one on $\calH_{M-1}\supseteq\calH_B$, and the error and the cost are those of \cref{prop:finite-su2} for the bandlimit $M-1$, also in superposition over $\alpha$ and $\beta$.
\end{proof}

The circuit never evaluates a Jacobi polynomial. Special cases include the transforms for the Legendre polynomials ($\alpha=\beta=0$), the associated Legendre functions of order $m$ ($\alpha=\beta=m$), and the radial Zernike polynomials on the unit disc ($\alpha=0$, $\beta=m$). An efficient Jacobi transform for integer parameters was left open in~\cite{prakash2026opt}.

The second reading is the Hahn transform. It is a classical fact that the Hahn polynomials are the Clebsch--Gordan coefficients of $SU(2)$ in disguise~\cite{koornwinder1981hahn}, where the grid variable $x$ labels the uncoupled states of a fixed total weight and the degree $k$ labels the total spin. In our setting, this is part (b) of \cref{lem:opt-poly}: the Hahn polynomials are the coefficients of a basis vector of the Howe transform.

\begin{corollary}[Quantum Hahn transform]\label{cor:hahn}
Let $L,\alpha,\beta\ge0$ be integers and $B=\max(1,2L+\alpha+\beta)$. For every $\eps\in(0,\tfrac1{10})$, the Hahn transform \eqref{eq:hahn-transform} and its inverse are implemented up to error $\eps$, in the sense of \cref{thm:schur}, by quantum circuits with $\poly(\log B,\log(1/\eps))$ gates and qubits. The same holds if $L$, $\alpha$ and $\beta$ are held in registers.
\end{corollary}
\begin{proof}
In \cref{lem:opt-poly}(b), the term with the index $x$ is a multiple of the monomial with the occupation table
\[
\mathbf M_x=\begin{pmatrix}L+\beta-x&\alpha+x\\x&L-x\end{pmatrix},\qquad\text{and}\qquad\binom Lx\sqrt{\mathbf M_x!}=L!\,\sqrt{\alpha!\,\beta!\;w(x)} .
\]
By \eqref{eq:sch-fock}, the Fock vector of the polynomial thus has the amplitudes $(-1)^x\sqrt{w(x)}\,Q_k(x)$ on the tables $\mathbf M_x$, up to a positive factor. On the other hand, by \cref{thm:sch-two} the normalized Fock vector of $\det(Z)^{L-k}D^{(n)}_{rs}(Z)$ is $\mathrm{How}_{2,2}^\dagger\ket{\lambda,a,b}$ for the shape $\lambda=(L+\alpha+\beta+k,\,L-k)$ and the patterns $a=(L+\alpha+\beta)$ and $b=(L+\beta)$. Hence
\[
\mathrm{How}_{2,2}^\dagger\ket{\lambda,a,b}=\sum_{x=0}^L(-1)^x\sqrt{w(x)/h_k}\;Q_k(x)\,\ket{\mathbf M_x}.
\]
The circuit computes the labels $(\lambda,a,b)$ from $k$, applies the adjoint of the circuit of \cref{thm:schur} for the array of size $2\times2$, replaces the table $\mathbf M_x$ by $x$, and applies the sign $(-1)^x$. The array holds $2L+\alpha+\beta$ bosons. The inverse is the adjoint circuit.
\end{proof}

Note that the tables $\mathbf M_x$ are exactly the tables with the row sums $(L+\alpha+\beta,L)$ and the column sums $(L+\beta,L+\alpha)$. The Hahn transform is thus the Howe transform of a $2\times2$ array with fixed row and column sums, that is, the coupling of two spins at a fixed total weight.

%======================================================================
\subsection{Spherical harmonics}\label{sec:spheres}

The Jacobi transform has a direct consequence for spheres. Recall from \cref{sec:su2-strategy} that the transform over $SU(2)$, which is the sphere $S^3$, separates into two Fourier transforms and a Jacobi transform. We now show that the same holds on the sphere $S^r\subset\R^{r+1}$ for every $r\ge1$: in suitable coordinates, the spherical harmonics are products of Fourier modes and of Jacobi polynomials with integer parameters. \Cref{cor:jacobi} then yields an efficient transform, whose only ingredients are the transform over $SU(2)$ and Fourier transforms over cyclic groups. For the most important case, the sphere $S^2$, an efficient transform was constructed in~\cite{harrow2026qsht} (and also in~\cite{prakash2026su2}, see our discussion of concurrent work in \cref{sec:intro-concurrent}). The construction of~\cite{harrow2026qsht} does not pass through $SU(2)$. It maps the states of two harmonic oscillators to the sphere by squaring a complex coordinate and applying a two-dimensional Fourier transform. As in our construction, the main difficulty is a contribution that depends on the degree. There, it is a normalization factor, which is absorbed by adding a single qubit. The paper also discusses applications to the time evolution of a rigid rotor, to the preparation of many-particle states on the sphere, and to interacting rotors.

We write $\sigma$ for the uniform probability measure on $S^r$. The \emph{spherical harmonics} of degree $n$ are the restrictions to $S^r$ of the homogeneous harmonic polynomials of degree $n$ on $\R^{r+1}$~\cite{axler2001harmonicfunctiontheory}. Harmonics of different degrees are orthogonal in $L^2(\sigma)$, and the harmonics of degree at most $n$ span the restrictions of all polynomials of degree at most $n$. We define coordinates and a basis by recursion on the dimension, in three cases. Coordinates and bases of this kind are classical~\cite[Section~10.5]{vilenkin1993representation},~\cite{meremianin2008hyperspherical}.

\emph{The circle.} On $S^1$, the coordinate is the angle $\phi\in\T$, and the basis consists of the functions $\ee^{\ii m\phi}$ with $m\in\Z$, which have the degree $\abs{m}$.

\emph{Spheres of odd dimension.} Let $r\ge3$ be odd. We group the coordinates of $\R^{r+1}$ into $(r+1)/2$ planes and split these evenly into $p$ and $q$ planes, with $p-q\in\{0,1\}$. Accordingly, we write
\begin{equation}\label{eq:sph-even}
\omega=\bigl(\sqrt t\,u,\;\sqrt{1-t}\,v\bigr),\qquad t\in[0,1],\quad u\in S^{2p-1},\quad v\in S^{2q-1}.
\end{equation}
Under $\sigma$, the three coordinates are independent, $u$ and $v$ are uniform, and $t$ has the density $t^{p-1}(1-t)^{q-1}/c_{pq}$ with $c_{pq}=\int_0^1t^{p-1}(1-t)^{q-1}\dd t$, as one sees by normalizing a Gaussian vector. For basis functions $Y_a$ on $S^{2p-1}$ and $Y_b$ on $S^{2q-1}$ of the degrees $a$ and $b$, and for $k\ge0$, we let
\begin{equation}\label{eq:sph-node}
Y(\omega)=\sqrt{c_{pq}}\;t^{a/2}(1-t)^{b/2}\,\frac{P_k(t)}{\sqrt{H_k}}\;Y_a(u)\,Y_b(v),
\end{equation}
with the Jacobi polynomial of \eqref{eq:opt-jacobi} for the parameters $\alpha=a+p-1$ and $\beta=b+q-1$. This function has the degree $n=a+b+2k$.

\emph{Spheres of even dimension.} Let $r=2s$ with $s\ge1$. We write
\begin{equation}\label{eq:sph-odd}
\omega=\bigl(1-2t,\;2\sqrt{t(1-t)}\,u\bigr),\qquad t\in[0,1],\quad u\in S^{2s-1},
\end{equation}
where $t$ and $u$ are independent, $u$ is uniform, and $t$ has the density $(t(1-t))^{s-1}/c_{ss}$, since the density of $\omega_1$ is proportional to $(1-\omega_1^2)^{s-1}$. For a basis function $Y_a$ on $S^{2s-1}$ of the degree $a$ and for $k\ge0$, we let
\begin{equation}\label{eq:sph-node-odd}
Y(\omega)=\sqrt{c_{ss}}\;\bigl(t(1-t)\bigr)^{a/2}\,\frac{P_k(t)}{\sqrt{H_k}}\;Y_a(u),
\end{equation}
with the parameters $\alpha=\beta=a+s-1$. This function has the degree $n=a+k$.

In both cases, the parameters of the Jacobi polynomial are nonnegative integers. Applying \eqref{eq:sph-even} again to $u$ and $v$ until only circles remain, we obtain $r$ coordinates on $S^r$, each of which is an angle or a variable $t\in[0,1]$, and $\sigma$ is a product measure in these coordinates. We denote the resulting functions on $S^r$ by $Y_\ell$. The label $\ell$ consists of the frequencies of the circles and of the degrees of all spheres of the recursion, and we write $\deg\ell$ for the degree of $Y_\ell$. For $r=2$, these are the usual spherical harmonics up to the phase convention, where $t=\sin^2(\theta/2)$ for the polar angle $\theta$ and the associated Legendre functions are the Jacobi polynomials with $\alpha=\beta=\abs{m}$. For $r=3$, the coordinates are those of \eqref{eq:hopf} up to the order of the two planes, and we recover the separation of variables of \cref{sec:su2-strategy}.

We sample these functions on a product grid. Let $M$ be a power of two. On a circle, we use the angles $2\pi i/M$ for $i\in\Z_M$ with the weights $1/M$. For a variable $t$ of \eqref{eq:sph-even}, we use the nodes $t_j=\sin^2\chi_j$ of \cref{sec:grid} with the weights $\lambda_j\,t_j^{\,p-1}(1-t_j)^{q-1}/c_{pq}$ for $0\le j<M$, and for \eqref{eq:sph-odd} the same with $p=q=s$. The product of these grids consists of $M^r$ points $\omega_x$ with the product weights $\nu_x>0$.

\begin{corollary}[Spherical harmonics in all dimensions]\label{cor:spheres}
Let $r\ge1$ and $B\ge1$, and let $M$ be the smallest power of two with $M>2B+r$. For every $n\ge0$, the functions $Y_\ell$ with $\deg\ell=n$ form an orthonormal basis of the spherical harmonics of degree $n$ on $S^r$, and the map
\begin{equation}\label{eq:sph-transform}
\ket\ell\;\longmapsto\;\sum_x\sqrt{\nu_x}\;Y_\ell(\omega_x)\,\ket x,\qquad\deg\ell\le B,
\end{equation}
is an isometry. For every $\eps\in(0,\tfrac1{10})$, it is implemented up to error $\eps$, in the sense of \cref{prop:finite-su2}, by a quantum circuit with $r\cdot\poly(\log(B+r),\log(1/\eps))$ gates and qubits.
\end{corollary}
\begin{proof}
We prove the first claim by induction over the recursion. For the circle it holds, since $\ee^{\pm\ii m\phi}=(\omega_1\pm\ii\omega_2)^m$ for $m\ge0$. Suppose that it holds for the spheres of $u$ and $v$. First, the functions \eqref{eq:sph-node} are orthonormal. Functions with different $Y_a$ or $Y_b$ are orthogonal because the coordinates are independent, and for the same $Y_a$ and $Y_b$, the inner product of the functions with the indices $k$ and $k'$ is
\[
\int_0^1t^{\alpha}(1-t)^{\beta}\,\frac{P_k(t)\,P_{k'}(t)}{\sqrt{H_kH_{k'}}}\dd t=\delta_{kk'}
\]
by \eqref{eq:opt-jacobi}. Second, a function of the degree $n$ is the restriction of a polynomial of degree at most $n$. Indeed, $t^{a/2}\,Y_a(u)$ and $(1-t)^{b/2}\,Y_b(v)$ are the values of homogeneous polynomials of the degrees $a$ and $b$ at the two blocks of $\omega$, and $t$ is the squared norm of the first block, so that $P_k(t)$ is a polynomial of degree $2k$. Third, we count. The homogeneous polynomials of degree $n$ on $\R^D$ are the direct sum of the harmonic ones and of the multiples of $\norm{x}^2$, so the dimension of the spherical harmonics of degree $n$ on $S^{D-1}$ is the coefficient of $z^n$ in $h_D(z)=(1-z^2)/(1-z)^D$. The generating function of the degrees $a+b+2k$ is $h_{2p}(z)\,h_{2q}(z)/(1-z^2)=h_{2p+2q}(z)$, so the number of our functions of every degree is the dimension of the spherical harmonics of this degree. The functions of degree at most $n$ are thus linearly independent restrictions of polynomials of degree at most $n$, and their number is the dimension of this space. Hence they span it, and a function of the degree $n$ is orthogonal to all polynomials of smaller degree, that is, it is a spherical harmonic of degree $n$. The same three steps apply to \eqref{eq:sph-node-odd}: the function $(t(1-t))^{a/2}\,Y_a(u)$ is a homogeneous polynomial of degree $a$ in the last $2s$ coordinates of $\omega$, we have $t=(1-\omega_1)/2$, and the generating function of the degrees $a+k$ is $h_{2s}(z)/(1-z)=h_{2s+1}(z)$.

We now turn to the circuit. A label is stored as the frequencies of the circles and the degrees of all spheres of the recursion, where the degree of a circle is computed from its frequency when it is needed. We process the spheres in the order of the recursion. In the case \eqref{eq:sph-even}, we replace the degree $n$ by $k=(n-a-b)/2$, which is reversible because $a$ and $b$ are still stored, and apply the circuit of \cref{cor:jacobi} to $\ket k$, with the parameters $\alpha$ and $\beta$ computed in registers. Its output has the amplitudes
\[
\sqrt{\lambda_j\,t_j^{\,\alpha}(1-t_j)^{\beta}/H_k}\;P_k(t_j)=\sqrt{\lambda_j\,t_j^{\,p-1}(1-t_j)^{q-1}/c_{pq}}\;\cdot\;\sqrt{c_{pq}}\;t_j^{\,a/2}(1-t_j)^{b/2}\,\frac{P_k(t_j)}{\sqrt{H_k}},
\]
that is, the square root of the weight of the node times the factor of \eqref{eq:sph-node}. The case \eqref{eq:sph-odd} is the same with $k=n-a$, and on a circle we apply the quantum Fourier transform over $\Z_M$ to the frequency. All degrees are at most $B$, so that $2k+\alpha+\beta\le2B+r-2<M$ in both cases, and the frequencies are distinct modulo $M$. Each step is therefore an isometry, controlled on labels that are processed later, and the product of the amplitudes is $\sqrt{\nu_x}\,Y_\ell(\omega_x)$. Hence \eqref{eq:sph-transform} is an isometry. There are $r$ steps, which we implement with the error $\eps/r$ each, and the errors add.
\end{proof}

The grid does not depend on $\eps$. Since the blocks of \eqref{eq:sph-even} are split evenly, the recursion has $O(\log r)$ levels, and the spheres of one level are processed on different registers, so the depth of the circuit is $\poly(\log(B+r),\log(1/\eps))$. Note that for $r\ge3$ the functions $Y_\ell$ are not the basis of the chain $S^r\supset S^{r-1}\supset\dots\supset S^1$. In that basis, the latitude functions of the spheres of odd dimension are Jacobi polynomials with half-integer parameters, which is the reason why we pair the coordinates into planes.

%======================================================================
\subsection{Real parameters}\label{sec:opt-real}

The constructions of \cref{sec:opt} are restricted to integer parameters, since the representation theory of $SU(2)$ only provides these. In this section, we show that the Hahn and the Jacobi transforms have efficient circuits for all real parameters $\alpha,\beta>-1$. This includes the Chebyshev polynomials ($\alpha=\beta=\pm\tfrac12$) and the ultraspherical polynomials, which describe the zonal functions on spheres of all dimensions. We assume that $\alpha$ and $\beta$ are binary rationals of at most $\ell$ bits.

The starting point is that the identity \eqref{eq:opt-bern} holds for real parameters and has a probabilistic meaning. Let $t$ be distributed according to $\mu_{\alpha\beta}$, and let $X$ be binomial with $L$ trials and success probability $t$. Then $X$ has the distribution $\bar w(x)=w(x)/\sum_yw(y)$, and we write $\wh Q_k=Q_k/\norm{Q_k}_{L^2(\bar w)}$ for the orthonormal Hahn polynomials. Consider the conditional expectation
\begin{equation}\label{eq:opt-cond}
(\calE f)(t)=\mathbf E\bigl[f(X)\,\big|\,t\bigr]=\sum_{x=0}^Lb_x(t)\,f(x),
\end{equation}
which maps the functions on the grid $\{0,\dots,L\}$ to polynomials of degree at most $L$. By \eqref{eq:opt-bern}, it maps a Hahn polynomial to a multiple of the Jacobi polynomial of the same degree. More precisely~\cite{diaconis2008gibbs},
\begin{equation}\label{eq:opt-svd}
\calE\,\wh Q_k=\sigma_k\,\wh P_k\qquad\text{with}\qquad\sigma_k^2=\prod_{i=0}^{k-1}\frac{L-i}{L+\alpha+\beta+2+i}\qquad\text{for }0\le k\le L .
\end{equation}
To see this, note that the adjoint of $\calE$ between $L^2(\bar w)$ and $L^2(\mu_{\alpha\beta})$ is the conditional expectation $(\calE^*g)(x)=\mathbf E[g(t)\,|\,X=x]$, and that the conditional distribution of $t$ is $\mu_{\alpha+x,\,\beta+L-x}$. The moments of the binomial and of the beta distribution show that $\calE$ maps $x^k$ to $L(L-1)\cdots(L-k+1)\,t^k$ and that $\calE^*$ maps $t^k$ to $x^k/(L+\alpha+\beta+2)_k$, in both cases up to terms of lower degree. The operator $\calE^*\calE$ is therefore triangular with respect to the degree, with the diagonal entries $\sigma_k^2$. Since it is self-adjoint, its eigenvectors are the orthogonal polynomials $\wh Q_k$, and \eqref{eq:opt-svd} follows, where the sign is fixed by \eqref{eq:opt-bern}. For nonnegative integer parameters, $\calE$ is the restriction to the group of \cref{sec:opt}: on $SU(2)$, where $Z_{11}Z_{22}=1-t$ and $-Z_{12}Z_{21}=t$, the sum over $x$ in \cref{lem:opt-poly}(b) becomes $(\calE Q_k)(t)$.

We use \eqref{eq:opt-svd} in two ways. First, the operator $\calE$ does not depend on the parameters, whereas its singular vectors do. Differentiating \eqref{eq:opt-svd} with respect to $\alpha$ therefore expresses the derivative of the Hahn transform by the derivatives of the Jacobi polynomials, which are known in closed form. We obtain $\partial_\alpha\mathrm{Hahn}^{\alpha,\beta}_L=\mathrm{Hahn}^{\alpha,\beta}_L\,\mathsf G$ for an explicit antisymmetric matrix $\mathsf G$, whose norm is $O(\log(L+2))$ after a change of the parameter near $-1$ (\cref{lem:hahn-gen,lem:hahn-bound}). The Hahn transform for real parameters is thus obtained from the transform for integer parameters of \cref{cor:hahn} by simulating a time-dependent Hamiltonian for a time of the order $\ell\log(L+2)$. A related evolution, which starts from the parameters $(\tfrac12,\tfrac12)$, is used in~\cite{sethi2026hahn}. Second, for $L\gg K(K+\alpha+\beta+1)$ the singular values $\sigma_k$ with $k\le K$ are close to one. The conditional expectation then is close to an isometry on the polynomials of degree at most $K$, and it converts the Hahn transform into the Jacobi transform.

\begin{theorem}[Hahn and Jacobi transforms for real parameters]\label{thm:opt-real}
Let $\alpha,\beta>-1$ be binary rationals of at most $\ell$ bits, and let $\eps\in(0,\tfrac1{10})$.
\begin{enumerate}[label=(\alph*)]
\item For every $L\ge1$, the Hahn transform $\mathrm{Hahn}^{\alpha,\beta}_L$ and its inverse are implemented up to error $\eps$ by quantum circuits with $\poly(\ell,\log L,\log(1/\eps))$ gates and qubits. The same holds if $L$, $\alpha$ and $\beta$ are held in registers.
\item For every $K\ge0$, there is a grid with positive weights that integrates all polynomials of degree at most $2K$ exactly with respect to $\mu_{\alpha\beta}$, such that the Jacobi transform \eqref{eq:jacobi-transform} on this grid is implemented up to error $\eps$ by a quantum circuit with $\poly(\ell,\log(K+2),\log(1/\eps))$ gates and qubits. The grid is given in \cref{prop:jac-grid}. It does not depend on $\eps$, and its addresses have $O(\ell+\log(K+2))$ qubits.
\end{enumerate}
\end{theorem}
\begin{proof}
Part (a) is proved in \cref{app:hahn-flow}. For (b), let $L=\max\bigl(1,\,2K,\,\ceil{4K(K+\alpha+\beta+1)}\bigr)$, and let $(t_j,\omega_j)$ be the grid of \cref{prop:jac-grid}, which is exact for all polynomials of degree at most $L$. In particular, \eqref{eq:jacobi-transform} is an isometry, and $\sum_j\omega_j\,b_x(t_j)=\bar w(x)$ for all $x$. Moreover, for $k\le K$ we have
\[
1-\sigma_k^2\le\sum_{i<k}\frac{\alpha+\beta+2+2i}{L+\alpha+\beta+2+i}\le\frac{K(K+\alpha+\beta+1)}{L}\le\frac14 ,
\]
so that $\sigma_k>\tfrac12$. Starting from $\ket k$ with $k\le K$, the circuit proceeds as follows.
\begin{enumerate}[label=(\arabic*)]
\item Rotate a flag qubit to a state with the amplitude $1/(2\sigma_k)$ on $\ket0$, and apply $\mathrm{Hahn}^{\alpha,\beta}_L$ to $\ket k$. This yields the amplitudes $\sqrt{\bar w(x)}\,\wh Q_k(x)/(2\sigma_k)$ on $\ket x\ket0$.
\item Controlled on $x$, prepare the state $\sum_j\bigl(\omega_j\,b_x(t_j)/\bar w(x)\bigr)^{1/2}\ket j$ in a second register.
\item Controlled on $j$, apply the inverse of a circuit that prepares the state $\sum_x\sqrt{b_x(t_j)}\,\ket x$ from $\ket0$, and accept if the register of $x$ and the work register of this circuit are returned to $\ket0$ and the flag is $\ket0$.
\end{enumerate}
The accepted amplitude of $\ket j$ is
\[
\frac1{2\sigma_k}\sum_x\sqrt{\bar w(x)}\,\wh Q_k(x)\cdot\sqrt{\frac{\omega_j\,b_x(t_j)}{\bar w(x)}}\cdot\sqrt{b_x(t_j)}=\frac{\sqrt{\omega_j}}{2\sigma_k}\,(\calE\,\wh Q_k)(t_j)=\tfrac12\sqrt{\omega_j}\;\wh P_k(t_j)
\]
by \eqref{eq:opt-cond} and \eqref{eq:opt-svd}. The successful block is therefore one half of the isometry \eqref{eq:jacobi-transform}, and a single round of amplitude amplification (\cref{lem:amplify-one}) yields the transform. The state of step (3) is the square root of a binomial distribution, which is prepared by \cref{lem:logconcave} and is a basis state at the two endpoints, and the state of step (2) is prepared in \cref{app:jac-grid}. Step (1) uses part (a), and the number $\sigma_k$ is computed from \eqref{eq:opt-svd} by the arithmetic of \cref{app:logconcave}. In step (3), the accepted block is the adjoint of the prepared vector, so its error is that of the preparation on every input. The errors of the three steps thus add. We choose their sum to be at most $\eps/7$, so that the error after the amplification is at most $\eps$ by \cref{lem:amplify-one}.
\end{proof}

Note that the grid of part (b) has more nodes than necessary. It has $128T^2+2$ nodes with $T$ of the order of $L+\alpha+\beta+2$ (\cref{prop:jac-grid}), that is, of the order of $K^4$ nodes for fixed parameters, whereas $K+1$ nodes suffice for the exactness. For integer parameters, the grid of \cref{cor:jacobi} has only $O(K+\alpha+\beta)$ nodes. Only the logarithm of the number of nodes enters the cost, but we do not obtain a transform on the Gauss nodes in this way. The argument of part (b) is the same as in the proof of \cref{prop:finite-su2}: an amplitude that is known and at least one half is removed by a single round of amplification.

%======================================================================
\subsection{Recoupling and Racah polynomials}\label{sec:racah}

Finally, we consider three spins. The product $V_{n_1}\otimes V_{n_2}\otimes V_{n_3}$ can be decomposed by first coupling the first two spins to an intermediate degree $n_{12}$ and then coupling the result with the third spin to the total degree $n$, or by first coupling the last two spins to the degree $n_{23}$. For a fixed total degree, each scheme yields an orthonormal basis of the multiplicity space of $V_n$, labelled by the admissible values of $n_{12}$ and of $n_{23}$, respectively. The change of basis between them is the recoupling matrix~\cite{varshalovich1988angularmomentum}
\begin{equation}\label{eq:recoupling}
U_{n_{12},n_{23}}=(-1)^{(n_1+n_2+n_3+n)/2}\sqrt{(n_{12}+1)(n_{23}+1)}\;
\begin{Bmatrix}n_1/2&n_2/2&n_{12}/2\\n_3/2&n/2&n_{23}/2\end{Bmatrix},
\end{equation}
where the last factor is the $6j$ symbol.

\begin{corollary}[Recoupling]\label{cor:recoupling}
Let $n_1,n_2,n_3\le B$ and $n$ be integers such that the multiplicity space of $V_n$ in $V_{n_1}\otimes V_{n_2}\otimes V_{n_3}$ is nonzero. For every $\eps\in(0,\tfrac1{10})$, the map $\ket{n_{12}}\mapsto\sum_{n_{23}}U_{n_{12},n_{23}}\ket{n_{23}}$ is implemented up to error $\eps$ by a quantum circuit with $\poly(\log B,\log(1/\eps))$ gates and qubits, which uses four circuits of \cref{cor:sch-cg}. The same holds if $n_1,n_2,n_3$ and $n$ are held in registers.
\end{corollary}
\begin{proof}
The recoupling matrix does not depend on the position of a vector in $V_n$, so we may work with the highest vector. We append the register $\ket{n,n}$ and apply $\mathrm{CG}^\dagger$ to the pair of degrees $(n_{12},n_3)$, and then to the pair $(n_1,n_2)$ and the resulting register of degree $n_{12}$. The registers $\ket{r_1,r_2,r_3}$ then hold the basis vector $n_{12}$ of the first coupling scheme. Applying $\mathrm{CG}$ to the pair $(n_2,n_3)$ and then to the pair $(n_1,n_{23})$ expands it in the second scheme. Since the state is a highest vector of total spin $n/2$, the last step returns the register $\ket{n,n}$, which we remove, and leaves $\sum_{n_{23}}U_{n_{12},n_{23}}\ket{n_{23}}$. The four circuits are used with the bandlimit $3B$ and the error $\eps/4$.
\end{proof}

The recoupling coefficients \eqref{eq:recoupling} are the Racah polynomials in disguise~\cite{askey1979racah}, which form the top level of the discrete families of the Askey scheme~\cite{koekoek2010hypergeometric}. As for the Hahn polynomials, the representation theory of $SU(2)$ only yields integer parameters. For real parameters, we replace the coupling of spins by the Hahn transforms of \cref{thm:opt-real}. Let $L\ge1$ be an integer and let $\alpha,\beta>-1$ and $\sigma>\alpha-1$ be real. For $0\le k,x\le L$, let
\begin{equation}\label{eq:racah}
R_k(\lambda(x))={}_4F_3\biggl(\begin{matrix}-k,\;k+\alpha+\beta+1,\;-x,\;x+\sigma+1\\\alpha+1,\;\beta+L+\sigma+2,\;-L\end{matrix}\,;1\biggr),\qquad\lambda(x)=x(x+\sigma+1),
\end{equation}
which is a polynomial of degree $k$ in $\lambda(x)$. In the notation of~\cite{koekoek2010hypergeometric}, this is the Racah polynomial with the parameters $\alpha$, $\beta$, $\gamma=-L-1$ and $\delta=L+1+\sigma$. These polynomials are orthogonal on the grid $\{\lambda(0),\dots,\lambda(L)\}$ with respect to the positive weight
\begin{equation}\label{eq:racah-weight}
w_{\mathrm R}(x)=\frac{(\alpha+1)_x\,(\beta+1)_{L-x}\,(\beta+\sigma+L+2)_x}{x!\,(L-x)!\,(\sigma-\alpha+1)_x\,(\sigma+x+1)_x\,(\sigma+2x+2)_{L-x}},
\end{equation}
and we write $h^{\mathrm R}_k=\sum_xw_{\mathrm R}(x)\,R_k(\lambda(x))^2$.

\begin{corollary}[Quantum Racah transform]\label{cor:racah}
Let $L\ge1$ be an integer, and let $\alpha,\beta>-1$ and $\sigma>\alpha-1$ be binary rationals of at most $\ell$ bits. For every $\eps\in(0,\tfrac1{10})$, the Racah transform
\begin{equation}\label{eq:racah-transform}
\ket k\;\longmapsto\;\sum_{x=0}^{L}\sqrt{w_{\mathrm R}(x)/h^{\mathrm R}_k}\;R_k(\lambda(x))\,\ket x,\qquad0\le k\le L,
\end{equation}
and its inverse are implemented up to error $\eps$ by quantum circuits with $\poly(\ell,\log L,\log(1/\eps))$ gates and qubits, which use four Hahn transforms of \cref{thm:opt-real}. The same holds if $L$, $\alpha$, $\beta$ and $\sigma$ are held in registers.
\end{corollary}
\begin{proof}
We use the positive discrete series of the Lie algebra $\mathfrak{su}(1,1)$~\cite[Section~3]{koelink1998convolutions}. For every real $p>0$, it has an irreducible representation $\pi_p$ with an orthonormal basis $e_0,e_1,\dots$, where $p$ is twice the lowest weight and we call the index of $e_z$ the \emph{excitation}. The product $\pi_{p_1}\otimes\pi_{p_2}$ is the direct sum of the representations $\pi_{p_1+p_2+2j}$ with $j\ge0$, and the vector of the summand $j$ with the excitation $N-j$ is a combination of the vectors $e_z\otimes e_{N-z}$ with $0\le z\le N$. The coefficients of this combination are Hahn polynomials: with the phases of~\cite{koelink1998convolutions}, they are the entries of $\mathrm{Hahn}^{p_1-1,\,p_2-1}_N$ between $\ket j$ and $\ket z$. Thus the Hahn transform is the Clebsch--Gordan transform of the positive discrete series for a fixed total excitation. For three representations with $p_1=\beta+1$, $p_2=\alpha+1$ and $p_3=\sigma-\alpha+1$, the multiplicity space of $\pi_{p_1+p_2+p_3+2L}$ has dimension $L+1$. As for spins, it has a basis labelled by the summand $k$ of the first two factors and a basis labelled by the summand $x$ of the last two factors, and the change of basis between them is an orthogonal matrix $U$. By~\cite[(3.16)]{koelink1998convolutions}, its entries have the form
\begin{equation}\label{eq:6j-form}
U_{k,x}=A_k\,B_x\,R_k(\lambda(x))
\end{equation}
with positive numbers $A_k$ and $B_x$. Since $U$ is orthogonal and $R_0=1$, the polynomials $R_1,\dots,R_L$ are orthogonal to the constants with respect to the weight $B_x^2$. They are linearly independent as functions on the grid, so these $L$ conditions determine the weight up to a factor. Hence $B_x^2$ is a multiple of $w_{\mathrm R}(x)$, and the normalization shows that $U$ is the matrix of \eqref{eq:racah-transform}, where $U_{k,x}$ is the amplitude of the output $x$ on the input $k$ as in \cref{cor:recoupling}.

The circuit follows the proof of \cref{cor:recoupling}, with the excitations in place of the positions of the spins. We work with the vector of the excitation zero in $\pi_{p_1+p_2+p_3+2L}$, for which the three excitations add up to $L$. Starting from $\ket k$, we proceed as follows.
\begin{enumerate}[label=(\arabic*)]
\item The pair of the first two factors is in the summand $k$ and is coupled to the third factor in the summand $L-k$, with the total excitation $L-k$. Apply $\mathrm{Hahn}^{\alpha+\beta+1+2k,\,\sigma-\alpha}_{L-k}$ to the label $L-k$, which is computed from $k$ in a second register. This yields the excitation $z$ of the pair. The third factor then has the excitation $L-k-z$.
\item Replace $z$ by $k+z$, and apply $\mathrm{Hahn}^{\beta,\alpha}_{k+z}$ to the label $k$, which yields the excitation $z_1$ of the first factor. The second factor has the excitation $k+z-z_1$.
\item The last two factors have the total excitation $L-z_1$. Replace $k+z$ by the excitation $k+z-z_1$ of the second factor, and apply the inverse of $\mathrm{Hahn}^{\alpha,\,\sigma-\alpha}_{L-z_1}$ to it, which yields the summand $x$ of the last two factors.
\item Apply the inverse of $\mathrm{Hahn}^{\beta,\,\sigma+1+2x}_{L-x}$ to the excitation $z_1$. This returns the label $L-x$, because the total state lies in $\pi_{p_1+p_2+p_3+2L}$, and we uncompute it.
\end{enumerate}
The parameters of these transforms are greater than $-1$, and their sizes are at most $L$, where a transform of size zero is the identity. Both are computed from the registers by additions and have $O(\ell+\log L)$ bits. The four errors add.
\end{proof}

For nonnegative integers $\alpha$, $\beta$ and $\sigma\ge\alpha$, the Racah transform is the recoupling matrix of three spins: with $(n_1,n_2,n_3,n)=(L+\alpha+\beta,\,L,\,L+\sigma,\,L+\beta+\sigma-\alpha)$ and $(n_{12},n_{23})=(\alpha+\beta+2k,\,\sigma+2x)$, the entry \eqref{eq:recoupling} is $(-1)^{L+k+x}$ times the entry of \eqref{eq:racah-transform}~\cite{askey1979racah}. In this case \cref{cor:recoupling} provides a second circuit.

In the notation of~\cite{koekoek2010hypergeometric}, the Racah polynomials with $\gamma=-L-1$ also have a positive weight for $\delta<-L-\beta$, and the reflection $x\mapsto L-x$ of the grid reduces this case to \cref{cor:racah} with the parameters $(\beta,\alpha,-L-\delta-1)$ in place of $(\alpha,\beta,\sigma)$, up to the signs $(-1)^k$.

\begin{remark}[Open questions]\label{rem:opt-open}
The transforms of this section cover the Jacobi, Hahn and Racah polynomials with real parameters in the ranges stated above. For real parameters, the Jacobi transform is obtained on a grid that is much larger than the number of degrees, and a transform with polylogarithmic cost on the Gauss nodes remains open beyond the case of~\cite{duong2026ultraspherical}. Transforms for the Wilson and the continuous Hahn polynomials, which are related to further representations of noncompact groups, also remain open.
\end{remark}

%======================================================================
\section{Phase estimation for unitary groups}\label{sec:phase}

Before we turn to applications, we describe the two ways in which the transform is used as a measurement. The transform relates two bases, the positions on the group and the irreducible representations, and either can be measured. Measuring the position estimates an unknown group element that has acted on a known state. Measuring the representation determines which irreducible representation an unknown state carries under a known action of the group. Both generalize phase estimation. The first generalizes the estimation of an unknown phase with a known probe. The second generalizes the estimation of an eigenvalue of a known unitary, where the group is $\Z$, acting by the powers of the unitary, and its irreducible representations are the eigenvalues. For abelian groups, measuring the representation of a group amounts to estimating an element of its dual group, which is why a single circuit serves both purposes. For non-abelian groups there is no dual group, and the two are different measurements.

For the first measurement, we show that every covariant measurement of $U(d)$ or $SU(d)$ reduces to a single transform over the group, followed by a measurement of the grid register (\cref{thm:covariant}). The representation has to be given in a basis that is adapted to the group, which for spins and for bosons is provided by \cref{sec:schur,sec:cg}. Apart from an isometry that depends on the measurement, and that is trivial in all of our examples, the cost is that of the transform, $\poly(d,\log B,\log(1/\eps))$. As a first example, we obtain the optimal estimation of a rotation with a cost that is polylogarithmic in the size of the spins (\cref{cor:rotations}). For the second, the representation only has to be given by its action, and in no particular basis (\cref{thm:gpe}). We use it to prepare maximally entangled states of representations of large weight (\cref{cor:cov-pairs}), and in \cref{sec:lgt} to measure the charge of a lattice gauge theory.

This section and the applications of \cref{sec:applications} rely on the following statements, and can otherwise be read without the constructions of \cref{sec:su2,sec:schur,sec:unitary}: the circuits for the transforms (\cref{prop:finite-su2,thm:main-ud}), the exactness of the grid and its consequence for products with polynomials (\cref{prop:ud-exact,lem:compression}), the circuits for the representation matrices (\cref{cor:rep}), and the transforms of \cref{sec:schur,sec:cg} for representations that are not given in a basis that is adapted to the group.

%======================================================================
\subsection{Estimating a group element}\label{sec:covariant}

Many estimation problems of quantum information have a symmetry: an unknown element $g$ of a group acts on a known state and the task is to estimate $g$, or the state itself is unknown and the figure of merit does not depend on the choice of a basis. Examples are the estimation of a phase, of a rotation or a reference frame~\cite{bartlett2007reference}, of a unitary gate from a number of queries~\cite{acin2001dynamics,chiribella2005estimation}, and quantum state tomography~\cite{keyl2006estimation,odonnell2016tomography}. For such problems, the optimal measurement can be chosen \emph{covariant}~\cite{holevo1982probabilistic}: its outcome is an element $\wh g$ of the group, and rotating the state by $g$ multiplies the outcome by $g$. For the group $U(1)$, this is the measurement of phase estimation, which consists of an inverse Fourier transform and a measurement in the computational basis. For the unitary groups, the optimal covariant measurements are known explicitly in all of these examples, but efficient circuits are only known in special cases. The examples of tomography are discussed in \cref{sec:tomography}.

The main idea is that a covariant measurement is a measurement of the position on the group. Recall that the transform maps a label $\ket{\lambda,a,b}$ to the function $f^\lambda_{ab}$ on the group, and that a rotation of the index $a$ translates this function. Measuring where the function is located is therefore a covariant measurement of the register $\ket{\lambda,a}$. Which covariant measurement it is depends on the state of the index $b$, which a rotation does not affect, and we show that every covariant measurement arises from a suitable choice of this state. On a quantum computer, the position is measured on the grid of \cref{sec:ud-grid}. Since this grid is an exact quadrature, the ideal finite measurement reproduces all moments of the outcome of the continuous measurement up to a degree that we are free to choose.

%======================================================================
\subsubsection{Covariant measurements as position measurements}\label{sec:cov-position}

Let $G\in\{U(d),SU(d)\}$ with $d\ge2$, and let $B\ge1$. We consider a unitary representation of $G$ of the form
\[
\calH=\bigoplus_\lambda V_\lambda\otimes M_\lambda,\qquad\pi(g)=\bigoplus_\lambda\pi_\lambda(g)\otimes I,
\]
where $\lambda$ runs over the highest weights within the bandlimit $B$ and $M_\lambda$ is a multiplicity space, on which the group does not act. We say that $\calH$ is given in \emph{Schur form} if its states are stored on registers $\ket{\lambda,a}\ket m$, where $a$ is a pattern, $\ket{\lambda,a}$ stands for the vector $e_{\lambda,a}$ of the standard basis of \cref{sec:sch-def}, and $\ket m$ runs over an orthonormal basis of $M_\lambda$. Every representation with weights within the bandlimit is of this form in a suitable basis, and we discuss in \cref{sec:cov-schur} how this basis is reached. For $SU(2)$, the patterns are the Dicke labels, so that $\ket{\lambda,a}=\ket{n,r}$.

Both measurements of this section rest on the same expansion. In Schur form, a group element acts by
\begin{equation}\label{eq:phase-orbit}
\pi(u)\,\ket{\lambda,a}\ket m=\frac1{\sqrt{D_d(\lambda)}}\sum_bf^\lambda_{ba}(u)\,\ket{\lambda,b}\ket m,
\end{equation}
which is the definition of the functions $f^\lambda_{ba}=\sqrt{D_d(\lambda)}\,D^\lambda_{ba}$. In \cref{sec:covariant}, the transform is used to evaluate the overlaps of a state with rotated vectors, and in \cref{sec:cov-gpe}, its inverse is used to recover the coefficients of a rotated vector.

A measurement on $\calH$ with outcomes in $G$ is described by a positive operator valued measure $\mathsf M$, which assigns to every measurable set $A\subseteq G$ a positive operator $\mathsf M(A)$ such that $\mathsf M(G)=I$. On a state $\psi$, the outcome lies in $A$ with probability $\langle\psi,\mathsf M(A)\psi\rangle$. The measurement is \emph{covariant} if
\[
\pi(g)\,\mathsf M(A)\,\pi(g)^\dagger=\mathsf M(gA)\qquad\text{for all }g\in G\text{ and all }A,
\]
that is, if rotating the state by $g$ multiplies the outcome by $g$. Every covariant measurement has a density with respect to the Haar measure~\cite{holevo1982probabilistic},
\begin{equation}\label{eq:cov-density}
\mathsf M(\dd{\wh g})=\pi(\wh g)\,\mathsf M_I\,\pi(\wh g)^\dagger\,\dd{\wh g},
\end{equation}
with a positive operator $\mathsf M_I$, which we call its \emph{element at the identity}. A covariant measurement is thus determined by a single operator, and all of its other elements are rotated copies of it. Conversely, a positive operator $\mathsf M_I$ defines a covariant measurement if \eqref{eq:cov-density} integrates to the identity, and we determine below when this is the case.

We write $\mathsf M_I=\sum_{j=1}^J\ket{\zeta_j}\bra{\zeta_j}$ with vectors $\zeta_j\in\calH$, which we call the \emph{templates} of the measurement. By \eqref{eq:cov-density}, the density of the outcome at $\wh g$ is $\sum_j\abs{\langle\pi(\wh g)\zeta_j,\psi\rangle}^2$, so the measurement asks which rotated copy of the templates the state resembles. Two examples will be used below. In Keyl's measurement, $\calH=V_\lambda$ is irreducible and the single template is a multiple of the highest vector, $\zeta=\sqrt{D_d(\lambda)}\,\ket{\lambda,h_\lambda}$. In the estimation of a unitary, each $V_\lambda$ is entangled with a copy of itself, so that $M_\lambda=V_\lambda$, and the single template is $\zeta=\sum_\lambda\sqrt{D_d(\lambda)}\sum_a\ket{\lambda,a}\ket a$.

The circuit is read off from these overlaps. For a state $\psi\in\calH$, consider the functions
\begin{equation}\label{eq:cov-overlap}
F_j(u)=\bigl\langle\pi(\ol u)\,\zeta_j,\,\psi\bigr\rangle,\qquad u\in G,\quad1\le j\le J,
\end{equation}
which record the overlaps of the state with all rotated copies of the templates. By \eqref{eq:cov-density}, the measurement $\mathsf M$ is the measurement of the position $u$ of these functions, together with $j$, with the outcome $\wh g=\ol u$. We now expand them in the Fourier basis. The matrix elements of the generators are real in the standard basis (\cref{lem:standard}), and hence $f^\lambda_{ab}(\ol u)=\ol{f^\lambda_{ab}(u)}$. Let $\zeta_j=\sum_{\lambda,b,m}\zeta^j_{\lambda,bm}\ket{\lambda,b}\ket m$. For a basis state $\psi=\ket{\lambda,a}\ket m$, the expansion \eqref{eq:phase-orbit} of the vector $\pi(\ol u)\,\zeta_j$ then gives
\[
F_j(u)=\frac1{\sqrt{D_d(\lambda)}}\sum_b\ol{\zeta^j_{\lambda,bm}}\;f^\lambda_{ab}(u) .
\]
Thus $F_j$ is a combination of the Fourier basis functions whose row index is the pattern $a$ of the state, and the templates only enter through the column index. This is the reason for the complex conjugate in the outcome. Accordingly, for each $\lambda$ we define
\[
\calA_\lambda\colon M_\lambda\to V_\lambda\otimes\C^J,\qquad\calA_\lambda\ket m=\frac1{\sqrt{D_d(\lambda)}}\sum_{j=1}^J\sum_b\ol{\zeta^j_{\lambda,bm}}\;\ket b\ket j,
\]
and we let $\calA$ be the map that sends $\ket{\lambda,a}\ket m$ to $\ket{\lambda,a}\otimes\calA_\lambda\ket m$. It only acts on the multiplicity register, controlled on $\lambda$, and replaces it by a column register $\ket b$ and a register $\ket j$ that labels the templates. By linearity,
\begin{equation}\label{eq:cov-synth}
\sum_{j=1}^JF_j\otimes\ket j=\bigl(\mathrm{QFT}_G\otimes I\bigr)\,\calA\,\psi\qquad\text{for all }\psi\in\calH,
\end{equation}
where the transform acts on the registers $\ket{\lambda,a,b}$. The transform is unitary, and complex conjugation preserves the Haar measure, so the integral of the density of the outcome is $\sum_j\norm{F_j}^2=\norm{\calA\psi}^2$. Hence \eqref{eq:cov-density} integrates to the identity if and only if $\calA$ is an isometry from $\calH$ to $\calH_{G,B}\otimes\C^J$, which we then call the \emph{template isometry}. Since $D_d(\lambda)\,\calA_\lambda^\dagger\calA_\lambda=\operatorname{Tr}_{V_\lambda}[(\mathsf M_I)_{\lambda\lambda}]$ by the definition of $\calA_\lambda$, this is the condition
\begin{equation}\label{eq:cov-normalization}
\operatorname{Tr}_{V_\lambda}\bigl[(\mathsf M_I)_{\lambda\lambda}\bigr]=D_d(\lambda)\,I\qquad\text{for all }\lambda,
\end{equation}
where $(\mathsf M_I)_{\lambda\lambda}$ is the block of $\mathsf M_I$ on $V_\lambda\otimes M_\lambda$, the trace is taken over the factor $V_\lambda$ only, and $I$ is the identity on $M_\lambda$. In the two examples, the template isometry is trivial. For Keyl's measurement it appends the column register in the state $\ket{h_\lambda}$, and for the estimation of a unitary it is the identity, because the multiplicity register already is a column register.

The element at the identity also determines what the measurement can distinguish. Let $H\subseteq G$ be the subgroup of all $h$ with $\pi(h)\,\mathsf M_I\,\pi(h)^\dagger=\mathsf M_I$. By \eqref{eq:cov-density}, the outcomes $\wh g$ and $\wh gh$ then have the same density for every state. The measurement therefore only carries information about the coset $\wh gH$, and it is a measurement of a point of the homogeneous space $G/H$, which is the set of these cosets. In Keyl's measurement, $H$ contains the diagonal matrices, so the measurement determines at most an orthonormal basis up to the phases of its vectors, which is all that the estimate of a state uses. In \cref{sec:tomography} we will encounter a template for which $H$ contains a copy of $U(d-r)$. The cosets are then the isometries from $\C^r$ to $\C^d$.

Finally, for $k\ge0$ let $\mathrm{Pol}_k$ denote the space of functions on $G$ that are polynomials of degree at most $k$ in the entries of the matrix $\wh g$ and of degree at most $k$ in their complex conjugates.

\begin{theorem}[Covariant measurements]\label{thm:covariant}
Let $\mathsf M$ be a covariant measurement on a representation $\calH$ of $G\in\{U(d),SU(d)\}$ in Schur form with the bandlimit $B$, let $\calA$ be its template isometry, and let $k\ge0$ and $B'=B+k$. Consider the following procedure on a state $\psi\in\calH$: apply $\calA$, apply $\mathrm{QFT}^\mu_{G,B'}$ to the registers $\ket{\lambda,a,b}$, measure the grid register and the register $\ket j$, and for the address $x$ output the complex conjugate $\wh g_x=\ol{g_x}$ of the grid point. Then:
\begin{enumerate}[label=(\alph*)]
\item The address $x$ is obtained with probability $\langle\psi,\mathsf M_x\psi\rangle$, where $\mathsf M_x=\nu_x\,\pi(\wh g_x)\,\mathsf M_I\,\pi(\wh g_x)^\dagger$.
\item For every $\varphi\in\mathrm{Pol}_k$,
\[
\sum_x\varphi(\wh g_x)\,\mathsf M_x=\int_G\varphi(\wh g)\,\mathsf M(\dd{\wh g}).
\]
\item Suppose that a circuit with $T_\calA$ gates implements $\calA$ up to an error $\eps_\calA$. Then for every $\eps\in(0,\tfrac1{10})$, the procedure is implemented with $T_\calA+\poly(d,\log B',\log(1/\eps))$ gates such that, for every state, the distribution of the outcome is within total variation distance $\eps_\calA+\eps$ of the distribution in (a).
\end{enumerate}
In particular, the operators $\mathsf M_x$ form a measurement, and for every state its outcome has the same moments up to degree $k$ as the outcome of $\mathsf M$.
\end{theorem}
\begin{proof}
Let $F_j$ be the functions \eqref{eq:cov-overlap} of the state $\psi$. By \eqref{eq:cov-synth}, we have $\calA\psi=\sum_j\Phi_j\otimes\ket j$ with vectors $\Phi_j\in\calH_{G,B}$ such that $\mathrm{QFT}_G\,\Phi_j=F_j$. For (a), the transform on the grid maps $\Phi_j$ to $\sum_x\sqrt{\nu_x}\,F_j(g_x)\ket x$ by \eqref{eq:qft-ud-grid}. The pair $(x,j)$ is therefore obtained with probability $\nu_x\abs{F_j(g_x)}^2=\nu_x\abs{\langle\pi(\wh g_x)\zeta_j,\psi\rangle}^2$ by \eqref{eq:cov-overlap}, and the sum over $j$ is $\langle\psi,\mathsf M_x\psi\rangle$.

For (b), let $\psi'$ be a second state with the functions $F'_j$. By the same computation,
\[
\Bigl\langle\psi',\sum_x\varphi(\wh g_x)\,\mathsf M_x\,\psi\Bigr\rangle=\sum_j\sum_x\nu_x\,\varphi(\ol{g_x})\,\ol{F'_j(g_x)}\,F_j(g_x).
\]
The functions $F_j$ and $F'_j$ lie in $\calB_{G,B}$, and the function $u\mapsto\varphi(\ol u)$ lies in $\mathrm{Pol}_k$, so it has degree at most $2k$ in the sense of \cref{lem:compression}. By that lemma, the grid of bandlimit $B'=B+k$ evaluates the sum exactly, and the right-hand side is $\sum_j\int\varphi(\ol u)\,\ol{F'_j(u)}\,F_j(u)\,\dd{u}$. Substituting $u=\ol{\wh g}$, which preserves the Haar measure, and using \eqref{eq:cov-overlap} and \eqref{eq:cov-density} gives $\langle\psi',\int\varphi(\wh g)\,\mathsf M(\dd{\wh g})\,\psi\rangle$.

For (c), we use the circuit of \cref{thm:main-ud} with the bandlimit $B'$, and of \cref{prop:finite-su2} for $SU(2)$, where the register $\ket j$ is part of the reference system. The state before the measurement is then within distance $\eps_\calA+\eps$ of the ideal one, and the total variation distance between the outcomes of a measurement on two pure states is at most their distance. The last claim follows from (b) with $\varphi=1$ and with the monomials of degree at most $k$.
\end{proof}

Note that the procedure calls the transform once, and that the template isometry is the only part that depends on the measurement. The outcome $\wh g_x$ is a classical description of a grid point: by \eqref{eq:ud-grid} it is given by $O(d^2)$ angles with $O(\log(B'+d))$ bits each, from which the matrix is computed as a product of planar rotations and phases.

The measurement on the grid has finitely many outcomes, so it cannot coincide with the continuous measurement, and part (b) states in which sense the two agree. For example, the entries of $\wh g$ lie in $\mathrm{Pol}_1$, and so does the loss $\norm{g-\wh g}_F^2=2d-2\operatorname{Re}\operatorname{Tr}(g^\dagger\wh g)$ for every $g$. With $k=1$, the measurement on the grid therefore has the same mean and the same expected loss as $\mathsf M$ on every state, and an unbiased estimator remains unbiased. That a covariant measurement can be replaced by a finite one is known in general~\cite{chiribella2007discrete}, and for the moments of bounded degree it also follows from the existence of unitary designs. The point of \cref{thm:covariant} is that the points and the weights of the grid have a description of polylogarithmic size, and that the measurement has a circuit. Since its cost is only polylogarithmic in $B'$, the degree $k$ can be chosen much larger than $B$.

%======================================================================
\subsubsection{Representations in Schur form}\label{sec:cov-schur}

\Cref{thm:covariant} assumes that the representation is given in Schur form. We now list the cases in which this form is available. The last two rely on \cref{sec:cg}, and in the first two the cost is polylogarithmic in the weights.

\emph{A single irreducible representation.} Nothing has to be done if the state is stored in the standard basis of \cref{sec:sch-def}. This includes a spin $n/2$ in its Dicke basis, and a register of $m$ bosons in $d$ modes, which carries the representation $\Sym^m(\C^d)=V_{(m,0,\dots,0)}$. The Fock state $\ket{\mathbf m}$ is the basis vector whose pattern has the rows $a^{(k)}=(m_1+\dots+m_k,0,\dots,0)$. Indeed, the operator $E_{j,j+1}$ moves a boson from the mode $j+1$ to the mode $j$ and has nonnegative matrix elements in the Fock basis. The Fock basis is therefore standard in the sense of \cref{app:gt}, and it is the standard basis by the uniqueness in \cref{lem:standard}.

\emph{Several spins or registers of bosons.} For a product $\Sym^{m^{(1)}}(\C^d)\otimes\dots\otimes\Sym^{m^{(s)}}(\C^d)$, the circuit of \cref{cor:boson-schur} maps the Fock states to the Schur form \eqref{eq:boson-schur} with $\poly(s,d,\log B,\log(1/\eps))$ gates, where the multiplicity register holds the chain of intermediate weights. For $d=2$, this couples $s$ arbitrary spins. The circuit is controlled on the occupations, so it also applies to superpositions of states with different occupations.

\emph{Qudits.} For $(\C^d)^{\otimes N}$, the Schur form is the output of the Schur transform~\cite{bacon2006schur}. This is the case $m^{(r)}=1$ of \cref{cor:boson-schur}, whose output is in the standard basis by construction. Here the multiplicity register carries the representation of the symmetric group. The circuits of~\cite{krovi2019schur,burchardt2025schur} can be used as well, provided that their output is in a standard basis. In contrast to the first two cases, the cost is polynomial in $N$ and not in $\log N$.

%======================================================================
\subsubsection{Rotations and reference frames}\label{sec:cov-rotations}

For $SU(2)$, every part of the procedure is polylogarithmic. Suppose that an unknown rotation $g\in SU(2)$ acts on two spins of degrees $n_1=\ceil{N/2}$ and $n_2=\floor{N/2}$, that is, by $\Sym^{n_1}(g)\otimes\Sym^{n_2}(g)$ on two registers in their Dicke bases. This is the setting of a reference frame that is encoded in a spin system~\cite{bartlett2007reference}. The product of the two spins contains each spin $n/2$ with $n\le N$ with $n\equiv N$ mod $2$ exactly once (\cref{sec:sch-two}). These are the spins that occur for $N$ spins $\tfrac12$, but they are now reached by the Clebsch--Gordan transform of \cref{cor:sch-cg} instead of a Schur transform. If each of these spins is maximally entangled with a reference system of the same dimension, the optimal weights for the infidelity are known in closed form~\cite{bagan2004dense,chiribella2004referenceframe},
\begin{equation}\label{eq:cov-sine}
c_n\;\propto\;\sin\frac{\pi(n+1)}{N+3},\qquad n\le N,\quad n\equiv N\ \mathrm{mod}\ 2,
\end{equation}
and the optimal expected infidelity is $\sin^2(\pi/(N+3))$, which is $\pi^2/N^2$ to leading order.

\begin{corollary}[Rotations]\label{cor:rotations}
Let $N\ge1$ and $\eps\in(0,\tfrac1{10})$, and suppose that an unknown $g\in SU(2)$ acts on two spins of degrees $n_1=\ceil{N/2}$ and $n_2=\floor{N/2}$ by $\Sym^{n_1}(g)\otimes\Sym^{n_2}(g)$. Then there is a procedure that uses this joint action once and $\poly(\log N,\log(1/\eps))$ gates, whose output $\wh g$ satisfies
\[
\mathbf E\Bigl[1-\tfrac14\abs{\operatorname{Tr}(g^\dagger\wh g)}^2\Bigr]\le\sin^2\frac{\pi}{N+3}+\eps\qquad\text{for every }g .
\]
\end{corollary}
\begin{proof}
The squares of the weights \eqref{eq:cov-sine} form a log-concave distribution in the index $(N-n)/2$, which runs over consecutive integers, and its normalization is a geometric sum, so the state $\sum_nc_n\ket n$ is prepared by \cref{lem:logconcave}. We prepare the uniform superposition over $0\le r\le n$ and copy $r$ to a second register $\ket s$, which serves as the reference. We then apply the inverse of the circuit of \cref{cor:sch-cg}, which moves the register $\ket{n,r}$ to the two spins, apply $g$, and apply the circuit of \cref{cor:sch-cg}. Since the Clebsch--Gordan transform intertwines $\Sym^{n_1}(g)\otimes\Sym^{n_2}(g)$ with $\Sym^n(g)$, this yields the rotated probe on the registers $\ket{n,r,s}$. We then apply the circuit of \cref{prop:finite-su2} with the bandlimit $N+1$, measure the grid address $x$ and return $\wh g=\ol{g_x}$. The infidelity lies in $\mathrm{Pol}_1$ as a function of $\wh g$. By \cref{thm:covariant}(b) with $k=1$, its expectation for the measurement on the grid is the same as for the continuous measurement, which is $\sin^2(\pi/(N+3))$~\cite{bagan2004dense,chiribella2004referenceframe}. Since the infidelity takes values in $[0,1]$, the error of the circuits changes its expectation by at most $\eps$.
\end{proof}

Note that two spins of unequal degrees $n_1>n_2$ only contain the spins $n/2$ with $n\ge n_1-n_2$, which is why we split $N$ evenly.

%======================================================================
\subsection{Measuring the representation}\label{sec:cov-gpe}

In \cref{thm:covariant}, the representation is known and the group element is measured. The transform can also be used in the opposite direction, to measure the representation. This is the generalized phase estimation of~\cite{harrow2005thesis}, with the transform over the group in place of the transform over a finite group. Let $G\in\{U(d),SU(d)\}$, and let $\rho$ be a unitary representation of $G$ on a finite-dimensional space $\calH$, which need not be given in Schur form. We say that $\rho$ has the bandlimit $K$ if all functions $g\mapsto\langle\psi',\rho(g)\psi\rangle$ lie in $\calB_{G,K}$. For a highest weight $\mu$, let $P_\mu$ be the projector onto the vectors of $\calH$ that transform under $\rho$ by copies of $\pi_\mu$. In particular, $P_0$ is the projector onto the invariant vectors. Now let $\ket{\sqrt\nu}=\sum_x\sqrt{\nu_x}\,\ket x$ be the image of the label of the trivial representation under the transform on the grid of bandlimit $K$, and let $C_\rho=\sum_x\ket x\bra x\otimes\rho(g_x)$ be the representation controlled on a grid register.

\begin{theorem}[Measuring a representation]\label{thm:gpe}
Let $\rho$ be a unitary representation of $G\in\{U(d),SU(d)\}$ on $\calH$ with the bandlimit $K$, and let
\[
\calI_\rho=\bigl((\mathrm{QFT}^\mu_{G,K})^\dagger\otimes I\bigr)\,C_\rho\,\bigl(\ket{\sqrt\nu}\otimes I\bigr)\colon\ \calH\to\calH_{G,K}\otimes\calH .
\]
Then $\calI_\rho$ is an isometry, and in every basis $\ket{\mu,a}\ket m$ of $\calH$ in which $\rho$ has Schur form,
\begin{equation}\label{eq:gpe-schur}
\calI_\rho\,\ket{\mu,a}\ket m=\frac1{\sqrt{D_d(\mu)}}\sum_c\ket{\mu,c,a}\otimes\ket{\mu,c}\ket m .
\end{equation}
Consequently, $(\ket\mu\bra\mu\otimes I)\,\calI_\rho=\calI_\rho\,P_\mu$ for every $\mu$, where $\ket\mu\bra\mu$ projects onto the labels with the weight $\mu$, and
\begin{equation}\label{eq:gpe-projector}
\bigl(\bra{\sqrt\nu}\otimes I\bigr)\,C_\rho\,\bigl(\ket{\sqrt\nu}\otimes I\bigr)=P_0 .
\end{equation}
\end{theorem}
\begin{proof}
Every representation has a basis in which it has Schur form, and we choose one for the proof. The weights $\mu$ that occur are within the bandlimit $K$, since the functions $f^\mu_{ca}$ are multiples of matrix coefficients of $\rho$. By \eqref{eq:phase-orbit}, the controlled representation maps $\ket x\otimes\ket{\mu,a}\ket m$ to $D_d(\mu)^{-1/2}\sum_cf^\mu_{ca}(g_x)\,\ket x\otimes\ket{\mu,c}\ket m$, and therefore
\[
\begin{aligned}
C_\rho\,\bigl(\ket{\sqrt\nu}\otimes\ket{\mu,a}\ket m\bigr)&=\frac1{\sqrt{D_d(\mu)}}\sum_c\Bigl(\sum_x\sqrt{\nu_x}\;f^\mu_{ca}(g_x)\,\ket x\Bigr)\otimes\ket{\mu,c}\ket m\\
&=\frac1{\sqrt{D_d(\mu)}}\sum_c\mathrm{QFT}^\mu_{G,K}\ket{\mu,c,a}\otimes\ket{\mu,c}\ket m
\end{aligned}
\]
by \eqref{eq:qft-ud-grid}. The grid register is thus in the range of the transform, which is an isometry on $\calH_{G,K}$ (\cref{prop:ud-exact}), so its adjoint returns the labels $\ket{\mu,c,a}$. This proves \eqref{eq:gpe-schur}. The vectors on its right-hand side are orthonormal, so $\calI_\rho$ is an isometry, and their auxiliary register has the weight $\mu$ of the state, which gives the identity for $P_\mu$. Finally, let $\ket0$ denote the label of the trivial representation, so that $\bra{\sqrt\nu}=\bra0(\mathrm{QFT}^\mu_{G,K})^\dagger$ and the left-hand side of \eqref{eq:gpe-projector} is $(\bra0\otimes I)\,\calI_\rho$. By \eqref{eq:gpe-schur}, this operator is the identity on the invariant vectors and vanishes on the summands with $\mu\ne0$, that is, it is equal to $P_0$.
\end{proof}

In other words, the weight of the auxiliary register is the irreducible representation that the state carries: measuring it realizes the measurement with the projectors $P_\mu$, and no basis of $\calH$ that is adapted to the group is required. The Schur form only enters the proof, whereas in \cref{thm:covariant} it is required of the input. By \eqref{eq:gpe-schur}, the row index of the auxiliary register is maximally entangled with the state, and its column index records the pattern that the state had. We have already used this map for $SU(2)$: for the copy of $SU(2)$ that rotates two rows of an array, $\calI_\rho$ is the map $\mathsf Y_{ij}$ of \eqref{eq:sch-analysis}, with which the resets of \cref{sec:sch-resets} expose the position of a state in its representation.

Applied to a highest vector, \eqref{eq:gpe-schur} prepares maximally entangled states of representations whose dimension is exponential in the number of qubits of their weight.

\begin{corollary}[Maximally entangled states]\label{cor:cov-pairs}
Let $d\ge2$, $B\ge1$ and $\eps\in(0,\tfrac1{10})$. There is a quantum circuit with $\poly(d,\log B,\log(1/\eps))$ gates that implements the map
\[
\ket\lambda\;\longmapsto\;\ket\lambda\otimes\frac1{\sqrt{D_d(\lambda)}}\sum_a\ket a\ket a
\]
up to error $\eps$ for all dominant weights of $U(d)$ with $\abs{\lambda_i}\le B$, where $a$ runs over the patterns of $\lambda$.
\end{corollary}
\begin{proof}
Let $\rho$ be the representation of $U(d)$ on the registers $\ket{\lambda,a}$ with $\abs{\lambda_i}\le B$, on which $g$ acts by the maps of \cref{cor:rep}. Its matrix coefficients are the functions $D^\lambda_{ca}$, so it has the bandlimit $B$. We compute the highest pattern $h_\lambda$ from $\lambda$ and apply $\calI_\rho$ to $\ket{\lambda,h_\lambda}$, which yields $D_d(\lambda)^{-1/2}\sum_c\ket{\lambda,c,h_\lambda}\otimes\ket{\lambda,c}$ by \eqref{eq:gpe-schur}. The weight and the column pattern of the auxiliary register are copies of $\lambda$ and of $h_\lambda$, which we erase. The circuit of $\calI_\rho$ consists of the transform of \cref{thm:main-ud}, applied to the trivial label, of the circuit of \cref{cor:rep}, controlled on the grid register, whose address determines the coordinates \eqref{eq:givens} of $g_x$, and of the inverse transform. The latter acts on a state in the range of the transform, so all errors are forward errors of these modules on valid inputs, as in \cref{lem:compose}(b).
\end{proof}

%======================================================================
\section{Applications}\label{sec:applications}

We now turn to applications of the transforms. We consider three: tomography (\cref{sec:tomography}), the simulation of lattice gauge theories (\cref{sec:lgt}) and the hidden subgroup problem (\cref{sec:hsp}). Tomography and the hidden subgroup problem build on \cref{thm:covariant}. The lattice gauge theory uses the transform itself as a change of basis, and \cref{thm:gpe} only for the measurement of the charge.

%======================================================================
\subsection{Tomography}\label{sec:tomography}

In tomography, an unknown object is learned from copies or from queries. We consider two cases: a state on $\C^d$, of which $n$ copies are given, and an isometry from $\C^r$ to $\C^d$, which can be queried $n$ times and which for $r=d$ is a unitary. Both problems are symmetric under the unitary group, and the measurements of choice are covariant. They are known in closed form, and the question is how to implement them. For states, these are Keyl's measurement~\cite{keyl2006estimation} and, for pure states, Hayashi's measurement~\cite{hayashi1998pure}. Efficient circuits for these measurements were found only very recently~\cite{west2026pgm,yoshida2026covariant}. In this section, we show how both arise (via \cref{thm:covariant}) from a single transform over $U(d)$ (\cref{sec:cov-states}). For unitaries, a covariant measurement after parallel queries was recently shown to achieve the optimal number of queries~\cite{he2026parallel} (see also~\cite{scully2026parallel}), and efficient circuits for the covariant measurements of unitaries and isometries were left open~\cite{yoshida2026covariant}. This is our main application (\cref{sec:cov-unitary}): \cref{thm:covariant} provides the circuit, for which we show the number of queries is optimal.

%======================================================================
\subsubsection{States}\label{sec:cov-states}

Let $\rho$ be an unknown state on $\C^d$ of which $n$ copies are given. After a Schur transform of $\rho^{\otimes n}$ and a measurement of $\lambda$, the register $\ket{\lambda,a}$ holds a state of $V_\lambda$, and the multiplicity register is maximally mixed and is discarded. Keyl's measurement~\cite{keyl2006estimation} is the covariant measurement on $V_\lambda$ whose element at the identity is $D_d(\lambda)\ket{h_\lambda}\bra{h_\lambda}$. Its outcome $\wh U$ is turned into the estimate $\wh\rho=\wh U\,\Lambda\,\wh U^\dagger$ with a diagonal matrix $\Lambda$ that depends on $\lambda$, for example $\Lambda=\diag(\lambda_1,\dots,\lambda_d)/n$, which yields a sample-optimal tomography algorithm~\cite{odonnell2016tomography}, or the choice of~\cite{pelecanos2025debiased}, which yields an unbiased one. For pure states, only $\lambda=(n,0,\dots,0)$ occurs, and the measurement is Hayashi's measurement~\cite{hayashi1998pure} on the symmetric subspace $\Sym^n(\C^d)$, where the first column of $\wh U$ is the estimate of the state vector.

In the setting of \cref{thm:covariant}, the multiplicity space is trivial, and the template isometry appends the column register in the state $\ket{h_\lambda}$.

\begin{corollary}[Keyl's and Hayashi's measurements]\label{cor:keyl}
Let $\lambda$ be a partition of $n$ with at most $d$ rows, and let a state of $V_\lambda$ be given on the register $\ket{\lambda,a}$. For every $k\ge0$ and $\eps\in(0,\tfrac1{10})$, the following procedure uses $\poly(d,\log(n+k),\log(1/\eps))$ gates: append the column register in the state $\ket{h_\lambda}$, apply the circuit for $\mathrm{QFT}^\mu_{U(d),n+k}$, measure the address $x$, and output $\wh U=\wh g_x$. Up to total variation distance $\eps$, the outcome is distributed according to the measurement
\[
\mathsf M_x=\nu_x\,D_d(\lambda)\;\pi_\lambda(\wh g_x)\ket{h_\lambda}\bra{h_\lambda}\pi_\lambda(\wh g_x)^\dagger,
\]
which agrees with Keyl's measurement on all statistics in $\mathrm{Pol}_k$. In particular, for $k=1$ and every estimate of the form $\wh\rho=\wh U\Lambda\wh U^\dagger$ with a matrix $\Lambda$ that only depends on $\lambda$, the expectation of $\wh\rho$ and the expected squared error $\mathbf E\norm{\wh\rho-\rho}_F^2$ are the same as for Keyl's measurement. Moreover, for $\lambda=(n,0,\dots,0)$, $k=1$ and $n$ copies of an unknown pure state on the register, the first column of $\wh U$ has the same expected fidelity with this state as for Hayashi's measurement, which is the optimal value $(n+1)/(n+d)$.
\end{corollary}
\begin{proof}
The first claims are \cref{thm:covariant} with $B=n$, since the entries of $\lambda$ lie in $[0,n]$. The entries of $\wh\rho$ lie in $\mathrm{Pol}_1$, and so does $\norm{\wh\rho-\rho}_F^2=\operatorname{Tr}\Lambda^\dagger\Lambda-2\operatorname{Re}\operatorname{Tr}(\wh U\Lambda\wh U^\dagger\rho)+\operatorname{Tr}\rho^2$. For the last claim, the fidelity $\abs{\langle\phi,\wh Ue_1\rangle}^2$ with a state vector $\phi$ lies in $\mathrm{Pol}_1$. For the continuous measurement, the density of the outcome is $D_d(\lambda)\abs{\langle\phi,\wh Ue_1\rangle}^{2n}$, so the expected fidelity is the ratio $D_d(n,0,\dots,0)/D_d(n+1,0,\dots,0)=(n+1)/(n+d)$ of the dimensions of two symmetric powers, which is optimal~\cite{hayashi1998pure}.
\end{proof}

In this application, the column index is the highest pattern and $\lambda$ is known. For the column $h_\lambda$ of a shape $\lambda$, the amplitude in \eqref{eq:ud-alpha} is equal to one. On these labels, the circuit of \cref{thm:main-ud} thus requires no twist: the inverse of the Howe transform is followed by the QR decomposition, which leaves the modes above the diagonal in the vacuum.

The first efficient circuit for Keyl's measurement was recently given by West, Visnevskyi, Grinko and Larocca~\cite{west2026pgm}, by a different method: a sequence of weak covariant measurements, whose record is processed classically. Their construction applies to the highest vector as a template for every compact semisimple group. It acts on the copies directly, with a cost that is polynomial in $n$. For the unitary groups, \cref{cor:keyl} costs one Schur transform and $\poly(d,\log n)$ further gates, and \cref{thm:covariant} covers all templates. The two notions of accuracy differ: their outcome is close in total variation distance to the outcome of the continuous measurement, whereas ours lies on a grid and has exactly the same moments up to the chosen degree. For Hayashi's measurement, an efficient circuit based on bosonic modes and heterodyne detection was given in~\cite{yoshida2026covariant}. If the symmetric subspace is stored as a register of $n$ bosons, then \cref{cor:keyl} requires no Schur transform by \cref{sec:cov-schur}, and its cost is $\poly(d,\log n)$.

%======================================================================
\subsubsection{Unitaries and isometries}\label{sec:cov-unitary}

We now turn to the main application of \cref{thm:covariant}, the tomography of unitaries and isometries. The situation is the same as in phase estimation, which consists of an inverse Fourier transform that is always the same, and of a probe whose weights, the \emph{window}, are chosen for the task. \Cref{thm:covariant} provides the transform and leaves the weights free. We give weights for which the measurement learns an unknown isometry from $\C^r$ to $\C^d$ to diamond distance $\eps$ with probability $1-\delta$ from $O(r(d+\log(1/\delta))/\eps^2)$ parallel queries, and from $O(d(d+\log(1/\delta))/\eps)$ parallel queries if $r=d$, that is, for a unitary. Apart from two Schur transforms, the circuits have a size that is polynomial in $d$, $\log(1/\eps)$ and $\log(1/\delta)$ (\cref{thm:tomography}). For a constant failure probability $\delta$, these numbers of queries are known to be optimal~\cite{haah2023query,chen2026channel,chen2026boundary}, and for $r<d$ the number of queries was obtained for all $\delta$ in~\cite{yoshida2026covariant}. We show that the dependence on $\delta$ is optimal as well, also for sequential algorithms (\cref{thm:tomography-lower}). In particular, a failure probability of $\ee^{-d}$ requires the same number of queries, up to a constant factor, as a failure probability of $1/3$. For channels with a bounded Kraus rank, we determine the number of queries up to a constant factor for small $\eps$ (\cref{cor:channel-confidence}).

The main idea is to choose the weights as a Slater determinant that is defined by a single polynomial $p$. The amplitude of an estimate $\wh V$ is then proportional to $\det p(\wh V^\dagger V)$ (\cref{lem:cov-det}), so that the zeros of $p$ determine which estimates are unlikely. Two choices of $p$ give the two numbers of queries. In both cases, a single moment of the measurement bounds the diamond distance. The grid reproduces this moment exactly, so the analysis is that of the continuous measurement (\cref{lem:cov-moment,lem:cov-windows}). The probes are prepared with the Hahn transform of \cref{sec:opt} and with \cref{cor:cov-pairs}.

%======================================================================
\subsubsection{The probe and the measurement}\label{sec:cov-probe}

Let $1\le r\le d$, and let $V\colon\C^r\to\C^d$ be an unknown isometry, that is, a matrix with $d$ rows and $r$ orthonormal columns. A \emph{query} applies the channel $\rho\mapsto V\rho V^\dagger$ to a system of dimension $r$, which may be entangled with other systems. The task is to output the description of an isometry $\wh V$ such that $\mathrm{dist}_\diamond(V,\wh V)\le\eps$ with probability at least $1-\delta$, where $\mathrm{dist}_\diamond$ denotes the diamond norm of the difference of the two channels, which takes values in $[0,2]$. For $r=d$, this is the tomography of a unitary. For $r=1$, the isometry is a state vector, a query provides a copy of the state, and the diamond distance is twice the trace distance. In the literature the two dimensions are often denoted by $d$ and $D$. We write $r$ and $d$, so that the group is $U(d)$ as in the rest of this section.

For a constant failure probability $\delta$, the number of queries that this task requires is known. A unitary is learned from $O(d^2/\eps)$ queries~\cite{haah2023query}, which may be made in parallel~\cite{he2026parallel}, and this number is optimal~\cite{haah2023query}. For $r<d$, the optimal number of queries is of the order $rd/\eps^2$~\cite{mele2025diamond,chen2026channel,chen2026boundary}. An error that decreases as the inverse of the number of queries is called \emph{Heisenberg scaling}, whereas independent repetitions of an experiment lead to an error that decreases as the inverse square root. Heisenberg scaling is thus possible for unitaries, and it is lost as soon as the output space is larger than the input space~\cite{chen2026channel,chen2026boundary}.

We first describe the probe and the measurement. Every isometry consists of the first $r$ columns of a unitary. For a matrix $u$ with $d$ rows we write $u_{[r]}$ for the matrix of its first $r$ columns, and for a square matrix $u$ of size $d$ we write $u_{[r,r]}$ for its leading block of size $r$. Thus $V=g_{[r]}$ for some $g\in U(d)$, and we may use covariant measurements of $U(d)$. The representations that occur are labelled by the \emph{partitions with at most $r$ rows}, by which we mean the dominant weights $\lambda$ of $U(d)$ with $\lambda_r\ge0$ and $\lambda_{r+1}=\dots=\lambda_d=0$. We write $\abs{\lambda}=\lambda_1+\dots+\lambda_r$ for the size of such a partition. Let $\mathrm P_r(\lambda)$ be the set of the patterns $a$ of $\lambda$ whose rows $a^{(k)}$ with $k\ge r$ are all equal to $(\lambda_1,\dots,\lambda_r,0,\dots,0)$. By the interlacing conditions, these are the patterns whose weight vanishes in the coordinates $r+1,\dots,d$. The vectors $e_{\lambda,a}$ with $a\in\mathrm P_r(\lambda)$ span the irreducible representation of the subgroup $U(r)$ with the highest weight $(\lambda_1,\dots,\lambda_r)$, and we write $D_r(\lambda)$ for its dimension. For $r=d$, the set $\mathrm P_d(\lambda)$ contains all patterns.

We consider probes of the form
\begin{equation}\label{eq:cov-probe}
\psi_c=\sum_\lambda c_\lambda\,\frac1{\sqrt{D_r(\lambda)}}\sum_{a\in\mathrm P_r(\lambda)}\ket{\lambda,a}\ket a,\qquad\sum_\lambda\abs{c_\lambda}^2=1,
\end{equation}
where $\lambda$ runs over the partitions with at most $r$ rows and $\lambda_1\le M$ for a bandlimit $M$. Every representation of $U(r)$ is maximally entangled with a copy of itself, on which the queries do not act. For $r=d$, these are the probes of~\cite{acin2001dynamics,chiribella2005estimation}, which suffice by the symmetry of the problem. The first register is the Schur form of $n=\abs{\lambda}$ systems of dimension $d$ (\cref{sec:cov-schur}). Since the weight of the patterns in $\mathrm P_r(\lambda)$ vanishes in the last $d-r$ coordinates, these $n$ systems only occupy their first $r$ levels, and a query to each of them acts as $g$. Hence the size of $\lambda$ is the number of queries. The query model gives no coherent control over whether a query is applied. We therefore first measure $n=\abs{\lambda}$ and query the part of the probe on the partitions of size $n$. We first consider the state $(\pi(g)\otimes I)\,\psi_c$ of the entire probe, and return to the measurement of $n$ below.

We measure this state by the covariant measurement of $U(d)$ with the single template
\[
\zeta=\sum_\lambda\sqrt{D_d(\lambda)}\sum_{a\in\mathrm P_r(\lambda)}\ket{\lambda,a}\ket a,
\]
which satisfies \eqref{eq:cov-normalization}. For $r=d$ and nonnegative weights $c_\lambda$, this is the optimal measurement for a large class of losses, which includes $\norm*{g-\wh g}_F^2$~\cite{chiribella2005estimation}, and for isometries, covariant measurements of this kind are discussed in~\cite{yoshida2026covariant}. The template isometry regards the pattern in the second register as a column and is the identity. The procedure of \cref{thm:covariant} is therefore to apply the transform to the registers $\ket{\lambda,a,b}$ of the state $(\pi(g)\otimes I)\psi_c$ and to measure the grid register. For the outcome $\wh g_x$, we output the isometry $\wh V=(\wh g_x)_{[r]}$. By \eqref{eq:cov-overlap} and \cref{lem:cov-block} of \cref{app:covariant}, for the entire probe the address $x$ is obtained with probability
\begin{equation}\label{eq:cov-unitary}
\nu_x\,\Bigl|\sum_\lambda c_\lambda\,\sqrt{\frac{D_d(\lambda)}{D_r(\lambda)}}\;s_\lambda\bigl(\wh V^\dagger V\bigr)\Bigr|^2 ,
\end{equation}
where $s_\lambda(A)$ denotes the Schur polynomial of the eigenvalues of a square matrix $A$ of size $r$, and the same expression with the Haar measure in place of $\nu_x$ is the density of the continuous measurement. With the measurement of $n$, the expression \eqref{eq:cov-unitary} is replaced by its average over the phases $V\mapsto\ee^{\ii t}V$, since the terms of size $n$ acquire the phase $\ee^{\ii nt}$. For the continuous measurement, this average does not affect the statistics of the estimate that do not depend on its phase: the expression for $\ee^{\ii t}V$ at $\wh g$ is the expression for $V$ at $\ee^{-\ii t}\wh g$, and the Haar measure is invariant. Note that, apart from the weight $\nu_x$, the expression \eqref{eq:cov-unitary} only depends on the first $r$ columns of $\wh g$. In the terminology of \cref{sec:cov-position}, the measurement determines a point of the homogeneous space $U(d)/U(d-r)$, which is the set of the isometries from $\C^r$ to $\C^d$. Two special cases are familiar. For $r=d$, we have $s_\lambda(\wh V^\dagger V)=\chi_\lambda(\wh g^{-1}g)$ with the character $\chi_\lambda=\operatorname{Tr}\pi_\lambda$, so that the density is a function of the error $\wh g^{-1}g$. This is the direct generalization of phase estimation: for $d=1$, the probe is $\sum_nc_n\ket n$ and the measurement is an inverse Fourier transform. For $r=1$, the partitions are the integers $n$, and $s_n(\wh V^\dagger V)$ is the $n$-th power of the inner product of the two state vectors. For a probe with a single $n$, this is Hayashi's measurement on $n$ copies of a pure state (\cref{sec:cov-states}).

%======================================================================
\subsubsection{Determinant windows}\label{sec:cov-windows}

The weights $c_\lambda$ determine the accuracy. They play the role of the window in phase estimation, and the same circuit implements the measurement for every choice of the weights. For unitaries, He, Li and Yang~\cite[Theorem~1.1]{he2026parallel} showed that a suitable choice estimates $g$ to diamond distance $\eps$ from $O(d^2/\eps)$ parallel queries with a probability of at least $2/3$; see also~\cite{scully2026parallel}. Their weights are a Slater determinant: in terms of the strictly decreasing integers $x_j=\lambda_j+d-j$, the expected loss $2d-2\operatorname{Re}\operatorname{Tr}(g^\dagger\wh g)$ for the entire probe is the energy of $d$ fermions that hop on a path, and the weights are the ground state, that is, the Slater determinant of the $d$ lowest modes of the path. For $d=1$, this is the sine window of optimal phase estimation.

The sine window makes the expected loss small. For a small failure probability, we need a window for which a large error is very unlikely, which is a different requirement. We again use Slater determinants, and choose their modes such that the density of the estimate is known in closed form.

\begin{lemma}[Determinant windows]\label{lem:cov-det}
Let $1\le r\le d$ and $q=d-r$, let $M\ge1$ and $L=M+r-1$, and let $p(z)=\sum_lp_lz^l$ be a nonzero polynomial of degree at most $M$, where we set $p_l=0$ for $l<0$ and for $l>M$. Let $\calU_p$ be the space of functions on $\{0,\dots,L\}$ that is spanned by
\[
v_j(x)=\sqrt{\frac{x!}{(x+q)!}}\;p_{x-j},\qquad0\le j<r,
\]
and let $u_1,\dots,u_r$ be an orthonormal basis of $\calU_p$. For the partitions $\lambda$ with at most $r$ rows and $\lambda_1\le M$, let $x_i=\lambda_i+r-i$ and
\begin{equation}\label{eq:cov-window}
c_\lambda=\det\bigl[u_a(x_i)\bigr]_{a,i=1}^r .
\end{equation}
Then $\sum_\lambda\abs{c_\lambda}^2=1$, and there is a constant $C\ne0$ such that for every square matrix $A$ of size $r$,
\begin{equation}\label{eq:cov-det}
\sum_\lambda c_\lambda\,\sqrt{\frac{D_d(\lambda)}{D_r(\lambda)}}\;s_\lambda(A)=C\,\det p(A) .
\end{equation}
\end{lemma}
\begin{proof}
The map $\lambda\mapsto\{x_1>\dots>x_r\}$ is a bijection from these partitions onto the subsets of $\{0,\dots,L\}$ with $r$ elements. The first claim is therefore the Cauchy--Binet formula for the orthonormal functions $u_a$. Up to the positive factors $\sqrt{x!/(x+q)!}$, the function $v_j$ consists of the coefficients of the polynomial $z^jp(z)$. Hence the $v_j$ are linearly independent, and $u_a=\sum_jT_{ja}v_j$ with an invertible matrix $T$, so that
\[
c_\lambda=\det T\;\prod_{i=1}^r\sqrt{\frac{x_i!}{(x_i+q)!}}\;\det\bigl[p_{x_i-j}\bigr]_{i,j}.
\]
By \eqref{eq:weyl-dim}, the factors of $D_d(\lambda)$ with $j\le r$ are those of $D_r(\lambda)$, the factors with $i>r$ are equal to one, and
\[
\frac{D_d(\lambda)}{D_r(\lambda)}=\prod_{i=1}^r\prod_{j=r+1}^d\frac{\lambda_i+j-i}{j-i}=\prod_{i=1}^r\frac{(x_i+q)!}{x_i!}\,\frac{(r-i)!}{(d-i)!}.
\]
The square roots therefore cancel, and $c_\lambda\sqrt{D_d(\lambda)/D_r(\lambda)}=C'\det[p_{x_i-j}]$ with a constant $C'\ne0$. Now let $A$ have distinct eigenvalues $z_1,\dots,z_r$. Then $s_\lambda(A)=\det[z_k^{x_i}]_{k,i}/\det[z_k^{r-i}]_{k,i}$ by Weyl's character formula~\cite{fulton1991representationtheory}, and by the Cauchy--Binet formula,
\[
\sum_{x_1>\dots>x_r}\det\bigl[z_k^{x_i}\bigr]_{k,i}\,\det\bigl[p_{x_i-j}\bigr]_{i,j}=\det\Bigl[\sum_xz_k^{x}\,p_{x-j}\Bigr]_{k,j}=\det\bigl[z_k^{j}\,p(z_k)\bigr]_{k,j}=\prod_kp(z_k)\cdot\det\bigl[z_k^{j}\bigr]_{k,j},
\]
where the sum over $x$ may be restricted to $\{0,\dots,L\}$ because $p_{x-j}$ vanishes for $x>L$. The last determinant is $\pm\det[z_k^{r-i}]$, and $\prod_kp(z_k)=\det p(A)$. This proves \eqref{eq:cov-det} for matrices with distinct eigenvalues, and both sides are polynomials in the entries of $A$.
\end{proof}

For the probe \eqref{eq:cov-probe} with these weights, the address $x$ is thus obtained with the probability $\nu_x\,\abs{C}^2\abs*{\det p(\wh V^\dagger V)}^2$ by \eqref{eq:cov-unitary}, and the same expression with the Haar measure in place of $\nu_x$ is the density of the continuous measurement. The weights describe $r$ fermions that occupy the functions of $\calU_p$, and the lemma holds for every polynomial $p$. We use two choices.

For $r<d$, let
\begin{equation}\label{eq:cov-binomial}
p(z)=(1+z)^M .
\end{equation}
The density of the estimate is then proportional to $\abs*{\det(I+\wh V^\dagger V)}^{2M}$. Since the norm of $\wh V^\dagger V$ is at most one, this function is maximal if and only if $\wh V=V$, and to leading order it decays around its maximum like a Gaussian whose width in the Frobenius distance is of the order $M^{-1/2}$. The number of queries is at most $rM$, so the error decreases as the inverse square root of the number of queries. By the results quoted above, this is optimal for $r<d$, but not for $r=d$.

For $r=d$, let $k\ge1$ and $Q=d+k$, let $T>Q$, and let $\Omega$ be the set of the $Q$ roots of unity $\ee^{2\pi\ii j/T}$ with $-\floor{Q/2}\le j<\ceil{Q/2}$, which are the ones closest to $1$. We set
\begin{equation}\label{eq:cov-roots}
p(z)=\prod_{\omega^T=1,\ \omega\notin\Omega}(z-\omega),
\end{equation}
which has the degree $M=T-Q$. The amplitude $\det p(\wh g^{-1}g)$ vanishes if an eigenvalue of the error $\wh g^{-1}g$ is a $T$-th root of unity outside of $\Omega$. Here $q=0$, and $\calU_p$ consists of the coefficients of the polynomials $p(z)h(z)$ with $\deg h<d$. Equivalently, it consists of the functions on the ring $\Z_T$ that are linear combinations of the $Q$ Fourier modes $x\mapsto\ee^{-2\pi\ii jx/T}$ with $j$ as above, and that vanish at the $k$ sites $T-k,\dots,T-1$ (\cref{app:covariant}). The weights thus describe $d$ fermions that occupy slowly varying functions on the ring, which is cut open at the sites where these functions vanish. As in phase estimation, the number of these sites controls the probability of a large error. The price is an increase of the number of modes from $d$ to $Q=d+k$, and thus of the number of queries, which is at most $dT$ for an error of the order $Q/T$.

Both windows are analyzed with the same quantity.

\begin{lemma}[A moment that bounds the diamond distance]\label{lem:cov-moment}
For a square matrix $W$ of size $r$ and $k\ge1$, let
\begin{equation}\label{eq:cov-moment}
H_k(W)=\int\bigl(1-\abs{\langle x,Wx\rangle}^2\bigr)^k\dd{x},
\end{equation}
where the integral is over the unit sphere of $\C^r$ with its normalized invariant measure.
\begin{enumerate}[label=(\alph*)]
\item For all isometries $V,\wh V\colon\C^r\to\C^d$ and all $k\ge r$, we have $\mathrm{dist}_\diamond(V,\wh V)^{2k}\le32^k\,H_k(\wh V^\dagger V)$.
\item For every isometry $V$, the function $\wh g\mapsto H_k(\wh g_{[r]}^\dagger V)$ on $U(d)$ lies in $\mathrm{Pol}_k$, and it does not change if $\wh g$ is multiplied by a phase.
\end{enumerate}
\end{lemma}

\begin{lemma}[Moments of the two windows]\label{lem:cov-windows}
Let $V\colon\C^r\to\C^d$ be an isometry, and let $\wh V$ be a random isometry whose density with respect to the invariant measure is $\abs{C}^2\abs*{\det p(\wh V^\dagger V)}^2$, as for the continuous measurement with the weights of \cref{lem:cov-det}. Let $k\ge1$.
\begin{enumerate}[label=(\alph*)]
\item For $r<d$ and the polynomial \eqref{eq:cov-binomial},
\[
\mathbf E\,H_k(\wh V^\dagger V)=\frac{(d-1)_k\,(d+2M)_k}{\bigl((d+M)_k\bigr)^2}\le\Bigl(\frac{2(d+k)}{d+M}\Bigr)^k ,
\]
where $(z)_k=z(z+1)\cdots(z+k-1)$.
\item For $r=d$ and the polynomial \eqref{eq:cov-roots} with $Q=d+k$, we have $\mathbf E\,H_k(\wh V^\dagger V)\le(\pi Q/T)^{2k}$.
\end{enumerate}
\end{lemma}

The proofs are given in \cref{app:covariant}. \Cref{lem:cov-moment}(a) uses that the square of a homogeneous polynomial of degree $2k$ on the sphere exceeds its mean at most by a factor of the dimension of the space of these polynomials, as in the lower bounds below. In \cref{lem:cov-windows}(a), the first column of the estimate has an explicit distribution, and in (b) the integral over the eigenvalues of the error is equal to a sum over the $T$-th roots of unity, to which only the roots in $\Omega$ contribute.

To run the procedure, the probe has to be prepared. This requires the weights $c_\lambda$ and the maximally entangled states in \eqref{eq:cov-probe}.

\begin{lemma}[Preparation of the probes]\label{lem:cov-probe}
Let $d\ge2$, $1\le r\le d$ and $\eta\in(0,\tfrac1{10})$. There are circuits that prepare, up to an error of $\eta$,
\begin{enumerate}[label=(\alph*)]
\item for $r<d$ and the polynomial \eqref{eq:cov-binomial}, the state $\sum_\lambda c_\lambda\ket\lambda$ with the weights \eqref{eq:cov-window}, using $\poly(d,\allowbreak\log M,\allowbreak\log(1/\eta))$ gates,
\item for $r=d$ and the polynomial \eqref{eq:cov-roots}, where $T$ is a power of two, the state $\sum_\lambda c_\lambda\ket\lambda$ with the weights \eqref{eq:cov-window}, using $\poly(Q,\log T,\log(1/\eta))$ gates, and
\item the maximally entangled state $D_r(\lambda)^{-1/2}\sum_{a\in\mathrm P_r(\lambda)}\ket{\lambda,a}\ket a$, controlled on $\lambda$, for all partitions with at most $r$ rows and $\lambda_1\le M$, using $\poly(d,\log M,\log(1/\eta))$ gates.
\end{enumerate}
\end{lemma}

The proof is given in \cref{app:covariant}. For (a) and (b), we prepare the fermions in first quantization, map each of them to the space $\calU_p$, and sort their positions. For (a), this space is spanned by the last $r$ columns of the Hahn transform with the parameters $(\alpha,\beta)=(d-r,0)$, up to signs, so the map is the circuit of \cref{cor:hahn}. For (b), it is a unitary on $Q$ modes, followed by a Fourier transform over $\Z_T$. Part (c) is \cref{cor:cov-pairs} for the group $U(r)$.

%======================================================================
\subsubsection{The number of queries}\label{sec:cov-queries}

We can now state the result.

\begin{theorem}[Tomography of unitaries and isometries]\label{thm:tomography}
There is a constant $C$ such that the following holds. Let $d\ge2$, $1\le r\le d$, $\eps\in(0,1)$ and $\delta\in(0,\tfrac13]$, and let
\[
N=\Bigl\lceil C\,\frac{d\,\bigl(d+\log(1/\delta)\bigr)}{\eps}\Bigr\rceil\quad\text{if }r=d,\qquad
N=\Bigl\lceil C\,\frac{r\,\bigl(d+\log(1/\delta)\bigr)}{\eps^2}\Bigr\rceil\quad\text{if }r<d .
\]
There is a procedure that makes at most $N$ queries to an unknown isometry $V\colon\C^r\to\C^d$, all of them in parallel, and that outputs an isometry $\wh V$ with
\[
\Pr\bigl[\mathrm{dist}_\diamond(V,\wh V)\le\eps\bigr]\ge1-\delta .
\]
\begin{enumerate}[label=(\alph*)]
\item The procedure uses two Schur transforms on the queried systems and $\poly(d,\log(1/\eps),\log(1/\delta))$ further gates. Here the preparation of the multiplicity register of these transforms and the test of the queried systems in step (3) of the proof, which take $O(N\poly(d,\log N))$ gates, are counted as part of the transforms.
\item Suppose instead that the isometry acts on registers of bosons, that is, by $\Sym^\ell(V)$ on a register that holds $\ell$ bosons in $r$ modes, which it maps to $\ell$ bosons in $d$ modes. Then the same guarantee is achieved with $r$ such registers that hold at most $N$ bosons in total, and with $\poly(d,\log(1/\eps),\log(1/\delta))$ gates in total.
\end{enumerate}
\end{theorem}
\begin{proof}
Let $k=\max\{d,\ceil{\log_2(2/\delta)}\}$. For $r<d$, we use the weights of \cref{lem:cov-det} for the polynomial \eqref{eq:cov-binomial} with $M=\ceil{128(d+k)/\eps^2}$. For $r=d$, we use the polynomial \eqref{eq:cov-roots} with $Q=d+k$, where $T$ is the smallest power of two with $T\ge8\pi Q/\eps$, and $M=T-Q$. The procedure is as follows.
\begin{enumerate}[label=(\arabic*)]
\item Prepare $\sum_\lambda c_\lambda\ket\lambda$ by \cref{lem:cov-probe}, test that $\lambda$ is a partition with at most $r$ rows and $\lambda_1\le M$, and measure $n=\abs{\lambda}$. This yields the normalized restriction of the state to the partitions of size $n$, and $n\le rM$.
\item Controlled on $\lambda$, prepare the maximally entangled state of \cref{lem:cov-probe}(c). The registers now hold the restriction of the probe \eqref{eq:cov-probe}.
\item Move the register $\ket{\lambda,a}$ to $n$ systems of dimension $d$ by the inverse of the Schur transform, with the multiplicity register in a basis state that is computed from $\lambda$. These systems only occupy their first $r$ levels, which we test. Apply the query to each of them, and apply the Schur transform. Since the queries act on $\ket{\lambda,a}$ by $\pi_\lambda(g)$ with $V=g_{[r]}$ and do not change the multiplicity register, the latter is uncomputed.
\item Apply the circuit of \cref{thm:covariant} with the bandlimit $B'=M+k$, where the template isometry is the identity, and output $\wh V=(\wh g_x)_{[r]}$.
\end{enumerate}
For (b), we replace step (3) by a Howe transform. We compute from $\lambda$ a pattern $b(\lambda)$ of $U(r)$ whose weight $(m_1,\dots,m_r)$ only depends on $n$, and apply the inverse of the circuit of \cref{thm:schur} for $\mathrm{How}_{d,r}$ to the registers $\ket{\lambda,a,b(\lambda)}$. This moves the register $\ket{\lambda,a}$ to $r$ registers of bosons with the occupations $m_1,\dots,m_r$, which we test together with the absence of bosons in the modes $r+1,\dots,d$. We apply the query to each of them, apply the circuit for $\mathrm{How}_{d,r}$, and uncompute $b(\lambda)$. The details are given in \cref{app:covariant}.

The tests in steps (1) and (3) succeed with certainty if the circuits are exact. If a test fails, the procedure outputs a fixed isometry and makes no further queries. Every query is therefore applied to a valid input, and the number of queries never exceeds $rM$, also for the circuits that are actually implemented.

We now bound the probability of a large error, first for ideal circuits. By \cref{lem:cov-moment}(a) and Markov's inequality,
\[
\Pr\bigl[\mathrm{dist}_\diamond(V,\wh V)>\eps\bigr]\le\Bigl(\frac{32}{\eps^2}\Bigr)^k\;\mathbf E\,H_k(\wh V^\dagger V).
\]
By \cref{lem:cov-moment}(b) and \cref{thm:covariant}(b), applied for each value of $n$, the expectation on the right-hand side is the same as for the continuous covariant measurement in place of step (4). Since $H_k$ does not depend on the phase of the estimate, it is also the same as for the probe \eqref{eq:cov-probe} without the measurement of $\abs{\lambda}$ (\cref{sec:cov-probe}), for which the estimate has the density of \cref{lem:cov-windows}. By that lemma and by the choice of $M$ and $T$, the expectation is at most $(\eps^2/64)^k$ in both cases, so the probability of a large error is at most $2^{-k}\le\delta/2$. All circuits are implemented with a total error of $\delta/2$, which changes the distribution of the outcome of the entire procedure, including the measurement of $n$ and the tests, by at most $\delta/2$ in total variation distance. The number of queries is at most $rM$, which is at most $r\ceil{128(d+k)/\eps^2}$ for $r<d$ and at most $16\pi dQ/\eps$ for $r=d$. The cost of steps (1), (2) and (4), and of step (3) in (b), is polynomial in $d$, $\log(1/\eps)$ and $\log(1/\delta)$, since $\log B'$ is of this order.
\end{proof}

The cost of the procedure is dominated by the two Schur transforms, whose size is polynomial in the number of queries. The preparation of the probe and the measurement only cost $\poly(d,\log(1/\eps),\log(1/\delta))$ gates. In (b), the entire procedure has this cost, which for fixed $d$ and $\delta$ is polylogarithmic in the number of bosons. We note that for unitaries and a constant $\delta$, the sequential algorithm of~\cite{haah2023query} has the same query complexity, acts on a single qudit and needs no Schur transform. Parallel protocols are required if only the state after the queries is available, as in the transmission of a reference frame, or if the unitary is to be stored in a quantum memory~\cite{yang2020programming}. For $r=1$, the procedure is Hayashi's measurement on a random number $n$ of copies, and $N$ is the known number of copies that the tomography of a pure state requires (see~\cite{mele2025diamond} and the references therein).

The dependence of $N$ on the failure probability is additive: a failure probability of $\ee^{-d}$ requires the same number of queries, up to a constant factor, as a failure probability of $1/3$. Repeating a procedure with a constant failure probability and comparing the estimates would instead multiply the number of queries by $\log(1/\delta)$. Our second result shows that \cref{thm:tomography} is optimal in all parameters, also among sequential procedures. We call a query \emph{forward} if it applies $V$ itself, as opposed to its inverse or a controlled version.

\begin{theorem}[Lower bound]\label{thm:tomography-lower}
There is a constant $c>0$ such that the following holds. Let $d\ge2$, $1\le r\le d$, $\eps\in(0,1)$ and $\delta\in(0,\tfrac13]$. Consider a procedure that makes $N$ forward queries to an unknown isometry $V\colon\C^r\to\C^d$, which may be interleaved with arbitrary operations on the queried system and on a reference system of any dimension, and that outputs the description of a channel. If for every $V$ the output is within diamond distance $\eps$ of the channel $\rho\mapsto V\rho V^\dagger$ with probability at least $1-\delta$, then
\[
N\ge c\,\frac{d\,\bigl(d+\log(1/\delta)\bigr)}{\eps}\quad\text{if }r=d,\qquad
N\ge c\,\frac{r\,\bigl(d+\log(1/\delta)\bigr)}{\eps^2}\quad\text{if }r<d .
\]
\end{theorem}

The proof is given in \cref{app:covariant}. It rests on a single property of such a procedure: the probability of each outcome is the squared norm of a vector whose entries are homogeneous polynomials of degree $N$ in the entries of $V$. The lower bounds then state that a polynomial of degree $N$ cannot be concentrated on a small set, in the same way in which a probe with the bandlimit $B$ has the resolution $1/B$. The term $d^2/\eps$ follows from a count of dimensions. For the remaining terms, we consider one column of $V$ at a time, which is distributed on a sphere when the other columns are fixed. For $r=d$ this sphere consists of a single phase, and the bound is the cost of $d$ independent phase estimations. For $r<d$ it has at least two dimensions, which is the reason for the two different powers of $\eps$.

\Cref{thm:tomography,thm:tomography-lower} determine the number of queries up to a constant factor, and they show that sequential queries do not help for any $\delta$. The following table lists which parts were known.
\begin{center}
\small
\begin{tabular}{lll}
\toprule
 & $r=d$ & $r<d$\\
\midrule
Number of queries & $\Theta\bigl(d\,(d+\log(1/\delta))/\eps\bigr)$ & $\Theta\bigl(r\,(d+\log(1/\delta))/\eps^2\bigr)$\\
\midrule
Upper bound, constant $\delta$ & \cite{haah2023query}, in parallel~\cite{he2026parallel} & \cite{mele2025diamond}\\
Upper bound, all $\delta$ & \cref{thm:tomography} & \cite{yoshida2026covariant}\\
Lower bound, constant $\delta$ & \cite{haah2023query} & \cite{chen2026channel,chen2026boundary}\\
Lower bound, all $\delta$ & \cref{thm:tomography-lower} & \cref{thm:tomography-lower}\\
\bottomrule
\end{tabular}
\end{center}
For $r<d$, the number of queries in \cref{thm:tomography} is thus not new. The algorithm of~\cite{mele2025diamond} applies the queries to halves of maximally entangled states, reduces the problem to the tomography of a pure state, and outputs a channel that is obtained from a semidefinite program. The algorithm of~\cite{yoshida2026covariant} makes parallel queries and outputs an isometry, with a number of gates that is polynomial in the number of queries. \Cref{thm:tomography} implements the covariant measurement instead. Apart from the two Schur transforms, its cost is $\poly(d,\log(1/\eps),\log(1/\delta))$, and in the setting of (b) this holds for the entire procedure. For $r=d$, we are not aware of a previous bound with an additive dependence on $\delta$ for parallel queries. For sequential queries, such a bound should also follow by using the algorithm of~\cite{mele2025diamond} or of~\cite{yoshida2026covariant} at a constant accuracy inside the iterative refinement of~\cite{haah2023query}. For the lower bounds, the terms without $\delta$ are known, and the lower bound of~\cite{haah2023query} also allows queries to the inverse and to controlled versions of the unitary, which \cref{thm:tomography-lower} does not. The terms with $\delta$ are new to our knowledge. For the estimation of a single phase, a lower bound of this form was proved in~\cite{mande2023tight}, and the lower bound of~\cite{mele2025diamond} contains a term of this form for channels in general, but not for isometries. Since the proofs are short and use the same property, we prove all four terms in \cref{app:covariant}.

We finally turn to channels, for which the dimension $r$ of the input may exceed the dimension $d$ of the output. A channel from $\C^r$ to $\C^d$ with a Kraus rank of at most $s$ is an isometry from $\C^r$ to $\C^d\otimes\C^s$, followed by the partial trace over the second factor, which requires $r\le ds$. For small $\eps$, the number of queries turns out to be that of an isometry with these dimensions, up to a constant factor.

\begin{corollary}[Tomography of channels]\label{cor:channel-confidence}
There is a constant $\eps_0\in(0,\tfrac14]$ such that the following holds. Let $r\ge1$, $d\ge2$ and $1\le s\le rd$ be integers with $r\le ds$, and let $\eps\in(0,\eps_0]$ and $\delta\in(0,\tfrac13]$. The number of queries that are needed to learn every channel from $\C^r$ to $\C^d$ with a Kraus rank of at most $s$ to diamond distance $\eps$ with probability at least $1-\delta$ is
\[
\Theta\Bigl(\frac{r\,\bigl(r+\log(1/\delta)\bigr)}{\eps}\Bigr)\quad\text{if }ds=r,\qquad
\Theta\Bigl(\frac{r\,\bigl(ds+\log(1/\delta)\bigr)}{\eps^2}\Bigr)\quad\text{if }ds>r .
\]
The upper bound holds for all $\eps\in(0,1)$ and is achieved by a procedure that makes its queries in parallel and outputs a channel with a Kraus rank of at most $s$. The lower bound holds for all procedures that make their queries to the channel one after the other, interleaved with arbitrary operations as in \cref{thm:tomography-lower}, and whose output may be any channel.
\end{corollary}

The proof is given in \cref{app:covariant}. For the upper bound, a random dilation~\cite{girardi2025random,yoshida2025random} converts parallel queries to the channel into the same number of parallel queries to the isometry~\cite[Theorem~3.3]{chen2026channel}, to which we apply \cref{thm:tomography} with $ds$ in place of $d$. For $ds>r$, the same bound follows from~\cite[Theorem~8]{yoshida2026covariant}, applied to the isometry as in the proof of Corollary~9 there, and for $ds=r$, where the isometry is a unitary, the bound was known for a constant $\delta$~\cite[Theorem~1.3]{he2026parallel}. We did not study the gate complexity of the dilation. For the lower bound, the terms without $\delta$ are known~\cite{chen2026channel,chen2026boundary}, and they are the only reason for the restriction on $\eps$: the terms with $\delta$ hold for all $\eps\le\tfrac14$. For $s\ge2r$, a term of the order $r\log(1/\delta)/\eps^2$ was proved in~\cite[Corollary~IV.23]{mele2025diamond}, with a smaller factor in place of $r$ for smaller $s$, which vanishes when $s$ is as small as possible. We obtain the factor $r$ for all $s$, and the first power of $\eps$ for $ds=r$. The main idea is to use a part of the input space as a reference, similarly to~\cite{chen2026boundary}, such that an estimate of the channel determines an unknown isometry $W$ with about $r/3$ columns. The two bounds for the columns of an isometry in the proof of \cref{thm:tomography-lower} then apply. Note that $W$ can have one more row than columns as soon as $ds>r$, so a single additional dimension of the dilation changes the power of $\eps$ in the term with $\delta$ from one to two.

\begin{remark}[Scope and open questions]\label{rem:covariant}
\Cref{thm:covariant} reduces a covariant measurement to its template isometry. In all of the above examples this isometry is trivial, and we did not study templates for which it is not. Second, \cref{thm:tomography} concerns the probability of a large error. For the estimation of a unitary from a fixed number $N$ of queries, the optimal expected infidelity decays as $1/N^2$ for every $d$~\cite{kahn2007fast}, but the optimal weights are known in closed form only for $d=2$, and the optimal constant only for $d\le3$~\cite{yoshida2025su3}. Our circuit applies to any weights that can be prepared, and it would be interesting to prepare the optimal ones. Third, \cref{thm:tomography-lower} only allows forward queries, and we did not consider the dependence on the failure probability for procedures that also query the inverse. Fourth, the Schur form of a product of two general representations requires a basis of the multiplicity spaces, as discussed in \cref{rem:multiplicity}. Finally, we only considered the unitary groups. For every other fixed compact Lie group, \cref{thm:lie-fixed} provides the transform, and for a given representation it remains to implement the change to the bases of that theorem and the template isometry. For the highest vector as a template, the method of~\cite{west2026pgm} applies to all compact semisimple groups.
\end{remark}

%======================================================================
\subsection{Lattice gauge theory}\label{sec:lgt}

We now turn to the simulation of lattice gauge theories. The real-time dynamics of non-abelian gauge theories such as quantum chromodynamics is one of the main prospective applications of quantum computers~\cite{byrnes2006lattice,zohar2015formulation}. In the Hamiltonian formulation of Kogut and Susskind~\cite{kogut1975hamiltonian}, every link of a spatial lattice carries a particle that moves on the gauge group $G$, that is, a register $L^2(G)$. This register has two natural bases. In the \emph{electric basis} of the labels $\ket{\lambda,a,b}$, the kinetic energy of the link is diagonal. In the \emph{magnetic basis} of the group elements, the link variable is diagonal, and with it the interactions of the links with each other and with the matter fields. The two bases are related by the Fourier transform over $G$~\cite{lamm2019general}. For $G=U(1)$ this is the ordinary Fourier transform, and both bases are in use~\cite{haase2021resource,bauer2023efficient}. For non-abelian groups, no efficient circuit for the transform over the continuous group was known, and, as noted in~\cite{jakobs2025stress}, there was no equivalent of the magnetic basis of $U(1)$. For $SU(2)$, a classical digitization with a discrete transform that is exact on a subspace was given in~\cite{romiti2024digitizing}. The existing algorithms for the Hamiltonian of Kogut and Susskind therefore typically either work in the electric basis, in which the interactions are expressed by Clebsch--Gordan coefficients and for which explicit circuits have been given for $SU(2)$ and $SU(3)$~\cite{byrnes2006lattice,kan2021lattice,davoudi2023general,tong2022provably,rhodes2024exponential,balaji2025circuits,draper2026block}, or replace the gauge group by one of its finite subgroups~\cite{alexandru2019gluon,gustafson2022primitive}, which approximate the group only to a fixed resolution. A different approach that applies to all $N$ is the orbifold lattice~\cite{buser2021orbifold,halimeh2024universal}, which replaces the group by a space of matrices and recovers the Hamiltonian of Kogut and Susskind in the limit of a large mass~\cite{bergner2025orbifold}.

We show that the transform of \cref{thm:main-ud} makes the magnetic basis of the continuous group $SU(N)$ available, at a cost that is polynomial in the number of colours $N$ and in the logarithm of the electric cutoff, and that this gives a simulation algorithm for all $N$. Specifically, the time evolution of the Kogut--Susskind Hamiltonian with staggered fermions is simulated with a number of gates that is linear in the volume of the lattice and in the time, up to logarithmic factors, and polynomial in $N$ (\cref{thm:lgt-sim}). The algorithm is that of Tong, Albert, McClean, Preskill and Su~\cite{tong2022provably}, who established this scaling for $U(1)$ and $SU(2)$ and anticipated it for other gauge groups. Our contribution is the implementation of the interactions, which works for all $N$ and uses no Clebsch--Gordan coefficients.

The main idea is that in the magnetic basis the interactions are functions of the group elements, which are evaluated by arithmetic, and that the grid of \cref{sec:ud-grid} represents these functions without error. Since the grid is an exact quadrature, the truncation of a polynomial in the link variables to the electric cutoff is equal to a diagonal operator on the grid, conjugated by the transform (\cref{lem:compression}). This yields block-encodings of the interactions whose normalization is the norm of the untruncated interaction and does not depend on the cutoff (\cref{cor:lgt-terms}). The magnetic basis has further uses. A charge in an arbitrary representation is transported along a path of links, which yields Wilson loops in all representations (\cref{prop:lgt-transport,cor:lgt-loops}). A single measurement of the links on the grid yields unbiased estimates of all magnetic observables of bounded degree at once (\cref{prop:lgt-measure}). Finally, gauge transformations, the projection onto the gauge-invariant states and the measurement of the charge at a site have efficient circuits, which do not decompose the tensor product of the representations at the site (\cref{cor:gauss}).

%======================================================================
\subsubsection{The model and its two bases}\label{sec:lgt-model}

Let $G=SU(N)$ with $N\ge2$, which is the group $SU(d)$ of \cref{sec:unitary} with $d=N$. We consider a cubic lattice in a fixed number $d_s\ge1$ of spatial dimensions, with sites $V$ and oriented links $E$. The boundary conditions are open or periodic, and we assume that the two ends of every link are distinct and that every plaquette consists of four distinct links. Every link $e=(u\to v)$ carries a register $L^2(G)$, and every site $v$ carries $N$ fermionic modes $\psi_{v,1},\dots,\psi_{v,N}$, one for each colour. We write $(U_e)_{cc'}$ for the operator that multiplies the wavefunction of the link $e$ by the entry $g_{cc'}$ of its group element. The Hamiltonian of Kogut and Susskind~\cite{kogut1975hamiltonian} with staggered fermions is $H=H_E+H_B+H_{\mathrm{hop}}+H_m$ with
\begin{equation}\label{eq:lgt-H}
\begin{aligned}
H_E&=\frac{g_{\mathrm{YM}}^2}{2a_s}\sum_{e\in E}E_e^2,&
H_B&=-\frac1{a_sg_{\mathrm{YM}}^2}\sum_{p}\operatorname{Re}\operatorname{Tr}U_p,\\
H_{\mathrm{hop}}&=\frac1{2a_s}\sum_{e=(u\to v)}\eta_e\sum_{c,c'=1}^N\bigl(\psi_{u,c}^\dagger\,(U_e)_{cc'}\,\psi_{v,c'}+\mathrm{h.c.}\bigr),&
H_m&=m_{\mathrm f}\sum_{v\in V}(-1)^{\abs{v}}\sum_{c=1}^N\psi_{v,c}^\dagger\psi_{v,c} .
\end{aligned}
\end{equation}
Here $a_s$ is the lattice spacing, $g_{\mathrm{YM}}$ the coupling and $m_{\mathrm f}$ the mass of the fermions, the sum in $H_B$ is over the plaquettes $p$ of the lattice, $U_p=U_{e_1}U_{e_2}U_{e_3}^\dagger U_{e_4}^\dagger$ is the product of the link variables around the plaquette $p$, $\eta_e=\pm1$ are the signs of the staggered fermions, and $(-1)^{\abs{v}}$ is the parity of the site. The electric term $H_E$ is the kinetic energy of the links: $E_e^2$ is the quadratic Casimir operator of $G$, that is, minus the Laplacian of the group. It is diagonal in the electric basis, with the eigenvalue
\begin{equation}\label{eq:lgt-casimir}
c(\lambda)=\frac12\sum_{j=1}^N\bigl(\lambda_j-\bar\lambda\bigr)^2+\frac12\sum_{j<k}(\lambda_j-\lambda_k)\ \ge\ \frac{\lambda_1^2}4,\qquad\bar\lambda=\frac1N\sum_{j=1}^N\lambda_j,
\end{equation}
on the label $\ket{\lambda,a,b}$. For $N=2$ this is $\tfrac n2(\tfrac n2+1)$ with $n=\lambda_1$. The magnetic term $H_B$ and the hopping term $H_{\mathrm{hop}}$ are the interactions. As functions of the link variables, they are polynomials of degree one in every link. The pure gauge theory is the model without the fermions.

The gauge symmetry acts at the sites. A gauge transformation by $h\in G$ at the site $v$ acts on the wavefunction of an outgoing link $e=(v\to w)$ by $f(U)\mapsto f(h^{-1}U)$, on the wavefunction of an incoming link $e'=(u\to v)$ by $f(U)\mapsto f(Uh)$, and on the modes at $v$ by $\psi_{v,c}^\dagger\mapsto\sum_{c'}h_{c'c}\,\psi_{v,c'}^\dagger$. We write $\rho_v(h)$ for this unitary. It commutes with every term of $H$, and the physical states are those that are invariant under all $\rho_v(h)$, which is Gauss's law.

To obtain finite registers, the electric field is truncated~\cite{byrnes2006lattice,tong2022provably}. We fix an integer cutoff $B\ge1$ and store every link in the register $\calH_{SU(N),B}$ of the labels with $\lambda_1\le B$, which consists of $O(N^2\log B)$ qubits. Let $\Pi_B$ denote the projector onto the states in which every link satisfies $\lambda_1\le B$. The truncated Hamiltonian is $H^{(B)}=\Pi_BH\Pi_B$, and we write $A^{(B)}=\Pi_BA\Pi_B$ in general. Left and right translations of a function on the group do not change its weight $\lambda$. Hence the truncation commutes with all gauge transformations, and every term of $H^{(B)}$ is gauge invariant.

%======================================================================
\subsubsection{The interactions on the grid}\label{sec:lgt-terms}

In the electric basis, the interactions are complicated: a link variable $(U_e)_{cc'}$ changes the weight and both patterns of a label, with coefficients that are products of Clebsch--Gordan coefficients of $SU(N)$. In the magnetic basis, they are functions. For example, let $\varphi_p(g_1,\dots,g_4)=\tfrac1N\operatorname{Re}\operatorname{Tr}(g_1g_2g_3^\dagger g_4^\dagger)$, so that $\tfrac1N\operatorname{Re}\operatorname{Tr}U_p$ is the multiplication operator $M_{\varphi_p}$ on the four links of a plaquette. Since $\varphi_p$ has degree one in every variable, \cref{lem:compression} with $k=1$ gives
\begin{equation}\label{eq:lgt-plaquette}
\Pi_B\;\tfrac1N\operatorname{Re}\operatorname{Tr}U_p\;\Pi_B
=\Pi_B\,\bigl(\mathrm{QFT}^\mu_{SU(N),B+1}\bigr)^{\dagger\otimes4}\;\wh M_{\varphi_p}\;\bigl(\mathrm{QFT}^\mu_{SU(N),B+1}\bigr)^{\otimes4}\,\Pi_B,
\end{equation}
where $\wh M_{\varphi_p}$ is diagonal on the grid, with the entries $\varphi_p(g_{x_1},\dots,g_{x_4})$. Thus the truncated plaquette operator is a transform of the four links to the grid of bandlimit $B+1$, a diagonal operator, and the inverse transform. Note that this is an identity, with no error from the discretization of the group. The same holds for every polynomial in the link variables.

To state the resulting circuits, recall that a unitary $W$ is a \emph{block-encoding} of an operator $A$ with normalization $\alpha$ and error $\delta$ if $\norm{A-\alpha\,(\bra0\otimes I)\,W\,(\ket0\otimes I)}\le\delta$, where $\ket0$ is the state of the work registers~\cite{gilyen2019qsvt}. An operator on truncated links is regarded as an operator on the label registers of these links that vanishes on the labels that are invalid or exceed the cutoff, and that acts as the identity on all other links.

\begin{proposition}[Polynomials in the link variables]\label{prop:lgt-block}
Let $\varphi$ be a real function on $G^m$ with $\abs{\varphi}\le1$ that has degree at most $2k$ in each variable, and let $B\ge1$ and $\delta\in(0,\tfrac1{10})$. Suppose that $\varphi(g_x)$ is computed from the addresses of the grid points to $\ceil{\log_2(4/\delta)}$ bits by a reversible circuit of size $s_\varphi$. Then the operator $\Pi_BM_\varphi\Pi_B$ on $m$ truncated links has a block-encoding with normalization $1$ and error $\delta$, with $m\cdot\poly(N,\log(B+k),\log(m/\delta))+O(s_\varphi)$ gates.
\end{proposition}
\begin{proof}
Let $U$ be the circuit of \cref{thm:main-ud} for $SU(N)$ with the bandlimit $B+k$ and the error $\delta/(4m)$, and let $R_\varphi=P^\dagger ZP$, where $P$ computes $\varphi(g_x)$ to $\ceil{\log_2(4/\delta)}$ bits and rotates a qubit such that its Pauli operator $Z$ has the expectation $\varphi(g_x)$ up to $\delta/2$. Then $\bra0R_\varphi\ket0$ is diagonal on the grid, with real entries, and within $\delta/2$ of $\wh M_\varphi$. The circuit is $W=(U^{\otimes m})^\dagger R_\varphi\,U^{\otimes m}$, preceded and followed by a test that the labels are valid and within the cutoff, each of which sets a flag of its own otherwise. Its block is $\Pi_B\,\wh V^\dagger\bra0R_\varphi\ket0\,\wh V\,\Pi_B$ with the isometry $\wh V=U^{\otimes m}(\,\cdot\otimes\ket0)$. By \cref{thm:main-ud}, applied to one link at a time with the other links as the reference system, $\wh V$ is within $\delta/4$ of $(\mathrm{QFT}^\mu_{SU(N),B+k})^{\otimes m}\otimes\ket0$ on the valid labels. Replacing it on both sides changes the block by at most $\delta/2$, and the result is within $\delta/2$ of the right-hand side of \eqref{eq:compression}.
\end{proof}

The proof only uses the forward error of the transform on valid labels. The vector after the diagonal operator need not lie in the range of the transform, and the inverse circuit need not be accurate on it.

\begin{corollary}[Magnetic and hopping terms]\label{cor:lgt-terms}
Let $N\ge2$, $B\ge1$ and $\delta\in(0,\tfrac1{10})$.
\begin{enumerate}[label=(\alph*)]
\item For every plaquette $p$, the term $-\tfrac1{a_sg_{\mathrm{YM}}^2}\,\Pi_B\operatorname{Re}\operatorname{Tr}U_p\,\Pi_B$ of $H_B^{(B)}$ has a block-encoding with normalization $\tfrac N{a_sg_{\mathrm{YM}}^2}$ and error $\tfrac N{a_sg_{\mathrm{YM}}^2}\delta$.
\item For every link $e$, the term of $H_{\mathrm{hop}}^{(B)}$ on $e$ has a block-encoding with normalization $\tfrac N{2a_s}$ and error $\tfrac N{2a_s}\delta$.
\end{enumerate}
Both use the transform with the bandlimit $B+1$ and $\poly(N,\log B,\log(1/\delta))$ gates.
\end{corollary}
\begin{proof}
Part (a) is \cref{prop:lgt-block} for the function $\varphi_p$ with $m=4$ and $k=1$. The group element $g_x$ is obtained from its address by multiplying the $\binom N2$ planar rotations and the phases of \eqref{eq:givens}, so $\varphi_p$ is evaluated with $O(N^3)$ arithmetic operations.

For (b), let $\mathsf V_v(g)$ denote the unitary on the modes at $v$ with $\mathsf V_v(g)\,\psi_{v,c}^\dagger\,\mathsf V_v(g)^\dagger=\sum_{c'}g_{c'c}\,\psi_{v,c'}^\dagger$, which is the action of a gauge transformation on these modes. Then $\mathsf V_v(g)^\dagger\,\psi_{v,c}\,\mathsf V_v(g)=\sum_{c'}g_{cc'}\psi_{v,c'}$, and hence
\begin{equation}\label{eq:lgt-hop}
\sum_{c,c'}\bigl(\psi_{u,c}^\dagger\,g_{cc'}\,\psi_{v,c'}+\mathrm{h.c.}\bigr)=\mathsf V_v(g)^\dagger\,A_e\,\mathsf V_v(g),\qquad A_e=\sum_c\bigl(\psi_{u,c}^\dagger\psi_{v,c}+\mathrm{h.c.}\bigr).
\end{equation}
In other words, on the grid the gauge field is removed from the hopping term by a rotation of the colours at one end of the link, controlled on the grid register. The left-hand side of \eqref{eq:lgt-hop} is a function of $g$ of degree one with values in the operators on the fermions, to which \cref{lem:compression} applies with $k=1$, and the corresponding diagonal operator on the grid is $C_{\mathsf V}^\dagger(I\otimes A_e)\,C_{\mathsf V}$ with $C_{\mathsf V}=\sum_x\ket x\bra x\otimes\mathsf V_v(g_x)$. The operator $A_e$ has norm $N$, and in the encoding of the fermions of \cref{app:lgt} it is a sum of $2N$ Pauli strings on $O(N)$ qubits with the coefficients $\tfrac12$, which gives a block-encoding with normalization $N$. By \eqref{eq:givens}, $\mathsf V_v(g_x)$ is a product of $\binom N2$ rotations of two modes and of $N$ phases, whose angles are affine functions of the integers of the address. Hence $C_{\mathsf V}$ consists of $O(N^2\log(B+N))$ rotations by fixed angles, each controlled on one bit of the address (\cref{app:lgt}). The claim now follows as in the proof of \cref{prop:lgt-block}.
\end{proof}

The normalizations are the norms of the untruncated terms, and they do not depend on the cutoff. For comparison, in~\cite{rhodes2024exponential} the trace of a plaquette is treated in the electric basis as a sum over the $N^4$ assignments of colours to its corners, and a linear combination of the corresponding products of four link entries, each of norm one, has the normalization $N^4$ in place of $N$. The identity \eqref{eq:lgt-hop} is the one that is used in the digital scheme of~\cite{bender2018digital}, in which the gauge field is stored in the basis of the group elements.

In the hopping term, the function of the link variable takes values in the operators on a further register. The most general operation of this kind applies a representation matrix of the link variables to a register that carries a charge. For a highest weight $\lambda$ of $SU(N)$, let
\begin{equation}\label{eq:lgt-D}
\mathsf D(g)\colon\ \ket{\lambda,a}\;\longmapsto\;\sum_c\pi_\lambda(g)_{ca}\,\ket{\lambda,c}
\end{equation}
denote the map of \cref{cor:rep}. For a path $\gamma$ on the lattice, let $U_\gamma$ denote the ordered product of the link variables along $\gamma$, with $U_e^\dagger$ for a link that is traversed against its orientation, and let $\mathsf T_\gamma$ be the unitary on the register $\ket{\lambda,a}$ and the links of $\gamma$ that applies $\mathsf D(U_\gamma)$ to the register. In other words, $\mathsf T_\gamma$ multiplies a wavefunction $\Psi$ of the links with values in $V_\lambda$ by the matrix $\pi_\lambda(g_\gamma)$, where $g_\gamma$ is the product of the group elements along the path.

\begin{proposition}[Transport along a path]\label{prop:lgt-transport}
Let $\gamma$ be a path of $L$ links that traverses every link at most $j$ times, and let $\lambda$ be a highest weight of $SU(N)$ with $\lambda_1\le w$. Then $\mathsf T_\gamma$ maps the states in which the links of $\gamma$ have the cutoff $B$ to states with the cutoff $B+jw$. For every $\delta\in(0,\tfrac1{10})$, it is implemented on these states up to an error of $\delta$ by a circuit with $L\cdot\poly(N,\log(B+jw),\log(L/\delta))$ gates, which uses the transform with the bandlimit $B+jw$.
\end{proposition}
\begin{proof}
The entries of $\pi_\lambda(g)$ lie in $\calB_{G,w}$, and so do their complex conjugates, which are the entries of $\pi_\lambda(g^{-1})$ up to a transposition. Every entry of $\pi_\lambda(g_\gamma)$ is a sum of products of such entries, with at most $j$ factors for each link. By \cref{lem:products}, the multiplication by $\pi_\lambda(g_\gamma)$ therefore maps $\calB_{G,B}$ to $\calB_{G,B'}$ with $B'=B+jw$ in the variable of every link. The circuit applies the transform with the bandlimit $B'$ to the links of $\gamma$. It then applies the maps $\mathsf D(g_x)$ of \cref{cor:rep}, or their inverses for the links that are traversed against their orientation, to the register $\ket{\lambda,a}$, controlled on the grid registers of the links in the reverse order of the path. Finally, it applies the inverse transforms. By \eqref{eq:qft-ud-grid}, the transform maps the labels of a function in $\calB_{G,B'}$ to its weighted values on the grid. After the controlled maps, the registers therefore hold the weighted values of the function $\mathsf T_\gamma\Psi$, which lies in the range of the transform, and the inverse transforms return its labels. All errors are forward errors of the modules on valid inputs, as in \cref{lem:compose}(b), and we implement each of the at most $3L$ modules with the error $\delta/(3L)$.
\end{proof}

Since a gauge transformation changes $U_\gamma$ only at the two ends of the path, $\mathsf T_\gamma$ commutes with all gauge transformations if the register $\ket{\lambda,a}$ is transformed together with the site at the end of the path before $\mathsf T_\gamma$ is applied, and together with the site at its beginning afterwards. In this sense, $\mathsf T_\gamma$ transports a charge in the representation $\lambda$ along the path, from its end to its beginning. For a closed path, it yields the Wilson loop in this representation.

\begin{corollary}[Wilson loops]\label{cor:lgt-loops}
Let $B\ge1$ and $\delta\in(0,\tfrac1{10})$, and let $\gamma$ be a closed loop of $L$ links that traverses every link at most $j$ times.
\begin{enumerate}[label=(\alph*)]
\item The operator $\Pi_B\tfrac1N\operatorname{Re}\operatorname{Tr}U_\gamma\,\Pi_B$ has a block-encoding with normalization $1$ and error $\delta$, which uses the transform with the bandlimit $B+\ceil{j/2}$ and $L\cdot\poly(N,\log(B+j),\log(L/\delta))$ gates.
\item For every highest weight $\lambda$ of $SU(N)$ with $\lambda_1\le w$, the operator $\Pi_B\,D_N(\lambda)^{-1}\operatorname{Re}\operatorname{Tr}\pi_\lambda(U_\gamma)\,\Pi_B$ has a block-encoding with normalization $1$ and error $\delta$, which uses the transform with the bandlimit $B+jw$ and $L\cdot\poly(N,\log(B+jw),\log(L/\delta))$ gates.
\end{enumerate}
\end{corollary}
\begin{proof}
For (a), the function $\tfrac1N\operatorname{Re}\operatorname{Tr}g_\gamma$ is real and bounded by one, it has degree at most $j$ in each variable, and it is evaluated at a grid point by multiplying $L$ matrices. Hence \cref{prop:lgt-block} applies. For (b), let $\Phi_\lambda=D_N(\lambda)^{-1/2}\sum_a\ket{\lambda,a}\ket a$, which is prepared by \cref{cor:cov-pairs}. Since $\langle\Phi_\lambda,(A\otimes I)\,\Phi_\lambda\rangle=\operatorname{Tr}A/D_N(\lambda)$ for every operator $A$ on $V_\lambda$, the operator $(\bra{\Phi_\lambda}\otimes I)\,\mathsf T_\gamma\,(\ket{\Phi_\lambda}\otimes I)$ on the links is the multiplication by $D_N(\lambda)^{-1}\operatorname{Tr}\pi_\lambda(g_\gamma)$. We prepare $\Phi_\lambda$, apply the circuit of \cref{prop:lgt-transport} and unprepare $\Phi_\lambda$, preceded and followed by the test of the labels of \cref{prop:lgt-block}. This is a block-encoding of $\Pi_B\,D_N(\lambda)^{-1}\operatorname{Tr}\pi_\lambda(U_\gamma)\,\Pi_B$ with normalization one, and its real part is obtained from a linear combination with the adjoint circuit.
\end{proof}

Part (a) covers the rectangular loops of improved actions. The same proof applies to products of traces of degree two, such as the plaquette in the adjoint representation, $\tfrac1{N^2-1}(\abs{\operatorname{Tr}U_p}^2-1)$, which therefore only requires the bandlimit $B+1$. Note that the cost is linear in the length of the loop, up to logarithmic factors, whereas the number of its colour assignments is $N^L$. In part (b), the cost is polylogarithmic in the weight, whereas the dimension of the representation is exponential in the number of qubits of $\lambda$, and no entry of $\pi_\lambda$ is computed. The construction of part (a) also applies to the interaction $\operatorname{Re}\operatorname{Tr}(U_x^\dagger U_y)$ of the principal chiral model $H=\kappa\sum_xE_x^2-\beta\sum_{\langle x,y\rangle}\operatorname{Re}\operatorname{Tr}(U_x^\dagger U_y)$, in which the sites carry the group elements and the symmetry is global~\cite{milsted2016rotor}, with the bandlimit $B+1$ on the two sites. For $N=2$ it is the $O(4)$ rotor model. The algorithm of \cref{sec:lgt-sim} applies to this model with the same proof.

%======================================================================
\subsubsection{Simulation}\label{sec:lgt-sim}

We now turn to the time evolution. Two issues remain: the electric field is unbounded, and the cost should be linear in the volume. Both were resolved by Tong et al.~\cite{tong2022provably} for $U(1)$ and $SU(2)$, and their arguments apply to $SU(N)$ once the interactions are implemented. We begin with the cutoff. Let
\[
J_{\mathrm{int}}=\frac N{a_sg_{\mathrm{YM}}^2}+\frac N{2a_s},
\]
which bounds the norm of every term of $H_B$ and of $H_{\mathrm{hop}}$. The interactions change the electric field of a link only slowly: by \cref{lem:products}, a link variable changes $\lambda_1$ by at most one, and every link is contained in at most $2d_s$ terms of the interactions. Consequently, a state that starts below a cutoff $B_0$ stays below a slightly larger cutoff for a long time.

\begin{lemma}[Truncation]\label{lem:lgt-truncation}
Let $\psi$ be a state in which every link satisfies $\lambda_1\le B_0$, and let $t\in\R$ and $\eps\in(0,1)$. If
\[
B\ \ge\ B_0+6\,d_s\,J_{\mathrm{int}}\abs{t}+\ln\frac{\sqrt{\abs{E}}}{\eps},
\]
then $\norm{\ee^{-\ii tH}\psi-\ee^{-\ii tH^{(B)}}\psi}\le\eps\,\norm{\psi}$.
\end{lemma}

A bound of this form is the main technical result of~\cite{tong2022provably}, whose framework applies to every Hamiltonian whose interaction is bounded and changes a quantum number by at most one. For $SU(N)$ with the quantum number $\lambda_1$, these properties hold by \cref{lem:products}. We give a short direct proof in \cref{app:lgt}. Note that the cutoff grows linearly with the time, which affects the cost only through $\log B$.

\begin{theorem}[Simulation of $SU(N)$ lattice gauge theories]\label{thm:lgt-sim}
Let $N\ge2$, and consider the Hamiltonian \eqref{eq:lgt-H} on a cubic lattice with the sites $V$ in a fixed number $d_s$ of spatial dimensions. Let $t>0$, $\eps\in(0,\tfrac1{10})$ and let $B_0\ge0$ be an integer. We assume that the fermions are given in the local encoding of \cref{app:lgt}, with the auxiliary modes in their code space. Then there is a quantum circuit that implements $\ee^{-\ii tH}$ up to an error of $\eps$ on all states in which every link satisfies $\lambda_1\le B_0$, with
\[
\abs{V}\,\bigl(J_{\mathrm{int}}\,t+1\bigr)\cdot\poly(N,\log\Theta)
\quad\text{gates, where}\quad
\Theta=\frac{(B_0+2)\,\abs{V}\,(2+t/a_s)(g_{\mathrm{YM}}+g_{\mathrm{YM}}^{-1})(2+a_s\abs{m_{\mathrm f}})}{\eps},
\]
and with depth $(J_{\mathrm{int}}\,t+1)\cdot\poly(N,\log\Theta)$. The same holds for the pure gauge theory, with $J_{\mathrm{int}}=\tfrac N{a_sg_{\mathrm{YM}}^2}$.
\end{theorem}
The proof is given in \cref{app:lgt}. It follows the algorithm of~\cite[Appendix~E.1]{tong2022provably}: the Hamiltonian is truncated by \cref{lem:lgt-truncation}, its time evolution is decomposed into the evolutions of blocks of side length $O(\log\Theta+\log N)$~\cite{haah2018lattice}, and each block is simulated in the interaction picture~\cite{low2018interaction}. The gauge group only enters through the truncation and through the block-encodings of \cref{cor:lgt-terms}.

Up to logarithmic factors, the cost is linear in the volume and in the time, as in~\cite{tong2022provably}, and it is polynomial in the number of colours. For $N\le3$, circuits in the electric basis with a polylogarithmic dependence on the cutoff are known~\cite{tong2022provably,rhodes2024exponential}. \Cref{thm:lgt-sim} gives circuits for all $N$, with a cost that is polynomial in $N$, and no Clebsch--Gordan coefficients are computed or tabulated. We do not claim that the magnetic basis is the only route to this scaling: in the electric basis, a link variable acts by Clebsch--Gordan transforms with the defining representation and its dual, for which efficient circuits are known for all $N$~\cite{bacon2006schur}. We made no attempt to optimize the polynomial.

The assumption on the initial state can be replaced by a bound on its electric energy. If $\langle\psi,H_E\psi\rangle\le E_0$, then by \eqref{eq:lgt-casimir} the projection of $\psi$ onto the states with $\lambda_1\le B_0$ on every link changes it by at most $\eps$ for $B_0=\ceil{\sqrt{8a_sE_0}/(g_{\mathrm{YM}}\eps)}$. The evolution of $\psi$ is thus obtained from this projection up to an error of $2\eps$, and $B_0$ only enters the cost through its logarithm. Note also that every block of the decomposition is the time evolution of a sum of gauge-invariant terms. The ideal circuit therefore preserves Gauss's law exactly, and the implemented circuit preserves it up to its error.

%======================================================================
\subsubsection{Magnetic observables}\label{sec:lgt-measure}

The identity of \cref{lem:compression} also describes a measurement. In the electric basis, the expectation of a Wilson loop is estimated one loop at a time. On the grid, all functions of the link variables are diagonal, and a single measurement of the links yields unbiased estimates of all polynomials of bounded degree at once.

\begin{proposition}[Magnetic measurements]\label{prop:lgt-measure}
Let $\psi$ be a normalized state of $m$ links with the cutoff $B$, possibly entangled with other registers, and let $k\ge0$. Apply $\mathrm{QFT}^\mu_{SU(N),B+k}$ to every link and measure the grid registers, which yields a group element $g_{x_i}$ for every link. Then for every function $\varphi$ of degree at most $2k$ in each link variable, the expectation of $\varphi(g_{x_1},\dots,g_{x_m})$ is $\langle\psi,M_\varphi\psi\rangle$. For every $\eps\in(0,\tfrac1{10})$, the measurement is implemented with $m\cdot\poly(N,\log(B+k),\log(m/\eps))$ gates, up to total variation distance $\eps$.
\end{proposition}
\begin{proof}
By \eqref{eq:qft-ud-grid}, the outcome $x$ has the probability $\nu_x\norm{\Psi(g_x)}^2$, where $\Psi$ is the wavefunction of $\psi$ on the $m$ links, with values in the remaining registers. The first claim is thus \cref{lem:compression} for the expectation in the state $\psi$. For the second, we use the circuit of \cref{thm:main-ud} with the error $\eps/m$ on every link.
\end{proof}

Here $\langle\psi,M_\varphi\psi\rangle$ is the expectation of the untruncated observable. With $k=1$, the same sample yields unbiased estimates of the traces of all plaquettes, of all Wilson loops in the defining representation that traverse no link more than twice, and of all correlations between two plaquettes. In particular, as a function of the link variables, $H_B$ has degree one in every link and $H_B^2$ has degree two. The value $X$ of $H_B$ on the sample therefore satisfies
\[
\mathbf E\,X=\langle H_B\rangle_\psi\qquad\text{and}\qquad\operatorname{Var}X=\langle H_B^2\rangle_\psi-\langle H_B\rangle_\psi^2 ,
\]
so a single shot estimates the magnetic energy with its quantum variance, as an ideal measurement of $H_B$ would. For the hopping energy of a link $e=(u\to v)$, we measure the link on the grid, apply $\mathsf V_v(g_x)$ to the modes at $v$ and measure $A_e$, which has the correct expectation by \eqref{eq:lgt-hop}. The electric energy is diagonal in the labels and requires no transform.

%======================================================================
\subsubsection{Gauge transformations and Gauss's law}\label{sec:lgt-gauss}

Finally, we consider the gauge symmetry itself. A simulation has to prepare states that satisfy Gauss's law, and errors lead out of them. It is therefore useful to apply gauge transformations~\cite{lamm2020suppressing}, to test Gauss's law, and to measure the \emph{charge} at a site, that is, the representation of $\rho_v$ that a state carries. In the electric basis, the last task appears to require the decomposition of the tensor product of the representations of all links at the site, for which no efficient circuit is known for $N\ge3$ (\cref{rem:multiplicity}). We show that it does not.

We first express a gauge transformation in the electric basis, in terms of the maps $\mathsf D(g)$ of \eqref{eq:lgt-D}. For an outgoing link, $f^\lambda_{ab}(h^{-1}U)=\sum_c\ol{\pi_\lambda(h)_{ca}}\,f^\lambda_{cb}(U)$, and $\ol{\pi_\lambda(h)}=\pi_\lambda(\ol h)$, because the matrices of the generators are real in the standard basis (\cref{lem:standard}). For an incoming link, $f^\lambda_{ab}(Uh)=\sum_c\pi_\lambda(h)_{cb}\,f^\lambda_{ac}(U)$. Hence
\begin{equation}\label{eq:lgt-gauge}
\rho_v(h)=\bigotimes_{e=(v\to w)}\mathsf D^{\mathrm{row}}_e\bigl(\ol h\bigr)\;\otimes\bigotimes_{e'=(u\to v)}\mathsf D^{\mathrm{col}}_{e'}(h)\;\otimes\;\mathsf V_v(h),
\end{equation}
where $\mathsf D^{\mathrm{row}}_e$ and $\mathsf D^{\mathrm{col}}_e$ act on the registers $\ket{\lambda,a}$ and $\ket{\lambda,b}$ of the link $e$. Thus a gauge transformation is one application of \cref{cor:rep} for every link at the site, together with a rotation of the colours.

The charge is measured by \cref{thm:gpe}, applied to the representation $\rho_v$, which acts on the links at $v$ and on its modes. By \eqref{eq:lgt-gauge} and \cref{lem:products}, it has the bandlimit $K_v=\deg(v)\,B+1$, where $\deg(v)$ is the number of links at $v$: every link contributes a matrix coefficient of bandlimit $B$, and the fermions carry the exterior powers of the defining representation, which have the bandlimit one. The weight of the auxiliary register of \cref{thm:gpe} is then the charge.

\begin{corollary}[Gauss's law]\label{cor:gauss}
Let $v$ be a site of a lattice with the cutoff $B$, and let $\eps\in(0,\tfrac1{10})$. Each of the following has a circuit with $\poly(N,\deg(v),\log B,\log(1/\eps))$ gates and error $\eps$.
\begin{enumerate}[label=(\alph*)]
\item The gauge transformation $\rho_v(h)$, for $h$ given by its coordinates \eqref{eq:givens}, either classically or in a register.
\item A block-encoding of the projector $P_v$ onto the states that satisfy Gauss's law at $v$, with normalization $1$, which uses one controlled gauge transformation.
\item The coherent measurement of the charge, $\psi\otimes\ket0\mapsto\sum_\mu P_\mu\psi\otimes\ket\mu$, where $P_\mu$ projects onto the states with the charge $\mu$ at $v$.
\end{enumerate}
\end{corollary}
\begin{proof}
Part (a) is \eqref{eq:lgt-gauge}: we apply \cref{cor:rep} to every link at $v$, and the rotation $\mathsf V_v(h)$, which is implemented as in the proof of \cref{cor:lgt-terms}. The complex conjugate of a group element has the coordinates $(\chi_{ij},-\phi_{ij},-\theta_i)$. In particular, this gives the controlled transformation $C_{\rho_v}$ on a grid register of bandlimit $K_v$. Part (b) is \eqref{eq:gpe-projector}, where $\ket{\sqrt\nu}$ is prepared by the circuit of \cref{thm:main-ud} from the trivial label. For (c), we apply the circuit of $\calI_{\rho_v}$, copy the weight $\mu$ of the auxiliary register, and apply the inverse circuit. After the copy, the state is $\sum_\mu(\ket\mu\bra\mu\otimes I)\,\calI_{\rho_v}\psi\otimes\ket\mu$, and $(\ket\mu\bra\mu\otimes I)\,\calI_{\rho_v}=\calI_{\rho_v}P_\mu$ by \cref{thm:gpe}, so the inverse returns $P_\mu\psi$. The circuit of $\calI_{\rho_v}$ consists of the transform, of $C_{\rho_v}$ and of the inverse transform, which acts on a state in the range of the transform. All errors are therefore forward errors of these modules on valid inputs, as in \cref{lem:compose}(b).
\end{proof}

Measuring the auxiliary register in (c) instead of copying it yields the charge $\mu$ with the probability $\norm{P_\mu\psi}^2$. On the outcome $\mu=0$ it leaves the state $P_v\psi$, which is a test of Gauss's law. Note that the charge is determined without a basis of the multiplicity spaces. This is why the obstruction of \cref{rem:multiplicity} does not arise: a Clebsch--Gordan transform of the links at $v$ would also resolve the multiplicities, on which the charge does not depend. The sectors with $\mu\ne0$ at some sites describe static charges. Moreover, the transformations at different sites commute, since at a common link they act on different patterns, so the projector onto the physical states is the product of the $P_v$.

For $N=2$, the maps $\mathsf D(g)$ are the Wigner matrices. For $N\ge3$, a gauge transformation in the electric basis requires the representation matrices of general highest weights, which are provided by \cref{cor:rep}. Applied with a random $h$, it is the operation required by the method of~\cite{lamm2020suppressing}, which suppresses coherent violations of Gauss's law. A protocol of the form (c) was proposed for $SU(2)$ in~\cite{bradshaw2026approximate}, with a unitary design in place of the grid and without a circuit for the transform over $SU(2)$. \Cref{cor:gauss} provides its three ingredients, the auxiliary state, the controlled gauge transformation and the transform, for all $N$.

\begin{remark}[Scope and open questions]\label{rem:lgt}
\Cref{thm:lgt-sim} concerns the time evolution. The preparation of physically relevant initial states, such as the vacuum at weak coupling, is not addressed by our results. Second, we simulate the full Hilbert space of the links, with $O(N^2\log B)$ qubits per link, and Gauss's law is preserved by the dynamics but not used to reduce the registers. Third, the electric cutoff that is required for a given accuracy grows as the coupling decreases towards the continuum limit. Since the cost only depends on the logarithm of the cutoff, this is no obstacle in principle, but we did not study whether the grid itself is a better computational basis in this regime. Finally, the cost of the transform is polynomial in all parameters for products of unitary groups, which include the gauge group of the Standard Model. For the other compact groups, \cref{thm:lie-fixed} provides a transform whose dependence on the group is not controlled, and an extension of \cref{thm:lgt-sim} would also require circuits for the local operations.
\end{remark}

\subsection{The hidden subgroup problem}\label{sec:hsp}

The quantum Fourier transform over a finite abelian group is the main ingredient of the algorithms for the abelian hidden subgroup problem, and the transforms over non-abelian finite groups were developed largely with the non-abelian problem in mind~\cite{beals1997symmetric,moore2006generic,childs2010algebraic}. It is therefore natural to ask what the transform over the unitary groups contributes to the hidden subgroup problem for these groups. In this section, we answer this question for the simplest example, the group of all rotations about an unknown axis. We show that two Fourier states of this group determine the axis with the best possible accuracy, that the corresponding measurement is efficient, and that measuring the two states one after the other does not suffice (\cref{thm:hsp-axis}). The measurement combines the Clebsch--Gordan transform of \cref{sec:schur} with a covariant measurement of \cref{sec:covariant}. We do not obtain a quantum advantage for a problem that is specified by a function, and we explain at the end of this section where the obstacle lies.

\subsubsection{Fourier states of a hidden subgroup}\label{sec:hsp-sampling}

Let $G\in\{U(d),SU(d)\}$, and let $H\subseteq G$ be a closed subgroup. In the standard approach to the hidden subgroup problem~\cite{childs2010algebraic}, a function that is constant on the cosets $gH$ and takes different values on different cosets is evaluated in superposition, and its value is discarded. For a finite group, this leaves the normalized projection onto the functions that are invariant under multiplication by $H$ from the right~\cite{hallgren2003normal}. We take the analogous state as our starting point. For $h\in G$ let $(R_hF)(g)=F(gh)$, let $P_H=\int_HR_h\,\dd h$ be the projection of $\calB_{G,B}$ onto the functions that are invariant under all $R_h$ with $h\in H$, and let $\rho_H=P_H/\operatorname{Tr}P_H$. Since $f^\lambda_{ab}(gh)=\sum_cD^\lambda_{cb}(h)\,f^\lambda_{ac}(g)$, a translation from the right acts on the column index by $\pi_\lambda(h)$. In the basis of the labels $\ket{\lambda,a,b}$, the state is therefore
\begin{equation}\label{eq:hsp-state}
\mathrm{QFT}_G^\dagger\;\rho_H\;\mathrm{QFT}_G=\frac1Z\sum_\lambda\ket\lambda\bra\lambda\otimes I\otimes\Pi^H_\lambda,\qquad Z=\sum_\lambda D_d(\lambda)\,\dim V_\lambda^H,
\end{equation}
where $\lambda$ runs over the bandlimit, $I$ is the identity on the row index, and $\Pi^H_\lambda$ is the projection onto the space $V_\lambda^H\subseteq V_\lambda$ of the vectors that are fixed by $H$. Thus the inverse of the circuit of \cref{thm:main-ud}, followed by a measurement of $\lambda$, yields a weight with probability $D_d(\lambda)\dim V_\lambda^H/Z$, a row index that carries no information, and a column register that is maximally mixed on $V_\lambda^H$. In the following, a \emph{copy} is a copy of the state $\rho_H$ on the grid register, or equivalently of the state \eqref{eq:hsp-state}.

\subsubsection{The axis of a group of rotations}\label{sec:hsp-axis}

Let $G=SU(2)$ with the bandlimit $B$. Every $g\in SU(2)$ defines a rotation $R(g)\in SO(3)$ of three-dimensional space, and $R(g)=R(g')$ if and only if $g'=\pm g$. For a point $\omega$ of the unit sphere $S^2$, let $T_\omega=\{g:R(g)\,\omega=\omega\}$ be the group of the rotations about the axis $\omega$, which is a conjugate of the diagonal subgroup. In the physics notation of \cref{sec:su2-problem}, it fixes the vector $\ket{j,0}_\omega$ with magnetic number zero along $\omega$ in every representation of integer spin $j$, and it fixes no vector if the spin is a half-integer. By \eqref{eq:hsp-state}, a copy of $\rho_{T_\omega}$ therefore consists of an integer spin $j\le B/2$, which is obtained with probability proportional to $2j+1$, and of the state $\ket{j,0}_\omega$. Note that the distribution of the spin does not depend on the axis, so that all information about the axis is contained in this state. Since $T_\omega=T_{-\omega}$, only the line through $\omega$ can be determined. We measure the error of an estimate $\wh\omega$ by the sine of the angle between the two lines, which is $\abs{\wh\omega\times\omega}$. Since the spins are at most $B/2$, the best accuracy that can be expected is of order $1/B$, which part (d) of the following theorem confirms. We say that an estimate \emph{succeeds} if $\abs{\wh\omega\times\omega}\le C/B$.

\begin{theorem}[Hidden axis]\label{thm:hsp-axis}
Let $C$ be a sufficiently large constant and let $B$ be sufficiently large.
\begin{enumerate}[label=(\alph*)]
\item \emph{Two copies, measured jointly.} There is a joint measurement on two copies of $\rho_{T_\omega}$, with $\poly(\log B)$ gates, that succeeds with probability at least $2/3$ for every axis $\omega$.
\item \emph{One copy.} For a uniformly random axis, every measurement on one copy succeeds with probability $O(C^2/B)$. There is a measurement on one copy with $\poly(\log B)$ gates that succeeds with probability $\Omega(1/B)$ for every axis.
\item \emph{Two copies, measured one after the other.} For a uniformly random axis, every procedure that measures the first copy and then the second, passing only a classical record from the first measurement to the second, succeeds with probability $O(C^2B^{-1/2})$. There is such a procedure with $\poly(\log B)$ gates that succeeds with probability $\Omega(B^{-1/2})$ for every axis.
\item \emph{Accuracy.} For a uniformly random axis and every $s\in(0,1]$, every measurement on two copies achieves $\abs{\wh\omega\times\omega}\le s$ with probability at most $(B+1)^2s^2$.
\end{enumerate}
\end{theorem}

Hence the optimal probabilities of success are of the orders $B^{-1}$, $B^{-1/2}$ and $1$ for one copy, for two copies that are measured one after the other, and for two copies that are measured jointly. In particular, two copies are necessary and sufficient, and a classical record of the first copy cannot replace the copy itself.

The main idea of the measurement of (a) is to keep the two copies coherent across their total spin. We measure the two spins $j\ge k$, which are both of order $B$ with high probability, and couple the two columns by the Clebsch--Gordan transform of \cref{cor:sch-cg}. Since the product $\ket{j,0}_\omega\otimes\ket{k,0}_\omega$ has magnetic number zero along $\omega$, this yields a superposition
\[
\sum_{i=0}^ka_i\,\ket{\ell_i,0}_\omega,\qquad\ell_i=j-k+2i,
\]
with the known coefficients $a_i=\langle j0,k0|\ell_i0\rangle$. If we measured the total spin at this point, we would be left with a single state $\ket{\ell_i,0}_\omega$ and with a label that does not depend on the axis, which is no better than one copy. Instead, we correct the signs of the coefficients and perform the covariant measurement with the template $\sum_\ell\sqrt{2\ell+1}\,\ket{\ell,0}$ (\cref{thm:covariant}). Its outcome is a rotation $\wh g$, and our estimate is the image $\wh\omega=R(\wh g)e_z$ of the axis $e_z$ of the diagonal subgroup. The density of this estimate is the square of a sum of Legendre polynomials of $\wh\omega\cdot\omega$ with positive coefficients, one for each of the $\Theta(B)$ coupled spins, and these add up in the direction of $\omega$. The amplitudes near the two ends of the range of spins can be larger than the others, which would cause a heavy tail of the error. We remove them with a flag qubit that accepts with a probability close to one. Conditioned on acceptance, the mean squared error is $O(B^{-2})$.

For (c), after refining the first measurement to rank one, the posterior density of the axis is the squared modulus of a spherical harmonic of degree $j$. We show that such a function cannot be concentrated on the set of axes for which the second measurement succeeds, using Bernstein's inequality for the Legendre polynomials. The bound is attained as follows. We measure the first copy with the coherent states, which yields a direction $\nu$, prepare a new spin in the coherent state $\ket{j,j}_\nu$, and measure it jointly with the second copy as in (a). The squared overlap of the new spin with the original state, averaged over $\nu$, is of order $(j+1)^{-1/2}$ and hence $\Omega(B^{-1/2})$. The proofs are given in \cref{app:hsp}.

Each ingredient of the measurement of (a) has appeared before. Coupling the Fourier states of two copies by a Clebsch--Gordan transform is the basic step of Kuperberg's sieve for the dihedral groups~\cite{kuperberg2005dihedral}, which keeps the label of the coupled representation, and of Bacon's algorithm for the Heisenberg group~\cite{bacon2008clebsch}, which measures its multiplicity space. For $SU(2)$ there are no multiplicities, and the information lies in the relative phases between the total spins. Superpositions of states of different spins with a common magnetic number were used by Peres and Scudo as indicators of a direction~\cite{peres2001entangled}, and the flag is a filter in the sense of estimation with abstention~\cite{gendra2013abstention}. A related effect is known for the alignment of two reference frames, for which one entangled pair of large spins is of little use and two pairs are not~\cite{chiribella2014gyroscopes}. The transforms of this paper make the measurement efficient: the coupling and the covariant measurement have $\poly(\log B)$ gates, whereas the spins have dimension of order $B$.

\subsubsection{Finite subgroups and hiding functions}\label{sec:hsp-access}

The same measurement finds the axis of a finite cyclic group of rotations whose order is sufficiently large. For $p\ge1$ let $C_{\omega,p}\subset T_\omega$ be the group of all $g$ for which $R(g)$ is a rotation about $\omega$ by a multiple of $2\pi/p$. This group has $2p$ elements and its image in $SO(3)$ has order $p$. It fixes the vectors $\ket{j,m}_\omega$ of integer spin whose magnetic number $m$ is divisible by $p$. For $p>B/2$ only $m=0$ remains, so that $\rho_{C_{\omega,p}}=\rho_{T_\omega}$ at the bandlimit $B$: the axis is found as before, and the order of the group is invisible. For smaller $p$, the column of a copy of spin $j$ contains each magnetic number $m\in p\Z$ with $\abs{m}\le j$ with the same probability. These can be seen by measuring the copy with the coherent states, that is, with the covariant measurement whose template is a multiple of the highest vector $\ket{j,j}$. For the state $\ket{j,m}_\omega$, its outcome is a direction $\nu\in S^2$ for which $(1+\nu\cdot\omega)/2$ has the Beta distribution with the parameters $j+m+1$ and $j-m+1$, so that $(j+1)\,\nu\cdot\omega$ has the mean $m$ and a variance of at most $(j+1)/2$. For $p\gg\sqrt B$, the points $(j+1)\,\nu$ therefore concentrate near the planes $\{x:\omega\cdot x\in p\Z\}$. This is the analogue of the fact that, for a finite abelian group, Fourier sampling yields the characters that are trivial on the hidden subgroup.

\Cref{thm:hsp-axis} counts copies of the state $\rho_{T_\omega}$ and not queries to a function. For a finite group, one query to a function that hides the subgroup yields one copy. For a continuous group this is not the case. Suppose that a function assigns the same name to $x$ and $y$ if and only if $xT_\omega=yT_\omega$, that is, if and only if the rotation $R(y^{-1}x)$ fixes $\omega$. For $x\ne\pm y$ this rotation is not the identity and fixes exactly one line. Hence for every finite set of points of $SU(2)$, such as the grid, and for all but finitely many lines, no two points $x\ne\pm y$ of the set lie in the same coset. If the names carry no further information, the function then takes the same value on $x$ and $-x$ and different values otherwise, for each of these axes, and no algorithm that queries it on this set, classical or quantum, can distinguish between them. In particular, evaluating such a function on the grid in superposition and discarding its value does not yield the state $\rho_{T_\omega}$. A function with such names from which the Fourier states can be prepared therefore has to assign them at a finite resolution, so that nearby cosets receive the same name, and the complexity of the problem then depends on how this is done. We do not pursue this here. We therefore do not claim a quantum advantage, and we leave open whether there is a natural way to hide a subgroup of a unitary group by a function for which the transform yields a superpolynomial speedup. More generally, it would be very interesting to find a natural problem with such a speedup for which the transform over a continuous non-abelian group is the essential step. Natural places to look are systems whose configuration space is a group or a sphere, such as rotors and nonlinear sigma models~\cite{harrow2026qsht,herman2026riemannian}, and systems of many bosons in few modes, for which the cost of the Howe transform is polylogarithmic in the number of bosons (\cref{thm:schur}).

\section{Beyond unitary groups}\label{sec:discussion}

We have constructed quantum Fourier transforms over the unitary groups, with a cost that is polynomial in the dimension and polylogarithmic in the bandlimit and in the inverse error, together with several transforms that are derived from them. The construction has three ingredients. First, the group is embedded into a vector space, in which the eigenstates of harmonic oscillators form a basis that is cheap to prepare (\cref{sec:su2}). Second, the representations are reached by resets along root subgroups, so that the QFT over $SU(2)$ is the only nonabelian primitive (\cref{sec:schur}). Third, the vectors of a representation are labelled by patterns of integers, which record the highest weights along the chain $U(1)\subset\dots\subset U(d)$. They determine a vector because the restriction from $U(k)$ to $U(k-1)$ is free of multiplicities. The third ingredient is tied to this chain. In this section, we replace it by a geometric construction and obtain an efficient quantum Fourier transform over every compact Lie group (\cref{sec:lie}). We then turn to homogeneous spaces (\cref{sec:homogeneous}).

\subsection{Compact Lie groups}\label{sec:lie}

Let $G$ be a compact Lie group, for example an orthogonal, a symplectic or an exceptional group. Its irreducible representations $\pi_\lambda$ are labelled by vectors of integers, which for a simply connected simple group are the coefficients $\lambda_i\ge0$ of the highest weight in the fundamental weights. A bandlimit $B\ge1$ bounds the absolute values of these integers, and we write $\calH_{G,B}$ for the span of the labels $\ket{\lambda,a,b}$ within the bandlimit, where $a$ and $b$ range over a basis of the representation of dimension $d_\lambda$. The conventions for general groups, which may be disconnected, are given in \cref{app:compact-lie}.

\begin{theorem}[Quantum Fourier transforms over compact Lie groups]\label{thm:lie-fixed}
Let $G$ be a compact Lie group. There are orthonormal bases $(e_{\lambda,a})_a$ of its irreducible representations with the following properties. For every bandlimit $B\ge1$, there is a grid of $O(B^{\dim G})$ points $g_x\in G$ with weights $\nu_x>0$ that is an exact quadrature for the functions of bandlimit $B$, so that
\[
\mathrm{QFT}^\mu_{G,B}\ket{\lambda,a,b}=\sum_x\sqrt{\nu_x\,d_\lambda}\;\bra{e_{\lambda,a}}\pi_\lambda(g_x)\ket{e_{\lambda,b}}\ket x
\]
is an isometry on $\calH_{G,B}$. For every $\eps\in(0,\tfrac1{10})$, there is a quantum circuit $U$ over a fixed universal gate set, with $\poly(\log B,\log(1/\eps))$ gates and qubits, such that
\[
\norm{U\bigl(\psi\otimes\ket0\bigr)-\bigl(\mathrm{QFT}^\mu_{G,B}\,\psi\bigr)\otimes\ket0}\le\eps\,\norm{\psi}\qquad\text{for all }\psi\in\calH_{G,B}\otimes\calR,
\]
where $\ket0$ denotes the work register and $\calR$ is an arbitrary reference system. The circuit is generated by a classical algorithm in time $\poly(\log B,\log(1/\eps))$, and $U^\dagger$ implements the adjoint of $\mathrm{QFT}^\mu_{G,B}$ on its range with the same error. The bases do not depend on $B$ and $\eps$.
\end{theorem}

Here the group is fixed, and the polynomial depends on it, including its degree. In contrast to \cref{thm:main-ud}, the theorem does not control the cost in terms of the dimension of the group. Moreover, the bases are not given in advance. They are constructed together with the circuit, and the construction involves finitely many choices for each group, of which we only prove that they exist. For the unitary groups, \cref{thm:main-ud} is therefore the stronger statement. 
The proof is given in \cref{app:compact-lie}. In contrast to the rest of the paper, it uses the structure theory of compact Lie groups and the geometry of holomorphic line bundles on flag manifolds, which we do not develop here. The appendix begins with a list of what is needed and corresponding references. In the remainder of this subsection, we explain the three ideas of the proof and illustrate them for $SU(2)$, where the sections are polynomials in one variable.

\emph{One column.} Two parts of the construction for the unitary groups carry over to every root system. First, the reset of \cref{sec:sch-resets} works along every positive root: the computation with the Casimir operator in the proof of \cref{thm:sch-reset} shows that a reset along a uniformly random positive root contracts the deficit by a factor of at most $1-1/n_+$, where $n_+$ is the number of positive roots (\cref{lem:lie-reset}). We apply the resets to functions on the group, on which the group acts by right translations. They bring every matrix coefficient arbitrarily close to the column of the highest vector $v_\lambda$, and they record the original column in a history that does not depend on the row. Second, the Givens coordinates \eqref{eq:givens} have an analogue for every root system, in which the Haar measure is a product measure and the matrix coefficient of the highest vector is a product function~\cite{lu1999coordinates,caine2017noncompact} (\cref{lem:lie-chart}). These coordinates provide the grid, which is built from one grid of $SU(2)$ for every positive root and from cyclic grids for the maximal torus. Together, the two parts reduce the transform to a single task: to construct an orthonormal basis of the \emph{highest column} of every representation, that is, of the functions $\bra e\pi_\lambda(g)\ket{v_\lambda}$, together with a circuit that prepares a basis function from its index.

\emph{What replaces a pattern.} For the unitary groups, the indices are the patterns, and the Howe transform prepares their vectors. For the symplectic and the exceptional groups, the restrictions along the natural chains of subgroups have multiplicities, so that the highest weights along a chain do not determine a vector. Bases that are labelled by patterns are known for the classical groups~\cite{molev2006gelfandtsetlin}, but we do not know how to prepare their vectors. We instead construct a basis geometrically, together with a circuit that prepares its vectors from integer indices. For $SU(2)$, the highest column of the spin $N/2$ consists of the polynomials of degree at most $N$ in a coordinate $z$ of the projective line. Such a polynomial is the sum of its terms of degree less than $M$ and of $z^M$ times a polynomial of degree at most $N-M$. For a general group, the projective line becomes the flag manifold $F$, on which the highest column is the space $\calH_F(\lambda)$ of the holomorphic sections of a line bundle by the Borel--Weil theorem, and the point $z=0$ becomes a hypersurface $D$, the zero set of a section $s$. In the direction normal to $D$, the sections behave as the states of a harmonic oscillator, whose occupation number takes the role of the exponent of $z$. Splitting off the occupations below $M$ gives
\begin{equation}\label{eq:lie-split-intro}
\calH_X(\lambda)\ \cong\ \calH_X(\lambda-M\varpi)\ \oplus\ \bigoplus_{j=0}^{M-1}\calH_D(\lambda-j\varpi),
\end{equation}
where $X$ is the flag manifold or a submanifold that was cut out by earlier steps, and $\varpi$ is the sum of the fundamental weights with the largest coefficients in $\lambda$. The first summand lowers the weight, and the others lower the dimension of the manifold. We take $M$ to be a fixed fraction of the largest coefficient, or the distance to the next coefficient if this is smaller, which happens in a bounded number of steps. Then $O(\log B)$ steps lead to spaces of bounded dimension. The sizes of the summands are known: the restriction of the sections to $D$ is onto, and its kernel consists of the multiples of $s$, so that
\begin{equation}\label{eq:lie-count-intro}
\sum_{j=0}^{k-1}\dim\calH_D(\lambda-j\varpi)=\dim\calH_X(\lambda)-\dim\calH_X(\lambda-k\varpi)\qquad\text{for }k\le M,
\end{equation}
and by induction the right-hand side is a combination of values of Weyl's dimension formula. A bisection thus locates an index among the summands, and the sequence of the summands along the recursion, together with an index in the final space, is the label of a basis vector.

\emph{A well-conditioned step.} The count alone does not yield a circuit. The natural map from the first summand of \eqref{eq:lie-split-intro} to the left-hand side multiplies by $s^M$, but its smallest singular value can be exponentially small: already on the projective line, the squared norm of $z^j$ in the degree $N$ is $\binom Nj^{-1}$. Instead, we shift the normalized modes of the oscillator near $D$, and transport the rest of the section away from $D$ by a flow. The resulting map is bounded, and it retains a constant fraction of the norm of every holomorphic section, even after the projection onto the holomorphic sections of the summands (\cref{prop:lie-split}). The main estimate is that the restriction to $D$ is close to the coefficient of the vacuum of the oscillator (\cref{lem:lie-restriction}). It follows from a bound on the gradients of the holomorphic sections. Together with a spectral gap above the holomorphic sections, which is provided by the Casimir operator that also controls the reset, it shows that the restriction is onto and that the gap passes from $X$ to $D$. Finally, all spaces in \eqref{eq:lie-split-intro} are stored in a single register that holds functions on the group. This is possible because the restriction of a holomorphic section to a submanifold is a local average, and because the projector onto the highest column is an average of right translations whose total weight is bounded independently of $\lambda$ (\cref{lem:lie-reset}). On this register, the split is composed with the restriction to $X$ and with the adjoints of the restrictions to the manifolds of the summands, and the polar part of the composition \eqref{eq:lie-Z} is the unitary of the step. A step is therefore implemented and normalized without calling the circuits of the smaller spaces, so that the costs of the steps add along the recursion.

For a disconnected group, we combine the transform over the identity component with Fourier transforms over finite groups, which account for the components, and with changes of basis (\cref{sec:lie-components}). For groups that are not compact, the representations form continuous families and are in general of infinite dimension, so already the notion of a bandlimit requires new ideas.

\subsection{Homogeneous spaces}\label{sec:homogeneous}

Beyond groups, it is natural to ask for efficient quantum Fourier transforms on homogeneous spaces. For a compact Lie group $G$ and a closed subgroup $H\subseteq G$, the Peter--Weyl theorem and Frobenius reciprocity give
\[
L^2(G/H)\cong\widehat{\bigoplus}_{\lambda}\;V_\lambda^*\otimes V_\lambda^H,
\]
where the sum is over the irreducible representations of $G$, and $V_\lambda^H$ denotes the subspace of the vectors of $V_\lambda$ that are invariant under $H$. Indeed, a translation from the left acts on the row index of a matrix coefficient by the dual representation, and a translation from the right acts on its column index by $\pi_\lambda$. The functions on $G/H$ are thus the matrix coefficients whose column is invariant under $H$. Given a transform over $G$, the task is to label and to prepare an orthonormal basis of the invariant columns, and the transform then yields the harmonics as functions on the grid of the group. For the subgroups of the chain, such as $U(d-1)\subset U(d)$, the invariant vectors are vectors of the standard basis, and \cref{thm:main-ud} already yields the harmonics of $U(d)/U(d-1)=S^{2d-1}$ and, for the representations with $\sum_i\lambda_i=0$, of the complex projective spaces. The same holds for two further families. For the manifold $U(d)/U(d-p)$ of the orthonormal frames of $p$ vectors, the invariant columns are spanned by the patterns whose row of length $d-p$ vanishes. For the manifold $U(d)/U(1)^d$ of the full flags of $\C^d$, they are spanned by the patterns of weight zero.

The question is particularly appealing for the compact symmetric spaces, for which the invariant subspaces have a dimension of at most one. The most familiar examples are the spheres $S^r=SO(r+1)/SO(r)$, for which \cref{cor:spheres} gives an efficient transform in every dimension, without a transform over $SO(r+1)$. The quaternionic projective spaces are obtained in the same way. The proof of \cref{cor:spheres} applies to every split of the coordinates into two blocks of even dimension, so the coordinates of the sphere $S^{4m-1}$ of unit vectors in $\mathbb H^m$ can be split into $m$ blocks of four. On each block, the harmonics of degree $n$ are the matrix coefficients of the spin $n/2$ of the unit quaternions $SU(2)$, and the right multiplication of all coordinates by a unit quaternion acts on their column indices. Coupling the $m$ column indices to the total spin zero by \cref{cor:sch-cg}, with the intermediate spins of the coupling as labels, therefore yields the harmonics on $\mathbb H\mathrm P^{m-1}$, as functions on the grid of the sphere. For the Grassmannians, the invariant vector is a superposition of patterns, which has to be prepared.

More broadly, the spherical functions of the compact symmetric spaces are multivariate orthogonal polynomials, namely Jack and Heckman--Opdam polynomials for special values of their parameters. It would be interesting to obtain efficient transforms for these polynomials with arbitrary parameters, in the same way in which \cref{thm:opt-real} extends the Jacobi transform from integer to real parameters. Such transforms would diagonalize interacting integrable systems such as the Calogero--Sutherland models.

\bibliographystyle{alpha}
{\small\bibliography{references}}

\appendix
\addtocontents{toc}{\protect\setcounter{tocdepth}{1}}

%======================================================================
\section{Elementary operations}\label{app:elementary}
In this appendix, we construct the elementary operations listed at the end of \cref{sec:su2-eraser} on cell codes, in the sense of \cref{def:module}: amplitude amplification (\cref{app:amplification}), the preparation of log-concave states (\cref{app:logconcave}), Fourier transforms on the circle and on the line (\cref{app:fourier}), and changes of coordinates (\cref{app:coordinates}).

\subsection{Amplitude amplification}\label{app:amplification}

Several modules of our construction succeed only with a constant amplitude: the rejection steps in the state preparations of \cref{app:logconcave}, the changes of coordinates of \cref{app:coordinates}, the Fourier bridge of \cref{sec:bridge}, and the final step of our circuits. Such a module is turned into a clean implementation by amplitude amplification~\cite{brassard2002amplitudeamplification}. Note that we do not amplify a single state, but the entire successful block of a unitary, so that the procedure acts correctly on all valid inputs at once~\cite{gilyen2019qsvt}. We use two forms, which we prove directly and whose errors are linear in the error of the block. The first is a single round of amplification for the amplitude $\tfrac12$, which is exact.

\begin{lemma}[A single round]\label{lem:amplify-one}
Let $U$ be a unitary, let $P$ and $R$ be projectors, and let $X=RUP$ and $\wt U=-U(I-2P)\,U^\dagger(I-2R)\,U$. Then
\[
\wt UP=2X+U\bigl(P-4X^\dagger X\bigr).
\]
Consequently, if $Q$ is an isometry from $\ran P$ into $\ran R$, that is, $Q^\dagger Q=P$ and $RQ=Q$, and if $\norm{X-\tfrac12Q}\le\xi$, then $\norm{\wt UP-Q}\le6\xi+4\xi^2$.
\end{lemma}
\begin{proof}
We have $(I-2R)\,UP=UP-2X$ and $PU^\dagger X=X^\dagger X$, and therefore
\[
U(I-2P)\,U^\dagger\bigl(UP-2X\bigr)=U(I-2P)\bigl(P-2U^\dagger X\bigr)=-UP-2X+4UX^\dagger X,
\]
which is the first claim. For the second claim, let $E=X-\tfrac12Q$. Then $2X-Q=2E$ and $P-4X^\dagger X=-2(Q^\dagger E+E^\dagger Q)-4E^\dagger E$, and the norms of these two operators are at most $2\xi$ and $4\xi+4\xi^2$.
\end{proof}

Here $P$ projects onto the valid inputs with an empty work register and $R$ onto success, so that $\wt UP$ is the amplified circuit on the valid inputs. Note that the two reflections only test the formats of registers. If the successful block of a module is a known multiple $c'>\tfrac12$ of an isometry, we first attenuate it to the amplitude $\tfrac12$ by a rotation of a flag qubit. In a state preparation, the successful block maps $\ket0$ to $\tfrac12v$ for a vector $v$ that is close to a unit vector, and the lemma applies with the isometry that maps $\ket0$ to $v/\norm{v}$ and with $\xi=\tfrac12\abs{\norm{v}-1}$.

The second form applies if the amplitude is not known. Let $X=V\abs{X}$ with $\abs{X}=(X^\dagger X)^{1/2}$ be the polar decomposition of the block. If $X$ is injective on $\ran P$, then $V$ is an isometry from $\ran P$ into $\ran R$.

\begin{lemma}[Normalization]\label{lem:normalize}
Let $U$, $P$, $R$ and $X=RUP$ be as in \cref{lem:amplify-one}, and suppose that $X^\dagger X\ge c^2P$ for some $c\in(0,1]$. Then for every $\eta\in(0,1)$ there is a circuit $W$ on the same space and $t=O(\log(1/c)+\log\log(1/\eta))$ further qubits, which consists of $3^t$ applications of $U$ and $U^\dagger$ and of $O(3^t)$ reflections and gates on single qubits, such that
\[
\norm{W\bigl(\psi\otimes\ket0\bigr)-V\psi\otimes\ket0}\le\eta\,\norm{\psi}\qquad\text{for all }\psi\in\ran P .
\]
\end{lemma}
\begin{proof}
We append a qubit and let $G$ be a gate on this qubit with $\bra0G\ket0=\tfrac12$. For the unitary $U'=U\otimes G$ and the projectors $P'=P\otimes\ket0\bra0$ and $R'=R\otimes\ket0\bra0$, the block is $R'U'P'=\tfrac12X\otimes\ket0\bra0$. By \cref{lem:amplify-one}, the circuit $\wt U'$ satisfies $\wt U'P'=X\otimes\ket0\bra0+U'\bigl((P-X^\dagger X)\otimes\ket0\bra0\bigr)$, and its block is therefore
\[
R'\,\wt U'P'=\tfrac12X\bigl(3P-X^\dagger X\bigr)\otimes\ket0\bra0 .
\]
Thus one step replaces the block $X=V\abs{X}$ by $V\phi(\abs{X})$ with $\phi(\sigma)=\tfrac12\sigma(3-\sigma^2)$, at the cost of three applications of $U$ and $U^\dagger$ and of one qubit. The function $\phi$ is increasing on $[0,1]$ with $\phi(1)=1$, it satisfies $\phi(\sigma)\ge\tfrac{11}8\sigma$ for $\sigma\le\tfrac12$, and it maps $1-e$ to $1-\tfrac12e^2(3-e)$. We iterate this step $t$ times, each time with the circuit of the previous step in place of $U$. After $O(\log(1/c))$ steps, all singular values of the block on $\ran P$ are at least $\tfrac12$, and after $k$ further steps they are at least $1-e_k$ with $\tfrac32e_k\le(\tfrac34)^{2^k}$. We choose $k=O(\log\log(1/\eta))$ such that $e_k\le\eta^2/2$, and let $W$ denote the resulting circuit. For a unit vector $\psi\in\ran P$, the component of $W(\psi\otimes\ket0)$ in the successful sector is $V\phi^t(\abs{X})\psi\otimes\ket0$. Hence $\operatorname{Re}\langle V\psi\otimes\ket0,W(\psi\otimes\ket0)\rangle=\langle\psi,\phi^t(\abs{X})\psi\rangle\ge1-\eta^2/2$, which gives the claim.
\end{proof}

We use \cref{lem:normalize} for state preparations that are controlled on a label $j$, where $P$ projects onto the states $\ket j\ket0$ and the block maps $\ket j\ket0$ to $\ket j\otimes a_j$ with $c\le\norm{a_j}\le1$. In this case $V$ maps $\ket j\ket0$ to $\ket j\otimes a_j/\norm{a_j}$. The circuit $W$ thus prepares the normalized vectors without computing their norms, with a number of applications of $U$ that is polynomial in $1/c$ and $\log(1/\eta)$. Moreover, an error of $\xi$ in the vectors $a_j$ changes the normalized vectors by at most $2\xi/c$.

\subsection{Coherent preparation of log-concave amplitudes}\label{app:logconcave}

We prepare the one-dimensional states that occur in our construction, namely the radial states $\gamma_p$, the hypergeometric loader and the Gaussians. A standard approach to preparing a state $\sum_x\sqrt{p(x)}\ket x$ is to compute partial sums of $p$ and to prepare the state one bit at a time~\cite{grover2002creatingsuperpositions}. This is not directly possible here, because we do not have efficient access to these partial sums, for example for the hypergeometric distribution. Instead, we use that all of the above states are square roots of \emph{log-concave} distributions, for which rejection sampling is particularly simple~\cite{devroye1986nonuniform}. Such a distribution lies below an envelope that is constant on dyadic intervals around its mode, and whose mass is larger only by a constant factor. We prepare the envelope bit by bit and correct it by coherent rejection sampling~\cite{ozols2013quantumrejection}.

\begin{lemma}[Log-concave preparation]\label{lem:logconcave}
Let $\eta\in(0,\tfrac1{10})$, and let $p=q\,g$ be a positive function on $n$ consecutive integers with $\abs{\sum_xp(x)-1}\le\eta$, where $\log q$ is concave and $\tfrac34\le g\le1$, and where both factors may depend on parameters held in registers. Suppose that $\log q$ and $g$ can be evaluated to $t$ bits in time polynomial in $t$, in $\log n$ and in the bit lengths of the parameters. Then there is a circuit that prepares the normalized state $v/\norm{v}$ for $v=\sum_x\sqrt{p(x)}\,\ket x$ with clean error $4\eta$, and whose output is within $5\eta$ of $v$. Its cost is polynomial in $\log n$, in the bit lengths of the parameters and in $\log(1/\eta)$.
\end{lemma}
\begin{proof}
Let $\Lambda=\log q$ and $A=\ee^{1/32}$. We first locate the mode. The differences $\Lambda(x+1)-\Lambda(x)$ are nonincreasing in $x$. A bisection on their signs, evaluated to within $1/(32n)$, therefore yields a point $m$ such that the difference at $m$ is at most $1/(32n)$ and the difference at $m-1$ is at least $-1/(32n)$, where a condition is omitted if its difference is not defined. Summing the differences shows that
\begin{equation}\label{eq:logconcave-mode}
q(x)\le A\,q(y)\qquad\text{whenever $y$ lies between $m$ and $x$.}
\end{equation}
Next, we construct the envelope. The point $m$ forms a block by itself, and on each side of $m$ the points at the distances $2^i\le\abs{x-m}<2^{i+1}$ form a block for every $i\ge0$. For a block $I$, let $x_I$ denote its point that is closest to $m$. We let $r=q$ at $m$ and at its neighbours $m\pm1$, where they exist, and $r=A\,q(x_I)$ on every other block $I$. Then $p\le q\le r$ by \eqref{eq:logconcave-mode}. To bound the mass $R=\sum_xr(x)$ of the envelope, we compare the block of the distances $[2^i,2^{i+1})$ with $i\ge1$ to the points $y$ on the same side at the distances $2^{i-1}<\abs{y-m}\le2^i$. There are $2^{i-1}$ such points, which lie between $m$ and $x_I$, so that $q(y)\ge q(x_I)/A$ by \eqref{eq:logconcave-mode}, whereas the block has at most $2^i$ points. The mass of $r$ on the block is therefore at most $2A^2$ times the mass of $q$ on these points. For different blocks, these sets of points are disjoint, and hence
\[
R\le2A^2\sum_xq(x)\le\tfrac83A^2\sum_xp(x)<3.2 .
\]

Since $r$ is constant on at most $2\ceil{\log_2n}+3$ blocks, its sums over intervals are computed from as many values of $q$, so the proposal state $\sum_x\sqrt{r(x)/R}\,\ket x$ is prepared one bit at a time~\cite{grover2002creatingsuperpositions}. We then rotate a flag qubit such that the proposal is accepted at the point $x$ with the amplitude $\tfrac12\sqrt{R\,p(x)/r(x)}\le1$. The successful block of the resulting circuit maps $\ket0$ to $\tfrac12v$ with
\[
v=\sum_x\sqrt{p(x)}\,\ket x,
\]
which is the desired state. Since $\abs{\norm{v}-1}\le\eta$, a single round of amplification (\cref{lem:amplify-one}) removes the flag and prepares a state within $3\eta+\eta^2$ of $v/\norm{v}$, and hence within $4.1\eta$ of $v$. Finally, we uncompute $m$ and the auxiliary arithmetic. All quantities are evaluated through their logarithms. For an interval, we compute the logarithms of the sums of $r$ over its intersections with the blocks, subtract their maximum before exponentiating, and add it back after taking the logarithm of the sum. The conditional probabilities and the acceptance amplitudes are then obtained by subtracting logarithms. With $O(\log(n/\eta))$ fractional bits, and with a number of further bits that is polynomial in the bit lengths of the parameters, the arithmetic and the rotations add an error of at most $\eta/2$. The circuit is block diagonal in the parameters, so the same bound holds if they are held in registers.
\end{proof}

The circuit only evaluates the logarithm of the distribution at single points, and never sums over its support. Moreover, neither the mode nor the height of the distribution has to be known. Note that the normalization enters through the amplitude of the acceptance, which is the reason for the assumption on $\sum_xp(x)$.

For a log-concave probability density $p$ on an interval, we apply \cref{lem:logconcave} to its samples. Let $h$ be the height of $p$, let $x_j$ denote the midpoints of a mesh of width $\tau$ on a window that carries all but $\eta^2$ of the mass, and let $v=\sum_j\sqrt{\tau\,p(x_j)}\,\ket j$. The numbers $\tau\,p(x_j)$ are positive and log-concave in $j$. Since the total variation of the unimodal function $p$ is at most $2h$, their sum differs from the mass of the window by at most $2h\tau$, and the inequality $(\sqrt a-\sqrt b)^2\le\abs{a-b}$ gives $\norm{J_\tau v-\sqrt p}^2\le2h\tau+\eta^2$. For $\tau\le\eta^2/(2h)$, the lemma with $2\eta^2$ in place of $\eta$ thus prepares the state $\sqrt p$ on the cell code $J_\tau$ with a clean error of at most $10\eta^2+\sqrt2\,\eta\le3\eta$. We now verify the assumptions for the states of our construction.

The radial states satisfy $\gamma_p(\rho)^2=\tfrac2{p!}\rho^{2p+1}\ee^{-\rho^2}$, whose logarithm $(2p+1)\log\rho-\rho^2-\log(p!/2)$ is concave. The mode is $\sqrt{p+1/2}$, and by Stirling's formula the height is bounded by an absolute constant. Since the second derivative of the logarithm is at most $-2$, the density at the distance $u$ from the mode is at most the height times $\ee^{-u^2}$. A common grid of extent $\sqrt{B+2}+O(\sqrt{\log(1/\eta)})$ thus covers all $p\le B+1$. For later use, we record the two bounds
\begin{equation}\label{eq:radial-bounds}
\int_0^a\gamma_p(\rho)^2\dd\rho\le a^2\quad\text{for }0<a\le1,
\qquad
\int_0^\infty\rho^2\,\gamma_p(\rho)^2\dd\rho=p+1,
\end{equation}
which follow from the substitution $t=\rho^2$. The hypergeometric loader $P_{nrs}$ of \eqref{eq:loader} is a log-concave probability distribution on at most $n+1$ consecutive integers (\cref{sec:su2-loader}), and $\log P_{nrs}(k)$ is a signed sum of nine log-factorials. The Gaussian vacua $\phi_0$ are covered directly.

All of the above require the log-factorial $\log k!=\log\Gamma(k+1)$ to $t$ bits. For arguments $x\ge t$, we use Stirling's series, whose remainder on the positive real axis is bounded by the first omitted term~\cite{dlmf5}. Taking the first omitted term to be the one with Bernoulli number $B_{2t}$ gives an error at most $4(2t-2)!/((2\pi)^{2t}x^{2t-1})\le 2^{-t}$ for $t\ge1$. For $x<t$, we first shift the argument by the recurrence $\log\Gamma(x)=\log\Gamma(x+t)-\sum_{i=0}^{t-1}\log(x+i)$~\cite{johansson2021arbitraryprecisiongamma}. This takes a number of operations that is polynomial in $t$ and $\log(k+2)$.

\subsection{Fourier transforms on grids}\label{app:fourier}

We show that the ordinary quantum Fourier transform, combined with suitable diagonal phases, implements the Fourier transform on the circle and on the line with respect to cell codes. The two cases are of different difficulty. On the circle, the transform maps a frequency label to a Fourier mode, and the only error stems from representing this mode by a piecewise constant function. On the line, both sides are continuous, and we additionally have to control the truncation in position and in momentum.

We begin with the circle. Partition $\T$ into $N_c=2^m$ cells of width $h=2\pi/N_c$ with midpoints $\alpha_j=h(j+\tfrac12)$, and let $J_h$ denote the associated cell code. Let $e_p(\alpha)=\ee^{\ii p\alpha}/\sqrt{2\pi}$ denote the Fourier modes, and let
\[
v_p=N_c^{-1/2}\sum_{j=0}^{N_c-1}\ee^{\ii p\alpha_j}\ket j
\]
denote their samples at the midpoints. The map $F_{N_c}\colon\ket p\mapsto v_p$, defined on a range of $N_c$ consecutive frequencies, is the quantum Fourier transform on $m$ qubits preceded by the diagonal phase $\ee^{\ii ph/2}$.

\begin{lemma}[Circle grid]\label{lem:circle}
For distinct integers $p,p'$ in a range of length less than $N_c$, the errors $J_hv_p-e_p$ and $J_hv_{p'}-e_{p'}$ are orthogonal, and $\norm{J_hv_p-e_p}\le\abs{p}h/(2\sqrt3)$. Consequently, $F_{N_c}$ implements the map $\ket p\mapsto e_p$ on the frequencies $\abs{p}\le K$ with clean error at most $Kh/(2\sqrt3)$, for every $K<N_c/2$, including on superpositions of frequencies that are entangled with other registers.
\end{lemma}
\begin{proof}
Let $\sinc(x)=\sin(x)/x$. The inner product of the normalized indicator function $J_h\ket j$ of a cell with the mode $e_{p'}$ is $N_c^{-1/2}\sinc(p'h/2)\,\ee^{\ii p'\alpha_j}$. Hence
\[
\langle J_hv_p,e_{p'}\rangle=\sinc(p'h/2)\cdot\frac1{N_c}\sum_j\ee^{\ii(p'-p)\alpha_j}=\delta_{pp'}\,\sinc(ph/2),
\]
since $\abs{p-p'}<N_c$. Similarly, $\langle J_hv_p,J_hv_{p'}\rangle=\delta_{pp'}$. Together with the orthonormality of the Fourier modes, this shows that the errors are orthogonal and that $\norm{J_hv_p-e_p}^2=2(1-\sinc(ph/2))\le(ph)^2/12$. For a superposition $\sum_pc_p\ket p$, where the coefficients $c_p$ may take values in an auxiliary Hilbert space, the orthogonality of the errors gives $\norm{\sum_pc_p(J_hv_p-e_p)}^2=\sum_p\norm{c_p}^2\norm{J_hv_p-e_p}^2$, which proves the last claim.
\end{proof}

We now turn to the line, where we approximate the Fourier transform
\[
\calF f(k)=(2\pi)^{-1/2}\int\ee^{-\ii kt}f(t)\dd t .
\]
Take $N_F=2^m$ source cells of width $\tau$, centered at the origin, with midpoints $x_j=\tau(j+\tfrac12)$, and target cells of width $h'=2\pi/(N_F\tau)$ with midpoints $k_q=h'(q+\tfrac12)$, where $j,q\in\{-N_F/2,\dots,N_F/2-1\}$. The target cells cover the interval $[-\pi/\tau,\pi/\tau]$ of momenta. The centered discrete Fourier transform
\[
D_{qj}=N_F^{-1/2}\,\ee^{-\ii k_qx_j}
\]
is unitary, and it equals the inverse of the quantum Fourier transform on $m$ qubits up to diagonal phases on both sides. To see how $D$ is related to $\calF$, let $G=P_\tau f$ denote the piecewise constant approximation of $f$. Integrating over each source cell gives the exact identity
\begin{equation}\label{eq:line-identity}
\sqrt{h'}\,(\calF G)(k_q)=\sinc(\tau k_q/2)\,\bigl(DJ_\tau^\dagger f\bigr)_q .
\end{equation}
In other words, the discrete transform of the encoded state yields the samples of $\calF G$ at the target midpoints, up to a factor that is close to one at small momenta. The following lemma quantifies the resulting error.

\begin{lemma}[Line grid]\label{lem:line}
Let $f$ be a function on the line such that $f$, $f'$ and the function $xf$ are square-integrable. Then
\[
\norm{J_{h'}DJ_\tau^\dagger f-\calF f}\le C\bigl(\tau\norm{f'}+h'\norm{xf}\bigr)
\]
for an absolute constant $C$. The same holds for functions $f$ with values in a Hilbert space.
\end{lemma}
\begin{proof}
Let $u=DJ_\tau^\dagger f$, and write $a=\tau\norm{f'}$ and $b=h'\norm{xf}$. Let $I=[-\pi/\tau,\pi/\tau]$ denote the interval of the target cells, and let $m$ be the function on $I$ that is equal to $\sinc(\tau k_q/2)$ on the target cell $q$, so that $\tfrac2\pi\le m\le1$. We compare $J_{h'}u$ with $\calF f$ in three steps.

First, by \eqref{eq:line-identity} the function $m\,J_{h'}u$ takes the value of $\calF G$ at the midpoint of each target cell. It therefore differs from $\calF G$ on $I$ by at most $h'\norm{(\calF G)'}=h'\norm{xG}$ in norm. Now $G$ is the average of $f$ over each source cell, on which $x$ varies by at most $\tau$, and hence $\norm{xG}\le\norm{xf}+\tau\norm{f}$.

Second, the source cells cover the interval $\abs{x}\le\pi/h'$, so that $\norm{G-f}\le(a+b)/\pi$ by \eqref{eq:poincare}. Moreover, $1-\sinc(x)\le\abs{x}$ gives $1-m(k)\le\tau(\abs{k}+h')$ on $I$, and hence $\norm{(1-m)\,\calF f}\le a+\tau h'\norm{f}$. Dividing by $m$, we obtain on the interval $I$
\[
\norm{J_{h'}u-\calF f}_{L^2(I)}\le\tfrac\pi2\Bigl(\norm{m\,J_{h'}u-\calF G}_{L^2(I)}+\norm{G-f}+\norm{(1-m)\,\calF f}\Bigr)\le\tfrac\pi2\bigl(2a+2b+2\tau h'\norm{f}\bigr).
\]

Third, outside of $I$ the function $J_{h'}u$ vanishes, and $\norm{\bbone_{\abs{k}>\pi/\tau}\,\calF f}\le a/\pi$. It remains to bound the mixed term. Integration by parts gives $\norm{f}^2=-2\operatorname{Re}\langle xf,f'\rangle\le2\norm{xf}\norm{f'}$, so that $\tau h'\norm{f}^2\le2ab\le\tfrac12(a+b)^2$. Since $\tau h'=2\pi/N_F\le\pi$, we obtain $\tau h'\norm{f}\le2(a+b)$, which proves the claim.
\end{proof}

Note that the two norms on the right-hand side are the two terms of the energy of the harmonic oscillator. For the states of our construction, both are bounded by \eqref{eq:energy}, so that neither a cutoff in position nor a cutoff in momentum is required. For a function with $\norm{f'}\le F_1\norm{f}$ and $\norm{xf}\le F_1\norm{f}$, the error is at most $\eta\norm{f}$ if both meshes are at most $\eta/(2CF_1)$. In particular, we may choose $\tau=h'=(2\pi/N_F)^{1/2}$, so that the transform returns a grid of the same mesh.

\subsection{Changes of coordinates}\label{app:coordinates}

We implement a change of coordinates on cell codes. By design, every change of coordinates in our constructions for the unitary groups is a map of the plane, so we first restrict to this case. Let $F\colon x\mapsto y$ be a diffeomorphism between regions of $\R^2$. The associated unitary change of variables is
\[
(\calT_Ff)(y)=\mathfrak g(y)^{1/2}\,f\bigl(F^{-1}(y)\bigr),\qquad\mathfrak g=\abs{\det DF^{-1}},
\]
which includes the square root of the Jacobian. Differentiating this expression shows that
\begin{equation}\label{eq:derivative-propagation}
\norm{\nabla\calT_F f}\le\norm{DF^{-1}}_\infty\norm{\nabla f}+\tfrac{1}{2}\norm{\nabla\log\mathfrak g}_\infty\norm{f},
\end{equation}
so derivative bounds on the reference states are propagated from one coordinate system to the next.

On finite registers, $\calT_F$ has to map a superposition of source cells to a superposition of target cells. The difficulty is that the image of a source cell is a curved region which is not a union of target cells. The main idea is to treat each source cell separately: controlled on the address $j$ of a source cell, we prepare the image of this cell on a finer target grid, and afterwards we erase $j$, which is possible because a target point determines the source cell it came from. To prepare the image of a cell, we approximate $F$ on the cell by its linearization. Let the source cells $C_j$ be squares of side $h$ with centers $x_j$, and let $A_j=DF(x_j)$. For $x$ in the doubled square of side $2h$ around $x_j$ and $y=F(x)$ we assume
\begin{equation}\label{eq:resampling-hyp}
\norm{A_j^{-1}(DF(x)-A_j)}_{\infty\to\infty}\le\tfrac{1}{8},
\qquad
\sigma_{\min}(A_j)\ge s_*,
\qquad
\abs{\nabla\log\mathfrak g(y)}\le L_*,
\end{equation}
that is, $F$ is nearly affine on each cell, does not contract by more than $s_*$, and has a slowly varying Jacobian. We assume that the target grid covers the images of the retained source cells together with the proposals of the proof below. We also assume that $F$, $F^{-1}$, $DF$ and $\mathfrak g$ can be evaluated to $t$ bits in time polynomial in $t$ and in the bit lengths of their arguments. Finally, the map $F$ may depend on a parameter that is held in a register, such as the angle of a rotation. In this case, we assume \eqref{eq:resampling-hyp} for every value of the parameter.

\begin{lemma}[Coordinate resampling]\label{lem:resampling}
Assume \eqref{eq:resampling-hyp} for all retained source cells, and let the mesh $\tau$ of the target grid satisfy $\tau\le s_*h/80$ and $L_*\tau\le1$. Then there is a circuit $\wh U$ such that
\[
\norm{J_\tau\wh U\bigl(c\otimes\ket0\bigr)-\calT_FJ_h\,c\otimes\ket0}\le\eta_F\,\norm{c},\qquad
\eta_F=C\biggl(\sqrt{\frac{\tau}{s_*h}}+L_*\tau\biggr),
\]
for all states $c$ on the retained source cells and an absolute constant $C$. The cost is polynomial in the bit lengths of the coordinate ranges, of the parameters of $F$, and of $h^{-1}$, $\tau^{-1}$, $s_*^{-1}$ and $L_*$. If $F$ depends on a parameter that is held in a register, the same bound holds for superpositions over this register.
\end{lemma}
\begin{proof}
The image of a single source cell under $\calT_F$ is the function $h^{-1}\,\mathfrak g^{1/2}\,\bbone_{F(C_j)}$. We prepare it by rejection sampling from a uniform proposal. Let $b=F(x_j)$, and let $A_j=LO$ with a lower triangular matrix $L$ with positive diagonal and an orthogonal matrix $O$, which are obtained by orthogonalizing the rows of $A_j$. The singular values of $L$ are those of $A_j$, and hence $L_{11},L_{22}\ge s_*$. Integrating \eqref{eq:resampling-hyp} along the segment from $x_j$ to a point $x\in C_j$ gives $\norm{A_j^{-1}(F(x)-b)}_\infty\le\tfrac{9}{16}h$. The vector $z=L^{-1}(y-b)=O\,A_j^{-1}(y-b)$ therefore satisfies $\abs{z_1},\abs{z_2}\le\tfrac{9\sqrt2}{16}h<0.8\,h$ for all $y\in F(C_j)$. In coordinates, this states that
\[
\abs{y_1-b_1}<0.8\,hL_{11}\qquad\text{and}\qquad\abs{y_2-b_2-L_{21}z_1}<0.8\,hL_{22},\qquad z_1=(y_1-b_1)/L_{11} .
\]
Accordingly, we choose integers $N_1,N_2$ with $1.65\,hL_{ii}\le N_i\tau\le1.7\,hL_{ii}$, for example by rounding $1.675\,hL_{ii}/\tau$ to within one unit, since $\tau\le s_*h/80$. Retaining the address $j$, we prepare the uniform superposition over $N_1$ consecutive target cells of the first coordinate, centered at $b_1$ up to rounding. Controlled on the first coordinate, we then prepare the uniform superposition over $N_2$ consecutive target cells of the second coordinate, centered at $b_2+L_{21}z_1$ up to rounding, where $z_1$ is evaluated at the midpoint of the cell. Since the half-widths $N_i\tau/2$ exceed $0.8\,hL_{ii}$ by at least $2\tau$, the proposal contains all target midpoints that lie in $F(C_j)$. Moreover, every point of the proposal has the amplitude $(N_1N_2)^{-1/2}$, and $N_1N_2\,\tau^2\le2.89\,h^2\abs{\det A_j}$.

The inverse $F^{-1}$ can only be evaluated at points whose preimage lies in the doubled square. Before evaluating it at a proposed midpoint $y_p$, we therefore test the number $\norm{A_j^{-1}(y_p-b)}_\infty$. We keep the midpoint if this number is at most $9h/16$ and reject it if it is at least $3h/4$, where either decision is allowed in between, so that the test tolerates rounding. By the bound above, all midpoints in $F(C_j)$ are kept. For every midpoint that is kept, the map $x\mapsto x+A_j^{-1}(y_p-F(x))$ is a contraction with the constant $\tfrac18$ in the maximum norm on the doubled square by \eqref{eq:resampling-hyp}. It moves $x_j$ by less than $3h/4$, so it maps the doubled square into the square of side $7h/4$ around $x_j$, and its fixed point is a preimage of $y_p$ in the doubled square.

For these midpoints we compute $F^{-1}(y_p)$ up to an error of $\tau/s_*$, and we say that $j$ \emph{owns} the point if the computed preimage lies in $C_j$ at a distance of more than $3\tau/s_*$ from the boundary of $C_j$, in the maximum norm. The true preimage then has a distance of more than $2\tau/s_*$ from the boundary. By \eqref{eq:resampling-hyp}, we have $\norm{F(x)-F(x')}_2\ge\tfrac78s_*\norm{x-x'}_\infty$ on the doubled square. Hence the image of the square of side $4\tau/s_*$ around the preimage, which lies in $C_j$, contains the disc of radius $\tau$ around $y_p$, and with it the entire target cell of $y_p$. Thus every owned target cell lies in $F(C_j)$. Conversely, if a point $x\in C_j$ has a distance of more than $5\tau/s_*$ from the boundary, then the midpoint of the target cell that contains $F(x)$ has a preimage within $\tau/s_*$ of $x$ and is owned by $j$. The owned target cells therefore cover the image of $C_j$ up to the image of a strip of width $5\tau/s_*$ along its boundary.

If $j$ owns the point $y_p$, we accept it with the amplitude $\tfrac12\bigl(N_1N_2\,\tau^2\,\mathfrak g(y_p)/h^2\bigr)^{1/2}$. This is at most one, because $\mathfrak g\,\abs{\det A_j}\le(8/7)^2$ on $F(C_j)$ and $2.89\cdot(8/7)^2<4$. The successful block maps $\ket j$ to $\tfrac12\ket j\otimes v_j$, where $v_j$ is the vector with the amplitudes $(\tau/h)\,\mathfrak g(y_p)^{1/2}$ on the target midpoints owned by $j$. The vectors $v_j$ have disjoint supports.

We now bound the error of a single cell, $e_j=J_\tau v_j-\calT_FJ_h\ket j$. This function is supported in $F(C_j)$. On an owned target cell it is equal to $h^{-1}\bigl(\mathfrak g(y_p)^{1/2}-\mathfrak g(y)^{1/2}\bigr)$, and $\mathfrak g^{1/2}$ differs from its value at the midpoint by a relative error of at most $L_*\tau$. On the rest of $F(C_j)$ it is equal to $-\calT_FJ_h\ket j$, whose squared norm there is the fraction of the area of $C_j$ that lies in the strip, which is at most $20\,\tau/(s_*h)$. Hence
\[
\norm{e_j}\le5\,\sqrt{\frac{\tau}{s_*h}}+L_*\tau ,
\]
and $\abs{\norm{v_j}-1}\le\norm{e_j}$. We may assume that the right-hand side is at most $\tfrac12$, since otherwise the claim holds trivially for a sufficiently large constant $C$. The successful block is therefore within $\tfrac12\max_j\norm{e_j}$ of one half of the isometry $Q$ that maps $\ket j$ to $\ket j\otimes v_j/\norm{v_j}$, since the vectors $v_j$ are orthogonal. By \cref{lem:amplify-one}, a single round of amplification implements $Q$ up to an error of $4\max_j\norm{e_j}$, uniformly in $j$. Finally, we recompute the owner of the target address: we evaluate $F^{-1}(y_p)$ up to an error of $\tau/s_*$ from the target address and the parameters alone, which determines the source cell by the margin of the owned points. We use the address of the source cell to clear the register $j$, and uncompute it. Note that this computation cannot use the test above, which depends on $j$. It is run for a fixed number of steps on every target address, and its output is arbitrary on the addresses that are not owned, which only occur in the part of the state that is covered by the error of the amplification.

For a superposition $c=\sum_jc_j\ket j$, after clearing $j$ the ideal output $J_\tau\sum_jc_j\,v_j/\norm{v_j}$ differs from $\calT_FJ_hc$ by the sum of the functions $c_j\bigl(e_j+(\norm{v_j}^{-1}-1)\,J_\tau v_j\bigr)$. These functions are supported in the disjoint sets $F(C_j)$ and have norms of at most $2\norm{c_j}\norm{e_j}$, so their sum has a norm of at most $2\max_j\norm{e_j}\,\norm{c}$. Together with the error of the amplification, this proves the claim, where we choose the precision of the arithmetic and of the rotations such that their errors are smaller than $\eta_F$. If $F$ depends on a parameter held in a register, the centers $F(x_j)$, the matrices $A_j$ and the owners are computed from this register. The circuit is then block diagonal in the parameter, so the bound holds for superpositions.
\end{proof}

\begin{remark}[Fixed dimension]\label{rem:resampling-k}
\Cref{lem:resampling} extends to maps $F$ between regions of $\R^k$ for every fixed $k$, with the same proof and with constants that depend on $k$. We use this in \cref{app:compact-lie}. The source cells are cubes of side $h$, the hypotheses \eqref{eq:resampling-hyp} are assumed on the doubled cubes, and $\tau\le c_k\,s_*h$ for a small constant $c_k$. With $A_j=LO$ as before, we have $L_{ii}\ge s_*$, and the vector $z=L^{-1}(y-b)$ satisfies $\abs{z_i}\le\tfrac{9\sqrt k}{16}h$ for all $y\in F(C_j)$. The proposal prepares the coordinates $y_1,\dots,y_k$ one after the other, each uniformly over $N_i$ consecutive target cells that are centered at $b_i+\sum_{l<i}L_{il}z_l$ up to rounding, where $\tfrac76\sqrt k\,hL_{ii}\le N_i\tau\le1.2\sqrt k\,hL_{ii}$. It contains all target midpoints in $F(C_j)$, and $\prod_iN_i\,\tau^k\le(1.2\sqrt k)^k\,h^k\abs{\det A_j}$. The test before evaluating $F^{-1}$ is unchanged. In the ownership test, the tolerance of the inverse and the margins at the boundary are multiplied by $\sqrt k$, since a target cell has the diameter $\sqrt k\,\tau$. An owned point is accepted with the amplitude $a_k\bigl(\prod_iN_i\,\tau^k\,\mathfrak g(y_p)/h^k\bigr)^{1/2}$, where $a_k=(1.2\sqrt k\cdot\tfrac87)^{-k/2}$, which is at most one because $\mathfrak g\,\abs{\det A_j}\le(8/7)^k$. As before, we may assume $\max_j\norm{e_j}\le\tfrac12$. The block has orthogonal columns of norms $a_k\norm{v_j}\ge a_k/2$, so \cref{lem:normalize} implements its polar part $Q$ before we clear $j$. The resulting error is $\eta_F=C_k\bigl(\sqrt{\tau/(s_*h)}+L_*\tau\bigr)$.
\end{remark}

Note that the target mesh $\tau$ has to be finer than the source mesh by a factor of order $\eta_F^2$. A long sequence of changes of coordinates would therefore require finer and finer grids. To avoid this, we return to a coarser mesh after each change of coordinates. Let $J_h$ and $J_\tau$ be cell codes on the same region such that the cells of $J_\tau$ are obtained from those of $J_h$ by repeatedly halving the mesh in each coordinate. The address of a fine cell then consists of the address of a coarse cell and a number of further qubits, and we write $H$ for the Hadamard gates on these further qubits.

\begin{lemma}[Refinement and coarsening]\label{lem:coarsen}
Let $P_h=J_hJ_h^\dagger$.
\begin{enumerate}[label=(\alph*)]
\item For every state $c$ on the coarse grid, $J_\tau H(c\otimes\ket0)=J_hc$.
\item For every function $f$, we have $\norm{H\,J_\tau^\dagger f-J_h^\dagger f\otimes\ket0}\le\norm{(I-P_h)f}$.
\end{enumerate}
\end{lemma}
\begin{proof}
The gates $H$ map $\ket0$ to the uniform superposition over the fine cells that subdivide a given coarse cell, and the cell code of this superposition is the normalized indicator function of the coarse cell. This proves (a), which states that $R=H(\,\cdot\otimes\ket0)$ is an isometry with $J_\tau R=J_h$. For (b), note that the component of $H\,J_\tau^\dagger f$ on which the further qubits are zero is $R^\dagger J_\tau^\dagger f\otimes\ket0=J_h^\dagger f\otimes\ket0$. The squared norm of the remainder is therefore $\norm{J_\tau^\dagger f}^2-\norm{J_h^\dagger f}^2=\norm{(P_\tau-P_h)f}^2\le\norm{(I-P_h)f}^2$, where we used that $P_h\le P_\tau$.
\end{proof}

Thus refinement is exact, and coarsening implements the identity map from the code $J_\tau$ to the code $J_h$ with a clean error of at most $2\norm{(I-P_h)f}$, where the further qubits serve as the work register. By \eqref{eq:poincare}, this error is controlled by the derivatives of $f$. Following \cref{lem:resampling} by a coarsening step, we can thus implement a change of coordinates between two codes of comparable mesh, and \eqref{eq:derivative-propagation} bounds the loss of the coarsening in terms of the derivatives of the reference state before the change of coordinates. This allows us to apply an arbitrary number of changes of coordinates on registers of a fixed size, with errors that add up by \cref{lem:compose}.

It remains to verify the hypotheses \eqref{eq:resampling-hyp} for the maps of our constructions. For the unitary groups, there are only two, and the maps of \cref{app:compact-lie} are discussed there. The first is an orthogonal change of coordinates in the plane, fixed as in \cref{lem:pairing} or controlled by a register. In this case $\mathfrak g=1$, $s_*=1$ and $L_*=0$. The second is the planar polar map $(\rho,\alpha)\mapsto\rho\,\ee^{\ii\alpha}$ and its inverse, which is used for the vortices in \cref{sec:su2-encoder} and for all three stages of $\calT_{\mathrm{pol}}$ in \cref{sec:su2-loader}, including the map $(\rho_z,\rho_w)\mapsto(R,\chi)$. Its Jacobian is $\mathfrak g=1/\rho$ in the direction from polar to Cartesian coordinates, and on an annulus $\rho_0\le\rho\le R_0$ all quantities in \eqref{eq:resampling-hyp} are polynomially bounded in $R_0$ and $1/\rho_0$, provided that $h$ is a sufficiently small polynomial in $\rho_0/R_0$. The periodicity of the angle causes no difficulty: cells that cross the seam of the angular coordinate are lifted locally to an interval, and the result is wrapped modulo $2\pi$.

%======================================================================
\section{Finite implementation for \texorpdfstring{$SU(2)$}{SU(2)}}\label{app:finite}
In this appendix, we complete the proofs of \cref{sec:finite}. We first record how clean errors compose and list the elementary operations (\cref{app:finite-codes}). We then implement the encoder (\cref{sec:finite-encoder}) and the continuum synthesis of \cref{thm:continuum} (\cref{sec:finite-synthesis}) on finite registers, convert the resulting wavefunction into samples on the grid (\cref{sec:bridge}), and assemble the complete circuit (\cref{app:finite-proofs}).

\subsection{Clean errors and the elementary operations}\label{app:finite-codes}

Clean errors add under composition, and a clean implementation can be run backwards on its image.

\begin{lemma}[Composition and inverse]\label{lem:compose}
Suppose that $U_1$ implements $\Phi_1$ on $\calX_0$ with clean error $\eta_1$ and output code $J_1$.
\begin{enumerate}[label=(\alph*)]
\item If $U_2$ implements $\Phi_2$ on $\Phi_1\calX_0$ with input code $J_1$ and clean error $\eta_2$, using a separate work register, then $U_2U_1$ implements $\Phi_2\Phi_1$ on $\calX_0$ with clean error $\eta_1+\eta_2$.
\item For all $f\in\calX_0\otimes\calR$, we have $\norm{U_1^\dagger\bigl(J_1^\dagger\Phi_1f\otimes\ket0\bigr)-J_{\mathrm{in}}^\dagger f\otimes\ket0}\le\eta_1\norm{f}$.
\end{enumerate}
\end{lemma}
\begin{proof}
Let $a=U_1(J_{\mathrm{in}}^\dagger f\otimes\ket0)$. Since $J_1^\dagger J_1=I$, we have
\[
\norm{a-J_1^\dagger\Phi_1f\otimes\ket0}=\norm{J_1^\dagger(J_1a-\Phi_1f\otimes\ket0)}\le\eta_1\norm{f}.
\]
Part (b) follows from the unitarity of $U_1$, and part (a) from the unitarity of $U_2$ and the triangle inequality.
\end{proof}

Note that part (b) compares states of finite registers. The embedded state $J_{\mathrm{in}}J_{\mathrm{in}}^\dagger f$ additionally differs from $f$ by the loss of the projection onto the input code, which the forward error only bounds by $\sqrt{2\eta_1}\,\norm{f}$. For this reason, we state all inverses in the form of part (b).

All of our estimates are operator-norm estimates. In particular, if a module is controlled on a finite register and has error at most $\eta$ for each value of the control, then its error on superpositions is at most $\eta$ as well, because the module is block diagonal in the control. The elementary operations listed at the end of \cref{sec:su2-eraser} have the following clean implementations on cell codes. \Cref{lem:logconcave} prepares the square root of a log-concave distribution with clean error $\eta$, using only evaluations of the logarithm of its density. \Cref{lem:circle,lem:line} show that the ordinary quantum Fourier transform with suitable phases implements the Fourier transform on the circle and on the line. \Cref{lem:resampling} implements a change of coordinates, including the square root of its Jacobian, on regions where the map and its inverse have polynomially bounded derivatives. Classical functions of register contents, such as coordinates, thresholds and rotation angles, are computed reversibly to polynomially many bits, and compiling the resulting rotations over a fixed universal gate set~\cite{dawson2006solovaykitaev} adds an operator error that is counted towards the clean error of the module.

\subsection{The finite encoder}\label{sec:finite-encoder}

We now implement the encoder $\calG$ on finite registers. The loader produces only tables with $\abs{\mathbf m}\le B$ and each threshold satisfies $K\le B$ (\cref{thm:continuum}). By \cref{lem:reflection}, accuracy on these tables suffices even for the threshold reflections. Let $\eta>0$ be an error allowance per module. We first prove the energy bound of \cref{sec:complete}. Consider the encoder applied to a superposition of tables with $\abs{\mathbf m}\le B$. The four input vortices form a state on $\R^8$ in the spectral subspace $-\Delta+\abs{X}^2\le2B+8$, since the vortex $\Phi_p$ is an eigenstate of the planar oscillator $-\Delta+\abs{z}^2$ with eigenvalue $2p+2$. The orthogonal changes of coordinates and the Fourier transforms of single coordinates in \cref{lem:pairing} commute with $-\Delta+\abs{X}^2$, and removing a Gaussian vacuum lowers this operator by one. Hence every state $f$ at a Cartesian stage of the encoder satisfies
\begin{equation}\label{eq:energy}
\norm{\nabla f}^2+\norm{\abs{X}f}^2\le(2B+8)\norm{f}^2,\qquad\norm{\bbone_{\abs{X}>R_0}f}\le\frac{\sqrt{2B+8}}{R_0}\,\norm{f}.
\end{equation}
The singular points of the polar coordinates require one more estimate. For a function $f$ of a coordinate $t$ with values in a Hilbert space, integrating $\partial_t\norm{f(t)}^2=2\operatorname{Re}\langle f,\partial_tf\rangle$ gives $\sup_t\norm{f(t)}^2\le2\norm{f}\norm{\partial_tf}$. Hence a slab $\abs{t}<a$, and therefore any disc $\abs{z}<a$ in a coordinate plane, carries at most the mass $4a\sqrt{2B+8}\,\norm{f}^2$.

\begin{proposition}[Finite encoder]\label{prop:finite-encoder}
There exist a unitary circuit $\wh\calG$ with $\poly(\log B,\log(1/\eta))$ gates and a product code $J=J_R\otimes J_H$, consisting of a radial code $J_R$ and an angular code $J_H$ on $\Omega_H$, such that
\[
\norm{(J\otimes I)\,\wh\calG\bigl(c\otimes\ket0\bigr)-\calG\,c\otimes\ket0}\le\eta\,\norm{c}\qquad\text{for all }c\in\operatorname{span}\{\ket{\mathbf m}:\abs{\mathbf m}\le B\},
\]
where $\ket0$ denotes the private work register of $\wh\calG$. All extents and reciprocal meshes are polynomial in $B$ and $1/\eta$, and within these bounds $J_H$ may be any sufficiently fine uniform grid with a power-of-two number of cells in each of $\chi,\theta,\varphi$.
\end{proposition}
\begin{proof}
The encoder is a fixed sequence of modules. By \cref{lem:compose}, it suffices to implement each of them with clean error $c\eta$ on its reference states, for a small constant $c$.
\begin{enumerate}[label=(\arabic*)]
\item \emph{Sign and vortices.} We apply the sign $(-1)^{m_{21}}$ exactly. In each of the four planes, we prepare $\gamma_p$ controlled on $p\le B$ (\cref{lem:logconcave}), apply the circle transform (\cref{lem:circle}) on $N_c\ge C(B+1)/\eta$ cells, and change from polar to Cartesian coordinates (\cref{lem:resampling}) on the region $\rho\ge\rho_0=c\eta$. By \eqref{eq:radial-bounds}, the excluded disc has norm at most $\rho_0$. In polar coordinates the reference states are superpositions of $\gamma_p(\rho)\,\ee^{\ii p\alpha}/\sqrt{2\pi}$, and since $\partial_\rho\gamma_p=((p+\tfrac12)/\rho-\rho)\gamma_p$, their derivatives are bounded by $C(B+1)/\rho_0$ on the retained region. This bound is uniform on superpositions because the angular modes are orthogonal.
\item \emph{Pairing.} We apply the orthogonal changes of coordinates and the one-dimensional Fourier transforms of the two pairings (\cref{lem:pairing}), which are implemented by \cref{lem:resampling,lem:line}, using the cutoff $R_0=C\sqrt{B+1}/\eta$ and the bounds \eqref{eq:energy}. The inverse $W^\dagger$ in each pairing is implemented in the forward direction, by the inverse orthogonal map and the Fourier transform with the opposite sign, to which \cref{lem:line} applies in the same way. We then unprepare the four Gaussian vacua, which is possible by \cref{lem:compose}(b).
\item \emph{Polar maps.} We change $z$ and $w$ to planar polar coordinates and then $(\rho_z,\rho_w)$ to $(R,\chi)$, on the region $\rho_z,\rho_w\ge a$ and $\abs{X}\le R_0$ with $a=c\eta^2/\sqrt{B+1}$. By the slab bound and \eqref{eq:energy}, the excluded region has norm $O(\eta)$. Each of the three maps is a planar polar map on an annulus with radii between $a$ and $R_0$, on which all Jacobians and derivatives are polynomially bounded. By \eqref{eq:derivative-propagation}, the reference states then have polynomially bounded derivatives in each new coordinate system.
\end{enumerate}
The excluded regions are routed to a flagged branch and are accounted for as error. A cell is excluded if its center lies within a margin of an excluded region that covers the doubled cell, as \cref{lem:resampling} requires. On the cells away from these regions, the projection losses are bounded by \eqref{eq:poincare}, applied to the exact wavefunctions. For sufficiently fine meshes, the remaining cells lie in slightly larger neighbourhoods of the excluded regions, and their contribution is bounded by the norm of the wavefunction there, which is still $O(\eta)$ by the bounds above.

It remains to choose the grids, which have to be compatible: \cref{lem:line} relates the meshes of its two grids, \cref{lem:resampling} requires square source cells, and \cref{lem:coarsen} requires nested cells. Let $\Delta=2\pi/2^q$ be the largest of the prescribed meshes of the angles $\chi$, $\theta$ and $\varphi$. We use the mesh $\Delta$ for all polar coordinates, that is, for all angles and all radii, so that $\chi$ has $2^{q-2}$ cells and the circle transforms of step (1) act on $N_c=2^q$ cells, and we refine the angles to the prescribed grids at the end by \cref{lem:coarsen}(a). For all Cartesian coordinates, we use $N_F$ cells of the mesh $h=(2\pi/N_F)^{1/2}$, which is preserved by the Fourier transforms of \cref{lem:line}. The extents of the radii and the extent $\pi/h$ of the Cartesian coordinates are at least $4R_0$. Since only radii up to $R_0$ are retained, this leaves room for the proposals of \cref{lem:resampling}. Every change of coordinates thus has square source cells, and we choose $\Delta$ and $h$ so small that \eqref{eq:resampling-hyp} holds. For the target grid of a change of coordinates, we take a refinement of the desired grid by repeated halving that satisfies the conditions of \cref{lem:resampling} for the error $c\eta$, and return to the desired grid by \cref{lem:coarsen}(b). Since the number of modules is fixed, all extents and reciprocal meshes are polynomial in $B$ and $1/\eta$.
\end{proof}

The third polar map is the reason for working with the latitude $\chi$ rather than with $x=\cos2\chi$: every change of coordinates in the encoder is either a planar orthogonal map or a planar polar map.

\subsection{The finite continuum synthesis}\label{sec:finite-synthesis}

We now implement the continuum synthesis of \cref{thm:continuum} on finite registers. Throughout, we write $F_B$ for the restriction of $\mathrm{QFT}_{SU(2)}$ to $\calH_B$. Fix the code $J=J_R\otimes J_H$ of \cref{prop:finite-encoder}, and let
\[
T_h=J_H^\dagger F_B ,
\]
which maps a label to the code of its Fourier basis function, that is, to the vector of the averages of this function over the cells of the angular grid. As explained in \cref{sec:complete}, the finite circuit follows the codes of the ideal states: every module maps the code of its ideal input to the code of its ideal output, up to its clean error. Note that $T_h$ is a contraction, and that we do not need to know how close it is to an isometry. In particular, the analysis of this section uses no regularity of the bandlimited functions at the poles.

The angular code is compatible with the parity: since the angular grids have an even number of cells, the antipodal map $\calP$ permutes the cells of $J_H$. Let $\wh\calP$ denote this permutation, so that $\wh\calP J_H^\dagger=J_H^\dagger\calP$ and therefore
\begin{equation}\label{eq:parity-exact}
\wh\calP\,T_h\ket{n,r,s}=(-1)^nT_h\ket{n,r,s}\qquad\text{exactly}.
\end{equation}

We now turn to the threshold reflections. Their accuracy on states of large occupation number rests on the following lemma.

\begin{lemma}[Reflections on codes]\label{lem:reflection}
Let $G$ be an isometry into a continuous register, let $\wh G$ be an isometry from the same space into a finite register, and let $J$ be a code with $\norm{J\wh G-G}\le\eta$. Then
\[
\norm{(2\wh G\wh G^\dagger-I)\,J^\dagger-J^\dagger\,(2GG^\dagger-I)}\le4\eta .
\]
\end{lemma}
\begin{proof}
Since $J^\dagger J=I$, we have $\wh G\wh G^\dagger J^\dagger-J^\dagger GG^\dagger=\wh G\,(J\wh G-G)^\dagger+J^\dagger(J\wh G-G)\,G^\dagger$, and both terms have norm at most $\eta$.
\end{proof}

Note that the estimate holds on the entire continuous register, although $\wh G$ is only compared with $G$ on their common domain: the reflection about the image of $\wh G$ maps the code of every wavefunction to the code of its reflection about the image of $G$. We apply the lemma to the encoder restricted to the tables with $\abs{\mathbf m}\le K$. For $K\le B$, let $\calM_K=\operatorname{span}\{\ket{\mathbf m}:\abs{\mathbf m}\le K\}$, and define two isometries on $\calM_K$ by $G_K\ket{\mathbf m}=\calG\ket{\mathbf m}\otimes\ket0$ and $\wh G_K\ket{\mathbf m}=\wh\calG(\ket{\mathbf m}\otimes\ket0)$, where $\ket0$ is the private work register of $\wh\calG$. We regard this register as a part of both the continuous and the finite register, on which the code acts as the identity, so that \cref{prop:finite-encoder} gives $\norm{(J\otimes I)\,\wh G_K-G_K}\le\eta$. On states with zero private work, $2G_KG_K^\dagger-I$ acts as the reflection $\calR_K$ of \eqref{eq:reflection}, and $2\wh G_K\wh G_K^\dagger-I$ is the compiled reflection
\[
\wh\calR_K=\wh\calG\,(2P^{\mathrm{in}}_K-I)\,\wh\calG^\dagger ,
\]
where $P^{\mathrm{in}}_K$ tests both that $\abs{\mathbf m}\le K$ and that the private work register of $\wh\calG$ is zero. With these conventions, and with $J$ and $\calR_K$ standing for $J\otimes I$ and $2G_KG_K^\dagger-I$, \cref{lem:reflection} gives
\begin{equation}\label{eq:projected-reflection}
\norm{\wh\calR_K\,J^\dagger-J^\dagger\,\calR_K}\le4\eta .
\end{equation}

Let $\wh\Gamma$ prepare $\gamma_p$ on the radial code $J_R$, controlled on $p\le B+1$, with clean error $\eta$ (\cref{lem:logconcave}). For a threshold $K\le B$, the finite comparator $\wh\calC_K$ consists of three steps: apply $\wh\Gamma$ with $p=K+1$, apply a Hadamard test of $\wh\calR_K$ in which only the middle phase is controlled, and apply $\wh\Gamma^\dagger$.

\begin{lemma}[Finite comparator]\label{lem:finite-comparator}
Let $K\le B$, and let $\phi$ be a state of the target qubit and of $\calH_B\otimes\calR$ that is a combination of labels with $n\equiv K\pmod2$. Let $\phi'$ denote the state that is obtained from $\phi$ by flipping the target qubit in the components of degree $n>K$. Then
\[
\wh\calC_K\bigl((I\otimes T_h)\,\phi\otimes\ket0\bigr)=(I\otimes T_h)\,\phi'\otimes\ket0
\]
up to an error of at most $6\eta\norm{\phi}$. The same holds when $K$ is held in a register.
\end{lemma}
\begin{proof}
Let $\norm{\phi}=1$, and let $\wh\gamma=\wh\Gamma_{K+1}\ket0$ denote the state of the radial register and of the work register of $\wh\Gamma$ after the first step. The clean error of $\wh\Gamma$ gives $\norm{\wh\gamma-J_R^\dagger\gamma_{K+1}\otimes\ket0}\le\eta$ (\cref{lem:compose}). Since $T_h$ is a contraction, the state after the first step is thus within $\eta$ of $J_R^\dagger\gamma_{K+1}\otimes(I\otimes T_h)\,\phi$, which is the code of the unit vector $X=\gamma_{K+1}\otimes(I\otimes F_B)\,\phi$. The Hadamard test applies the reflection controlled on the target qubit, between two Hadamard gates. By \eqref{eq:projected-reflection}, the Hadamard test of $\wh\calR_K$ therefore maps the code of $X$ to the code of the Hadamard test of $\calR_K$ applied to $X$, up to an error of $4\eta$. By \cref{lem:threshold}, the latter state is $\gamma_{K+1}\otimes(I\otimes F_B)\,\phi'$, and its code is $J_R^\dagger\gamma_{K+1}\otimes(I\otimes T_h)\,\phi'$. Since $\norm{\phi'}=1$ and $T_h$ is a contraction, replacing $J_R^\dagger\gamma_{K+1}$ by $\wh\gamma$ costs another $\eta$, and $\wh\Gamma^\dagger$ maps the resulting state exactly to the claimed one. Finally, the circuit is block diagonal in $K$, which gives the last claim.
\end{proof}

Let $\wh V$ denote the finite version of the circuit of \cref{thm:continuum}. It consists of the loader (retaining $\ket n$), the encoder $\wh\calG$, the unpreparation $\wh\Gamma^\dagger$ with $p=n+1$, the $b$ comparators, whose thresholds are computed and uncomputed exactly, and a Hadamard test of $\wh\calP$.

\begin{proposition}[Finite continuum synthesis]\label{prop:finite-synthesis}
For all $\psi\in\calH_B\otimes\calR$,
\[
\norm{\wh V(\psi\otimes\ket0)-T_h\psi\otimes\ket0}\le(4+6b)\,\eta\,\norm{\psi}.
\]
\end{proposition}
\begin{proof}
Let $\psi_n$ denote the component of $\psi$ of degree $n$. The loader has clean error $\eta$ (\cref{lem:logconcave}), and the encoder adds at most $\eta$ (\cref{prop:finite-encoder}). By \cref{prop:polar,lem:compose}, the finite state after these two steps is thus within $2\eta$ of the code $\sum_n\ket n\otimes J_R^\dagger\gamma_{n+1}\otimes T_h\psi_n$ of the state $\sum_n\ket n\otimes\gamma_{n+1}\otimes F_B\psi_n$. Since $\norm{J_R^\dagger\gamma_{n+1}-\wh\Gamma_{n+1}\ket0}\le\eta$ for every $n$, the terms are orthogonal in the register $\ket n$ and $T_h$ is a contraction, it is within $3\eta$ of $\sum_n\ket n\otimes\wh\Gamma_{n+1}\ket0\otimes T_h\psi_n$, which the controlled unpreparation maps exactly to $\sum_n\ket n\otimes\ket0\otimes T_h\psi_n$. On this state, each of the $b$ comparators acts correctly up to $6\eta$ by \cref{lem:finite-comparator}, where the target is a bit of the degree register and the remaining bits belong to the reference system, the threshold arithmetic is exact, and the parity test is exact by \eqref{eq:parity-exact}. All errors add by unitarity, and a further $\eta$ accounts for the synthesis of gates.
\end{proof}

\subsection{From wavefunctions to samples}\label{sec:bridge}

We now construct the Fourier bridge of \cref{sec:complete}, which converts the wavefunction in the angular register into the weighted samples \eqref{eq:qft-su2-grid}. We first extend the latitude to a full circle, and then replace the factor $\sqrt{\sin2\chi}$ of the flat wavefunction \eqref{eq:flat} by the vector $P$ of \eqref{eq:Pvec}.

Recall the extension $g_{\mathrm{ext}}$ of the Hopf coordinates to all $\chi\in\T$ and its symmetries \eqref{eq:unfold-quads} from \cref{sec:grid}.
Accordingly, we define the \emph{unfolding} $\calU\colon L^2(\Omega_H)\to L^2(\T^3)$, which places one half of the correspondingly reflected and shifted copy of a wavefunction in each of the four quadrants of $\chi$. It is an isometry, and it maps the flat wavefunction of a function $f$ on $SU(2)$ to
\begin{equation}\label{eq:unfolded-state}
(\chi,\theta,\varphi)\;\longmapsto\;\frac{\sqrt{\abs{\sin2\chi}}}{4\pi}\;f\bigl(g_{\mathrm{ext}}(\chi,\theta,\varphi)\bigr)\qquad\text{on }\T^3 .
\end{equation}
Since every entry of $g_{\mathrm{ext}}$ is a trigonometric polynomial of degree one in each coordinate, $f\circ g_{\mathrm{ext}}$ is a trigonometric polynomial of degree at most $B$ in each of $\chi,\theta,\varphi$ for every $f\in\calB_B$. On finite registers, the unfolding is exact. Let $J_{\T^3}$ be the cell code on $\T^3$ with the same cells as $J_H$, extended to four times as many cells in $\chi$. We append two qubits in the state $\ket+\ket+$, which select the quadrant, complement the cell index of $\chi'$ in the two reflected quadrants, and shift the cell indices of $\theta$ and $\varphi$ by half a period according to \eqref{eq:unfold-quads}. Because all cells are uniform and their numbers are powers of two, reflections and shifts by $\pi$ map cells onto cells, and the resulting isometry $\wh\calU$ satisfies
\begin{equation}\label{eq:unfold-exact}
J_{\T^3}\,\wh\calU=\calU\,J_H\qquad\text{and}\qquad\wh\calU\,J_H^\dagger=J_{\T^3}^\dagger\,\calU .
\end{equation}

We now turn to the multiplication by the vector $A=P/(2\sqrt s)$ of \eqref{eq:Avec}, where $s(\chi)=\abs{\sin2\chi}$ and $A$ vanishes at the poles $\chi\in\tfrac\pi2\Z$. Its entries are loaded as the amplitudes of a register $\ket t$ with $1\le t\le M/2$ by a rejection step, for which we use the following probability distribution on this range. For $s\in(0,1]$, let
\begin{equation}\label{eq:qt}
q_t(s)=\frac{s}{(1+(t-1)s)(1+ts)}\quad(1\le t<M/2),\qquad q_{M/2}(s)=\frac1{1+(M/2-1)s},
\end{equation}
so that $\sum_{t\ge r}q_t(s)=1/(1+(r-1)s)$ for all $1\le r\le M/2$.

\begin{lemma}[Vector multiplier]\label{lem:multiplier}
\begin{enumerate}[label=(\alph*)]
\item For all $\chi\notin\tfrac\pi2\Z$ and all $t$, we have $P_t(\chi)^2\le4\,s\,q_t(s)$ with $s=s(\chi)$. In particular, $\norm{A(\chi)}\le1$.
\item At every latitude of the grid, $\norm{A(\chi_j)}\ge\sqrt\pi/4$.
\item For all $\chi,\chi'\in\T$, we have $\norm{A(\chi)-A(\chi')}\le4\sqrt{M\abs{\chi-\chi'}}$.
\end{enumerate}
\end{lemma}
\begin{proof}
For (a), we use $\abs{\sin(tx)}\le\min\{1,t\abs{\sin x}\}$ with $x=2\chi$. For $t<M/2$, this gives
\[
\frac{P_t^2}{4\,s\,q_t}\le\frac{\min\{1,t^2s^2\}\,(1+(t-1)s)(1+ts)}{(4t^2-1)\,s^2}\le\frac{2t}{2t+1},
\]
because the middle expression is increasing in $s$ for $ts\le1$ and decreasing for $ts\ge1$, and equals the right-hand side at $s=1/t$. In the same way, $P_{M/2}^2/(4s\,q_{M/2})\le\tfrac12$. Since the $q_t$ sum to one, it follows that $\norm{A}^2=\sum_tq_t\cdot P_t^2/(4s\,q_t)\le1$. Part (b) follows from $\norm{A(\chi_j)}^2=M\lambda_j/(4\sin2\chi_j)$ and \cref{prop:su2-exact}(b).

For (c), let $\delta(\chi)$ denote the distance from $\chi$ to the nearest pole, so that $\tfrac4\pi\delta\le s\le2\delta$. We have $\norm{P'(\chi)}^2\le\sum_{t<M/2}\tfrac{16t^2}{4t^2-1}+\tfrac{2M^2}{M-1}\le7M$, and $P$ vanishes at the poles. Hence $\norm{P}\le\sqrt{7M}\,\delta$ and $\norm{A}^2=\norm{P}^2/(4s)\le\tfrac{7\pi}{16}M\delta$. Now let $\tau=\abs{\chi-\chi'}$ and suppose that $\delta(\chi)\ge\delta(\chi')$. If $\delta(\chi)\le2\tau$, then $\norm{A(\chi)-A(\chi')}\le2\,(\tfrac{7\pi}8M\tau)^{1/2}\le4\sqrt{M\tau}$. Otherwise, $\delta\ge\tau$ on the segment between the two points, which then contains no pole. On this segment, $A'=P'/(2\sqrt s)-P\,s'/(4s^{3/2})$ and $\abs{s'}\le2$ give $\norm{A'}\le\tfrac12\sqrt{7M}\,\bigl((\tfrac\pi4)^{1/2}+(\tfrac\pi4)^{3/2}\bigr)\,\delta^{-1/2}\le3\sqrt{M/\tau}$, and hence $\norm{A(\chi)-A(\chi')}\le3\sqrt{M\tau}$.
\end{proof}

The multiplication is implemented as follows. Let $\chi_a$ denote the midpoint of the cell with the index $a$ in $\chi$, and let $s_a=s(\chi_a)$. The number of cells is a power of two, so no midpoint is a pole, and $s_a$ is at least of the order of the mesh. Controlled on $a$, we prepare the state $\sum_t\sqrt{q_t(s_a)}\ket t$ one bit at a time~\cite{grover2002creatingsuperpositions}, which is possible because the partial sums of \eqref{eq:qt} are given in closed form, and rotate a flag qubit such that the branch $t$ succeeds with the signed amplitude $P_t(\chi_a)/(2\sqrt{s_a\,q_t(s_a)})$, which lies in $[-1,1]$ by \cref{lem:multiplier}(a). The successful block of this circuit is the map
\begin{equation}\label{eq:mult-block}
\ket a\;\longmapsto\;\ket a\otimes\sum_tA_t(\chi_a)\ket t .
\end{equation}
The same circuit at the latitudes of the grid, with $\chi_j$ in place of $\chi_a$, has the block $\ket j\mapsto\ket j\otimes A(\chi_j)$, where $\sqrt\pi/4\le\norm{A(\chi_j)}\le1$ by \cref{lem:multiplier}. By \cref{lem:normalize}, it yields a circuit $\Theta$ that prepares the normalized vectors,
\begin{equation}\label{eq:Theta}
\Theta\colon\ \ket j\ket0\;\longmapsto\;\ket j\otimes\frac{P(\chi_j)}{\norm{P(\chi_j)}},
\end{equation}
with a clean error $\eta_{\mathrm a}$ and $\poly(\log M,\log(1/\eta_{\mathrm a}))$ gates. We let $\eta_{\mathrm a}$ also bound the error of the arithmetic and of the rotations in \eqref{eq:mult-block}.

We can now describe the conversion. Let $F_{L'}$ denote the circle transform of \cref{lem:circle} on $L'$ cells, and let $\mathrm{QFT}_{L'}$ denote the ordinary quantum Fourier transform $\ket p\mapsto L'^{-1/2}\sum_x\ee^{2\pi\ii px/L'}\ket x$. Suppose that $J_{\T^3}$ has $L_\chi\ge8M$ cells in $\chi$ and $L_\theta,L_\varphi\ge N$ cells in the two angles. The \emph{Fourier bridge} consists of the following steps:
\begin{enumerate}[label=(\arabic*)]
\item Apply the unfolding $\wh\calU$.
\item Multiply by the vector $A(\chi_a)$ as in \eqref{eq:mult-block}, which appends the register $\ket t$.
\item Apply the inverse circle transforms $F_{L_\chi}^\dagger\otimes F_{L_\theta}^\dagger\otimes F_{L_\varphi}^\dagger$, which map the registers to frequencies.
\item Project onto the frequencies in $[-2M,2M)\times[-N/2,N/2)^2$ with a flag. Negative frequencies are stored as residues, so that on the accepted branch the unused high bits of every register are copies of its highest retained bit. Clear them by bit flips that are controlled on this bit. The registers are now $\Z_{4M}\times\Z_N\times\Z_N$.
\item Multiply by the phase $\ee^{\ii\pi r/(4M)}$, where $r\in[-2M,2M)$ is the frequency of the latitude, and apply $\mathrm{QFT}_{4M}\otimes\mathrm{QFT}_N\otimes\mathrm{QFT}_N$. The first register now holds the index $a$ of the latitude $\chi_a=(2a+1)\pi/(4M)$.
\item Fold the four quadrants. Write $a\in\{j,\,2M-1-j,\,2M+j,\,4M-1-j\}$ with $0\le j<M$ as the index $j$ and two qubits that hold the quadrant, shift the indices of $\theta$ and $\varphi$ by $N/2$ according to \eqref{eq:unfold-quads}, multiply the second and the fourth quadrant by $-1$, and project the two qubits onto $\ket+\ket+$.
\item Apply $\Theta^\dagger$, and project the register $\ket t$ and the work register of $\Theta$ onto zero.
\end{enumerate}
The projections are implemented with flag qubits, where the two qubits of step (6) are first rotated by Hadamard gates, and all flags are tested at the end. We write $\mathsf B$ for the successful block of this circuit, that is, for the linear map from the angular register of $J_H$ to the grid register $\Z_M\times\Z_N\times\Z_N$ obtained by projecting all flags onto success. The signs in step (6) account for the symmetry $P(\pi-\chi)=P(2\pi-\chi)=-P(\chi)$ and $P(\pi+\chi)=P(\chi)$ of the vector \eqref{eq:Pvec}. Let
\[
c_*=\sqrt{\pi/8}.
\]

\begin{proposition}[Fourier bridge]\label{prop:bridge}
The map $\mathsf B$ has the following properties.
\begin{enumerate}[label=(\alph*)]
\item $\norm{\mathsf B}\le1$ on the entire angular register.
\item For all $\psi\in\calH_B\otimes\calR$,
\[
\norm{\mathsf B\,J_H^\dagger F_B\,\psi-c_*\,\mathrm{QFT}^\mu_{SU(2),B}\,\psi}\le\bigl(C(\sqrt{Mh_\chi}+Mh_\chi+Bh_\theta+Bh_\varphi)+2\eta_{\mathrm a}\bigr)\norm{\psi}
\]
for an absolute constant $C$.
\end{enumerate}
\end{proposition}
\begin{proof}
Part (a) holds because $\mathsf B$ is a product of isometries, unitaries, projectors and successful blocks of unitaries. For (b), let $\norm{\psi}=1$ and $f=F_B\psi$, let $\Psi$ denote the unfolded wavefunction \eqref{eq:unfolded-state}, and let $\Phi=A\Psi=P\cdot(f\circ g_{\mathrm{ext}})/(8\pi)$, which is a function on $\T^3$ with values in $\C^{M/2}$. By \eqref{eq:unfold-exact}, the state after step (1) is exactly $J_{\T^3}^\dagger\Psi$. On each cell, $A$ differs from its value at the midpoint by at most $4\sqrt{Mh_\chi/2}$ by \cref{lem:multiplier}(c), so the state after step (2) is within $3\sqrt{Mh_\chi}+\eta_{\mathrm a}$ of $J_{\T^3}^\dagger\Phi$, where the code acts on each entry of $\Phi$.

Now expand $\Phi=\sum_{r,a,b}\wh\Phi_{rab}\,e_r(\chi)e_a(\theta)e_b(\varphi)$ in the Fourier basis $e_q(\alpha)=\ee^{\ii q\alpha}/\sqrt{2\pi}$, with coefficients $\wh\Phi_{rab}\in\C^{M/2}$. The entries of $P$ have frequencies at most $M$ and $f\circ g_{\mathrm{ext}}$ has degree at most $B$, so $\abs{r}\le B+M<2M$ and $\abs{a},\abs{b}\le B$. By \cref{lem:circle} and \cref{lem:compose}(b), applied to each of the three registers, step (3) maps $J_{\T^3}^\dagger\Phi$ to the coefficient vector $\sum\wh\Phi_{rab}\ket{r,a,b}$ up to an error of $O(Mh_\chi+Bh_\theta+Bh_\varphi)$. Since $B<N/2$, step (4) accepts all terms and only shortens the registers of their frequencies. Step (5) then produces at the address $(a,k,\ell)$ the amplitude
\[
\frac{(2\pi)^{3/2}}{\sqrt{4MN^2}}\;\Phi\bigl(\chi_a,\theta_k,\varphi_\ell\bigr)=\frac{c_*}{2\sqrt M\,N}\;P(\chi_a)\,f\bigl(g_{\mathrm{ext}}(\chi_a,\theta_k,\varphi_\ell)\bigr).
\]
By \eqref{eq:unfold-quads} and the symmetry of $P$, the shifts and the signs of step (6) turn this into $\tfrac{c_*}{2\sqrt MN}\,P(\chi_j)\,f(g_{jk\ell})$ in each of the four quadrants. The two qubits are therefore in the state $\ket+\ket+$, and the projection leaves the amplitude $\tfrac{c_*}{\sqrt MN}\,P(\chi_j)\,f(g_{jk\ell})$. Finally, $P(\chi_j)$ is $\sqrt{M\lambda_j}$ times a unit vector by \cref{prop:su2-exact}(b), which $\Theta^\dagger$ maps to $\ket0$ up to an error of $\eta_{\mathrm a}$ by \eqref{eq:Theta} and \cref{lem:compose}(b). Step (7) therefore leaves the amplitude $c_*\sqrt{\lambda_j/N^2}\,f(g_{jk\ell})$, which is the amplitude of $c_*\,\mathrm{QFT}^\mu_{SU(2),B}\,\psi$ at $\ket{j,k,\ell}$. Steps (3) to (7) have norm at most one and thus do not increase the errors of the previous steps.
\end{proof}

Note that part (a) holds on the entire register and not only on bandlimited states. Moreover, the bridge only acts on the output of the synthesis and requires no correction of the labels, so the two parts of the circuit are independent of each other.

\subsection{The complete circuit}\label{app:finite-proofs}

We now assemble the circuit and prove \cref{prop:finite-su2}.

\begin{proof}[Proof of \cref{prop:finite-su2}]
We compose the circuit $\wh V$ of \cref{prop:finite-synthesis} with the Fourier bridge of \cref{sec:bridge}, on a common angular code $J_H$ that satisfies $C(\sqrt{Mh_\chi}+Mh_\chi+Bh_\theta+Bh_\varphi)\le\eta$ in \cref{prop:bridge}, with $\eta_{\mathrm a}=\eta$. Let the success projector $\Pi_1$ require that all work registers of $\wh V$ and all flags of the bridge vanish, and let $\psi\in\calH_B\otimes\calR$ with $\norm{\psi}=1$. By \cref{prop:finite-synthesis}, the output of $\wh V$ is within $(4+6b)\eta$ of $J_H^\dagger F_B\psi$ with zero work. Since $\norm{\mathsf B}\le1$, \cref{prop:bridge} shows that the successful block of the composition satisfies
\[
\norm{\Pi_1\,\mathsf B\,\wh V\bigl(\psi\otimes\ket0\bigr)-c_*\,\mathrm{QFT}^\mu_{SU(2),B}\,\psi\otimes\ket0}\le(4+6b)\eta+3\eta=(7+6b)\,\eta .
\]
Now $c_*=\sqrt{\pi/8}>\tfrac12$. We attenuate the successful block by the known factor $1/(2c_*)$ with a further flag rotation, and apply \cref{lem:amplify-one}, with the isometry $Q=\mathrm{QFT}^\mu_{SU(2),B}$ on the valid inputs. The projector onto the valid inputs tests that $0\le r,s\le n\le B$ and that the work is zero, and the projector onto success tests the flags and the work. Both tests are efficient. We choose $\eta=\eps/(50+42b)$, so that $(7+6b)\eta<\tfrac14$, and allow a further error of $\eta$ for the remaining gates, including the attenuation. The result is a circuit $U$ with clean error at most $7(7+6b)\eta+\eta=\eps$.

It remains to count resources. All extents and reciprocal meshes are polynomial in $B$ and $1/\eta$, so every register has $O(\log B+\log(1/\eps))$ qubits. The circuit makes $O(b)=O(\log B)$ calls to $\wh\calG$, to $\wh\Gamma$ and to their inverses, since every comparator prepares and unprepares a radial probe, and a fixed number of calls to the remaining modules in each of the three uses of the composition, where the circuit $\Theta$ of the bridge consists of $\poly(\log(1/\eta))$ uses of an arithmetic circuit by \cref{lem:normalize}. Each module has $\poly(\log B,\log(1/\eps))$ gates and is generated in the same classical time. Finally, since $U$ is unitary and $\mathrm{QFT}^\mu_{SU(2),B}$ is an isometry, the statement about $U^\dagger$ follows as in \cref{lem:compose}(b).
\end{proof}

%======================================================================
\section{The Howe transform}\label{app:schur}
In this appendix, we complete the proof of \cref{lem:two-modes} for finite registers (\cref{app:two-modes}), and we collect the properties of the standard basis that are used in \cref{sec:schur,sec:unitary} (\cref{app:gt}).

\subsection{Rotations of two modes on finite registers}\label{app:two-modes}

We bound the errors in the proof of \cref{lem:two-modes}. The diagonal factors of \eqref{eq:two-modes-factor} are phases that are computed by arithmetic, so it remains to implement $\rho(O)$ and $\rho(O^{\mathsf T})$ on the states with at most $L$ bosons. We use the circuits of \cref{app:finite} with $L$ in place of the bandlimit and with an error allowance $\eta'=\eta/7$ for every module. Let $\wh\calE$ consist of the modules of step (1) in the proof of \cref{prop:finite-encoder} for two planes instead of four, without the sign: the preparation of the two radial states controlled on the occupations, the circle transforms, and the polar maps. As in that proof, $\wh\calE$ implements the isometry $\calE$ on the Fock states with $m_1+m_2\le L$ with clean error $\eta'$, for a Cartesian code $J$ on $\R^4$. The states $\calE c$ lie in the spectral subspace $-\Delta+\abs{X}^2\le2L+4$ of $L^2(\R^4)$, which is invariant under rotations, so they satisfy \eqref{eq:energy} with $2L+4$ in place of $2B+8$. As in step (2) of that proof, the rotation of the two planes is therefore implemented with clean error $\eta'$ on these states by \cref{lem:resampling,lem:coarsen}, where we choose the code $J$ for its output as well.

Now let $c$ be a state of the two modes with at most $L$ bosons, possibly entangled with a reference. By \cref{lem:compose}(a), the two circuits map $c$ to the code $J^\dagger\calE\rho(O)\,c$ up to an error of $2\eta'$, and $\rho(O)\,c$ is again a state with at most $L$ bosons. By \cref{lem:compose}(b), the adjoint circuit $\wh\calE^\dagger$ maps this code to $\rho(O)\,c$ with an empty work register, up to an error of $\eta'$. The same holds for $O^{\mathsf T}$. The three phases are computed by arithmetic on the registers of the angles and of the occupations and are applied with a total error of $\eta'$. Altogether, the rotation of two modes is implemented up to an error of $7\eta'=\eta$ by a fixed number of modules with $\poly(t,\log L,\log(1/\eta))$ gates each.

\subsection{The standard basis and the dual representation}\label{app:gt}

We collect the properties of the standard basis of \cref{sec:sch-def}. It is unique up to a common phase (\cref{lem:standard}), and we determine the complex conjugate of a representation in this basis (\cref{lem:dual}). Throughout, $E_{ij}$ denotes the generators of a representation of $U(k)$, as in the proof of \cref{thm:sch-reset}.

We call an orthonormal basis of an irreducible representation of $U(k)$ \emph{adapted} if each of its vectors lies in a single irreducible component of every subgroup $U(j)$ of the chain. Such a basis is labelled by the patterns, and it is unique up to the phases of its vectors. We call an adapted basis \emph{standard} if the matrix elements of the operators $E_{j,j+1}$ with $1\le j<k$ are nonnegative.

\begin{lemma}[Standard basis]\label{lem:standard}
Every irreducible representation of $U(k)$ has a standard basis, and this basis is unique up to a common phase. In a standard basis, all generators $E_{ij}$ are represented by real matrices, and the matrix of $E_{ji}$ is the transpose of the matrix of $E_{ij}$.
\end{lemma}
\begin{proof}
A standard basis exists: the basis of~\cite[Theorem~2.3]{molev2006gelfandtsetlin} is adapted, and after normalization all coefficients in its formulas for $E_{j,j+1}$ are nonnegative by the interlacing conditions. For the uniqueness, note that two adapted bases differ by phases $\zeta_a$, and if a matrix element of some $E_{j,j+1}$ between the patterns $a$ and $b$ is positive in both bases, then $\zeta_a=\zeta_b$. The patterns that are connected to a given pattern in this way span a subspace that is invariant under all operators $E_{j,j+1}$, their adjoints and the diagonal matrices, which generate the Lie algebra, and this subspace is therefore the entire representation. Finally, the matrices of the operators $E_{j,j+1}$ are real, and so are those of their adjoints $E_{j+1,j}$ and of the operators $E_{jj}$, which are diagonal. The remaining generators are commutators of these, and $E_{ji}=E_{ij}^\dagger$.
\end{proof}

We now turn to the complex conjugate of a representation. For a dominant weight $\lambda$ of $U(d)$, let $\lambda^*=(-\lambda_d,\dots,-\lambda_1)$, and for a pattern $a$ let $a^*$ denote the pattern with the rows $(-a^{(k)}_k,\dots,-a^{(k)}_1)$.

\begin{lemma}[Dual representation]\label{lem:dual}
For every dominant weight $\lambda$ of $U(d)$, in the standard bases,
\begin{equation}\label{eq:dual}
\ol{\pi_\lambda(g)}=J_\lambda^{\mathsf T}\,\pi_{\lambda^*}(g)\,J_\lambda,\qquad J_\lambda\ket{\lambda,a}=(-1)^{S(a)}\ket{\lambda^*,a^*},\qquad S(a)=\sum_{k=1}^{d-1}\abs{a^{(k)}}.
\end{equation}
\end{lemma}
\begin{proof}
The matrices of the generators are real by \cref{lem:standard}. Hence the complex conjugate representation $\ol{\pi_\lambda}$ acts on $V_\lambda$ with the generators $-\pi_\lambda(E_{ji})$ in place of $\pi_\lambda(E_{ij})$. It is irreducible with the highest weight $\lambda^*$, and the vector $e_{\lambda,a}$ lies in the component of $U(k)$ with the highest weight $(a^{(k)})^*$. The vectors $e'_{a^*}=(-1)^{S(a)}e_{\lambda,a}$ thus form an adapted basis for $\ol{\pi_\lambda}$ that is labelled by the patterns $a^*$. In this basis, the matrix elements of $E_{j,j+1}$ are nonnegative: the operator $-\pi_\lambda(E_{j+1,j})$ lowers one entry of the row $j$ of a pattern, which changes the sign $(-1)^{S(a)}$, and $\pi_\lambda(E_{j+1,j})$ is the transpose of $\pi_\lambda(E_{j,j+1})$, whose matrix elements are nonnegative. The basis $e'_{a^*}$ is therefore standard. By the uniqueness of standard bases, the unitary intertwiner from $\ol{\pi_\lambda}$ to $\pi_{\lambda^*}$, normalized on the highest vector, maps $e'_{a^*}$ to $e_{\lambda^*,a^*}$ for all patterns. This intertwiner is $J_\lambda$, and \eqref{eq:dual} follows.
\end{proof}

%======================================================================
\section{Clebsch--Gordan transforms and orthogonal polynomials}\label{app:cg}
In this appendix, we complete the proof of \cref{thm:opt-real}. We derive the evolution of the Hahn transform in its parameters and implement it (\cref{app:hahn-flow}), and we construct the grid of the Jacobi transform for real parameters (\cref{app:jac-grid}).

\subsection{The Hahn transform for real parameters}\label{app:hahn-flow}

We prove \cref{thm:opt-real}(a). Throughout, $L\ge1$ and $\alpha,\beta>-1$. We write $\gamma=\alpha+\beta+1$, and $\mathsf H=\mathrm{Hahn}^{\alpha,\beta}_L$ denotes the orthogonal matrix \eqref{eq:hahn-transform}, whose entries are $\mathsf H_{xk}=\sqrt{\bar w(x)}\,\wh Q_k(x)$ in the notation of \cref{sec:opt-real}. Recall the numbers $\sigma_k$ of \eqref{eq:opt-svd}.

\begin{lemma}[Derivative of the Hahn transform]\label{lem:hahn-gen}
The matrix $\mathsf G^{(\alpha)}=\mathsf H^{\mathsf T}\,\partial_\alpha\mathsf H$ is antisymmetric, and for $0\le m<n\le L$ and $j=n-m$,
\begin{equation}\label{eq:hahn-gen}
\mathsf G^{(\alpha)}_{mn}=\frac{\sigma_n}{2\sigma_m}\cdot\frac1{(n-m)(n+m+\gamma)}\,\biggl(\frac{c_m\,(2n+\gamma)\,(m+1)_j\,(m+\beta+1)_j}{(m+\alpha+1)_j\,(m+\gamma+1)_{j-1}}\biggr)^{1/2},
\end{equation}
where $c_0=1$ and $c_m=(2m+\gamma)/(m+\gamma)$ for $m\ge1$. The matrix $\mathsf G^{(\beta)}=\mathsf H^{\mathsf T}\,\partial_\beta\mathsf H$ is obtained by exchanging $\alpha$ and $\beta$ in \eqref{eq:hahn-gen} and multiplying the entry $(m,n)$ by $(-1)^{n-m}$.
\end{lemma}
\begin{proof}
The matrix is antisymmetric because $\mathsf H$ is orthogonal. Let $m<n$. We first reduce the entry to the Jacobi polynomials. Differentiating the entries of $\mathsf H$ gives $\mathsf G^{(\alpha)}_{mn}=\langle\wh Q_m,\partial_\alpha\wh Q_n\rangle+\tfrac12\langle\wh Q_m,(\partial_\alpha\log\bar w)\,\wh Q_n\rangle$ in $L^2(\bar w)$. On the other hand, differentiating the relation $\langle\wh Q_m,\wh Q_n\rangle=0$ shows that the second inner product is equal to $-\langle\wh Q_m,\partial_\alpha\wh Q_n\rangle$, since $\partial_\alpha\wh Q_m$ has degree at most $m$ and is orthogonal to $\wh Q_n$. Hence $\mathsf G^{(\alpha)}_{mn}=\tfrac12\langle\wh Q_m,\partial_\alpha\wh Q_n\rangle$. Next, we differentiate \eqref{eq:opt-svd}. The operator $\calE$ does not depend on $\alpha$, so $\calE\,\partial_\alpha\wh Q_n=(\partial_\alpha\sigma_n)\,\wh P_n+\sigma_n\,\partial_\alpha\wh P_n$. We expand $\partial_\alpha\wh Q_n$ in the polynomials $\wh Q_i$ with $i\le n$, apply $\calE$ by \eqref{eq:opt-svd}, and compare the coefficients of $\wh P_m$ on both sides. This gives $\sigma_m\langle\wh Q_m,\partial_\alpha\wh Q_n\rangle=\sigma_n\langle\wh P_m,\partial_\alpha\wh P_n\rangle$, where the second inner product is taken in $L^2(\mu_{\alpha\beta})$, and therefore
\[
\mathsf G^{(\alpha)}_{mn}=\frac{\sigma_n}{2\sigma_m}\,\langle\wh P_m,\partial_\alpha\wh P_n\rangle=\frac{\sigma_n}{2\sigma_m}\cdot\frac{1}{\sqrt{H_mH_n}}\int_0^1t^\alpha(1-t)^\beta\,P_m\,\partial_\alpha P_n\dd t ,
\]
because the derivative of the normalization of $\wh P_n$ multiplies $P_n$, which is orthogonal to $P_m$.

We now compute the integral, which we denote by $I_{mn}$. The Jacobi polynomials satisfy $\calD P_n=n(n+\gamma)P_n$ for the differential operator $\calD=-t(1-t)\,\partial_t^2-\bigl(\alpha+1-(\gamma+1)t\bigr)\partial_t$, which is self-adjoint with respect to the weight $t^\alpha(1-t)^\beta$~\cite{szego1975orthogonalpolynomials}. Differentiating this equation with respect to $\alpha$ gives $\calD\,\partial_\alpha P_n-(1-t)P_n'=nP_n+n(n+\gamma)\,\partial_\alpha P_n$. Taking the inner product with $P_m$, we obtain
\[
(n-m)(n+m+\gamma)\,I_{mn}=-\int_0^1t^\alpha(1-t)^{\beta+1}\,P_m\,P_n'\dd t .
\]
We denote the right-hand side by $J_m$, also for $m=n$, and for the rest of this computation we write $\langle f,g\rangle=\int_0^1t^\alpha(1-t)^\beta f\,g\dd t$, without the normalization of $\mu_{\alpha\beta}$. Recall that $\calD$ is self-adjoint because $\langle f,\calD g\rangle=\int_0^1t^{\alpha+1}(1-t)^{\beta+1}f'g'\dd t$ for all polynomials $f$ and $g$, where the boundary terms of the integration by parts vanish for $\alpha,\beta>-1$. Now let $R_m(t)=\int_0^t\bigl(P_m(s)-P_m(0)\bigr)\,s^{-1}\dd s$, which is a polynomial of degree at most $m$ with $t\,R_m'=P_m-P_m(0)$. Then
\[
J_m-P_m(0)\,J_0=-\int_0^1t^{\alpha+1}(1-t)^{\beta+1}\,R_m'\,P_n'\dd t=-\langle R_m,\calD P_n\rangle=-n(n+\gamma)\,\langle R_m,P_n\rangle .
\]
For $m<n$, the right-hand side vanishes, since $P_n$ is orthogonal to the polynomials of smaller degree, so that $J_m=P_m(0)\,J_0$. To determine $J_0$, we evaluate $J_n$ in two ways. The leading coefficient of $R_n$ is the leading coefficient of $P_n$ divided by $n$. Hence $\langle R_n,P_n\rangle=H_n/n$, and the above identity gives $J_n=P_n(0)\,J_0-(n+\gamma)H_n$. On the other hand, $(1-t)P_n'$ is equal to $-nP_n$ up to terms of smaller degree, so that $J_n=nH_n$. Therefore $J_0=(2n+\gamma)H_n/P_n(0)$, and
\[
(n-m)(n+m+\gamma)\,I_{mn}=(2n+\gamma)\,H_n\,\frac{P_m(0)}{P_n(0)}\qquad\text{for }m<n .
\]
With $P_m(0)=(\alpha+1)_m/m!$ and with the norms~\cite{szego1975orthogonalpolynomials}
\[
H_0=\frac{\Gamma(\alpha+1)\,\Gamma(\beta+1)}{\Gamma(\gamma+1)},\qquad H_n=\frac{\Gamma(n+\alpha+1)\,\Gamma(n+\beta+1)}{(2n+\gamma)\,n!\;\Gamma(n+\gamma)}\quad(n\ge1),
\]
the quotient $I_{mn}/\sqrt{H_mH_n}$ simplifies to the last two factors of \eqref{eq:hahn-gen}.

For the derivative with respect to $\beta$, we use the reflection of the grid. The map $x\mapsto L-x$ exchanges the weights of the parameters $(\alpha,\beta)$ and $(\beta,\alpha)$, and it therefore maps the orthonormal polynomials of the two weights to each other up to signs. The sign is $(-1)^k$ in the degree $k$, since $Q_k(L)={}_2F_1(-k,k+\gamma;\alpha+1;1)=(-\beta-k)_k/(\alpha+1)_k$ by the Chu--Vandermonde identity. Hence $\mathrm{Hahn}^{\beta,\alpha}_L$ is obtained from $\mathrm{Hahn}^{\alpha,\beta}_L$ by reversing the order of the rows and multiplying the column $k$ by $(-1)^k$, which gives the claim.
\end{proof}

Note that no entry of \eqref{eq:hahn-gen} has a singularity for $\alpha,\beta>-1$. Near $\alpha=-1$ the entries are unbounded, which we compensate by a change of the parameter. Let $u=\alpha$ for $\alpha\ge0$ and $u=\log(1+\alpha)$ for $\alpha<0$, so that $\dot\alpha=\dd\alpha/\dd u=\min(1,1+\alpha)$, and let $\mathsf G=\dot\alpha\,\mathsf G^{(\alpha)}=\mathsf H^{\mathsf T}\partial_u\mathsf H$. We also write $n_L=\ceil{\log_2(L+2)}$.

\begin{lemma}[Bounds and block-encoding]\label{lem:hahn-bound}
For all $0\le m<n\le L$,
\begin{equation}\label{eq:hahn-bound}
\abs{\mathsf G_{mn}}\le\frac1{n-m}\sqrt{\frac n{m+1}}\le\frac1{n-m}+\frac1{\sqrt{(m+1)(n+1)}}\qquad\text{and}\qquad\abs{\partial_u\mathsf G_{mn}}\le2(L+2)\,\abs{\mathsf G_{mn}} .
\end{equation}
The derivative bound holds for $u\ne0$ and for both one-sided derivatives at $u=0$. For $u\ge-\ell$ and every $\eta\in(0,\tfrac1{10})$ there is a circuit with $\poly(\ell,\log L,\log(1/\eta))$ gates and qubits, controlled on registers that hold $u$, $\beta$ and $L$ with at most $\ell$ bits, whose block between the states with an empty work register is within $\eta$ of $\mathsf G/(4n_L)$.
\end{lemma}
\begin{proof}
We have $\sigma_n\le\sigma_m$, and
\[
\frac{(m+1)_j}{(m+\alpha+1)_j}\le\frac{n}{m+\dot\alpha}\qquad\text{and}\qquad\frac{(m+\beta+1)_j}{(m+\gamma+1)_{j-1}}\le n+\beta\le n+\gamma .
\]
Indeed, in the first quotient the factor $m+i$ of the numerator is at most the factor $m+\alpha+i+1$ of the denominator for $1\le i<j$, which leaves $n/(m+\alpha+1)\le n/(m+\dot\alpha)$. In the second quotient, the factor $m+\beta+i$ of the numerator is at most the factor $m+\gamma+i$ of the denominator for $1\le i<j$, which leaves $n+\beta$. Finally, $c_m(2n+\gamma)/(n+m+\gamma)\le2(1+1/\dot\alpha)$, which follows from $\gamma>\dot\alpha-1$. Inserting these bounds into \eqref{eq:hahn-gen} gives
\[
\mathsf G_{mn}^2\le\frac{\dot\alpha^2}{4}\cdot\frac{2(1+1/\dot\alpha)\,n}{(m+\dot\alpha)(n-m)^2}=\frac{\dot\alpha(1+\dot\alpha)}{2(m+\dot\alpha)}\cdot\frac{n}{(n-m)^2}\le\frac{n}{(m+1)(n-m)^2},
\]
since $\dot\alpha\le1$. The second inequality of \eqref{eq:hahn-bound} follows from $\sqrt n-\sqrt{m+1}\le(n-m)/\sqrt{n+1}$. On each side of $u=0$, including the corresponding one-sided limit, $\mathsf G_{mn}$ is the product of $\dot\alpha$, of the factor $(n+m+\gamma)^{-1}$, of at most $3j+2$ factors of the form $(z+\alpha)^{\pm1/2}$ with $z+\alpha\ge\dot\alpha$, and of factors that do not depend on $\alpha$. The logarithmic derivatives of these factors with respect to $u$ have absolute values of at most $1$, $1$ and $\tfrac12$, respectively, and adding them gives the bound $2(L+2)$.

For the block-encoding, let $f(0)=0$ and $f(z)=2^{-\floor{\log_2z}}$ for integers $z\ge1$, so that $f(z)\ge1/z$ and $f$ sums to one over every interval $[2^i,2^{i+1})$. For $0\le m,n\le L$, let $q_m(n)=\bigl(f(\abs{n-m})+2f(n+1)\bigr)/(4n_L)$. Then $\sum_nq_m(n)\le1$, and by the Cauchy--Schwarz inequality and \eqref{eq:hahn-bound},
\[
4n_L\sqrt{q_m(n)\,q_n(m)}\ \ge\ f(\abs{n-m})+2\sqrt{f(n+1)\,f(m+1)}\ \ge\ \abs{\mathsf G_{mn}}\qquad\text{for }m\ne n .
\]
Let $W_1$ and $W_2$ be unitaries whose actions on the indicated inputs are given by
\[
\begin{aligned}
W_1\ket n\ket0&=\sum_m\sqrt{q_n(m)}\,\ket m\ket n\ket0+\ket{\mathrm{fail}_{1,n}},\\
W_2\ket m\ket0&=\sum_n\sqrt{q_m(n)}\,\ket m\ket n\bigl(g_{mn}\ket0+\sqrt{1-g_{mn}^2}\ket1\bigr)+\ket{\mathrm{fail}_{2,m}},
\end{aligned}
\]
where $g_{mn}=\mathsf G_{mn}/(4n_L\sqrt{q_m(n)\,q_n(m)})$. The two failure vectors are orthogonal to each other and to the states without a flag. Thus $\bra m\bra0\,W_2^\dagger W_1\ket n\ket0=\mathsf G_{mn}/(4n_L)$, so that $W_2^\dagger W_1$ is the required circuit~\cite{gilyen2019qsvt}. We fix these unitaries by loading the flags and the bits one at a time with real rotations~\cite{grover2002creatingsuperpositions}, where a prefix of zero mass is treated by the identity, and by rotating the last flag of $W_2$ as displayed.

The interval sums of $q_m$ have $O(n_L)$ dyadic blocks and are computed exactly. For $m<n$ we evaluate $\log g_{mn}$ from \eqref{eq:hahn-gen} by writing rising factorials as quotients of Gamma functions and using \cref{app:logconcave}. The promise on $u$ gives $1+\alpha\ge\ee^{-\ell}$, and $1+\beta\ge 2^{-\ell}$. Thus $O(\ell+\log(L+2))$ guard bits suffice to resolve the positive arguments. We use the antisymmetry for $m>n$ and set $g_{mm}=0$. The amplitudes are clipped to $[-1,1]$, and an error of $O(\xi^2)$ in an amplitude gives an error of $O(\xi)$ in its rotation, also at the endpoints. Computing and uncomputing the angles, with the error divided among the rotations, therefore approximates the unitary $W_2^\dagger W_1$ itself, and not only its block, up to an error of $\eta$ at the stated cost.
\end{proof}

\begin{proof}[Proof of \cref{thm:opt-real}(a)]
Let $\alpha_0=\max(0,\floor{\alpha})$ and $\beta_0=\max(0,\floor{\beta})$. We connect $(\alpha_0,\beta_0)$ to $(\alpha,\beta)$ by two segments, on which first $\alpha$ and then $\beta$ varies. Each segment is parametrized by $\tau\in[0,1]$, linearly in the coordinate $u$ of the varying parameter, which changes by a number $\Delta u$ with $\abs{\Delta u}\le\ell$. Indeed, for $\alpha\ge0$ we have $\abs{\Delta u}<1$, and for $\alpha<0$ we have $\abs{\Delta u}=\abs{\log(1+\alpha)}\le\ell$, because $1+\alpha\ge2^{-\ell}$. Each segment stays on one side of $u=0$, where the relevant one-sided bound in \cref{lem:hahn-bound} applies. We implement a segment of zero length by the identity. On the first segment, the matrix $V(\tau)=\mathsf H(\tau)^{\mathsf T}\mathsf H(0)$ satisfies $\partial_\tau V=-\Delta u\,\mathsf G(\tau)\,V$ by the definition of $\mathsf G$. Thus $V$ is the evolution under the time-dependent Hamiltonian $-\ii\,\Delta u\,\mathsf G(\tau)$, which is Hermitian since $\mathsf G$ is real and antisymmetric. The same holds on the second segment with the matrix $V'(\tau)$ and the generator of the parameter $\beta$, to which \cref{lem:hahn-bound} applies by the symmetry of \cref{lem:hahn-gen}. Altogether,
\[
\mathrm{Hahn}^{\alpha,\beta}_L=\mathrm{Hahn}^{\alpha_0,\beta_0}_L\;V(1)^{\mathsf T}\;V'(1)^{\mathsf T}.
\]
The first factor has integer parameters and is implemented by \cref{cor:hahn}. For the other two factors, we use the simulation of time-dependent Hamiltonians by a truncated Dyson series~\cite[Corollary~4]{low2018interaction}. The Hamiltonian is given by the block-encoding of \cref{lem:hahn-bound}, with the normalization $4n_L\abs{\Delta u}$ and with the time held in a register, and the norm of its derivative is polynomial in $\ell$ and $L$ by \eqref{eq:hahn-bound}. For each segment, the simulation with the exact block-encoding yields a circuit whose block is within $\eta/3$ of $V(1)$, with $q=O\bigl(n_L\ell\log(n_L\ell/\eta)\bigr)$ uses of the block-encoding and $\poly(\ell,\log L,\log(1/\eta))$ further gates. We implement each use, including the evaluation of the parameter at the time held in the register, up to an error of $\eta/(3q)$ as a unitary, and allow $\eta/3$ for all other gates. Since $q_m(n)$ does not depend on $u$, \eqref{eq:hahn-bound} also bounds the logarithmic derivative of $\abs{g_{mn}}$ for $m\ne n$, so that $O(\ell+\log(L+2)+\log(1/\eta))$ bits of the parameter suffice. Altogether, the block is within $\eta$ of $V(1)$.

A unitary whose block is within $\eta$ of a unitary $V$ maps $\ket0\otimes\psi$ to a state within $3\sqrt\eta\,\norm{\psi}$ of $\ket0\otimes V\psi$, because it preserves the norm. We choose $\eta$ as a small multiple of $\eps^2$. The circuit for $\mathrm{Hahn}^{\alpha,\beta}_L$ applies the inverse of the simulation of the second segment, the inverse of the simulation of the first segment, and the circuit of \cref{cor:hahn}. All of these circuits are controlled on $L$, $\alpha$ and $\beta$. If these are held in registers, the simulation uses the normalization $4n\ell$ for a common bound $n\ge n_L$, and the block is attenuated by a controlled rotation. The adjoint circuit implements the inverse transform.
\end{proof}

\subsection{The grid of the Jacobi transform for real parameters}\label{app:jac-grid}

We construct the grid of \cref{thm:opt-real}(b) and the state of step (2) in its proof. The grid is an equispaced grid in the coordinate $y=\log(t/(1-t))$, in which the beta distribution has exponential tails. In this coordinate, the midpoint rule converges exponentially~\cite{trefethen2014trapezoidal}, and a small correction of a few weights makes it exact.

\begin{proposition}[An exact grid]\label{prop:jac-grid}
Let $\alpha,\beta>-1$ and $L\ge1$, and let $T$ be the smallest power of two with $T\ge\max(16,L,\alpha+\beta+2)$. Consider the nodes $t_-=0$ and $t_+=1$ and the $128T^2$ nodes
\[
t_j=\bigl(1+\ee^{-y_j}\bigr)^{-1}\qquad\text{with}\qquad y_j=-16T+\frac{2j+1}{8T},\qquad0\le j<128T^2 ,
\]
and let
\[
v_j=\frac{t_j^{\,\alpha+1}(1-t_j)^{\beta+1}}{4T},\qquad v_-=\frac{\ee^{-16T(\alpha+1)}}{8T\sinh\bigl(\tfrac{\alpha+1}{8T}\bigr)},\qquad v_+=\frac{\ee^{-16T(\beta+1)}}{8T\sinh\bigl(\tfrac{\beta+1}{8T}\bigr)} .
\]
Then there are numbers $\delta_j$ with $\abs{\delta_j}\le\ee^{-5T}$, which vanish for all but $L+1$ values of $j$, such that the weights $\omega_j=v_j(1+\delta_j)/H_0$ and $\omega_\pm=v_\pm/H_0$ are positive and integrate every polynomial of degree at most $L$ exactly with respect to $\mu_{\alpha\beta}$. For binary rationals $\alpha,\beta$ of at most $\ell$ bits, the numbers $\delta_j$ are computed to $n$ bits in time $\poly(T,n,\ell)$.
\end{proposition}
\begin{proof}
For a polynomial $f$, let $\rho(f)=\int_0^1f(t)\,t^\alpha(1-t)^\beta\dd t-\sum_jv_jf(t_j)-v_-f(0)-v_+f(1)$. We first show that $\abs{\rho(t^i)}\le\ee^{-13T}$ for $0\le i\le L$. Let $p=\alpha+1+i$ and $q=\beta+1$, so that $p+q\le2T$. In the coordinate $y$, the integral is $\int_\R g(y)\dd y$ with $g(y)=t^p(1-t)^q=\ee^{py}(1+\ee^y)^{-p-q}$, and the sum over $j$ is the midpoint rule with the step $1/(4T)$ on the interval $[-16T,16T]$.

Consider the midpoint rule on the entire line. By the Poisson summation formula, its error is at most $2\sum_{\kappa\ge1}\abs{\wh g(8\pi T\kappa)}$, where $\wh g(\xi)=\int g(y)\,\ee^{-\ii\xi y}\dd y$. The function $g$ is analytic in the strip $\abs{\operatorname{Im}y}\le1$. There we have $\abs{1+\ee^{y+\ii z}}\ge\tfrac12(1+\ee^y)$ for real $y$ and $\abs{z}\le1$, and hence $\abs{g'(y+\ii z)}\le2^{p+q+1}\bigl(p\,(1-t)+q\,t\bigr)\,g(y)$, since $g'=(p(1-t)-qt)\,g$. The integral of the right-hand side over $y$ is $2^{p+q+1}\bigl(p\int_0^1t^{p-1}(1-t)^q\dd t+q\int_0^1t^p(1-t)^{q-1}\dd t\bigr)\le2^{p+q+2}$. Integrating by parts once and shifting the contour by $\pm\ii$ therefore gives $\abs{\wh g(\xi)}\le2^{2T+2}\,\ee^{-\abs{\xi}}/\abs{\xi}$, and the error of the midpoint rule on the line is at most $2^{2T}\ee^{-8\pi T}\le\ee^{-23T}$.

It remains to compare the nodes outside the interval with the two endpoints. For $y\ge16T$, we have $0\le\ee^{-qy}-g(y)\le2T\,\ee^{-(q+1)y}$, and the midpoint rule for $\ee^{-qy}$ on the nodes beyond $16T$ is a geometric series with the sum $v_+$. Since $t^i=1$ at $t=1$, the weight $v_+$ thus replaces these nodes up to an error of at most $2T\ee^{-16T}$. For $y\le-16T$, we have $0\le\ee^{py}-g(y)\le2T\,\ee^{(p+1)y}$. For $i=0$, the midpoint rule for $\ee^{py}$ on the nodes below $-16T$ has the sum $v_-$. For $i\ge1$, the polynomial vanishes at $t=0$, and these nodes contribute at most $\ee^{-16T}$. Altogether, $\abs{\rho(t^i)}\le\ee^{-23T}+4T\ee^{-16T}\le\ee^{-13T}$.

We then correct the weights. For $0\le i\le L$, let $z_i$ be the node $t_j$ whose coordinate $y_j$ is closest to $-\tfrac12+i/L$, choosing the smaller $j$ in a tie. These coordinates differ by at least $3/(4L)$ from each other, and $\dd t/\dd y=t(1-t)\ge\tfrac18$ for $\abs{y}\le1$, so that $z_{i+1}-z_i\ge1/(16L)$. Let $\varphi_i$ be the polynomial of degree $L$ with $\varphi_i(z_i)=1$ and $\varphi_i(z_{i'})=0$ for $i'\ne i$. We add $\rho(\varphi_i)$ to the weight $v_j$ of the node $z_i$, that is, $\delta_j=\rho(\varphi_i)/v_j$. Every polynomial $f$ of degree at most $L$ is the combination $\sum_if(z_i)\,\varphi_i$, so the corrected rule integrates it exactly. The sum of the absolute values of the coefficients of $\varphi_i$ is at most
\[
\prod_{i'\ne i}\frac{1+z_{i'}}{\abs{z_i-z_{i'}}}\le\frac{2^L(16L)^L}{i!\,(L-i)!}\le(64\,\ee)^L,
\]
and hence $\abs{\rho(\varphi_i)}\le(64\ee)^L\,\ee^{-13T}$. At the nodes $z_i$ we have $t,1-t\ge\ee^{-1}$ and thus $v_j\ge\ee^{-T}/(4T)$. Therefore $\abs{\delta_j}\le4T\,\ee^T(64\ee)^L\,\ee^{-13T}\le\ee^{-5T}$, since $L\le T$ and $T\ge16$. In particular, the weights are positive. Finally, the numbers $\rho(t^i)$ are differences of the moments $\Gamma(\alpha+1+i)\,\Gamma(\beta+1)/\Gamma(\alpha+\beta+2+i)$ and of sums over the $128T^2+2$ nodes, which are evaluated with $O(T+n+\ell)$ bits by the arithmetic of \cref{app:logconcave}.
\end{proof}

Note that the corrections $\delta_j$ are far below the accuracy of any circuit unless $T$ is small. Their role is to make the grid exact, so that the Jacobi transform of \cref{thm:opt-real}(b) is an isometry and does not depend on the accuracy.

We now prepare the state of step (2) in the proof of \cref{thm:opt-real}(b), which is the square root of the conditional distribution $\omega_j\,b_x(t_j)/\bar w(x)$ of the node $j$ for a given $x$. These probabilities sum to one, because the grid integrates the polynomial $b_x$ exactly. Let $a=\alpha+1+x$ and $b=\beta+1+L-x$, so that $H_0\,\bar w(x)=\binom Lx\,\mathrm B(a,b)$ with the beta function $\mathrm B$. On the nodes other than the endpoints, the distribution is the product of the two factors
\[
q(j)=\frac{1+\ee^{-5T}}{4T\,\mathrm B(a,b)}\,\exp\Bigl(a\,y_j-(a+b)\,\log\bigl(1+\ee^{y_j}\bigr)\Bigr)\qquad\text{and}\qquad g(j)=\frac{1+\delta_j}{1+\ee^{-5T}} .
\]
The logarithm of the first factor is a concave function of $j$, and the second factor lies in $[\tfrac34,1]$. If $\ee^{-5T}\le2^{-n-2}$, the second factor is equal to one within $n$ bits, and otherwise $T<n$, so that it is computed to $n$ bits in time $\poly(n,\ell)$ by \cref{prop:jac-grid}. Since $b_x(0)$ vanishes unless $x=0$ and $b_x(1)$ vanishes unless $x=L$, the endpoint $t_-$ only occurs for $x=0$ and the endpoint $t_+$ only occurs for $x=L$, with the probabilities $v_-/\mathrm B(a,b)$ and $v_+/\mathrm B(a,b)$, respectively. The state is prepared as in the proof of \cref{lem:logconcave}, where the endpoint, if it occurs, is added to the envelope as one further block with $r=p$. The bound $R<3.2$ remains valid, so the successful block is again one half of the state, and a single round of amplification yields it with $\poly(\ell,\log T,\log(1/\eta))$ gates for an error $\eta$. Note that an endpoint can carry almost all of the probability if $\alpha$ or $\beta$ is close to $-1$, which is the reason for including it in the envelope rather than conditioning on the remaining nodes. The same construction applies if $x$ is held in a register, and we evaluate $\log t_j$ and $\log(1-t_j)$ from $y_j$ as $\min(y_j,0)-\log(1+\ee^{-\abs{y_j}})$ and $\min(-y_j,0)-\log(1+\ee^{-\abs{y_j}})$, which avoids cancellations.

%======================================================================
\section{Applications}\label{app:applications}
This appendix contains the proofs for \cref{sec:tomography} (\cref{app:covariant}), for \cref{sec:lgt} (\cref{app:lgt}) and for \cref{sec:hsp} (\cref{app:hsp}).

\subsection{Proofs for the tomography}\label{app:covariant}

We prove \cref{lem:cov-moment,lem:cov-windows,lem:cov-probe,thm:tomography-lower,cor:channel-confidence} of \cref{sec:tomography}, and we complete the proof of \cref{thm:tomography}(b). We begin with a property of the measurement of \cref{sec:cov-probe}.

\begin{lemma}[Characters of the leading block]\label{lem:cov-block}
Let $\lambda$ be a partition with at most $r$ rows. Then $\sum_{a\in\mathrm P_r(\lambda)}D^\lambda_{aa}(u)=s_\lambda(u_{[r,r]})$ for all $u\in U(d)$.
\end{lemma}
\begin{proof}
Since $\lambda_d\ge0$, the entries of $\pi_\lambda(u)$ are polynomials in the entries of $u$, and $\pi_\lambda$ extends to a multiplicative map on all square matrices of size $d$, whose trace is the Schur polynomial $s_\lambda$ of the eigenvalues~\cite{fulton1991representationtheory}. A diagonal matrix $\diag(t_1,\dots,t_d)$ acts on $e_{\lambda,a}$ by the factor $\prod_it_i^{w_i(a)}$. For the diagonal projection $p$ onto the first $r$ coordinates, $\pi_\lambda(p)$ is therefore the projection onto the span of the vectors $e_{\lambda,a}$ whose weight vanishes in the last $d-r$ coordinates, which are those with $a\in\mathrm P_r(\lambda)$. The left-hand side is thus $\operatorname{Tr}[\pi_\lambda(p)\pi_\lambda(u)\pi_\lambda(p)]=\operatorname{Tr}\pi_\lambda(pup)$, and the nonzero eigenvalues of $pup$ are those of $u_{[r,r]}$. Finally, the Schur polynomial of a partition with at most $r$ rows does not change if variables beyond the first $r$ are set to zero.
\end{proof}

For $u$ in the subgroup $U(r)$, the lemma shows that the character of $U(r)$ on the span of the vectors $e_{\lambda,a}$ with $a\in\mathrm P_r(\lambda)$ is $s_\lambda$. This span is therefore the irreducible representation with the highest weight $(\lambda_1,\dots,\lambda_r)$, as claimed in \cref{sec:cov-probe}.

\begin{proof}[Proof of \cref{lem:cov-moment}]
(a) Let $W=\wh V^\dagger V$. The diamond norm of the difference of two channels is attained on a pure state of the system and a reference~\cite{watrous2018theory}. For such a state with the reduced state $\rho$ on the system, the two outputs are pure states with the overlap $\operatorname{Tr}(\rho W)$, and the trace norm of their difference is $2\sqrt{1-\abs{\operatorname{Tr}(\rho W)}^2}$. We claim that the smallest value of $\abs{\operatorname{Tr}(\rho W)}$ is attained at a pure state. Indeed, let $\rho_0$ be a state at which it is attained. The states $\rho$ with $\operatorname{Tr}(\rho W)=\operatorname{Tr}(\rho_0W)$ form a compact convex set, and an extreme point of this set has rank one: for a state $\rho$ of rank at least two, the Hermitian operators on its support form a real vector space of dimension at least four, which contains a nonzero operator $\tau$ with $\operatorname{Tr}\tau=0$ and $\operatorname{Tr}(\tau W)=0$, and $\rho\pm t\tau$ are states with the same value for small $t>0$. Hence
\[
\tfrac14\,\mathrm{dist}_\diamond(V,\wh V)^2=\max_{\norm{x}=1}\bigl(1-\abs{\langle x,Wx\rangle}^2\bigr)=\max_{\norm{x}=1}\,\norm{\wh Vx\wedge Vx}^2,
\]
where $u\wedge v=(u\otimes v-v\otimes u)/\sqrt2$, so that $\norm{u\wedge v}^2=\norm{u}^2\norm{v}^2-\abs{\langle u,v\rangle}^2$. The map $x\mapsto(\wh Vx\wedge Vx)^{\otimes k}$ is a homogeneous polynomial of degree $2k$ in $x$, so there is a linear map $A$ on $\Sym^{2k}(\C^r)$ with $(\wh Vx\wedge Vx)^{\otimes k}=A\,x^{\otimes2k}$ for all $x$. By Schur's lemma, the integral of the projectors onto the vectors $x^{\otimes2k}$ over the unit sphere is the identity on $\Sym^{2k}(\C^r)$ divided by its dimension $\binom{2k+r-1}{2k}$, as for Hayashi's measurement. Hence $H_k(W)=\operatorname{Tr}(A^\dagger A)/\binom{2k+r-1}{2k}$. Since $\norm*{A\,x^{\otimes2k}}^2\le\operatorname{Tr}(A^\dagger A)$ for every unit vector $x$, we obtain
\[
\bigl(\tfrac12\,\mathrm{dist}_\diamond(V,\wh V)\bigr)^{2k}\le\binom{2k+r-1}{2k}\,H_k(W)\le2^{2k+r-1}\,H_k(W)\le8^k\,H_k(W)\qquad\text{for }k\ge r .
\]

(b) With $W=\wh g_{[r]}^\dagger V$, the number $\langle x,Wx\rangle$ is a linear function of the complex conjugates of the entries of $\wh g$, and its complex conjugate is a linear function of the entries. The integrand of \eqref{eq:cov-moment} is therefore a polynomial of degree at most $k$ in the entries of $\wh g$ and of degree at most $k$ in their complex conjugates, and a phase of $\wh g$ does not change it.
\end{proof}

\begin{proof}[Proof of \cref{lem:cov-windows}]
(a) We write $X=\wh V$, and $\dd X$ for the invariant measure on the isometries, so that $X$ has a density proportional to $\abs{\det(I+X^\dagger V)}^{2M}=\abs{\det(I+V^\dagger X)}^{2M}$. We first show that the expectation of $(1-\abs{\langle Xx,Vx\rangle}^2)^k$ is the same for all unit vectors $x$ and all isometries $V$. Let $S\in U(r)$ with $Se_1=x$. The substitution $X\mapsto XS$ preserves $\dd X$, and since $\det(I+S^\dagger X^\dagger VS)=\det(I+X^\dagger V)$, it shows that the expectation for the pair $(V,x)$ is the expectation for the pair $(VS,e_1)$. It therefore suffices to consider $x=e_1$ and to show that the result does not depend on $V$.

Let $u=Ve_1$ and $v=Xe_1$ be the first columns, let $a=\langle u,v\rangle$, and write $V=(u,U)$ and $X=(v,Y)$. We have $1-\abs{\langle Xe_1,Ve_1\rangle}^2=1-\abs{a}^2$. For $a\ne-1$, let
\[
R=I-\frac{(u+v)(u+v)^\dagger}{1+\ol a} .
\]
Since $\norm{u+v}^2=(1+a)+(1+\ol a)$ and $(u+v)^\dagger u=1+\ol a$, the matrix $R$ is unitary and $Ru=-v$. The matrix $I+V^\dagger X$ has the entry $1+a$ in its first row and column. By the Schur complement with respect to this entry, and by $Y^\dagger v=0$ and $U^\dagger u=0$,
\[
\det(I+V^\dagger X)=(1+a)\,\det\Bigl(I+U^\dagger\Bigl(I-\frac{vu^\dagger}{1+a}\Bigr)Y\Bigr)=(1+a)\,\det\bigl(I+(RU)^\dagger Y\bigr).
\]
The columns of $RU$ are orthonormal and orthogonal to $Ru=-v$. Under $\dd X$ and conditioned on $v$, the columns of $Y$ form a uniformly distributed orthonormal frame of $r-1$ vectors in the orthogonal complement of $v$, and $RU$ is a fixed frame of this kind. By invariance, the integral of $\abs{\det(I+(RU)^\dagger Y)}^{2M}$ over $Y$ depends neither on this frame nor on $v$. Hence $v$ has a density proportional to $\abs{1+a}^{2M}$ with respect to the uniform measure on the unit sphere of $\C^d$. For $r=1$ this holds trivially.

Under the uniform measure, $\abs{a}^2$ has the density $(d-1)(1-t)^{d-2}$ on $[0,1]$, and the phase of $a$ is uniform and independent of $\abs{a}$. Hence $\abs{a}^{2j}$ has the mean $j!/(d)_j$, and by the Chu--Vandermonde identity,
\[
Z_d:=\mathbf E_{\mathrm{unif}}\,\abs{1+a}^{2M}=\sum_{j=0}^M\binom Mj^{\!2}\frac{j!}{(d)_j}=\frac{(d+M)_M}{(d)_M} .
\]
Since $(1-t)^k(d-1)(1-t)^{d-2}$ is $\tfrac{d-1}{d+k-1}$ times the corresponding density in the dimension $d+k$, the same computation gives $\mathbf E_{\mathrm{unif}}\bigl[(1-\abs{a}^2)^k\abs{1+a}^{2M}\bigr]=\tfrac{d-1}{d+k-1}\,Z_{d+k}$. Therefore
\[
\mathbf E\bigl(1-\abs{a}^2\bigr)^k=\frac{d-1}{d+k-1}\,\frac{Z_{d+k}}{Z_d}=\frac{(d-1)_k\,(d+2M)_k}{\bigl((d+M)_k\bigr)^2}=\prod_{i=0}^{k-1}\frac{(d-1+i)(d+2M+i)}{(d+M+i)^2},
\]
and each factor is at most $2(d+k)/(d+M)$.

(b) Here $W=\wh V^\dagger V$ is unitary, with the eigenvalues $z_1,\dots,z_d$. For a unit vector $x$ and $z=\langle x,Wx\rangle$, we have $1-\abs{z}^2\le2-2\operatorname{Re}z=\norm{(I-W)x}^2\le\max_i\abs{1-z_i}^2$, and hence $H_k(W)\le\max_i\abs{1-z_i}^{2k}$. Moreover, $H_k(W)$ is a function of the eigenvalues. Indeed, in an eigenbasis of $W$ we have $\langle x,Wx\rangle=\sum_i\abs{x_i}^2z_i$, so $H_k(W)$ is a polynomial of degree at most $k$ in each $z_i$ and of degree at most $k$ in each $\ol{z_i}$. By Weyl's integration formula~\cite{fulton1991representationtheory}, for a random unitary $W$ with the density $\abs{C\det p(W)}^2$ with respect to the Haar measure, the expectation of $H_k(W)$ is therefore the ratio of the integrals of $H_k(W)\,\Delta(z)$ and of $\Delta(z)$ over the eigenvalues, with respect to the product of the uniform measures on the unit circle, where
\[
\Delta(z)=\Bigl|\prod_{i<j}(z_i-z_j)\,\prod_ip(z_i)\Bigr|^2 .
\]
This function has degree at most $d-1+M$ in each $z_i$ and in each $\ol{z_i}$, and $d-1+M+k=T-1$. On the unit circle, both integrands are thus combinations of the powers $z_i^m$ with $\abs{m}\le T-1$ in each variable, and the integral over each variable is equal to the mean over the $T$-th roots of unity. Now $p$ vanishes at the $T$-th roots of unity outside of $\Omega$, so only the points with $z_1,\dots,z_d\in\Omega$ contribute to the two sums. Since $\abs{1-\omega}\le\pi Q/T$ for $\omega\in\Omega$, we have $H_k(W)\le(\pi Q/T)^{2k}$ at these points, and hence the ratio is at most $(\pi Q/T)^{2k}$.
\end{proof}

\begin{proof}[Proof of \cref{lem:cov-probe}]
We first describe how a Slater determinant is prepared. Let $u_1,\dots,u_r$ be orthonormal functions on $\{0,\dots,L\}$, and suppose that a circuit implements an isometry that maps the label $a$ to $\sum_xu_a(x)\ket x$. We prepare the antisymmetric state
\[
\frac1{\sqrt{r!}}\sum_\sigma\operatorname{sgn}(\sigma)\ket{\sigma(1),\dots,\sigma(r)}
\]
on $r$ registers, where $\sigma$ runs over the permutations of $\{1,\dots,r\}$, with $\poly(r)$ gates~\cite{berry2018antisymmetrization}, and apply the isometry to each register. The registers now hold
\[
\frac1{\sqrt{r!}}\sum_{x_1,\dots,x_r}\det\bigl[u_a(x_j)\bigr]_{a,j}\,\ket{x_1,\dots,x_r},
\]
where the sum runs over all tuples in $\{0,\dots,L\}^r$. The amplitudes are antisymmetric, so they vanish unless the entries are distinct. We sort the registers in decreasing order with a sorting network and keep the outcomes of its comparators in a register $\ket\omega$. For distinct entries, $\omega$ only depends on the permutation $\sigma$ that sorts the tuple, and by the antisymmetry of the amplitudes the state becomes
\[
\sum_{x_1>\dots>x_r}\det\bigl[u_a(x_j)\bigr]_{a,j}\,\ket{x_1,\dots,x_r}\ \otimes\ \frac1{\sqrt{r!}}\sum_\sigma\operatorname{sgn}(\sigma)\ket{\omega(\sigma)} .
\]
The second factor does not depend on the first and is discarded. Subtracting $r-j$ from the register $j$ yields $\lambda$ with the amplitudes \eqref{eq:cov-window}. It remains to implement the isometry for an orthonormal basis of $\calU_p$. Note that any orthonormal basis may be used, since a change of the basis multiplies all weights by the same phase.

(a) Let $p(z)=(1+z)^M$ and $q=d-r\ge1$, and let $w(x)=\binom{x+q}{x}$, which is the weight of the Hahn polynomials on $\{0,\dots,L\}$ with the parameters $(\alpha,\beta)=(q,0)$ (\cref{sec:opt}). Since $x!/(x+q)!=1/(q!\,w(x))$, the functions of \cref{lem:cov-det} are $v_j(x)=\binom M{x-j}/\sqrt{q!\,w(x)}$. For a polynomial $b$ of degree at most $M-1$, we therefore have
\[
\sum_{x=0}^L(-1)^x\,v_j(x)\,\sqrt{w(x)}\;b(x)=\frac{(-1)^j}{\sqrt{q!}}\sum_{t=0}^M(-1)^t\binom Mt\,b(j+t)=0,
\]
because the difference of order $M$ of a polynomial of degree less than $M$ vanishes. The functions $(-1)^xu(x)$ with $u\in\calU_p$ are therefore orthogonal to the functions $\sqrt{w}\,b$, which span the first $M$ columns of the Hahn transform \eqref{eq:hahn-transform}. Since $\calU_p$ has the dimension $r=L+1-M$, they span its last $r$ columns, and
\[
u_a(x)=(-1)^x\,\bra x\mathrm{Hahn}^{q,0}_L\ket{M-1+a},\qquad1\le a\le r,
\]
is an orthonormal basis of $\calU_p$. The isometry is the circuit of \cref{cor:hahn}, applied to the label $M-1+a$, followed by the sign $(-1)^x$, with $\poly(\log(M+d),\log(1/\eta))$ gates for each of the $r$ registers.

(b) Let $\zeta=\ee^{2\pi\ii/T}$ and $s_0=-\floor{Q/2}$. For a vector $b\in\C^Q$, let $u(x)=T^{-1/2}\sum_{i=0}^{Q-1}b_i\,\zeta^{-(s_0+i)x}$ for $x\in\Z_T$, which is a combination of the $Q$ Fourier modes of \cref{sec:cov-windows}. The map $b\mapsto u$ is an isometry, and the polynomial $F(z)=\sum_{x=0}^{T-1}u(x)z^x$ takes the values $F(\zeta^{s_0+i})=\sqrt T\,b_i$ and vanishes at the other $T$-th roots of unity, which are the roots of $p$. The function $u$ vanishes at the sites $T-h$ with $1\le h\le k$ if and only if the polynomial $\sum_ib_iy^i$ vanishes at the $k$ points $\zeta^h$, that is, if and only if it is a multiple of $p_0(y)=\prod_{h=1}^k(y-\zeta^h)$. In this case $F$ has a degree of at most $T-k-1=L$, so that $F=p\,h$ with $\deg h<d$. Hence these functions $u$ form the space $\calU_p$, which has the dimension $Q-k=d$, and they are the images of the coefficient vectors of the polynomials $y^ap_0(y)$ with $0\le a<d$. The coefficients of $p_0$ are bounded by $2^k$ in total, and its leading coefficient is one. The matrix of these $d$ vectors therefore has a norm of at most $Q\,2^k$ and contains a triangular block with a unit diagonal, so that its smallest singular value is at least $(Q\,2^k)^{1-d}$ by the Cauchy--Binet formula. An orthonormal basis of the span of these vectors is thus computed classically to any accuracy $\eta'$ in time $\poly(Q,\log T,\log(1/\eta'))$. Let $\Theta$ be a unitary on $\C^Q$ whose first $d$ columns are the vectors of this basis, which is implemented with $\poly(Q,\log(1/\eta'))$ gates. The isometry applies $\Theta$ to the label, adds $s_0$ modulo $T$, and applies the quantum Fourier transform over $\Z_T$ in the form $\ket j\mapsto T^{-1/2}\sum_x\zeta^{-jx}\ket x$.

(c) For $r=1$, the set $\mathrm P_1(\lambda)$ has a single element. For $r\ge2$, we apply the circuit of \cref{cor:cov-pairs} for the group $U(r)$ with the bandlimit $M$ to the weight $(\lambda_1,\dots,\lambda_r)$. This yields the maximally entangled state of two registers that hold a pattern of $U(r)$. Appending the rows $(\lambda_1,\dots,\lambda_r,0,\dots,0)$ of the lengths $r,\dots,d-1$ to both patterns maps the patterns of $U(r)$ bijectively to $\mathrm P_r(\lambda)$.
\end{proof}

\begin{proof}[Proof of \cref{thm:tomography}\textup{(b)}, step (3)]
Let $n$ be the measured size, let $n_r=n$, and for $c=r,\dots,1$ let $m_c=\floor{n_c/c}$ and $n_{c-1}=n_c-m_c$, so that $m_1+\dots+m_r=n$. Every partition $\lambda$ of $n$ with at most $r$ rows has a pattern $b(\lambda)$ of $U(r)$ with the weight $(m_1,\dots,m_r)$. Indeed, let $b^{(r)}=\lambda$, and for $c=r,\dots,2$ let $b^{(c-1)}$ be obtained from $b^{(c)}$ by removing $m_c$ boxes: starting with the last row, we remove from each row as many boxes as the interlacing conditions allow, until $m_c$ boxes are removed. Since $b^{(c)}$ has $n_c$ boxes in $c$ rows, its last row has at most $m_c$ boxes and its first row has at least $m_c$ boxes. Hence the last row is removed completely, and $b^{(c-1)}$ has $n_{c-1}$ boxes in $c-1$ rows. We compute $b(\lambda)$ from $\lambda$ and apply the inverse of the circuit of \cref{thm:schur} for $\mathrm{How}_{d,r}$ to the registers $\ket{\lambda,a,b(\lambda)}$. This moves the register $\ket{\lambda,a}$ to an array of bosons with $d$ rows and $r$ columns, whose columns are $r$ registers of bosons with the occupations $m_1,\dots,m_r$, since these are the entries of the weight of the column pattern (\cref{sec:sch-def}). The rows $r+1,\dots,d$ of the array are empty, because the weight of $a$ vanishes in these coordinates, so every register only occupies its first $r$ modes. We apply the query to each register, apply the circuit for $\mathrm{How}_{d,r}$, and uncompute $b(\lambda)$. On the occupied modes, the queries act as $\Sym^{m_c}(g)$, and the Howe transform intertwines the product of these operators with $\pi_\lambda(g)$ on the register $\ket{\lambda,a}$. Note that the occupations only depend on $n$.
\end{proof}

We now turn to the lower bounds. Throughout, we consider a procedure as in \cref{thm:tomography-lower}. We may assume that it has countably many outcomes $y$, and we write $\calE_y$ for the channel that it outputs for the outcome $y$. We say that $y$ is \emph{successful} for an isometry $V$ if $\calE_y$ is within diamond distance $\eps$ of the channel of $V$. We write $\dd V$ for the invariant probability measure on the set of isometries from $\C^r$ to $\C^d$, which is the distribution of $h_{[r]}$ for a Haar random $h\in U(d)$, and $\operatorname{vol}$ for the measure of a set. The proofs use the following four lemmas.

\begin{lemma}[Polynomial amplitudes]\label{lem:cov-poly}
There are functions $f_y$ of the matrix $V$ with values in a Hilbert space, whose components are homogeneous polynomials of degree $N$ in the entries of $V$, such that the outcome $y$ occurs with probability $\norm{f_y(V)}^2$ for every isometry $V$.
\end{lemma}
\begin{proof}
After enlarging the reference system, the operations between the queries are isometries $A_0,\dots,A_N$, and the final measurement consists of orthogonal projections $\Pi_y$. The outcome $y$ then occurs with probability $\norm{f_y(V)}^2$ for $f_y(V)=\Pi_yA_N(V\otimes I)A_{N-1}\cdots(V\otimes I)A_0\,\psi_0$, where $\psi_0$ is the initial state. Each of the $N$ queries contributes one factor that is linear in the entries of $V$.
\end{proof}

A query to the inverse would contribute the complex conjugates of the entries, and a controlled query a polynomial that is not homogeneous. The next lemma is the dimension count.

\begin{lemma}[Dimension count]\label{lem:cov-volume}
Suppose that for every outcome $y$, the set of the isometries for which $y$ is successful has a measure of at most $v$. Then the probability of success, averaged over $V$ with respect to $\dd V$, is at most $\binom{N+rd-1}{N}\,v$.
\end{lemma}
\begin{proof}
Let $\calP$ be the space of the restrictions of the homogeneous polynomials of degree $N$ to the set of isometries, and let $M\le\binom{N+rd-1}{N}$ be its dimension. For an orthonormal basis $e_1,\dots,e_M$ of $\calP$ in $L^2(\dd V)$, the function $\sum_i\abs{e_i(V)}^2$ does not depend on the choice of the basis. The space $\calP$ and the measure are invariant under the maps $V\mapsto hV$ with $h\in U(d)$, which act transitively, so this function is constant, and its integral is $M$. By the Cauchy--Schwarz inequality, $\abs{f(V)}^2\le M\int\abs{f}^2\dd V$ for all $f\in\calP$ and all $V$. We apply this to the components of $f_y$ and integrate over the set $S_y$ of the isometries for which $y$ is successful. The average probability of success is $\sum_y\int_{S_y}\norm{f_y}^2\dd V\le Mv\sum_y\int\norm{f_y}^2\dd V=Mv$.
\end{proof}

\begin{lemma}[Columns of a successful outcome]\label{lem:cov-cap}
Let $\calE$ be a channel and $i\le r$, and let $a_i$ be a unit eigenvector of $\calE(\ket i\bra i)$ for its largest eigenvalue. If $\calE$ is within diamond distance $\eps<1$ of the channel of an isometry $V$, then the column $v_i=V\ket i$ satisfies $\abs{\langle a_i,v_i\rangle}^2\ge1-\eps^2/2$.
\end{lemma}
\begin{proof}
Let $\rho=\calE(\ket i\bra i)$ and $v=v_i$, so that $\norm*{\rho-vv^\dagger}_1\le\eps$ and $\langle v,\rho v\rangle\ge1-\eps/2>\tfrac12$. Let $\kappa>\tfrac12$ be the largest eigenvalue of $\rho$ and $t=1-\abs{\langle a_i,v\rangle}^2$. Since all other eigenvalues are at most $1-\kappa$, we have $\langle v,\rho v\rangle\le\kappa(1-t)+(1-\kappa)t$, which implies $t<\tfrac12$. Write $v=\sqrt{1-t}\,\ee^{\ii\phi}a_i+\sqrt t\,b$ with a unit vector $b$ that is orthogonal to $a_i$, and let $O=\ee^{\ii\phi}a_ib^\dagger+\ee^{-\ii\phi}ba_i^\dagger$, which has the operator norm $1$. Then $\operatorname{Tr}(O\rho)=0$ because $a_i$ is an eigenvector of $\rho$, and $\langle v,Ov\rangle=2\sqrt{t(1-t)}$. Hence $2\sqrt{t(1-t)}\le\eps$, and with $t<\tfrac12$ this gives $t\le\eps^2/2$.
\end{proof}

For a unit vector $a$ and $\tau\in(0,1)$, we call the set of the unit vectors $v$ with $\abs{\langle a,v\rangle}^2\ge1-\tau$ the \emph{cap} around $a$ with the parameter $\tau$.

\begin{lemma}[Polynomials on a sphere]\label{lem:cov-sphere}
Let $q\ge1$, let $S$ be the unit sphere of $\C^{q+1}$ with its uniform measure, and let $\calC\subseteq S$ be a cap with the parameter $\tau$. Let $f=\sum_kf_k$ be a nonzero polynomial on $S$ with values in a Hilbert space, where the components of $f_k$ are homogeneous polynomials of degree $k$ in the coordinates of $v$, and let $p_k=\int_S\norm{f_k}^2/\int_S\norm{f}^2$. Then $\sum_kp_k=1$, and
\[
\int_\calC\norm{f}^2\le\sum_kp_k\,\frac{(k+q)\,\tau}{q}\int_S\norm{f}^2,\qquad
\int_{S\setminus\calC}\norm{f}^2\ge\sum_kp_k\,(1-\tau)^{k+1}\int_S\norm{f}^2 .
\]
\end{lemma}
\begin{proof}
We choose orthonormal coordinates $z_0,\dots,z_q$ with $z_0=\langle a,v\rangle$, where $a$ is the center of the cap, and expand $f$ in the monomials $z^\gamma=\prod_iz_i^{\gamma_i}$. The sets $S$, $\calC$ and $S\setminus\calC$ are invariant under the phases of the coordinates, so distinct monomials are orthogonal on each of them. It therefore suffices to consider a single monomial of degree $k$. Under the uniform measure, the vector $(\abs{z_0}^2,\dots,\abs{z_q}^2)$ is uniformly distributed on the simplex. Weighted by $\abs*{z^\gamma}^2$, it has a Dirichlet distribution with the parameters $\gamma_i+1$, and $\abs{z_0}^2$ has the beta distribution with the parameters $(\gamma_0+1,\,q+k-\gamma_0)$. A beta distribution increases stochastically in its first parameter and decreases in its second, and $\gamma_0\le k$. The fraction of the mass of the monomial in $\calC$ is therefore at most the probability that a beta variable with the parameters $(k+1,q)$ is at least $1-\tau$. This variable is distributed as the $(k+1)$-st smallest of $k+q$ independent uniform variables, so this is the probability that at least $q$ of them are at least $1-\tau$, which is at most $(k+q)\tau/q$ by Markov's inequality. The fraction of the mass outside of $\calC$ is at least the probability that a beta variable with the parameters $(k+1,1)$ is less than $1-\tau$, which is $(1-\tau)^{k+1}$.
\end{proof}

\begin{proof}[Proof of \cref{thm:tomography-lower}]
Since the procedure succeeds with probability at least $1-\delta\ge\tfrac23$ for every $V$, it also does so on average. We prove a bound that holds for all $\eps$, and then the two terms of each of the two cases.

\emph{A bound for all $\eps$.} By \cref{lem:cov-cap}, an outcome $y$ is successful for $V$ only if each column $v_i$ lies in a cap with the parameter $\tau=\eps^2/2<\tfrac12$ around a vector that only depends on $y$. Under the invariant measure, the column $v_i$ is uniformly distributed on the unit sphere of the orthogonal complement of the previous columns, which has the dimension $d-i+1$, and it lies in the cap with a conditional probability of at most $\tau^{d-i}$. The set of the isometries for which $y$ is successful therefore has a measure of at most $2^{-r(2d-r-1)/2}\le2^{-rd/4}$. The first bound is at most $\tfrac12$, which excludes $N=0$ by \cref{lem:cov-volume}, and for $N\ge1$ the lemma gives $\tfrac23\le\binom{N+rd}{N}2^{-rd/4}\le(\ee(1+rd/N))^N\,2^{-rd/4}$. This implies $N\ge rd/40$. Indeed, for $rd<8$ there is nothing to show. For $rd\ge8$ and $N<rd/40$, the right-hand side would be at most $\bigl((41\ee)^{1/40}\,2^{-1/4}\bigr)^{rd}<\tfrac23$, because $(\ee(1+rd/N))^N$ increases in $N$.

\emph{Unitaries, the term $d^2/\eps$.} Let $r=d$ and $\eps\le1/(6\ee)$. If $y$ is successful for $g_0$ and for $g$, then the channels of $g_0$ and $g$ are within diamond distance $2\eps$. Applying them to the equal superposition of two eigenvectors of $u=g_0^{-1}g$ shows that any two eigenvalues of $u$ are within distance $2\eps$ of each other. By Weyl's integration formula, the set of these $u$ has a Haar measure of at most $(2\eps)^{d(d-1)}\eps^{d-1}\le(2\eps)^h$ with $h=d^2-1$: the squared Vandermonde determinant is at most $(2\eps)^{d(d-1)}$, and each eigenangle after the first is restricted to a fraction of at most $\eps$ of the circle. By \cref{lem:cov-volume} and $\binom{N+h}{h}\le(\ee(1+N/h))^h$, we obtain $\tfrac23\le(2\ee\eps(1+N/h))^h$, and hence $N\ge h/(6\ee\eps)$. For larger $\eps$, the first bound gives $N\ge d^2/40$.

\emph{The degrees in the columns.} For the remaining terms, we decompose $f_y$ according to its degrees in the columns of $V$. Since the measure $\dd V$ is invariant under the phases of the columns, the parts of $f_y$ with different degrees $(k_1,\dots,k_r)$ in the $r$ columns are orthogonal, and $k_1+\dots+k_r=N$. Let $\ol k_i$ be the mean of the degree in the column $i$ with respect to the squared norms of these parts, summed over $y$, so that $\sum_i\ol k_i=N$.

\emph{Unitaries, the term $d\log(1/\delta)/\eps$.} Let $r=d$. Fix $i$ with $\ol k_i\le N/d$, some $j\ne i$, and all columns but $v_i$. Then $v_i=za$ with a fixed unit vector $a$ and a uniformly distributed phase $z=\ee^{\ii t}$, and $f_y$ is a polynomial in $z$, whose part of degree $k$ is the part of $f_y$ of degree $k$ in the column $i$. If $y$ is successful, then the number $\langle a|\calE_y(\ket i\bra j)|v_j\rangle$ is within $\eps$ of $z$, since the diamond norm bounds the trace norm of the image of $\ket i\bra j$. The values of $t$ for which $y$ is successful therefore lie in an arc $I_y$ of length at most $2\arcsin\eps\le\pi\eps$. We now evaluate $f_y$ inside the unit disk. Let $\varrho=\ee^{-10\eps}$, let $P_\varrho(t)=(1-\varrho^2)/\abs*{1-\varrho\,\ee^{\ii t}}^2$ be the Poisson kernel, whose integral with respect to $\dd t/2\pi$ is $1$, and let $P_\varrho*h$ denote the convolution with respect to this measure. Since $P_\varrho\le(1+\varrho)/(1-\varrho)\le1+1/(5\eps)$, the indicator function of the arc satisfies $P_\varrho*1_{I_y}\le\tfrac\eps2\bigl(1+\tfrac1{5\eps}\bigr)\le\tfrac35$ at every point. Let $p_y(t)=\norm*{f_y(\ee^{\ii t})}^2$, and for $b\ge0$ let $w_y$ be the function that is equal to $1$ on $I_y$ and to $\ee^b$ on its complement, so that $P_\varrho*\log w_y\ge\tfrac25\,b$. The function $\log\norm{f_y(z)}^2$ is subharmonic, since it is the logarithm of a sum of squared moduli of holomorphic functions, and is therefore bounded by the Poisson integral of its boundary values. Together with Jensen's inequality, this gives
\[
\norm*{f_y(\varrho\,\ee^{\ii t})}^2\ \le\ \exp\bigl((P_\varrho*\log p_y)(t)\bigr)\ \le\ \ee^{-2b/5}\,\exp\bigl((P_\varrho*\log(p_yw_y))(t)\bigr)\ \le\ \ee^{-2b/5}\,\bigl(P_\varrho*(p_yw_y)\bigr)(t).
\]
We sum over $y$ and average over $t$ and over the other columns. On the left-hand side, the part of degree $k$ is multiplied by $\varrho^k$, and the parts are orthogonal. We thus obtain the mean of $\varrho^{2k_i}$, which is at least $\varrho^{2\ol k_i}\ge\ee^{-20\eps N/d}$ by the convexity of the exponential function. On the right-hand side, the convolution does not change the integral, and $t$ lies outside of $I_y$ with probability at most $\delta$, since the outcome is then not successful. With $\ee^b=1/\delta$, we obtain
\[
\ee^{-20\eps N/d}\ \le\ \ee^{-2b/5}\,\bigl(1-\delta+\delta\,\ee^b\bigr)\ \le\ 2\,\delta^{2/5},
\]
that is, $N\ge d\,(2\log(1/\delta)-4)/(100\,\eps)$. For $\delta\le\ee^{-4}$ this is at least $d\log(1/\delta)/(100\,\eps)$, and for larger $\delta$ the term $d\log(1/\delta)/\eps$ is at most twice the term $d^2/\eps$.

\emph{Isometries, the term $r\log(1/\delta)/\eps^2$.} Let $r<d$ and $q=d-r$. Fix $i$ with $\ol k_i\le N/r$, and fix all columns but $v_i$. Then $v_i$ is uniformly distributed on the unit sphere of a space of dimension $q+1$, and $f_y$ is a polynomial on this sphere. By \cref{lem:cov-cap}, $y$ is successful only if $v_i$ lies in a cap of this sphere with the parameter $\tau=\eps^2/2$, whose center is the normalized projection of the vector $a_i$ of \cref{lem:cov-cap} for $\calE_y$, and $y$ is never successful if this projection vanishes. By the second bound of \cref{lem:cov-sphere}, summed over $y$ and averaged over the other columns, and by Jensen's inequality, the probability of failure satisfies
\[
\delta\ \ge\ \Bigl(1-\frac{\eps^2}2\Bigr)^{\ol k_i+1}\ \ge\ \Bigl(1-\frac{\eps^2}2\Bigr)^{N/r+1} .
\]
Since $-\log(1-\eps^2/2)\le\eps^2\log2$ and $\delta\le\tfrac13$, this gives $N\ge r\log(1/\delta)/(2\eps^2)$.

\emph{Isometries, the term $rd/\eps^2$.} Let $r<d$ and $\eps\le\tfrac14$. For each outcome $y$ that is successful for some isometry, we fix such an isometry $V_y$ and let $P_y=I-V_yV_y^\dagger$. If $y$ is also successful for $V$, then the channels of $V$ and $V_y$ are within diamond distance $2\eps$, which implies $\norm{P_yVx}\le\eps$ for every unit vector $x$. Since $P_yV$ has a rank of at most $\min(r,q)$, we obtain $\norm{P_yV}_F^2\le\min(r,q)\,\eps^2$. We call the column $v_i$ \emph{good} if $\norm{P_yv_i}^2\le2\min(r,q)\,\eps^2/r$, which holds for at least half of the columns. Now fix $i$ and all columns but $v_i$, such that $y$ is successful for some choice of $v_i$, and let $\calH$ be the orthogonal complement of these columns. The matrix $V'$ of these columns satisfies $\norm{P_yV'}\le\eps$. Since
\[
 (P_y|_{\calH})(P_y|_{\calH})^\dagger=P_y-P_yV'V'^\dagger P_y\ge(1-\eps^2)P_y,
\]
the restriction of $P_y$ to $\calH$ maps a space of dimension $q+1$ onto a space of dimension $q$, and its nonzero singular values are at least $\sqrt{1-\eps^2}$. Its kernel is spanned by a unit vector $\xi$, and $\norm{P_yv}^2\ge(1-\eps^2)(1-\abs{\langle\xi,v\rangle}^2)$ for all unit vectors $v\in\calH$. Hence a good column lies in the cap around $\xi$ with the parameter $\tau=2\min(r,q)\,\eps^2/(r(1-\eps^2))$. By the first bound of \cref{lem:cov-sphere}, the probability that the outcome is successful and that the column $i$ is good is at most $(\ol k_i+q)\tau/q$. Summing over $i$, we obtain
\[
\frac r2\cdot\frac23\ \le\ \frac{(N+rq)\,\tau}{q},
\]
and with $\eps\le\tfrac14$ this gives $N\ge\tfrac3{32}\,r\max(r,q)/\eps^2\ge\tfrac3{64}\,rd/\eps^2$. For larger $\eps$, the first bound gives $N\ge rd/40$.

These bounds together imply the theorem.
\end{proof}

\begin{proof}[Proof of \cref{cor:channel-confidence}]
\emph{Upper bound.} We call an isometry $V\colon\C^r\to\C^d\otimes\C^s$ a dilation of a channel $\calE$ if $\calE(\rho)=\operatorname{Tr}_{\C^s}V\rho V^\dagger$. Suppose first that the queries are to a dilation $V$. We apply the procedure of \cref{thm:tomography}(a) with $ds$ in place of $d$, and output the channel with the dilation $\wh V$. The partial trace does not increase the diamond distance, so this channel is within diamond distance $\eps$ of $\calE$ with probability at least $1-\delta$, for every dilation of $\calE$. The procedure measures the number $n\le N$ of its queries before it makes them. We let it make further queries on fixed inputs and discard their outputs, also if one of its tests fails, so that it always makes $N$ queries in parallel. Whether an outcome is successful only depends on $\calE$. By~\cite[Theorem~3.3]{chen2026channel}, there is therefore a procedure with $N$ parallel queries to $\calE$ itself and the same guarantee. It simulates the queries to a random dilation of $\calE$, the same for all of them, from the queries to $\calE$~\cite{girardi2025random,yoshida2025random}.

\emph{Lower bound.} For $\eps\le\eps_0$ and a failure probability of $\tfrac13$, lower bounds of the order $r\,ds/\eps$ for $ds=r$ and $r\,ds/\eps^2$ for $ds>r$ are known~\cite[Corollary~1.3]{chen2026boundary}. It remains to prove the terms with $\delta$, which we do for all $\eps\le\tfrac14$ and $\delta\le\tfrac13$. We consider a procedure as in \cref{thm:tomography-lower} that makes $N$ queries to the channel, and we use the notation of the proof of that theorem.

For $s=1$, the channel is that of an isometry, and the claim is \cref{thm:tomography-lower}. For $s\ge2$ and $r\le2$, we have $ds>r$. The channel that discards its input and prepares a pure state $v\in\C^d$ has the Kraus operators $v\bra i$ with $i\le r$, so its Kraus rank is $r\le s$. A query to this channel is simulated with one copy of $v$, and the image of a fixed input under the reported channel is an estimate of the state with the same error. The claim thus follows from \cref{thm:tomography-lower} for $r=1$.

Now let $r\ge3$. Let $m=\floor{r/3}$, and let $n=m$ if $ds=r$ and $n=m+1$ if $ds>r$. We encode an isometry $W\colon\C^m\to\C^n$ into a channel in such a way that an estimate of the channel determines $W$. Let $X$ be the permutation matrix on $\C^d$ that exchanges the level $j$ with the level $j+\floor{d/2}$ for all $j\le\floor{d/2}$ and fixes the remaining level if $d$ is odd, and let $J\colon\C^n\to\C^d\otimes\C^s$ be a fixed isometry whose range only involves the first $\floor{d/2}$ levels of $\C^d$. It exists since $n\le\ceil{ds/3}\le\floor{d/2}\,s$. The ranges of $J$ and of $(X\otimes I)J$ are orthogonal. We write $\C^r=\C^m\oplus\C^n\oplus\C^{r-m-n}$, which is possible since $m+n\le2m+1\le r$, and let
\[
V_W=\bigl(\,JW\quad(X\otimes I)J\quad R\,\bigr)
\]
in these blocks, where the columns of $R$ are fixed, orthonormal, and orthogonal to the ranges of $J$ and of $(X\otimes I)J$. They exist since $2n+(r-m-n)=r+n-m\le ds$. Then $V_W$ is an isometry, and we let $\calE_W$ be the channel with this dilation. For a channel $\calE$, let $\calE^\dagger$ denote its adjoint with respect to the trace, so that $\calE_W^\dagger(X)=V_W^\dagger(X\otimes I)V_W$. Since $X^2=I$, the block of this matrix with the rows of the second and the columns of the first summand is
\[
\bigl((X\otimes I)J\bigr)^\dagger(X\otimes I)\,JW=J^\dagger JW=W .
\]
For an outcome $y$, let $B_y$ be the same block of $\calE_y^\dagger(X)$. If $y$ is successful for $\calE_W$, then
\[
\norm{B_y-W}\le\norm*{\calE_y^\dagger(X)-\calE_W^\dagger(X)}\le\eps,
\]
since $X$ is Hermitian with norm one, so that its expectation values in the outputs of the two channels differ by at most $\eps$ for every input state.

We now bound $N$. As in \cref{lem:cov-poly}, with a separate copy of $\C^s$ for every query, on which the later operations do not act, the outcome $y$ occurs with probability $\norm{f_y(W)}^2$, where the components of $f_y$ are polynomials in the entries of $W$. Their degree is at most $N$, since every query contributes a factor $V_W$, which is affine in $W$. Let $W$ be distributed according to the invariant measure. We decompose $f_y$ according to its degrees in the $m$ columns of $W$ as in the proof of \cref{thm:tomography-lower}, so that the mean degrees satisfy $\sum_i\ol k_i\le N$. We fix $i$ with $\ol k_i\le N/m$ and all columns of $W$ but $W\ket i$.

If $ds=r$, then $W$ is unitary and $W\ket i=za$ with a fixed unit vector $a$ and a uniformly distributed phase $z$. If $y$ is successful, the number $\langle a|B_y|i\rangle$ is within $\eps$ of $z$, so that $z$ lies in an arc $I_y$ of length at most $\pi\eps$ that only depends on $y$ and on the fixed columns. We now follow the argument for unitaries in the proof of \cref{thm:tomography-lower}, with the same $\varrho=\ee^{-10\eps}$ and $\ee^b=1/\delta$. Since $\eps\le\tfrac14$, we have $P_\varrho*1_{I_y}\le\tfrac\eps2+\tfrac1{10}\le\tfrac14$, so that $P_\varrho*\log w_y\ge\tfrac34\,b$, and we obtain
\[
\ee^{-20\eps N/m}\ \le\ \ee^{-3b/4}\,\bigl(1-\delta+\delta\,\ee^b\bigr)=(2-\delta)\,\delta^{3/4}\ \le\ \delta^{1/4},
\]
where the last step uses $\delta\,(2-\delta)^2\le\tfrac{25}{27}$ for $\delta\le\tfrac13$. Hence $N\ge m\log(1/\delta)/(80\,\eps)$.

If $ds>r$, then $W\ket i$ is uniformly distributed on the unit sphere of a space of dimension two. If $y$ is successful, it is within distance $\eps$ of the projection of $B_y\ket i$ onto this space. This projection does not vanish, and $W\ket i$ lies in the cap with the parameter $\eps^2$ around its normalization. As in the proof for isometries, the second bound of \cref{lem:cov-sphere} and Jensen's inequality give $\delta\ge(1-\eps^2)^{N/m+1}$. Since $-\log(1-\eps^2)\le\eps^2/(1-\eps^2)$ and $\log(1/\delta)\ge1$, this implies $N\ge m\log(1/\delta)/(2\eps^2)$ for $\eps\le\tfrac14$. Since $m\ge r/5$, this proves the corollary.
\end{proof}

\subsection{Proofs for the lattice gauge theory}\label{app:lgt}

In this appendix, we complete the proofs of \cref{sec:lgt}: the implementation of the rotation of the colours in \cref{cor:lgt-terms}, the proof of \cref{lem:lgt-truncation}, and the proof of \cref{thm:lgt-sim}.

We begin with the rotation of the colours. On the Fock space of the modes $\psi_1,\dots,\psi_N$ of a site, a unitary matrix $g=\ee^X$ acts by $\mathsf V(g)=\exp\bigl(\sum_{c,c'}X_{cc'}\,\psi_c^\dagger\psi_{c'}\bigr)$, which satisfies $\mathsf V(g)\,\psi_c^\dagger\,\mathsf V(g)^\dagger=\sum_{c'}g_{c'c}\,\psi_{c'}^\dagger$ and $\mathsf V(gg')=\mathsf V(g)\mathsf V(g')$. For the factors of \eqref{eq:givens}, this gives $\mathsf V(\diag(\ee^{\ii\theta_1},\dots,\ee^{\ii\theta_N}))=\prod_c\ee^{\ii\theta_c\psi_c^\dagger\psi_c}$ and
\[
\mathsf V\bigl(K_{ij}(\chi,\phi)\bigr)=\ee^{\ii\phi\,\psi_j^\dagger\psi_j}\;\exp\!\bigl(\chi\,(\psi_j^\dagger\psi_i-\psi_i^\dagger\psi_j)\bigr)\;\ee^{-\ii\phi\,\psi_j^\dagger\psi_j},
\]
since $K(\chi,\phi)=\diag(1,\ee^{\ii\phi})\,K(\chi,0)\,\diag(1,\ee^{-\ii\phi})$. At a grid point, the angles $\chi_{ij}$, $\phi_{ij}$ and $\theta_i$ are affine functions of the integers of the address by \eqref{eq:grid} and \eqref{eq:ud-grid}, with $O(\log(B+N))$ bits each. A rotation by such an angle, controlled on the address, is a product of rotations by fixed angles, each controlled on one bit. The controlled rotation $C_{\mathsf V}$ of \cref{cor:lgt-terms} is therefore exact up to the synthesis of $O(N^2\log(B+N))$ gates, each of which acts on two modes of the site.

\begin{proof}[Proof of \cref{lem:lgt-truncation}]
We may assume that $t\ge0$, that $\norm{\psi}=1$ and that $B_0$ is an integer. Let $\phi(s)=\ee^{-\ii sH^{(B)}}\psi$, which remains in the finite-dimensional range of $\Pi_B$ and hence in the domain of $H$. Since $H_E$ and $H_m$ commute with $\Pi_B$, we have $(H-H^{(B)})\,\phi(s)=(I-\Pi_B)\,H_{\mathrm{int}}\,\phi(s)$ with $H_{\mathrm{int}}=H_B+H_{\mathrm{hop}}$, and differentiating $\ee^{\ii sH}\phi(s)$ gives
\begin{equation}\label{eq:lgt-duhamel}
\norm{\ee^{-\ii tH}\psi-\phi(t)}\le\int_0^t\norm{(I-\Pi_B)\,H_{\mathrm{int}}\,\phi(s)}\dd{s} .
\end{equation}
Fix a link $e$, and let $A$ be the sum of the terms of $H_{\mathrm{int}}$ that contain $e$. Every link is contained in at most $2d_s$ terms, so $\norm{A}\le J$ with $J=2d_sJ_{\mathrm{int}}$. By \cref{lem:products}, a link variable and its adjoint raise $\lambda_1$ by at most one, and hence they also lower it by at most one. Thus $A$ changes $\lambda_1$ on the link $e$ by at most one, and the other terms of $H$ do not change it. For $j\ge0$, let $R_j$ be the projector onto the states in which the link $e$ satisfies $\lambda_1\ge B_0+j$. It commutes with $\Pi_B$ and with all terms of $H^{(B)}$ other than those of $A^{(B)}$, and $R_jA^{(B)}(I-R_j)=R_jA^{(B)}(I-R_j)R_{j-1}$ for $j\ge1$. Hence
\[
\frac{\dd}{\dd s}\,R_j\phi=-\ii\,R_jH^{(B)}R_j\,(R_j\phi)-\ii\,R_jA^{(B)}(I-R_j)\,R_{j-1}\phi .
\]
The first term does not change the norm of $R_j\phi$, and $R_j\phi(0)=0$ for $j\ge1$. Therefore $\norm{R_j\phi(s)}\le J\int_0^s\norm{R_{j-1}\phi(u)}\dd u$, and by induction, starting from $\norm{R_0\phi}\le1$, we obtain $\norm{R_j\phi(s)}\le(Js)^j/j!$ for all $j\ge0$. In other words, the label of the link rises by at most one each time the interaction acts.

Now let $D=B-B_0$, and let $Q_e=R_{D+1}$ be the projector onto the states in which the link $e$ exceeds the cutoff. Since $\phi(s)$ lies in the range of $\Pi_B$ and only $A$ changes the label of $e$, we have $Q_eH_{\mathrm{int}}\,\phi(s)=Q_eA\,R_D\,\phi(s)$, whose norm is at most $J\,(Js)^D/D!$. The projectors $Q_e$ of the different links commute, and $I-\Pi_B\le\sum_eQ_e$. Hence $\norm{(I-\Pi_B)\,H_{\mathrm{int}}\,\phi(s)}^2\le\sum_e\norm{Q_eH_{\mathrm{int}}\,\phi(s)}^2$, and by \eqref{eq:lgt-duhamel},
\[
\norm{\ee^{-\ii tH}\psi-\phi(t)}\le\sqrt{\abs{E}}\int_0^tJ\,\frac{(Js)^D}{D!}\dd{s}=\sqrt{\abs{E}}\;\frac{(Jt)^{D+1}}{(D+1)!}\le\sqrt{\abs{E}}\;\ee^{\ee Jt-(D+1)}\le\eps .
\]
Here we used that $x^m/m!\le(\ee x/m)^m\le\ee^{\ee x-m}$ for $x\ge0$ and $m\ge1$, and that $D\ge\ee Jt+\ln(\sqrt{\abs{E}}/\eps)$ by the assumption on $B$.
\end{proof}

\begin{proof}[Proof of \cref{thm:lgt-sim}]
We describe the steps of the algorithm of~\cite[Appendix~E.1]{tong2022provably} and the points at which our construction enters.

\emph{Truncation.} Let $B=\ceil{B_0+6d_sJ_{\mathrm{int}}t+\ln(3\sqrt{\abs{E}}/\eps)}$. By \cref{lem:lgt-truncation}, replacing $H$ by $H^{(B)}$ changes the evolved state by at most $\eps/3$, and $\log B=O(\log\Theta+\log N)$, because $J_{\mathrm{int}}t\le N(g_{\mathrm{YM}}+g_{\mathrm{YM}}^{-1})^2(2+t/a_s)$. The links are stored in registers of labels with the bandlimit $B+1$.

\emph{Fermions.} The modes are mapped to qubits by the Jordan--Wigner transformation, with the modes of a site adjacent. On an open chain this suffices. In general, also for a periodic chain, the hopping terms are made local by auxiliary modes~\cite{verstraete2005mapping}, as in~\cite{haah2018lattice,tong2022provably}. We assign auxiliary Majorana operators $\gamma_{u,e}$ and $\gamma_{v,e}$ to the two ends of every link $e=(u\to v)$, and the code space is the common eigenspace with the eigenvalue $+1$ of the commuting operators $Z_e=\ii\gamma_{u,e}\gamma_{v,e}$. Each hopping term on $e$ is multiplied by $Z_e$, which acts as the identity on the code space. The product is even at both of its sites, so that its Jordan--Wigner string cancels. The operators $Z_e$ commute with the rotations $\mathsf V_v(g)$, which are even and only act on the $N$ modes of a single site. Hence \eqref{eq:lgt-hop} and the block-encoding of \cref{cor:lgt-terms}(b) hold with $Z_eA_e$ in place of $A_e$, which is again a sum of $2N$ Pauli strings.

\emph{Decomposition.} Every term preserves the code space of the auxiliary modes, and on valid labels the convention of \cref{sec:lgt-terms} for a single term agrees with the truncation of the Hamiltonian. We write $H^{(B)}=H_0+H_{\mathrm{int}}^{(B)}$, where $H_0=H_E^{(B)}+H_m$ is a sum of diagonal terms on single links and sites, and $H_{\mathrm{int}}^{(B)}$ is a sum of terms of norm at most $J_{\mathrm{int}}$, each of which is supported on a plaquette or on the two ends of a link. By~\cite[Lemma~6]{haah2018lattice}, applied to $H^{(B)}/J_{\mathrm{int}}$, and by~\cite[Lemma~13]{tong2022provably}, which shows that the terms of $H_0$ do not change the Lieb--Robinson velocity, the evolution for the time $t$ is approximated up to an error of $\eps/3$ by a product of $n_{\mathrm{blk}}=O(\abs{V}(J_{\mathrm{int}}t+1))$ evolutions $\ee^{\mp\ii\tau H^{(B)}_R}$ of the restrictions of $H^{(B)}$ to blocks $R$ of side length $\ell=O(\log(\abs{V}(J_{\mathrm{int}}t+1)/\eps))$, with $\tau=O(1/J_{\mathrm{int}})$. They are arranged in $O(J_{\mathrm{int}}t+1)$ layers of disjoint blocks.

\emph{Blocks.} We simulate each evolution $\ee^{\mp\ii\tau H^{(B)}_R}$ up to an error of $\eps_R=\eps/(3n_{\mathrm{blk}})$ by~\cite[Lemma~6]{low2018interaction}, with $H_{0,R}$ as the term that is fast-forwarded and $H^{(B)}_{\mathrm{int},R}$ as the interaction. The evolution under $H_{0,R}$, controlled on the time register of the algorithm, is a diagonal phase, which is computed from the labels with \eqref{eq:lgt-casimir} and from the occupations of the modes. The interaction consists of $O(\ell^{d_s})$ terms, and we write $\alpha_R=O(\ell^{d_s}J_{\mathrm{int}})$ for the sum of the normalizations of their block-encodings in \cref{cor:lgt-terms}. If $\tau\alpha_R\le\eps_R/4$, we omit the interaction, which changes the evolution by at most $\tau\,\lVert H^{(B)}_{\mathrm{int},R}\rVert\le\eps_R/4$, and only the diagonal phase remains. This includes the blocks without interaction terms, for example in the pure gauge theory on a chain. Otherwise, the interaction is block-encoded by a linear combination of these block-encodings, with the normalization $\alpha_R$ and with the relative error $\delta=\min\{\tfrac1{20},\,\eps_R/(4\tau\alpha_R)\}$ for every term: a register selects a term, its links and modes are moved to a workspace by controlled swaps, and the block-encoding of the term is applied there. The block-encoded interaction thus differs from $H^{(B)}_{\mathrm{int},R}$ by at most $\alpha_R\delta$, which changes the evolution by at most $\eps_R/4$. The algorithm of~\cite{low2018interaction} yields a circuit whose block is close to the evolution. We use it with the accuracy $\eps_R^2/36$, so that the circuit itself is within $\eps_R/2$ of the evolution, as in the proof of \cref{thm:opt-real}(a), and we allow an error of $\eps_R/4$ for the remaining gates. Since $\alpha_R\tau=O(\ell^{d_s})$, the algorithm applies both operations $O(\ell^{d_s})\cdot\operatorname{polylog}((1+\tau(\norm{H_{0,R}}+\alpha_R))/\eps_R)$ times. Here $\tau\norm{H_{0,R}}=O(\ell^{d_s}((g_{\mathrm{YM}}^2+g_{\mathrm{YM}}^4)NB^2+a_s\abs{m_{\mathrm f}}))$, since $c(\lambda)=O(NB^2+N^2B)$ by \eqref{eq:lgt-casimir}, so all logarithms are $O(\log\Theta+\log N)$, and a block costs $\poly(N,\log\Theta)$ gates. The block-encodings are of the form required by~\cite{low2018interaction}: the circuits of \cref{prop:lgt-block,cor:lgt-terms} conjugate a Hermitian block by one and the same circuit, so the block-encoded operators are exactly Hermitian, and by the tests of the labels they vanish outside the labels within the cutoff.

\emph{Cost.} The three errors add up to at most $\eps$. There are $n_{\mathrm{blk}}$ blocks, which gives the number of gates. The blocks of a layer act on disjoint registers and are simulated in parallel with separate work registers, which gives the depth. The circuit acts on $O(\abs{E}N^2\log B)$ qubits for the links, $O(\abs{V}(N+d_s))$ qubits for the fermions, and the work registers of the blocks.
\end{proof}

\subsection{Proofs for the hidden subgroup problem}\label{app:hsp}

In this appendix, we prove \cref{thm:hsp-axis}. Throughout, $d_j=2j+1$, $\sigma$ is the normalized area on the sphere $S^2$, $r=C/B$, and $b_s=4^{-s}\binom{2s}s$, which is of order $(s+1)^{-1/2}$. For $\omega\in S^2$ we choose $g_\omega\in SU(2)$ with $R(g_\omega)e_z=\omega$, where $e_z$ is the axis of the diagonal subgroup, and write $e_{j,\omega}=\Sym^{2j}(g_\omega)\ket{j,0}$ for the state $\ket{j,0}_\omega$. It does not depend on the choice of $g_\omega$, because the diagonal subgroup fixes $\ket{j,0}$. The matrix coefficient of the vector $\ket{j,0}$ is a Legendre polynomial~\cite{varshalovich1988angularmomentum}, so that
\begin{equation}\label{eq:hsp-legendre}
\langle e_{j,\nu},e_{j,\omega}\rangle=P_j(\nu\cdot\omega)\qquad\text{for all }\nu,\omega\in S^2 .
\end{equation} The spins of the copies may be revealed, since the state \eqref{eq:hsp-state} is block diagonal, and the row registers are discarded. A measurement on a copy of spin $j$ is then a measurement on the state $e_{j,\omega}$. By Schur's lemma, $\int\ket{e_{j,\nu}}\bra{e_{j,\nu}}\,\dd\sigma(\nu)=I/d_j$.

\begin{proof}[Proof of \cref{thm:hsp-axis}\,(b) and (d)]
Let $\psi_\omega$ be states in a space of dimension $D$, and let $\{M_o\}$ be a measurement with the estimates $\wh\omega_o$. Since $\langle\psi_\omega,M_o\psi_\omega\rangle\le\operatorname{Tr}M_o$, the probability that $\abs{\wh\omega\times\omega}\le s$ for a uniformly random axis is at most $\sum_o\operatorname{Tr}M_o=D$ times the area of the set of all $\omega$ with $\abs{\wh\omega_o\times\omega}\le s$. This set consists of two caps of total area $1-(1-s^2)^{1/2}\le s^2$. For two copies of the spins $j$ and $k$ we have $D=d_jd_k\le(B+1)^2$, which is (d). For one copy, $D=d_j\le B+1$ and $s=r$, which is the first part of (b).

For the second part of (b), we measure a copy of spin $j$ with the measurement $d_j\ket{e_{j,\nu}}\bra{e_{j,\nu}}\,\dd\sigma(\nu)$ and output $\nu$. By \eqref{eq:hsp-legendre}, the density of $\nu$ with respect to $\sigma$ is $d_jP_j(\nu\cdot\omega)^2$. If the angle between $\nu$ and $\omega$ is at most $1/B$, then $e_{j,\nu}$ is obtained from $e_{j,\omega}$ by a rotation by this angle, whose generator has norm $j$. Hence $\norm{e_{j,\nu}-e_{j,\omega}}\le j/B\le\tfrac12$ and $P_j(\nu\cdot\omega)\ge\tfrac78$. These $\nu$ form a cap of area at least $1/(5B^2)$, on which the estimate succeeds. Since $j\ge B/8$ with probability at least $\tfrac12$, the probability of success is at least $\tfrac12\cdot\tfrac B4\cdot\tfrac{49}{64}\cdot\tfrac1{5B^2}=\Omega(1/B)$.

On a quantum computer, we use \cref{thm:covariant} for the spin $j$, whose bandlimit is at most $B$, with the template $\sqrt{d_j}\,\ket{j,0}$ and with $k=15B$, that is, on the grid of the bandlimit $16B$, for which $M>16B$ and $N>32B$. For the address $x$ we output $\nu_x=R(\wh g_x)e_z$. These directions have the colatitudes $\beta_i=2\chi_i$ and $N$ equally spaced azimuths, and each of them is the output of $N$ addresses with the total weight $\lambda_i/N$. By \cref{thm:covariant}(a) and \eqref{eq:hsp-legendre}, a direction $\nu$ of the colatitude $\beta_i$ is therefore obtained with probability $d_j\,(\lambda_i/N)\,P_j(\nu\cdot\omega)^2$. The spherical rectangles of the widths $\pi/M$ and $2\pi/N$ around these directions cover the sphere. Such a rectangle has the area $\sin\beta_i\,\sin(\pi/(2M))/N\le2\lambda_i/N$ by \cref{prop:su2-exact}(b), and its diameter is at most $\pi/M+2\pi/N<1/(2B)$. The rectangles that meet the cap of radius $1/(2B)$ around $\omega$ cover this cap, whose area is $\Omega(B^{-2})$, and their centers lie within an angle of $1/B$ of $\omega$. Hence the directions within this angle have a total weight of $\Omega(B^{-2})$, and the estimate succeeds with probability $\Omega(1/B)$ as before. We implement the measurement, and the inverse transform if the copy is given on the grid, up to an error of $B^{-2}$ each, with $\poly(\log B)$ gates by \cref{thm:covariant}(c) and \cref{prop:finite-su2}. This changes the probability of success by $O(B^{-2})$.
\end{proof}

\begin{proof}[Proof of \cref{thm:hsp-axis}\,(a)]
With probability at least $0.95$, both spins are at least $B/20$. Let $j\ge k$ be two such spins, and let $\ell_i=j-k+2i$ for $0\le i\le k$. The product $e_{j,\omega}\otimes e_{k,\omega}$ is the image of $\ket{j,0}\ket{k,0}$ under $g_\omega$, so the Clebsch--Gordan transform of \cref{cor:sch-cg} maps it to $\sum_ia_i\,e_{\ell_i,\omega}$ with $a_i=\langle j0,k0|\ell_i0\rangle$, and the coefficients of the remaining spins vanish. By the formula for the $3j$ symbols with vanishing magnetic numbers~\cite{varshalovich1988angularmomentum},
\begin{equation}\label{eq:hsp-cg}
a_i=(-1)^{k+i}\abs{a_i},\qquad\abs{a_i}^2=\frac{2\ell_i+1}{2(j+i)+1}\cdot\frac{b_i\,b_{j-k+i}\,b_{k-i}}{b_{j+i}}=O\Bigl(\frac1{\sqrt{(i+1)(k-i+1)}}\Bigr),
\end{equation}
where the last bound uses $2\ell_i+1\le4(j-k+i+1)$. We apply the phase $(-1)^{k+i}$ and a flag qubit that accepts with the amplitude $w_i$, both controlled on $j$, $k$ and $i$. Here $\eta>0$ is a small constant, and $w_i$ vanishes if $\min(i,k-i)\le\eta k$, equals one if $\min(i,k-i)\ge2\eta k$, and is linear in $\min(i,k-i)$ in between. By \eqref{eq:hsp-cg}, the flag rejects with probability at most $\sum_i\abs{a_i}^2$ over the indices with $\min(i,k-i)<2\eta k$, which is $O(\sqrt\eta)$. On the indices with $w_i>0$ and on their neighbours, the four arguments of $b$ in \eqref{eq:hsp-cg} and $\ell_i$ are at least $\eta k-1$. Hence $\abs{a_i}=O_\eta(B^{-1/2})$ and $\abs{a_{i+1}/a_i}=1+O_\eta(1/B)$, because $b_{s+1}/b_s=(2s+1)/(2s+2)$. Since also $\abs{w_{i+1}-w_i}\le1/(\eta k)$, the accepted state is $\sum_iv_i\,e_{\ell_i,\omega}$ with a normalized vector $v\ge0$ that vanishes at both ends and satisfies $\abs{v_{i+1}-v_i}=O_\eta(B^{-3/2})$.

We now perform the covariant measurement with the template $\zeta=\sum_{\ell\le B}\sqrt{d_\ell}\,\ket{\ell,0}$ on the representation $\bigoplus_{\ell\le B}V_{2\ell}$. It satisfies \eqref{eq:cov-normalization}, and its template isometry appends the column register in the state $\ket{\ell,0}$. For the outcome $\wh g$ we output $\wh\omega=R(\wh g)e_z$. By \eqref{eq:cov-density} and \eqref{eq:hsp-legendre}, the density of $\wh\omega$ with respect to $\sigma$ is
\[
\Bigl|\sum_iv_i\sqrt{d_{\ell_i}}\,P_{\ell_i}(x)\Bigr|^2,\qquad x=\wh\omega\cdot\omega .
\]
Under $\sigma$, the variable $x$ is uniformly distributed on $[-1,1]$, and the polynomials $p_\ell=\sqrt{d_\ell}\,P_\ell$ are orthonormal with respect to this distribution. They satisfy $x\,p_\ell=\alpha_{\ell+1}\,p_{\ell+1}+\alpha_\ell\,p_{\ell-1}$ with $\alpha_0=0$ and $\alpha_\ell=\ell/\sqrt{4\ell^2-1}\ge\tfrac12$ for $\ell\ge1$. In this basis, the multiplication by $x^2$ therefore has the diagonal entries $\alpha_\ell^2+\alpha_{\ell+1}^2\ge\tfrac12$ for $\ell\ge1$ and the entries $\alpha_{\ell+1}\alpha_{\ell+2}\ge\tfrac14$ between $\ell$ and $\ell+2$. Since $v\ge0$ vanishes at both ends,
\[
\mathbf E\,\abs{\wh\omega\times\omega}^2=\mathbf E\,(1-x^2)\le\tfrac12-\tfrac12\sum_iv_iv_{i+1}=\tfrac14\sum_i(v_{i+1}-v_i)^2=O_\eta(B^{-2}),
\]
where the last sum includes the two terms with $v_{-1}=v_{k+1}=0$.

On a quantum computer, we use \cref{thm:covariant} for this representation, whose bandlimit is $2B$, and for polynomials of degree two, that is, on the grid of the bandlimit $2B+2$. The entries of the rotation $R(\wh g)$ are polynomials of degree one in the entries of $\wh g$ and of degree one in their complex conjugates, so $1-x^2$ lies in $\mathrm{Pol}_2$ as a function of $\wh g$. By \cref{thm:covariant}(b), its expectation is the same for the measurement on the grid. By Markov's inequality, the estimate then fails with probability $O_\eta(C^{-2})$, conditioned on the two spins and on acceptance. We implement the entire procedure up to a total error of $B^{-2}\le0.02$, with $\poly(\log B)$ gates: the inverse transforms, if the copies are given on the grid (\cref{prop:finite-su2}), the Clebsch--Gordan transform (\cref{cor:sch-cg}), the phase and the rotation of the flag qubit, which are controlled on the labels, and the measurement (\cref{thm:covariant}(c)). Altogether, the probability of failure is at most $0.05+O(\sqrt\eta)+O_\eta(C^{-2})+0.02$, which is less than $\tfrac13$ if $\eta$ is chosen small and then $C$ large.
\end{proof}

\begin{proof}[Proof of \cref{thm:hsp-axis}\,(c)]
We begin with the upper bound. Let $j$ and $k$ be the spins of the first and of the second copy. We may assume that the elements of the first measurement have rank one, since a refinement of a measurement provides more information. Let $c\,\ket v\bra v$ be one of them, with a unit vector $v$. For a uniformly random axis, the posterior density of the axis with respect to $\sigma$ is then $W(\omega)=d_j\abs{\langle e_{j,\omega},v\rangle}^2$. Let $\{N_o\}$ be the second measurement for this outcome, with the estimates $\wh\omega_o$, and let $f(\omega)$ be its probability of success for the axis $\omega$, which is the sum of $\langle e_{k,\omega},N_o\,e_{k,\omega}\rangle$ over the outcomes with $\abs{\wh\omega_o\times\omega}\le r$. We show that
\begin{equation}\label{eq:hsp-seq}
\int Wf\,\dd\sigma=O\bigl(r^2\,(1+j+k\sqrt{j+1})\bigr),
\end{equation}
which is $O(C^2B^{-1/2})$.

We first show that for every cap $K\subset S^2$ of angular radius $h$,
\begin{equation}\label{eq:hsp-cap}
\int_Kf\,\dd\sigma=O\bigl(r^2\,(1+kh)\bigr).
\end{equation}
Let $n$ be the center of the cap, let $J_n$ be the component of the spin $k$ along $n$, whose eigenvalues are the magnetic numbers $-k,\dots,k$, and let $A=I+J_n^2/(1+kh)^2$. For $\omega\in K$ we have $J_\omega e_{k,\omega}=0$, hence $\norm{J_ne_{k,\omega}}=\norm{(J_n-J_\omega)e_{k,\omega}}\le k\,\abs{n-\omega}\le kh$ and $\langle e_{k,\omega},A\,e_{k,\omega}\rangle\le2$. By the Cauchy--Schwarz inequality, $\ket e\bra e\le\langle e,Ae\rangle\,A^{-1}$ for every vector $e$, so that $\ket{e_{k,\omega}}\bra{e_{k,\omega}}\le2A^{-1}$ on the cap. Moreover, the set of the axes for which the outcome $o$ succeeds has area at most $r^2$. Therefore
\[
\int_Kf\,\dd\sigma\le\sum_o2r^2\operatorname{Tr}\bigl(N_oA^{-1}\bigr)=2r^2\sum_{m=-k}^k\Bigl(1+\frac{m^2}{(1+kh)^2}\Bigr)^{-1}\le2(1+\pi)\,r^2\,(1+kh).
\]

Now let $T$ be the map that sends a vector $u$ of the spin $j$ to the function $\omega\mapsto\sqrt{d_j}\,\langle e_{j,\omega},u\rangle$ in $L^2(f\,\dd\sigma)$, so that the left-hand side of \eqref{eq:hsp-seq} is $\norm{Tv}^2\le\norm{TT^\dagger}$. By \eqref{eq:hsp-legendre}, $TT^\dagger$ is the integral operator on $L^2(f\,\dd\sigma)$ with the kernel $d_jP_j(\omega\cdot\nu)$. By Schur's test, its norm is at most the supremum over $\omega$ of $\int d_j\abs{P_j(\omega\cdot\nu)}f(\nu)\,\dd\sigma(\nu)$. Let $\theta\in[0,\pi/2]$ be the angle between $\nu$ and the line through $\omega$. By Bernstein's inequality~\cite[(18.14.7)]{dlmf18ineq}, $\abs{P_j(\omega\cdot\nu)}\le\min\{1,((j+\tfrac12)\,\theta)^{-1/2}\}$. The points $\nu$ with $\theta\le1/(j+1)$ form two caps, which contribute $O(d_j\,r^2(1+k/(j+1)))=O(r^2(1+j+k))$ to the integral by \eqref{eq:hsp-cap}. The points with $h<\theta\le2h$ lie in two caps of radius $2h$ and contribute $O(d_j\,((j+1)h)^{-1/2}\,r^2(1+kh))=O(r^2\sqrt{j+1}\,(h^{-1/2}+k\,h^{1/2}))$. Summing over $h=2^t/(j+1)$ with $t\ge0$ and $h\le\pi/2$ gives \eqref{eq:hsp-seq}.

For the lower bound, let $Q_\nu$ be the projection onto the coherent state $\ket{j,j}_\nu=\Sym^{2j}(g_\nu)\ket{j,j}$. We measure the first copy, of spin $j$, with the measurement $d_jQ_\nu\,\dd\sigma(\nu)$. For the outcome $\nu$, we prepare a new spin $j$ in the state $Q_\nu$ and apply the measurement of (a) to it and to the second copy. The preparation is part of the second measurement, so this is a procedure of the required form. Let $\rho=\ket{e_{j,\omega}}\bra{e_{j,\omega}}$. On average over $\nu$, the new spin is in the state $\tau=d_j\int Q_\nu\operatorname{Tr}(Q_\nu\rho)\,\dd\sigma(\nu)$, which commutes with the rotations about $\omega$. Since their generator has a simple spectrum, $\tau$ is diagonal in the basis $\ket{j,m}_\omega$, and thus $\tau\ge\langle e_{j,\omega},\tau\,e_{j,\omega}\rangle\,\rho$. By Schur's lemma, $\int Q_\nu\otimes Q_\nu\,\dd\sigma(\nu)$ is the projection onto the total spin $2j$ divided by $d_{2j}$, because $\ket{j,j}\otimes\ket{j,j}$ has the total spin $2j$. Hence, by \eqref{eq:hsp-cg} with $k=i=j$,
\[
\langle e_{j,\omega},\tau\,e_{j,\omega}\rangle=d_j\int\operatorname{Tr}(Q_\nu\rho)^2\,\dd\sigma(\nu)=\frac{d_j}{d_{2j}}\,\abs{\langle j0,j0|2j\,0\rangle}^2=\frac{d_j}{d_{2j}}\cdot\frac{b_j^2}{b_{2j}},
\]
which is of order $(j+1)^{-1/2}$ and hence $\Omega(B^{-1/2})$ for all $j\le B/2$. Since the measurement of (a) succeeds on $\rho$ and the second copy with probability at least $2/3$ on average over the spins, and since its elements are positive operators, the procedure succeeds with probability $\Omega(B^{-1/2})$ for every axis.

On a quantum computer, we perform the first measurement on the grid of the proof of (b), that is, by \cref{thm:covariant} with the template $\sqrt{d_j}\,\ket{j,j}$ and $k=15B$, and only keep the spin $j$ and the address $x$. The second measurement prepares the new spin in the state $Q_{\nu_x}$ with $\nu_x=R(\wh g_x)e_z$, by applying the matrix $\Sym^{2j}(\wh g_x)$ to $\ket{j,j}$ (\cref{cor:rep}), and then applies the circuit of (a). The entries of $Q_{R(\wh g)e_z}$ are polynomials of degree $2j\le B$ in the entries of $\wh g$ and of degree $2j$ in their complex conjugates, so they lie in $\mathrm{Pol}_k$. By \cref{thm:covariant}(b), the new spin is therefore again in the state $\tau$ on average over the outcomes. The circuit of (a) also succeeds on $\rho$ and the second copy with probability at least $2/3$ on average over the spins, so the argument above applies to it. We implement the inverse transforms, the first measurement and the preparation of the new spin up to a total error of $B^{-2}$, with $\poly(\log B)$ gates by \cref{prop:finite-su2,thm:covariant,cor:rep}, which changes the probability of success by $O(B^{-2})$.
\end{proof}

%======================================================================
\section{Compact Lie groups}\label{app:compact-lie}

In this appendix, we prove \cref{thm:lie-fixed}. Throughout, the group is fixed, and all constants, including the degrees of the polynomials that bound the costs, may depend on it. The construction involves a finite number of choices that are made once for each group, independently of the bandlimit and of the accuracy: hypersurfaces of a flag manifold, numerical thresholds, and bases of finitely many representations of bounded weight. We only show that suitable choices exist, and that they can be made computable, so that the circuits are generated by a classical algorithm (\cref{sec:lie-register}).

The rest of this paper only uses the representation theory of the unitary groups and harmonic oscillators. This appendix is different: it relies on the structure theory of compact Lie groups and on complex geometry. We do not develop this background here. We fix the notation where it is first used and state each fact that we need with a reference. Note that no other section depends on this appendix, so a reader who is only interested in the unitary groups can skip it. To give, however, an overview, we summarize briefly the three main sets of tools we use. First, roots, weights and the Weyl group replace the explicit matrices of the unitary groups. They provide the coordinates on the group, the Casimir operator that controls the resets, and Weyl's dimension formula~\cite{hall2015lie,sepanski2007compact}. Second, by the Borel--Weil theorem, the highest column of a representation is the space of holomorphic sections of a line bundle on the flag manifold $G/T$. This is what allows us to split a representation along a hypersurface, and it is the reason why line bundles with their connections and curvature, the operator $\bar\partial$ and the identity of Bochner and Kodaira appear, the last of which bounds the gradients of the sections~\cite{griffiths1978principles}. The spectral gap above the holomorphic sections is again provided by the Casimir operator. Third, we transport sections away from a hypersurface by a flow that preserves the curvature form, following Moser~\cite{moser1965volume}, and for disconnected groups we use Clifford's description of the representations of a group in terms of those of a normal subgroup~\cite{clifford1937representations}. 

We first consider a compact Lie group $G$ that is connected, simply connected and simple (\cref{sec:lie-roots,sec:lie-column,sec:lie-sections,sec:lie-tube,sec:lie-restriction,sec:lie-split,sec:lie-register,sec:lie-grid}), and pass to general compact Lie groups in \cref{sec:lie-components}. We use the following notation~\cite{hall2015lie,sepanski2007compact}. Let $T\subseteq G$ be a maximal torus of dimension $r$, let $\Phi^+$ be a set of positive roots and $n_+=\abs{\Phi^+}$, so that $\dim G=2n_++r$. We write $\alpha^\vee$ for the coroot of a root $\alpha$, $\beta_1,\dots,\beta_r$ for the simple roots and $\varpi_1,\dots,\varpi_r$ for the fundamental weights. A dominant weight is a combination $\lambda=\sum_i\lambda_i\varpi_i$ with integers $\lambda_i=\langle\lambda,\beta_i^\vee\rangle\ge0$, which we call its \emph{labels}, and $\rho=\sum_i\varpi_i$ is the half sum of the positive roots. The weights carry the inner product $(\cdot,\cdot)$ that is invariant under the Weyl group, normalized such that the short roots have squared length two, so that $(w,\alpha)=\tfrac12\abs{\alpha}^2\langle w,\alpha^\vee\rangle$ is an integer for every weight $w$ and every root $\alpha$. The irreducible representations $\pi_\lambda$ of $G$ on spaces $V_\lambda$ of dimension $d_\lambda$ are labelled by the dominant weights, and $v_\lambda\in V_\lambda$ denotes a unit highest vector. For every positive root $\alpha$ there is a homomorphism $\iota_\alpha\colon SU(2)\to G$ onto its \emph{root subgroup}. In every representation, we write $E_\alpha$ for the image of the raising operator of $SU(2)$ under $\iota_\alpha$, so that $E_\alpha$ raises the weight by $\alpha$, its adjoint $E_\alpha^\dagger$ lowers it by $\alpha$, and $[E_\alpha,E_\alpha^\dagger]$ acts on a vector of weight $w$ as $\langle w,\alpha^\vee\rangle$. We repeatedly use the numbers
\[
h_\alpha=\langle\rho,\alpha^\vee\rangle\ge1\qquad\text{and}\qquad m_\alpha=\langle\lambda,\alpha^\vee\rangle\ge0,
\]
in terms of which Weyl's formula for the dimension reads $d_\lambda=\prod_{\alpha\in\Phi^+}(h_\alpha+m_\alpha)/h_\alpha$.

Given orthonormal bases $(e_{\lambda,a})_a$ of the spaces $V_\lambda$, we write $D^\lambda_{ab}(g)=\bra{e_{\lambda,a}}\pi_\lambda(g)\ket{e_{\lambda,b}}$ and $f^\lambda_{ab}=\sqrt{d_\lambda}\,D^\lambda_{ab}$, as in \cref{sec:ud-reps}. The highest vector plays a special role, and we use the index $\top$ for it: for example, $D^\lambda_{a\top}(g)=\bra{e_{\lambda,a}}\pi_\lambda(g)\ket{v_\lambda}$ and $D^\lambda_{\top\top}(g)=\bra{v_\lambda}\pi_\lambda(g)\ket{v_\lambda}$. We call the span $\calV^\top_\lambda$ of the functions $f^\lambda_{a\top}$ the \emph{highest column} of the type $\lambda$. It does not depend on the bases. The bandlimit $B\ge1$ restricts the labels to $\lambda_i\le B$, the space $\calH_{G,B}$ is spanned by the corresponding labels $\ket{\lambda,a,b}$, and $\calB_{G,B}\subseteq L^2(G)$ is the span of the functions $f^\lambda_{ab}$ with these labels.

The proof has two parts of a different nature. The first part is algebraic and follows \cref{sec:schur,sec:unitary}: coordinates that are adapted to the roots (\cref{sec:lie-roots}), the reduction to the highest column by resets (\cref{sec:lie-column}), and the exact grid (\cref{sec:lie-grid}). The second part constructs a basis of the highest column together with its circuit, and it is geometric (\cref{sec:lie-sections,sec:lie-tube,sec:lie-restriction,sec:lie-split,sec:lie-register}).

%----------------------------------------------------------------------
\subsection{Root coordinates and the group register}\label{sec:lie-roots}

We first generalize the Givens coordinates \eqref{eq:givens}. Recall the matrices $K(\chi,\phi)\in SU(2)$ of \cref{sec:sch-qr}. Let $w_0=s_{i_{n_+}}\cdots s_{i_1}$ be a reduced word for the longest element of the Weyl group in the simple reflections $s_i$. Then the roots
\[
\alpha_j=s_{i_1}\cdots s_{i_{j-1}}\beta_{i_j},\qquad1\le j\le n_+,
\]
are the positive roots, each exactly once, and we write $h_j=h_{\alpha_j}$ and $m_j=m_{\alpha_j}$. For angles $\chi\in[0,\pi/2]^{n_+}$, $\phi\in\T^{n_+}$ and $\theta\in\T^r$, let
\begin{equation}\label{eq:lie-chart}
g(\chi,\phi,\theta)=\iota_{\alpha_{n_+}}\bigl(K(\chi_{n_+},\phi_{n_+})\bigr)\cdots\iota_{\alpha_1}\bigl(K(\chi_1,\phi_1)\bigr)\,d(\theta),\qquad d(\theta)=\exp\Bigl(\ii\sum_{k=1}^r\theta_k\beta_k^\vee\Bigr).
\end{equation}
We call these angles the \emph{root coordinates}. For $SU(d)$, the lexicographic order of the pairs is an order of this form. Note that the factors of \eqref{eq:lie-chart} are multiplied in the reverse order of the roots.

\begin{lemma}[Root coordinates]\label{lem:lie-chart}
\begin{enumerate}[label=(\alph*)]
\item Up to sets of measure zero, the map \eqref{eq:lie-chart} is a bijection onto $G$, and in the variables $t_j=\cos^2\chi_j$ the Haar probability measure is the product measure
\begin{equation}\label{eq:lie-haar}
\dd g=\prod_{j=1}^{n_+}h_j\,t_j^{\,h_j-1}\dd t_j\;\prod_{j=1}^{n_+}\frac{\dd\phi_j}{2\pi}\;\prod_{k=1}^{r}\frac{\dd\theta_k}{2\pi}.
\end{equation}
\item For every dominant weight $\lambda$, the coefficient of the highest vector is the product function
\begin{equation}\label{eq:lie-top}
D^\lambda_{\top\top}\bigl(g(\chi,\phi,\theta)\bigr)=\ee^{\ii\sum_k\lambda_k\theta_k}\,\prod_{j=1}^{n_+}\cos^{m_j}\!\chi_j .
\end{equation}
\end{enumerate}
\end{lemma}
\begin{proof}
These coordinates and the measure are due to Lu~\cite[Eq.~(33) and Remark~4.4]{lu1999coordinates}; see also~\cite[Theorem~2.3 and Eq.~(0.1)]{caine2015inner}. We include a proof, because we need the product form \eqref{eq:lie-top} and an explicit inverse. Let $N^-$, $T_\C$ and $N^+$ denote the lower unipotent subgroup, the complex torus and the upper unipotent subgroup of the complexification of $G$. An element of the \emph{big cell} $N^-T_\C N^+$ has a unique Gauss decomposition $g=L\,a\,U$ with $L\in N^-$, $a\in T_\C$ and $U\in N^+$, and the complement of the big cell in $G$ has measure zero. For $\chi<\pi/2$ and $\zeta=\ee^{\ii\phi}\tan\chi$, the Gauss decomposition of $K(\chi,\phi)$ is
\[
K(\chi,\phi)=\begin{pmatrix}1&0\\\zeta&1\end{pmatrix}\begin{pmatrix}\cos\chi&0\\0&1/\cos\chi\end{pmatrix}\begin{pmatrix}1&-\ol\zeta\\0&1\end{pmatrix},
\]
so that $\iota_\alpha(K(\chi,\phi))=\exp(\zeta E_\alpha^\dagger)\,(\cos\chi)^{\alpha^\vee}\exp(-\ol\zeta E_\alpha)$.

We multiply the factors of \eqref{eq:lie-chart} from the left to the right. Let $P_{>i}$ be the product of the factors with the indices $j>i$. The set $\Phi^+_i=s_{i_1}\cdots s_{i_i}\Phi^+$ is a system of positive roots, it consists of the roots $-\alpha_j$ with $j\le i$ and $\alpha_j$ with $j>i$, and $-\alpha_i=s_{i_1}\cdots s_{i_i}\beta_{i_i}$ is one of its simple roots. Let $N^-_i\subseteq N^-$ and $N^+_{>i}\subseteq N^+$ denote the subgroups with the roots $-\alpha_j$, $j\le i$, and $\alpha_j$, $j>i$, respectively. Both lie in the unipotent group of $\Phi_i^+$, on which the coordinate of the simple root $-\alpha_i$ is an additive character. On $N_i^-$, the kernel of this character is $N^-_{i-1}$. We claim that
\[
P_{>i}=L_{>i}\,a_{>i}\,U_{>i}\qquad\text{with }L_{>i}\in N^-,\quad a_{>i}=\prod_{j>i}(\cos\chi_j)^{\alpha_j^\vee},\quad U_{>i}\in N^+_{>i}.
\]
This holds for $i=n_+$, where all factors are trivial. For the step from $i$ to $i-1$, we multiply by the factor $i$ from the right. The elements $U_{>i}$ and $\exp(\zeta_iE_{\alpha_i}^\dagger)$ lie in the unipotent group of $\Phi_i^+$, so their product can be reordered as $U_{>i}\exp(\zeta_iE_{\alpha_i}^\dagger)=L'U'$ with $L'\in N_i^-$ and $U'\in N^+_{>i}$, and the character shows that the coordinate of $L'$ along $-\alpha_i$ is $\zeta_i$. Moving the torus elements to the middle gives the claim for $i-1$, with
\begin{equation}\label{eq:lie-triangular}
L_{>i}^{-1}L_{>i-1}=a_{>i}\,L'\,a_{>i}^{-1}\in N_i^-,\qquad\text{whose coordinate along $-\alpha_i$ is }\alpha_i(a_{>i})^{-1}\,\zeta_i .
\end{equation}
For $i=0$ we obtain the Gauss decomposition of $g(\chi,\phi,\theta)$. Its torus part is $a_{>0}\,d(\theta)$. Since the upper factor fixes the highest vector and the lower factor fixes its dual vector, $D^\lambda_{\top\top}$ is the character $\lambda$ of the torus part. This proves (b).

For (a), we invert the map. By \eqref{eq:lie-triangular}, the lower factor is $L=M_{n_+}\cdots M_1$ with $M_i=L_{>i}^{-1}L_{>i-1}\in N_i^-$. Given $L\in N^-=N^-_{n_+}$, we determine $\zeta_{n_+},\dots,\zeta_1$ in this order. Suppose that $\zeta_j$ is known for $j>i$ and that $L_{>i}^{-1}L\in N_i^-$. Its coordinate along $-\alpha_i$ is that of $M_i$, because the remaining factors lie in the kernel $N^-_{i-1}$, and \eqref{eq:lie-triangular} determines $\zeta_i$. With this choice, $L_{>i-1}^{-1}L$ lies in the kernel $N^-_{i-1}$. After $n_+$ steps the remainder is trivial. Hence the numbers $\zeta_j\in\C$ are coordinates on $N^-$, that is, on the big cell of $G/T$, and $d(\theta)$ parametrizes the fibre $T$, because the simple coroots are a basis of the cocharacters of a simply connected group.

It remains to compute the measure. If only $\zeta_i$ varies, then $L^{-1}\dd L$ takes values in the Lie algebra of $N_i^-$, and its component along $-\alpha_i$ is $\alpha_i(a_{>i})^{-1}\dd\zeta_i$ by \eqref{eq:lie-triangular}. The components of $L^{-1}\dd L$ are thus triangular in the coordinates, and the Haar measure of $N^-$ is $\prod_i\abs{\alpha_i(a_{>i})}^{-2}\dd^2\zeta_i$. The exponent of $\cos\chi_j$ in this product is $-2\sum_{i<j}\langle\alpha_i,\alpha_j^\vee\rangle=-2(h_j-1)$, since $\sum_{i<j}\alpha_i=\rho-s_{i_1}\cdots s_{i_{j-1}}\rho$ and $\langle s_{i_1}\cdots s_{i_{j-1}}\rho,\alpha_j^\vee\rangle=\langle\rho,\beta_{i_j}^\vee\rangle=1$. Next, we compare the Haar measure of $N^-$ with the invariant measure of $G/T$, in which $N^-$ is the big cell. For $g=L\,a\,U$ in the group and $X$ in the Lie algebra of $N^-$, we have $g^{-1}L\exp(sX)=\exp\bigl(s\operatorname{Ad}_{(aU)^{-1}}X\bigr)(aU)^{-1}$. Translating the point $gT$ back to the base point thus applies $\operatorname{Ad}_{(aU)^{-1}}$ to the tangent vectors, as a map on the quotient of the Lie algebra by its upper triangular part, and the density of the invariant measure with respect to the Haar measure of $N^-$ is the real determinant of this map, which is $\abs{a^{2\rho}}^2=\prod_j\cos^{4h_j}\!\chi_j$. Finally, $\dd^2\zeta_j=\dd t_j\,\dd\phi_j/(2t_j^2)$. The product of the three factors is proportional to $\prod_jt_j^{h_j-1}\dd t_j\,\dd\phi_j$, and normalizing gives \eqref{eq:lie-haar}.
\end{proof}

As a consistency check, integrating $\abs{D^\lambda_{\top\top}}^2$ with \eqref{eq:lie-haar} gives $\prod_jh_j/(h_j+m_j)=1/d_\lambda$, in agreement with Schur orthogonality.

\emph{The group register.} On finite registers, we store a function $f$ on $G$ as in \cref{sec:framework}, by a cell code of its flat wavefunction in the root coordinates,
\[
(\chi,\phi,\theta)\;\longmapsto\;\Bigl(\prod_j\frac{2h_j\cos^{2h_j-1}\!\chi_j\,\sin\chi_j}{2\pi}\Bigr)^{1/2}(2\pi)^{-r/2}\,f\bigl(g(\chi,\phi,\theta)\bigr),
\]
which has the norm of $f$ by \eqref{eq:lie-haar}. The coordinates are singular where some $\chi_j$ is $0$ or $\pi/2$. We therefore only cover the region $\Omega_{\rho_0}$ in which all $\chi_j$ lie in $[\rho_0,\pi/2-\rho_0]$ for a small \emph{guard} $\rho_0>0$. The complement of this region in $G$ has Haar measure $O(\rho_0^2)$ by \eqref{eq:lie-haar}. The operations that we apply to the group register are translations, the inversion and automorphisms. We call a function $f$ on $G$, possibly with values in a reference system, \emph{$S$-bounded} for a number $S>0$ if $\abs{f}\le S$ and $\abs{Yf}\le S$ pointwise for all left invariant vector fields $Y$ of unit length with respect to a fixed invariant inner product on the Lie algebra. For example, the functions of unit norm in $\calB_{G,B}$ are $S$-bounded with $S=\poly(B)$, since the squared supremum of such a function is at most the dimension of this space, and since the generators of the group act on the representations of the band with norms $O(B)$. Note that these bounds are absolute. We also apply the operations to functions of small norm, such as a function of the band multiplied by a cutoff, and their errors are then measured against $S$ and not against the norm of the function.

\begin{lemma}[Operations on the group register]\label{lem:lie-ops}
Let $\Upsilon$ be a right translation $x\mapsto xg$, a left translation $x\mapsto gx$, the inversion $x\mapsto x^{-1}$ or a fixed automorphism of $G$, where $g$ is a fixed element, and suppose that the matrices of $g$ and of the automorphism in a faithful representation are computed to $t$ bits in time polynomial in $t$. For every $S\ge1$ and $\eta\in(0,\tfrac1{10})$, there is a circuit $U$ with $\poly(\log S,\log(1/\eta))$ gates, on a cell code $J$ of the group register with a guard and meshes that are inverse polynomial in $S/\eta$, such that
\[
\norm{(J\otimes I)\,U\bigl(J^\dagger f\otimes\ket0\bigr)-(f\circ\Upsilon)\otimes\ket0}\le\eta
\]
for every $S$-bounded function $f$. Note that the right-hand side does not contain the norm of $f$. In particular, applying the bound to unit vectors shows that the circuit is a clean implementation of the map $f\mapsto f\circ\Upsilon$ with error $\eta$ on every space whose unit vectors are $S$-bounded. The element $g$ of a translation may also be held in a register $\ket j$, either in root coordinates or as $\iota_\alpha(g')$ for a point $g'$ of a grid of $SU(2)$. In this case, the same bound holds with $\sum_j\ket j\otimes f_j$ and $\sum_j\ket j\otimes f_j\circ\Upsilon_j$ in place of $f$ and $f\circ\Upsilon$, provided that the functions $f_j$ are $S_j$-bounded with $\sum_jS_j^2\le S^2$.
\end{lemma}
\begin{proof}
We first consider a fixed element. The map $\Upsilon$ preserves the Haar measure, and $f\circ\Upsilon$ is $O(S)$-bounded. The parts of $f$ and of $f\circ\Upsilon$ outside the guarded region therefore have norms $O(\rho_0S)$, which is at most $\eta/4$ for a guard $\rho_0$ that is a small multiple of $\eta/S$. On the guarded region, the flat wavefunction of $f\circ\Upsilon$ is obtained from that of $f$ by the change of coordinates $F=\mathsf c^{-1}\circ\Upsilon^{-1}\circ\mathsf c$ in the convention of \cref{app:coordinates}, where $\mathsf c$ denotes the chart \eqref{eq:lie-chart}. Note that $\Upsilon^{-1}$ is a map of the same kind. We implement this change of coordinates by the fixed-dimensional version of \cref{lem:resampling} (\cref{rem:resampling-k}), followed by a coarsening (\cref{lem:coarsen}), and verify its hypotheses. The chart \eqref{eq:lie-chart} is a product of trigonometric polynomials in a faithful representation, so its derivatives are bounded. By \eqref{eq:lie-haar}, its Jacobian with respect to the Haar measure is bounded from below by a power of $\rho_0$ on $\Omega_{\rho_0/2}$, and hence the first and second derivatives of the inverse chart are bounded by powers of $1/\rho_0$ there. The same therefore holds for $F$ and $F^{-1}$, which gives \eqref{eq:resampling-hyp} with $s_*^{-1}$ and $L_*$ polynomial in $1/\rho_0$ for a source mesh that is a sufficiently small power of $\rho_0$. Since $\norm{f}\le S$, we choose the target mesh such that the error of \cref{lem:resampling} is at most $\eta/(8S)$. The chart is evaluated by multiplying matrices in the faithful representation, and its inverse by the Gauss decomposition and the successive solution of \eqref{eq:lie-triangular} in the proof of \cref{lem:lie-chart}, in which all pivots are powers of the numbers $\cos\chi_j\ge\sin\rho_0$. An automorphism and its inverse are evaluated in a faithful representation on which they act by conjugation with a fixed matrix. Source cells whose image is too close to the boundary are discarded. Since this test has to tolerate rounding, it refers to the image of the centre of the cell: the cell is kept if this image lies in $\Omega_{3\rho_0/2}$, it is discarded if the image does not lie in $\Omega_{5\rho_0/4}$, and either decision is allowed in between. The computation of the inverse chart is aborted, and the cell is discarded, as soon as a pivot is too small for the latter region. For a sufficiently fine mesh, the images of the doubled cells that are kept lie in $\Omega_{\rho_0}$, and the discarded part is covered by the first estimate with $2\rho_0$ in place of $\rho_0$. Finally, the flat wavefunction of an $S$-bounded function has derivatives bounded by $S\cdot\poly(1/\rho_0)$ on the guarded region, so that the errors of the cell codes and of the coarsening are controlled by \eqref{eq:poincare}.

If the element is held in a register, it is an input of the arithmetic of the same circuit, and the bounds above are uniform in the element. Note that a translation which is controlled in this way does not preserve pointwise bounds on the joint function of the register and the group, which is why the assumption refers to the branches. For every $j$ with $f_j\ne0$, the function $Sf_j/S_j$ is $S$-bounded, so that the error on the branch $j$ is at most $\eta S_j/S$. The branches are orthogonal, and the squares of their errors add up to at most $\eta^2$.
\end{proof}

%----------------------------------------------------------------------
\subsection{Reduction to the highest column}\label{sec:lie-column}

We now show that it suffices to construct the highest columns. The right regular representation $(R_gf)(x)=f(xg)$ acts on the functions $f^\lambda_{ab}$ through the column index, $R_gf^\lambda_{ab}=\sum_cf^\lambda_{ac}\,D^\lambda_{cb}(g)$, and it commutes with left translations. Its highest vectors are the functions of the highest columns. We reset the column as in \cref{sec:sch-resets}. For a positive root $\alpha$, the root reset $\mathsf R_\alpha$ is defined by \eqref{eq:sch-root-reset} for the root subgroup $R\circ\iota_\alpha$, and it is implemented by the isometry \eqref{eq:sch-analysis}: we prepare the transform of the constant function in a grid register of $SU(2)$, apply the right translation by $\iota_\alpha(g_v)$ controlled on the grid point $g_v$ (\cref{lem:lie-ops}), and apply the inverse of the transform over $SU(2)$. As in \cref{sec:sch-resets}, we then replace the position $a$ by $n$, write the distance $n-a$ into the history, and undo the three steps. On the band, the spins of the root subgroups are $O(B)$, since they are bounded by the numbers $\abs{\langle w,\alpha^\vee\rangle}$ for the weights $w$ of the representations. A reset $W$ consists of rounds, each of which applies the root reset along a positive root that is chosen uniformly at random, with the choice kept in the history.

\begin{lemma}[Reduction to the highest column]\label{lem:lie-reset}
Let $P_\lambda$ denote the projector onto $\calV^\top_\lambda$ and $P=\sum_\lambda P_\lambda$.
\begin{enumerate}[label=(\alph*)]
\item For every $\xi\in(0,1)$, the reset $W$ with $O(\log(B/\xi))$ rounds satisfies
\[
\norm{((I-P)\otimes I)\,W(f\otimes\ket0)}\le\xi\,\norm{f}\qquad\text{for all }f\in\calB_{G,B}.
\]
\item The projector onto a highest column is an average of right translations with a bounded total weight,
\begin{equation}\label{eq:lie-average}
P_\lambda=d_\lambda\int_G\ol{D^\lambda_{\top\top}(g)}\,R_g\dd g,\qquad d_\lambda\int_G\abs{D^\lambda_{\top\top}(g)}\dd g=\prod_{j=1}^{n_+}\frac{h_j+m_j}{h_j+m_j/2}\le2^{n_+}.
\end{equation}
\item Suppose that circuits implement the maps $\ket{\lambda,a}\mapsto\ket\lambda\otimes f^\lambda_{a\top}$ and $\ket\lambda\mapsto\ket\lambda\otimes f^\lambda_{\top\top}$ with clean error $\xi$ on the labels of the band. Then two calls to the first circuit, one call to the second, the reset of (a) and its inverse, and $O(1)$ operations of \cref{lem:lie-ops} implement the map $\ket{\lambda,a,b}\mapsto f^\lambda_{ab}$ on $\calH_{G,B}$ with clean error $O(\xi)$.
\end{enumerate}
\end{lemma}
\begin{proof}
For (a), we follow the proof of \cref{thm:sch-reset}. Let $c(w)=(w,w+2\rho)$. The quadratic Casimir operator acts on $V_\nu$ as the scalar $c(\nu)$, and collecting its diagonal terms by the commutation relations shows that on the vectors of weight $w$,
\begin{equation}\label{eq:lie-deficit}
\Delta=c(\nu)-c(w)=\sum_{\alpha\in\Phi^+}\abs{\alpha}^2E_\alpha^\dagger E_\alpha\ \ge0 .
\end{equation}
Indeed, the Casimir operator is the sum of $(w,w)$ and of the terms $\tfrac12\abs{\alpha}^2(E_\alpha E_\alpha^\dagger+E_\alpha^\dagger E_\alpha)=\abs{\alpha}^2E_\alpha^\dagger E_\alpha+(w,\alpha)$, and $\sum_\alpha(w,\alpha)=(w,2\rho)$. The deficit $\Delta$ is an integer, its kernel consists of the highest vectors, and $\Delta=O(B^2)$ on the band. Now fix a root $\alpha$ and a weight vector of weight $w$ at the position $a$ of a representation of spin $n/2$ of the root subgroup, so that $\langle w,\alpha^\vee\rangle=2a-n$. The root reset changes its weight to $w+l\alpha$ with the distance $l=n-a$, and
\[
c(w+l\alpha)-c(w)=\abs{\alpha}^2\,l\,(a+h_\alpha)\ \ge\ \abs{\alpha}^2\,l\,(a+1),
\]
where the right-hand side is the value of $\abs{\alpha}^2E_\alpha^\dagger E_\alpha$ on this vector. As in \eqref{eq:contraction}, a round $W_1$ therefore satisfies $W_1^\dagger(\Delta\otimes I)W_1\le(1-1/n_+)\Delta$, and the claim follows from $I-P\le\Delta$.

For (b), the projector does not depend on the bases, and for this computation we use orthonormal bases that contain the highest vectors. Schur orthogonality gives $d_\lambda\int\ol{D^\lambda_{\top\top}(g)}\,D^\nu_{cb}(g)\dd g=\delta_{\lambda\nu}\,\delta_{c\top}\,\delta_{b\top}$, so the average maps $f^\nu_{ab}$ to $\delta_{\lambda\nu}\delta_{b\top}f^\lambda_{a\top}$. The total weight is computed from \eqref{eq:lie-haar} and \eqref{eq:lie-top}, since $d_\lambda\int\prod_jt_j^{m_j/2}\,\dd g=\prod_j\tfrac{h_j+m_j}{h_j}\cdot\tfrac{h_j}{h_j+m_j/2}$.

For (c), note that $W$ acts on the column index only. By (a), there are contractions $\mathsf H_\lambda$ from $V_\lambda$ to the histories such that
\begin{equation}\label{eq:lie-history}
\norm{W\bigl(f^\lambda_{ab}\otimes\ket0\bigr)-f^\lambda_{a\top}\otimes\mathsf H_\lambda e_{\lambda,b}}\le\xi\qquad\text{for all }a,
\end{equation}
and the same holds for superpositions and with any unit vector in place of $e_{\lambda,a}$. The history thus encodes the column, independently of the row. Given $\ket{\lambda,a,b}$, we prepare $f^\lambda_{a\top}$ in one group register and $f^\lambda_{\top b}$ in a second one. The latter is obtained from the complex conjugate of the first circuit and the inversion, since $f^\lambda_{\top b}(g)=\ol{f^\lambda_{b\top}(g^{-1})}$. We apply the reset to the second register, which yields $f^\lambda_{\top\top}\otimes\mathsf H_\lambda e_{\lambda,b}$ by \eqref{eq:lie-history}, and unprepare $f^\lambda_{\top\top}$. Next, we erase the label $\lambda$. The function $f^\lambda_{a\top}$ satisfies $f(x\,d(\theta))=\ee^{\ii\sum_k\lambda_k\theta_k}f(x)$. A cyclic Fourier transform of the register of $\lambda$ followed by the right translation of the first group register by $d(\theta)^{-1}$, controlled on the resulting grid point $\theta$, therefore leaves this register in a uniform state, which we unprepare. In the root coordinates, these translations are shifts of the angles $\theta$. Finally, we apply $W^\dagger$ to the first group register and the history. By \eqref{eq:lie-history} and the unitarity of $W$, the result is within $\xi$ of $f^\lambda_{ab}\otimes\ket0$. The states for different $\lambda$ are orthogonal at every stage, so the errors add as in \cref{lem:compose}.

On finite registers, the error $\xi$ of the reset is divided among its rounds. In the controlled translations of a root reset, the branches of the ideal state are multiples of translates of a function $f$ of the band, so that \cref{lem:lie-ops} applies with numbers $S_j$ whose squares add up to $\poly(B)\,\norm{f}^2$. The inverse $W^\dagger$ is applied to a state that is within $O(\xi)$ of the image of $W$, on which it has the same error as $W$ by \cref{lem:compose}(b).
\end{proof}

The coefficient $f^\lambda_{\top\top}$ is a product state in the root coordinates by \cref{lem:lie-chart}: the variables $t_j$ are independent with the densities $b_j\,t_j^{\,b_j-1}$ for $b_j=h_j+m_j$, the angles $\phi$ are uniform, and the angles $\theta$ carry the phase of \eqref{eq:lie-top}. The register stores the angles $\chi_j$, whose densities $2b_j\sin\chi\,\cos^{2b_j-1}\!\chi$ are log-concave and bounded by $2b_j$, so the state is prepared by \cref{lem:logconcave}. The remaining task is thus to construct an orthonormal basis of every highest column and a circuit that prepares its elements, which occupies the next five subsections.

%----------------------------------------------------------------------
\subsection{Sections on the flag manifold}\label{sec:lie-sections}

We now fix a type $\lambda$ and consider its highest column. The main idea is to regard its functions as holomorphic sections of a line bundle and to split them along a hypersurface, in the same way in which a polynomial in one variable splits into its terms of low degree and a multiple of a power of the variable. In this subsection, we set up the geometry and describe the recursion.

\emph{Sections.} Let $F=G/T$ be the flag manifold. A \emph{section} of the line bundle $\calL_\lambda$ over $F$ is a function $\sigma$ on $G$ with $\sigma(gt)=t^\lambda\,\sigma(g)$ for all $t\in T$, where $t^\lambda$ denotes the character of the torus. Its absolute value is a function on $F$, which defines the Hermitian metric of $\calL_\lambda$, and the product of a section of $\calL_\lambda$ and a section of $\calL_\mu$ is a section of $\calL_{\lambda+\mu}$. The functions $D^\lambda_{a\top}$ are sections of $\calL_\lambda$. The flag manifold is a complex manifold. It is the orbit of the highest lines $([v_{\varpi_1}],\dots,[v_{\varpi_r}])$ in the product of the projective spaces of the fundamental representations, and $\calL_\lambda$ is the corresponding product of powers of the duals of the tautological line bundles~\cite{sepanski2007compact}. Through a point $gT$, the positive roots define the \emph{root disks} $z\mapsto g\exp(zE_\alpha^\dagger-\ol zE_\alpha)\,T$, whose tangents at $z=0$ span the tangent space, and the derivative of a section along $\ol z$ at $z=0$ is $-E_\alpha\sigma$, where $E_\alpha$ acts on the argument from the right. A section is thus holomorphic if and only if it is annihilated by all raising operators. By the Peter--Weyl theorem, the space $\calH_F(\lambda)$ of the holomorphic sections of $\calL_\lambda$ is therefore spanned by the functions $D^\lambda_{a\top}$, which is the Borel--Weil theorem.

\emph{Metrics.} Let $\nabla$ denote the Chern connection of $\calL_\lambda$, which in a local frame of unit length reads $\nabla=\dd-\ii\vartheta_\lambda$, and let $\Omega_\lambda=\dd\vartheta_\lambda$ be its curvature form. It is invariant under $G$ and linear in $\lambda$, and at the centre of the root disks it equals $\sum_\alpha m_\alpha\,\ii\,\dd z_\alpha\wedge\dd\ol z_\alpha$: there are no mixed terms by the invariance under the torus, and $\calL_\lambda$ has the degree $m_\alpha$ on the sphere that the root subgroup of $\alpha$ sweeps out. In particular, $\Omega_\lambda\ge0$, and $\Omega_\rho$ is positive. We measure lengths and volumes with the K\"ahler metric of the shifted weight,
\begin{equation}\label{eq:lie-metric}
\gamma_\lambda=\Omega_{\lambda+\rho}(\,\cdot\,,J\,\cdot\,),\qquad\dd\mu_{X,\lambda}=\frac{\dd\!\vol_{\gamma_\lambda|X}}{(2\pi)^{\dim_\C X}},
\end{equation}
where $J$ is the complex structure and $X\subseteq F$ is a complex submanifold. In the root disks, $\gamma_\lambda=\sum_\alpha2(h_\alpha+m_\alpha)\abs{\dd z_\alpha}^2$ at the centre. The shift by $\rho$ only concerns the metric: the sections still have the weight $\lambda$. It makes the metric positive even if some labels of $\lambda$ vanish. For a compact complex submanifold $X$, we write $\calH_X(\lambda)$ for the space of the holomorphic sections of $\calL_\lambda$ over $X$, $P_X$ for the orthogonal projector onto it in the space of square integrable sections with respect to $\mu_{X,\lambda}$, and $\bar\partial$ for the antiholomorphic part of $\nabla$.

\begin{lemma}[Gap and gradient]\label{lem:lie-gap}
\begin{enumerate}[label=(\alph*)]
\item The measure $\mu_{F,\lambda}$ is $d_\lambda$ times the invariant probability measure. Hence $\sigma\mapsto\sqrt{d_\lambda}\,\sigma$ is an isometry from the square integrable sections of $\calL_\lambda$ to $L^2(G)$, which maps $\calH_F(\lambda)$ onto the highest column $\calV^\top_\lambda$.
\item For every smooth section $\sigma$ of $\calL_\lambda$ over $F$, we have $\norm{(I-P_F)\,\sigma}\le\norm{\bar\partial\sigma}$.
\item For every compact complex submanifold $X\subseteq F$ and every smooth section $\sigma$ of $\calL_\lambda$ over $X$,
\[
\norm{\nabla\sigma}^2\le2\,\norm{\bar\partial\sigma}^2+\dim_\C X\cdot\norm{\sigma}^2 .
\]
\end{enumerate}
\end{lemma}
\begin{proof}
For (a), both measures are invariant, so it suffices to compare their densities at one point. In the root disks, the density of $\mu_{F,\lambda}$ at the centre is $\prod_\alpha\tfrac1\pi(h_\alpha+m_\alpha)\,\dd^2z_\alpha$. By \eqref{eq:lie-haar}, the invariant probability measure has the density $\prod_j\tfrac1\pi h_j\,(1+\abs{\zeta_j}^2)^{-h_j-1}\dd^2\zeta_j$ in the coordinates $\zeta_j$ of the proof of \cref{lem:lie-chart}, which agree with the coordinates of the root disks to first order at $\zeta=0$. The ratio of the two densities is $\prod_\alpha(h_\alpha+m_\alpha)/h_\alpha=d_\lambda$.

For (b), the root disks are orthogonal at their centre, and $\abs{\dd\ol z_\alpha}^2=1/(h_\alpha+m_\alpha)$ there. Hence $\norm{\bar\partial\sigma}^2=\sum_\alpha\norm{E_\alpha\sigma}^2/(h_\alpha+m_\alpha)$. We decompose $\sigma$ under the right regular representation. Its component in a type $\nu$ has the weight $\lambda$, and if $E_\alpha$ does not annihilate it, then $\lambda+\alpha$ is a weight of $V_\nu$, so that $c(\nu)\ge c(\lambda+\alpha)$. The deficit \eqref{eq:lie-deficit} of this component therefore satisfies
\[
\Delta=c(\nu)-c(\lambda)\ \ge\ c(\lambda+\alpha)-c(\lambda)=\abs{\alpha}^2\,(h_\alpha+m_\alpha+1) .
\]
For every root that contributes, this gives $1/(h_\alpha+m_\alpha)\ge\abs{\alpha}^2/\Delta$, and by \eqref{eq:lie-deficit} the contribution of the type $\nu$ to $\norm{\bar\partial\sigma}^2$ is at least $\Delta^{-1}\sum_\alpha\abs{\alpha}^2\norm{E_\alpha\sigma_\nu}^2=\norm{\sigma_\nu}^2$. The components with $\Delta=0$ are the holomorphic ones.

Part (c) is the identity of Bochner and Kodaira~\cite[Chapter~1]{griffiths1978principles}: integrating by parts, $\norm{\nabla\sigma}^2-2\norm{\bar\partial\sigma}^2=\int_X\operatorname{tr}(\Omega_\lambda)\,\abs{\sigma}^2\dd\mu_{X,\lambda}$, where the trace of the curvature is taken with respect to $\gamma_\lambda$ on the tangent space of $X$. It is at most $\dim_\C X$, because $0\le\Omega_\lambda\le\Omega_{\lambda+\rho}$.
\end{proof}

Thus the highest column is the space of the holomorphic sections of $\calL_\lambda$ over $F$, up to the factor $\sqrt{d_\lambda}$, and the Casimir operator of the reset gives a spectral gap above the holomorphic sections. Note that the constant in (b) is one for all weights, including those on the walls. For $SU(2)$, the flag manifold is the projective line, and in a chart the holomorphic sections of $\calL_N$ are the polynomials of degree at most $N$.

\emph{Cuts.} For a set $I$ of indices, let $\varpi_I=\sum_{i\in I}\varpi_i$ and $\calL_I=\calL_{\varpi_I}$, and let $F_I$ be the orbit of the highest lines with indices in $I$, which is a partial flag manifold onto which $F$ projects. The holomorphic sections of $\calL_I$ are the functions $s(g)=\bra\eta\pi_{\varpi_I}(g)\ket{v_{\varpi_I}}$ with a vector $\eta$. They are pulled back from $F_I$, where they are the hyperplane sections of the projective embedding $F_I\subseteq\mathbb P(V_{\varpi_I})$. We consider submanifolds $X$ that are obtained from $F$ by a sequence of \emph{cuts},
\begin{equation}\label{eq:lie-cuts}
F=X_0\supset X_1\supset\dots\supset X_k=X,\qquad X_i=X_{i-1}\cap\{s_i=0\},
\end{equation}
where $s_i$ is a holomorphic section of $\calL_{I_i}$ whose derivative along $X_{i-1}$ does not vanish at the points of $X_i$, and where the sets are nested, $I_1\subseteq\dots\subseteq I_k$. Every cut lowers the dimension, so $k\le n_+$.

\emph{The recursion.} Let $N=\max_i\lambda_i$, and let $I=I(\lambda)$ be the set of the indices that attain the maximum. Fix a small number $\delta>0$ and a large integer $N_0$, which are chosen in \cref{sec:lie-split}. The nodes of the recursion are pairs $(X,\lambda)$ of a submanifold \eqref{eq:lie-cuts} with $I_k\subseteq I(\lambda)$ and a weight, and the root is $(F,\lambda)$. A node with $N\le2N_0$ is a leaf. At every other node, we lower the largest labels by
\[
M=\min\bigl(\floor{\delta N},\,N-N'\bigr),
\]
where $N'$ is the largest label below $N$, and the second term is omitted if all labels are equal. We choose a holomorphic section $s_I$ of $\calL_I$ with a zero set $D=X\cap\{s_I=0\}$ as in \eqref{eq:lie-cuts}, and construct a map
\begin{equation}\label{eq:lie-split}
\calH_X(\lambda)\ \longrightarrow\ \calH_X(\lambda-M\varpi_I)\ \oplus\ \bigoplus_{j=0}^{M-1}\calH_D(\lambda-j\varpi_I)
\end{equation}
whose singular values are bounded from above and from below. For the projective line and the section $z$, whose zero set is a point, the first summand corresponds to the polynomials that are divisible by $z^M$, and the others to the coefficients of $1,z,\dots,z^{M-1}$. The children of the node are the pairs $(X,\lambda-M\varpi_I)$ and $(D,\lambda-j\varpi_I)$. They are nodes, since the sets $I(\lambda)$ can only grow along the first kind of step and do not change along the second. The section $s_I$ is chosen once for every pair $(X,I)$, of which there are finitely many: all earlier cuts are pulled back from $F_I$, so that $X$ is the preimage of a smooth subvariety $X_I\subseteq F_I$, and by Bertini's theorem~\cite[Chapter~1]{griffiths1978principles} a generic hyperplane section of $X_I$ is smooth, and empty if $X_I$ is a finite set. In the latter case, there are no summands on $D$. Along a path of the recursion, at most $n_+$ steps cut, at most $r$ steps enlarge the set $I$, and every other step lowers $N$ by a factor of at least $1-\delta/2$. The depth of the recursion is therefore $O(\log B)$.

%----------------------------------------------------------------------
\subsection{The normal coordinate}\label{sec:lie-tube}

We construct a coordinate on $X$ that is normal to $D$, in which the sections near $D$ are described by a harmonic oscillator, and a transport of the sections away from $D$ between the weights $\lambda-M\varpi_I$ and $\lambda$. Both are obtained from the same flow, which fixes their relative phase.

Throughout \cref{sec:lie-tube,sec:lie-restriction,sec:lie-split}, $X$ is a submanifold \eqref{eq:lie-cuts}, $I\supseteq I_k$ is a set of indices, $s=s_I$ is the chosen section with the nonempty zero set $D$, and $\lambda$ is a weight whose labels are at most $N$ and whose labels with indices in $I$ are at least $N/2$. At a node of the recursion, $N$ is the largest label, and we use the same number $N$ for the weights $\lambda-m\varpi_I$ that occur at this node. All constants depend on the group and on the cuts only. A point near $D$ will be described by a point $y\in D$ and a vector $w$ in the fibre of $\calL_I$ at $y$. We write $\wh w=w/\abs{w}$ and
\[
u=\tfrac12N\abs{w}^2 ,
\]
and in a local frame of $\calL_I|_D$ of unit length, with the connection form $\vartheta_{I,D}$, we write $w=\abs{w}\ee^{\ii\theta}$. The form $\dd\theta-\vartheta_{I,D}$ does not depend on the frame. By \emph{scaled norms} we mean the norms of the metric $\gamma_\lambda$ on $X$ and, on the pairs $(y,w)$, of the metric $\gamma_\lambda$ on $D$, lifted horizontally by this form, and the Euclidean metric in $\sqrt N\,w$ on the fibres.

\begin{lemma}[Tube and transport]\label{lem:lie-tube}
There are constants $a_0\in(0,\tfrac18)$, $C$ and $N_1$ such that the following holds for $N\ge N_1$.
\begin{enumerate}[label=(\alph*)]
\item There is a diffeomorphism $\psi_\lambda$ from the \emph{tube} $\{(y,w):\abs{w}^2<2a_0\}$ onto a neighbourhood of $D$ in $X$ with $\psi_\lambda(y,0)=y$, and an identification of $\calL_{\lambda+\rho}$ over this neighbourhood with the pullback of $\calL_{\lambda+\rho}|_D$, under which its connection form is exactly
\begin{equation}\label{eq:lie-potential}
\vartheta_{\lambda+\rho,D}+u\,(\dd\theta-\vartheta_{I,D}) .
\end{equation}
In the coordinates of the tube, $\dd\mu_{X,\lambda}=\mathfrak j_\lambda\,\dd\mu_{D,\lambda}\,\dd u\,\tfrac{\dd\theta}{2\pi}$ with a density $\mathfrak j_\lambda(y,u)=1+O(u/N)$ that does not depend on $\theta$.
\item In the scaled norms, the differential of $\psi_\lambda$ and its inverse are bounded by $C$, and its antilinear part is bounded by $C\abs{w}$. Under the corresponding identification of $\calL_\lambda$, its connection form differs from $\vartheta_{\lambda,D}+u\,(\dd\theta-\vartheta_{I,D})$ by a form of scaled norm at most $C\abs{w}$.
\item Let $\lambda_i=N$ for all $i\in I$, let $0<5\tau<a_0$, and let $\lambda_-=\lambda-M\varpi_I$ with $M\le\delta N$. If $\delta$ is sufficiently small, depending on $\tau$, there is a diffeomorphism from the region $u\ge\tau N/4$ of the tube of $\lambda_-$ and its exterior onto the region $u\ge\tau N/4+M$ of the tube of $\lambda$ and its exterior, where both tubes are defined with the number $N$, covered by an isometry of the line bundles $\calL_{\lambda_-}$ and $\calL_\lambda$, which maps $\mu_{X,\lambda_-}$ to $\mu_{X,\lambda}$. The resulting unitary $\Psi$ on sections acts inside the tubes as
\begin{equation}\label{eq:lie-transport}
(\Psi\sigma)(y,u+M,\wh w)=\sigma(y,u,\wh w)\otimes\wh w^{\,M},
\end{equation}
that is, it shifts $u$ by $M$ and multiplies by $\ee^{\ii M\theta}$. In the scaled norms, the antilinear part of the differential and the difference of the two connections are bounded by $C_\tau\delta$.
\end{enumerate}
\end{lemma}
\begin{proof}
We consider the weights $\nu_q=\lambda_-+\rho+Nq\,\varpi_I$ for real $q$ between $-a_0$ and $M/N$, with the curvature forms $\Omega_q=\Omega_{\lambda_-+\rho}+Nq\,\Omega_I$ and the metrics $\gamma_q=\Omega_q(\,\cdot\,,J\,\cdot\,)$. For (a) and (b), we take $M=0$.

\emph{The flow away from $D$.} On the complement of $D$, the section $s/\abs{s}$ is a frame of $\calL_I$ of unit length. Let $\vartheta^\circ$ be the connection form of $\calL_I$ in this frame, so that $\nabla s/s=\dd\log\abs{s}-\ii\vartheta^\circ$. Since $s$ is holomorphic, this form is of type $(1,0)$, which gives $\dd\log\abs{s}\circ J=\vartheta^\circ$. Let
\[
V_q=N\operatorname{grad}_{\gamma_q}\log\abs{s} .
\]
Then $\iota_{V_q}\Omega_q=-N\vartheta^\circ$ and $\vartheta^\circ(V_q)=0$. If $Nq$ is an integer, the frame $(s/\abs{s})^{Nq}$ identifies $\calL_{\nu_q}$ with $\calL_{\nu_0}$ over the complement of $D$, with the connection form $\vartheta_{\nu_0}+Nq\,\vartheta^\circ$, and we use this form for all $q$. Regarded as a connection over the product of $X\setminus D$ and the interval of $q$, its curvature is $\Omega_q+N\,\dd q\wedge\vartheta^\circ$, which is annihilated by the vector field $\partial_q+V_q$. The flow of this vector field, lifted to the line bundle by parallel transport, therefore preserves the connection, as in the argument of Moser~\cite{moser1965volume}. In particular, the flow from $q=0$ to $q=M/N$ maps $\Omega_{\lambda_-+\rho}$ to $\Omega_{\lambda+\rho}$, and hence $\mu_{X,\lambda_-}$ to $\mu_{X,\lambda}$. Moreover, $\abs{s}$ increases along the flow, since the derivative of $\log\abs{s}$ is $\abs{V_q}^2/N$.

\emph{Rays.} The vector field $V_q$ is singular on $D$. We write it as $V_q=\Xi_q(s)/\abs{s}^2$ with the adjoint $\Xi_q=N(\nabla s)^*$ of $\nabla s$, which maps the fibre of $\calL_I$ to the tangent space and is taken with respect to $\gamma_q$ and the real part of the Hermitian metric. The map $\nabla s\circ\Xi_q$ is complex linear on a line and nonnegative, so it is the multiplication by a number $c_q\ge0$, and $c_q$ is bounded from above and from below near $D$, as we show below. Given $y\in D$, a vector $v$ in the fibre of $\calL_I$ at $y$ and a number $q_0$, we solve
\begin{equation}\label{eq:lie-ray}
\dot x=\Xi_q(v_t)/c_q,\qquad\nabla_tv_t=0,\qquad\dot q=t\abs{v}^2/c_q\qquad\text{for }0\le t\le1,
\end{equation}
with $x(0)=y$, $v_0=v$ and $q(0)=q_0$. These equations are regular. They imply $\nabla_ts(x(t))=v_t$ and hence $s(x(t))=t\,v_t$, so that $\dot x=\dot q\,V_q$ for $t>0$. The solutions are thus the trajectories of the flow that emanate from $D$. Let
\[
w=v\,\Bigl(2\int_0^1\frac{t}{c_q}\,\dd t\Bigr)^{1/2},\qquad\text{so that}\qquad q(1)-q_0=\tfrac12\abs{w}^2 .
\]
For a given final value $q$, we take $q_0=q-\tfrac12\abs{w}^2$ and define $\psi_q(y,w)=x(1)$, which is possible for small $w$ because $v\mapsto w$ is invertible near zero. Restricting a solution to $t\le t_1$ gives the solution with the initial vector $t_1v$, so that $y$, $\wh w$ and $q_0$ are constant along a trajectory. In the coordinates of the tubes, the flow from $q$ to $q'$ therefore fixes $y$ and $\wh w$ and adds $N(q'-q)$ to $u$. At $w=0$, the derivative of $\psi_q$ in the direction of the fibre is $\Xi_q/\sqrt{c_q}$. It is complex linear, orthogonal to the tangent space of $D$, and it maps the Euclidean metric in $\sqrt Nw$ to $\gamma_q$, because $\gamma_q(\Xi_qv,\Xi_qv)=N\,c_q\abs{v}^2$.

\emph{The connection in the tube.} We transport frames of $\calL_{\nu_0}$ and of $\calL_I$ from $D$ along the solutions of \eqref{eq:lie-ray} by parallel transport. In the transported frame of $\calL_I$, the frame $s/\abs{s}$ is $\ee^{\ii\theta}$, so that $\vartheta^\circ=\vartheta_I-\dd\theta$. The connection form $\vartheta_{\nu_0}+Nq\,\vartheta^\circ$ has no component along the trajectories, and its curvature annihilates them. It is therefore constant along the trajectories and equals its limit at their origin, which is $\vartheta_{\nu_0,D}+Nq_0\,(\vartheta_{I,D}-\dd\theta)$. At an integer $k=Nq$, we pass from the frame $(s/\abs{s})^k$ to the transported frame of $\calL_I^{\,k}$, which adds $k\,\dd\theta$ to the connection form. Since $Nq_0=k-u$, the result is $\vartheta_{\nu_q,D}+u\,(\dd\theta-\vartheta_{I,D})$, which is \eqref{eq:lie-potential}, and the flow from $q=0$ to $q=M/N$ acts as in \eqref{eq:lie-transport}. The curvature of \eqref{eq:lie-potential} is $\Omega_{\nu_q,D}-u\,\Omega_{I,D}+\dd u\wedge(\dd\theta-\vartheta_{I,D})$, and its top power gives the measure in (a), with $\mathfrak j=\det_\C(I-u\,\gamma_{q,D}^{-1}\,\Omega_{I,D}(\cdot,J\cdot))$, the determinant of a complex linear map of the tangent space of $D$. To pass to the line bundles $\calL_{\lambda_-}$ and $\calL_\lambda$, we transport $\calL_\rho$ along the same trajectories and divide by it. This does not change \eqref{eq:lie-transport}. The connection of $\calL_\rho$ is not preserved, and its form in the transported frame changes by the integral of $\iota_{\dot x}\Omega_\rho$ along the trajectory.

\emph{Uniform estimates.} It remains to prove the bounds in (b) and (c), uniformly in the labels of $\lambda$, some of which may be much smaller than $N$ or vanish. We collect the indices whose labels are at least $N/2$ in a first block of weight $n_1=N$, which contains $I$, and add the remaining indices one at a time, in the order of decreasing labels, with the weights $n_i=\lambda_i+1$. This defines a tower of partial flag manifolds that ends with $F$, each of which projects holomorphically onto the previous one, and the first of which projects onto $F_I$. The cuts are pulled back from the first one. We use holomorphic coordinates $x=(x_1,x_2,\dots)$ on $X$ that are adapted to this tower, so that the first $i$ blocks are coordinates on the image of $X$ at the level $i$, and we let $\Lambda=\operatorname{diag}(n_iI)$. The curvature form of the fundamental weights of the level $i$ only involves the first $i$ blocks, and the sum of these forms over the levels up to $i$ is positive on the first $i$ blocks, because it is the pullback of a Fubini--Study form under a projective embedding. In $\gamma_q$, the forms of the level $i$ carry coefficients that are comparable to $n_i$. Summing by parts with the differences $n_i-n_{i+1}\ge0$ shows that
\begin{equation}\label{eq:lie-comparison}
C^{-1}\,\Lambda\le\gamma_q\le C\,\Lambda ,
\end{equation}
also for $q\ge-a_0$. Since $\nabla s$ only involves the first block and does not vanish on $D$, this gives $C^{-1}\le c_q\le C$ near $D$ and $\Omega_I\le C\gamma_q/N$. Moreover, the block $(i,j)$ of $\gamma_q$ only receives contributions from the levels $l\ge\max(i,j)$, each of size $O(n_l)$, so it is $O(n_{\max(i,j)})$. Hence the matrix $\Lambda^{-1}\gamma_q$ is bounded. Its determinant is bounded from below by \eqref{eq:lie-comparison}, so its inverse is bounded as well. Note that \eqref{eq:lie-comparison} alone would not suffice for this, since it only bounds $\Lambda^{-1/2}\gamma_q\Lambda^{-1/2}$. We say that a vector is of unit size for $\Lambda$ if its block $i$ has a size of at most $n_i^{-1/2}$, and that a quantity is bounded with respect to $\Lambda$ if it is a bounded multiple of such a vector.

We apply $\Xi_q$ to a fixed analytic frame of $\calL_I$ of unit length, which is pulled back from $F_I$, and regard it as a vector field. We claim that it is bounded in the coordinates, and that its derivatives in the directions of unit size are bounded with respect to $\Lambda$. By definition, $\gamma_q(\Xi_q,z)=N\,\nabla s(z)$ for all vectors $z$, up to the real part. The matrix $\Lambda^{-1}\gamma_q$ has a bounded inverse, and $N\Lambda^{-1}(\nabla s)^{\mathsf T}$ is bounded, since $\nabla s$ only has components in the first block. Hence $\Xi_q$ is bounded. Differentiating in the direction of a vector $v$ gives
\[
\gamma_q(\partial_v\Xi_q,z)=N\,(\partial_v\nabla s)(z)-(\partial_v\gamma_q)(\Xi_q,z) .
\]
Let $v$ and $z$ be of unit size for $\Lambda$. The first term is bounded, because only the first blocks of $v$ and $z$ enter, which have the size $N^{-1/2}$. In the second term, the level $i$ of the metric has the weight $n_i$ and only involves the first $i$ blocks of $v$ and $z$, which have sizes at most $n_i^{-1/2}$, and $\Xi_q$ is bounded. Hence $\partial_v\Xi_q$ is bounded with respect to $\Lambda$ by \eqref{eq:lie-comparison}, and $\partial_vc_q=O(N^{-1/2})$. The coordinates, the section and the forms of the levels are analytic and do not depend on the weight, so they extend to a complex neighbourhood of the charts of a fixed size. The bound on $\Lambda^{-1}\gamma_q$ holds there for the same reason, and after shrinking the neighbourhood so does the bound on its inverse, because the determinant changes at a bounded rate. The estimates above therefore hold on a neighbourhood that is uniform in the weight, and Cauchy's estimate extends them to the derivatives of higher order in the coordinates.

Consequently, the vector fields of \eqref{eq:lie-ray} and, at a distance from $D$, the vector field $V_q$ have differentials that are bounded with respect to $\Lambda$, together with their derivatives in the coordinates, where the variables $v$ and $q$ are assigned the weight $N$. By the variational equation and Gronwall's inequality, the same holds for their flows over a time of order one. For the tube, the inverse function theorem applies at $w=0$, where the differential is the isometry computed above, and compactness gives a common radius $a_0$. The differential of $\psi_q$ is complex linear at $w=0$, and the differential of the flow is the identity at time zero. Integrating the bounds on the second derivatives along a ray of length $O(\abs{w})$, and along the flow for the time $M/N\le\delta$, gives the bounds on the antilinear parts in (b) and (c). The horizontal lift changes by $O(\abs{w})$ as well. Finally, the form $\iota_{\dot x}\Omega_\rho$ is bounded in the coordinates, and therefore also in the scaled norms, in which all weights are at least one. Its integral along a ray is $O(\abs{w})$, and along the flow of (c), which stays at a distance from $D$ that depends on $\tau$, it is $O_\tau(\delta)$. This proves the bounds on the connections. For (c), note finally that the flow is defined on the complement of $D$ for the whole interval of $q$, since $\abs{s}$ increases along it, and that it maps the region $u\ge\tau N/4$ of the first tube and its exterior onto the region $u\ge\tau N/4+M$ of the second tube and its exterior, because it adds $M$ to $u$ where both tubes are defined. Its inverse on the latter set therefore stays at a distance from $D$.
\end{proof}

%----------------------------------------------------------------------
\subsection{Restriction removes the vacuum}\label{sec:lie-restriction}

In the tube, we compare the sections with the lowest level of a harmonic oscillator in the normal direction. Let $z=\sqrt u\,\ee^{\ii\theta}$. By \eqref{eq:lie-potential}, the connection in the normal direction is that of a constant magnetic field, and its antiholomorphic part is the annihilation operator
\[
\mathsf a=\partial_{\ol z}+\tfrac12z .
\]
The functions that it annihilates are spanned by the \emph{modes}
\begin{equation}\label{eq:lie-modes}
\wh\Phi_m=\frac{z^m\ee^{-\abs{z}^2/2}}{\sqrt{m!}}=\sqrt\pi\,\Phi_m(z),\qquad m\ge0,
\end{equation}
which are the vortices of \cref{sec:su2-encoder} and are orthonormal for the measure $\dd u\,\tfrac{\dd\theta}{2\pi}$ on the whole plane $u\ge0$. Accordingly, the model below lives on the whole plane, and a section over the tube enters it only after it has been multiplied by a cutoff and extended by zero. For such a section $\sigma$ of $\calL_\lambda$, the coefficient $\wh\Phi_m^\dagger\sigma=\int\ol{\wh\Phi_m}\,\sigma\,\dd u\,\tfrac{\dd\theta}{2\pi}$ is a section of $\calL_{\lambda-m\varpi_I}$ over $D$, since the frequency $m$ in $\theta$ corresponds to the factor $\wh w^{\,m}$. Let $\Pi=\sum_{m\ge0}\wh\Phi_m\wh\Phi_m^\dagger$. By \eqref{eq:hpq-gen}, $\mathsf a\,h_{pq}=\sqrt q\,h_{p,q-1}$, so that for functions $f$ of $z$ and for the covariant gradient $\nabla$ of this connection in the variable $\sqrt2\,z=\sqrt N\,w$,
\begin{equation}\label{eq:lie-oscillator}
\norm{(I-\Pi)f}\le\norm{\mathsf af},\qquad\norm{\nabla f}^2=2\,\norm{\mathsf af}^2+\norm{f}^2 .
\end{equation}
In this \emph{model}, we use the measure $\dd\mu_{D,\lambda}\,\dd u\,\tfrac{\dd\theta}{2\pi}$ without the density $\mathfrak j_\lambda$, and the connection form $\vartheta_{\lambda,D}+u\,(\dd\theta-\vartheta_{I,D})$. Its horizontal derivatives act on the coefficient of the mode $m$ as the connection of $\calL_{\lambda-m\varpi_I}|_D$, so that the passage to the coefficients commutes with them.

For the projective line and $D=\{0\}$, the holomorphic sections of $\calL_N$ near $D$ are approximately $p(z)\,\ee^{-\abs{z}^2/2}$ for polynomials $p$, the mode $\wh\Phi_m$ is the monomial $z^m$, and the restriction to $D$ is the coefficient $p(0)$ of the vacuum $\wh\Phi_0$. The following lemma states that this holds in general. Let $\kappa$ be a twice continuously differentiable function on $[0,\infty)$ that is equal to one near zero and vanishes outside $[0,a_0)$, and let
\[
\mathsf L_0\colon\ f\longmapsto\kappa(u/N)\,\wh\Phi_0\,f
\]
extend a section $f$ of $\calL_\lambda$ over $D$ to a section over $X$ by the vacuum.

\begin{lemma}[Restriction]\label{lem:lie-restriction}
Suppose that $\norm{(I-P_X)\sigma}\le C_X\norm{\bar\partial\sigma}$ for all smooth sections of $\calL_\lambda$ over $X$. Then there are constants $C_D$ and $N_2$, depending on $C_X$, such that for $N\ge N_2$ the restriction $R\colon\calH_X(\lambda)\to\calH_D(\lambda)$ of holomorphic sections to $D$ satisfies the following.
\begin{enumerate}[label=(\alph*)]
\item $\norm{R\sigma-\mathsf L_0^\dagger\sigma}\le C_DN^{-1/2}\norm{\sigma}$ for all $\sigma\in\calH_X(\lambda)$.
\item $\norm{(I-P_D)f}\le C_D\norm{\bar\partial f}$ for all smooth sections $f$ of $\calL_\lambda$ over $D$.
\item $\norm{RR^\dagger-I}\le C_DN^{-1/2}$. In particular, $R$ is onto.
\end{enumerate}
\end{lemma}
\begin{proof}
For (a), let $\sigma$ be holomorphic, and let $c(\varrho)$ denote the average of $\kappa\sigma$ over the circle $\abs{z}=\varrho$ in the frames of the tube, which is a section over $D$. Integrating the derivative of $\ee^{-\varrho^2/2}c$ gives the identity
\begin{equation}\label{eq:lie-trace}
\int_0^\infty\ee^{-\varrho^2/2}\,c(\varrho)\,2\varrho\,\dd\varrho-c(0)=\int_0^\infty\ee^{-\varrho^2/2}\,\bigl(c'(\varrho)+\varrho\,c(\varrho)\bigr)\dd\varrho .
\end{equation}
On the left-hand side, $c(0)=R\sigma$, and the integral is $\mathsf L_0^\dagger\sigma$ up to an error of $O(N^{-1})\norm{\sigma}$, which stems from the density $\mathfrak j_\lambda=1+O(u/N)$ and is bounded by the fourth moment of the Gaussian. On the right-hand side, $c'+\varrho\,c$ is the average of $2\ee^{-\ii\theta}\mathsf a(\kappa\sigma)$ over the circle. Since $\bar\partial\sigma=0$, \cref{lem:lie-tube}(b) shows that $\abs{\mathsf a\sigma}\le C\varrho N^{-1/2}(\abs{\nabla\sigma}+\abs{\sigma})$, and the derivative of $\kappa$ only contributes where the Gaussian is exponentially small. The factor $\varrho$ turns $\dd\varrho$ into the measure of the plane. By the Cauchy--Schwarz inequality and \cref{lem:lie-gap}(c), the right-hand side of \eqref{eq:lie-trace} is therefore bounded by $CN^{-1/2}\norm{\sigma}$ in the norm of the sections over $D$.

For (b), let $f$ be a smooth section over $D$. We have $\mathsf L_0^\dagger\mathsf L_0=I+O(N^{-1})$, and
\[
\norm{\bar\partial\,\mathsf L_0f}\le C\norm{\bar\partial f}+CN^{-1/2}\bigl(\norm{\nabla f}+\norm{f}\bigr),
\]
because $\mathsf a$ annihilates the vacuum, the horizontal derivatives act on $f$, and the deviations of \cref{lem:lie-tube}(b) are integrated against the Gaussian and its first derivatives. By the assumption on $X$, by \cref{lem:lie-gap}(c) on $D$ and by (a), the identity
\[
f-RP_X\mathsf L_0f=(I-\mathsf L_0^\dagger\mathsf L_0)f+\mathsf L_0^\dagger(I-P_X)\mathsf L_0f+(\mathsf L_0^\dagger-R)P_X\mathsf L_0f
\]
gives $\norm{f-RP_X\mathsf L_0f}\le C\norm{\bar\partial f}+CN^{-1/2}\norm{f}$. If $f$ is orthogonal to $\calH_D(\lambda)$, the left-hand side is at least $\norm{f}$, since $RP_X\mathsf L_0f$ is holomorphic, and for large $N$ we obtain $\norm{f}\le C\norm{\bar\partial f}$. Applying this to $(I-P_D)f$ proves (b).

For (c), the same bound for $f\in\calH_D(\lambda)$ reads $\norm{f-RP_X\mathsf L_0f}\le CN^{-1/2}\norm{f}$. By (a), $R^\dagger f=P_X\mathsf L_0f+O(N^{-1/2})\norm{f}$, and $R$ is bounded. Hence $RR^\dagger=I+O(N^{-1/2})$.
\end{proof}

By \cref{lem:lie-gap}(b) and induction on the number of cuts, the gap holds on every submanifold \eqref{eq:lie-cuts} and for all weights whose labels with indices in $I_k$ are at least half of the largest one, with a constant that only depends on the cuts, provided that $N$ exceeds a threshold. Note that the induction is on the cuts, of which there are at most $n_+$, and not on the steps of the recursion. As a consequence, the restriction to $D$ is onto. Its kernel consists of the sections that are divisible by $s$, which is seen in a local coordinate in which $s$ is a coordinate function. Hence $\dim\calH_D(\mu)=\dim\calH_X(\mu)-\dim\calH_X(\mu-\varpi_I)$. At a node of the recursion, where $\lambda_i=N$ for $i\in I$, summing over the weights $\mu=\lambda-j\varpi_I$ gives the \emph{count}
\begin{equation}\label{eq:lie-count}
\sum_{j=0}^{k-1}\dim\calH_D(\lambda-j\varpi_I)=\dim\calH_X(\lambda)-\dim\calH_X(\lambda-k\varpi_I)\qquad\text{for }0\le k\le M .
\end{equation}
In particular, the two sides of \eqref{eq:lie-split} have the same dimension. Applying the same relation to the earlier cuts expresses $\dim\calH_X(\mu)$ as a signed sum of at most $2^{n_+}$ values of Weyl's formula, at weights that differ from $\mu$ by at most $n_+$ in the labels with indices in $I$. For all weights that occur, these labels are at least $(1-\delta)N-n_+$, so that the lemma applies to them if $N_0$ is sufficiently large.

%----------------------------------------------------------------------
\subsection{The split}\label{sec:lie-split}

We now construct the map \eqref{eq:lie-split}. Multiplying by $s^M$ maps $\calH_X(\lambda-M\varpi_I)$ into $\calH_X(\lambda)$, but as explained in \cref{sec:lie}, its smallest singular value can be exponentially small. Instead, we shift the normalized modes near $D$ and transport the rest of the section by \cref{lem:lie-tube}(c). We describe the map in the direction of \eqref{eq:lie-split}, which takes a section apart.

Let $\lambda_i=N$ for $i\in I$ and $\lambda_-=\lambda-M\varpi_I$, and fix $\tau$ with $0<5\tau<a_0$ and $\delta<\tau/4$. Let $\kappa_0$ and $\kappa_1$ be twice continuously differentiable functions of $u/N$ with values in $[0,1]$, where $\kappa_0$ is equal to one on $[0,3\tau]$ and vanishes beyond $4\tau$, and $\kappa_1$ vanishes on $[0,\tau/2]$ and is equal to one beyond $\tau$ and outside the tube. Let $m_*=\floor{2\tau N}$. For a section $\sigma$ of $\calL_\lambda$ over $X$, let $c_m=\wh\Phi_m^\dagger(\kappa_0\sigma)$ be the coefficients of its modes in the tube of $\lambda$, in the measure of the model. We define
\begin{equation}\label{eq:lie-spl}
\mathrm{Spl}\,\sigma=\Bigl(\ \kappa_0\bigl(\tfrac{u+M}{N}\bigr)\sum_{m=M}^{m_*}\wh\Phi_{m-M}\,c_m\ +\ \Psi^\dagger(\kappa_1\sigma)\ ,\ \ (c_j)_{0\le j<M}\Bigr),
\end{equation}
where the modes $\wh\Phi_{m-M}$ and the variable $u$ in the first component refer to the tube of $\lambda_-$, with the same number $N$. The first component is a section of $\calL_{\lambda_-}$ over $X$, because $c_m$ is a section of $\calL_{\lambda-m\varpi_I}=\calL_{\lambda_--(m-M)\varpi_I}$ over $D$. The low modes $j<M$ are split off, the modes $M\le m\le m_*$ are lowered by $M$, and the part of the section away from $D$ is transported. The transported term is defined, because $\kappa_1\sigma$ is supported in the region $u\ge\tau N/2\ge\tau N/4+M$ of the tube of $\lambda$ and in its exterior. If $D$ is empty, then $\abs{s}$ is locally constant on $X$, and $\mathrm{Spl}$ is the division by $(s/\abs{s})^M$, which is unitary and maps $\calH_X(\lambda)$ onto $\calH_X(\lambda_-)$.

\begin{proposition}[Split]\label{prop:lie-split}
There are $\tau$, $\delta$ and $N_0$ such that at every node with $N>2N_0$ the map $\mathrm{Spl}$ has norm at most $3$, and such that for all $\sigma\in\calH_X(\lambda)$,
\[
\norm{P_{\mathrm{out}}\,\mathrm{Spl}\,\sigma}\ge\tfrac12\norm{\sigma},
\]
where $P_{\mathrm{out}}$ is the projector onto the holomorphic sections on the right-hand side of \eqref{eq:lie-split}.
\end{proposition}
\begin{proof}
Bessel's inequality holds in the model, in which all coefficients $c_m$ are measured with the measure and the metric of $\lambda$ on $D$. We pass to the measures and metrics of the weights $\lambda-m\varpi_I$ only for the retained modes $m\le m_*$. On the supports of the cutoffs, they agree with those of $\lambda$ up to relative errors of $O(\tau)$, as do the densities $\mathfrak j$, since $\Omega_I\le C\gamma_\lambda/N$. Together with the unitarity of $\Psi$, this gives the bound on the norm. Now let $\sigma\in\calH_X(\lambda)$ have unit norm, and let $\epsilon_0=C\sqrt\tau+C_\tau(\delta+N^{-1/2})$, where the constants may change from line to line.

\emph{The image is almost holomorphic.} By \cref{lem:lie-gap}(c), $\norm{\nabla\sigma}$ is bounded. By \cref{lem:lie-tube}(b), the section $\kappa_0\sigma$ has a bounded gradient in the model, and $\norm{\mathsf a(\kappa_0\sigma)}$ and the norm of its horizontal antiholomorphic derivative are at most $\epsilon_0$: the deviations are $O(\sqrt\tau)$ on the support of $\kappa_0$, and the derivative of the cutoff is $O_\tau(N^{-1/2})$. In particular, $\norm{(I-\Pi)\kappa_0\sigma}\le\epsilon_0$ by \eqref{eq:lie-oscillator}. The horizontal derivatives commute with the passage to the coefficients, so Bessel's inequality in the model bounds $\sum_m\norm{\bar\partial c_m}^2$ by $\epsilon_0^2$ and $\sum_m\norm{\nabla c_m}^2$ by a constant. Note that this controls all coefficients at once. The sum in \eqref{eq:lie-spl} is annihilated by $\mathsf a$ and has a bounded gradient. Passing from the model to the connection of $\calL_{\lambda_-}$, multiplying by the cutoff and adding the transported term, to which \cref{lem:lie-tube}(c) applies, we obtain $\norm{\bar\partial\,\mathrm{Spl}\,\sigma}\le\epsilon_0$. By the gap on $X$ and on $D$, which holds for all weights that occur, $\norm{(I-P_{\mathrm{out}})\mathrm{Spl}\,\sigma}\le C\epsilon_0$.

\emph{The norm is retained.} Under $\abs{\wh\Phi_m}^2\dd u$, the variable $u$ has the mean and the variance $m+1$. By Chebyshev's inequality, a mode with $m>m_*$ has a mass of $O_\tau(1/N)$ in the region $u\le\tau N$, and for $M\le m\le m_*$ the mode $\wh\Phi_{m-M}$ has a mass of $O_\tau(1/N)$ in the region $u+M\ge3\tau N$, in which the cutoff of \eqref{eq:lie-spl} differs from one. Different modes are orthogonal on every circle. Together with $\norm{(I-\Pi)\kappa_0\sigma}\le\epsilon_0$, this shows that the squared norms of the sum in \eqref{eq:lie-spl} and of the coefficients $c_j$ with $j<M$ add up to at least $\norm{\bbone_{u\le\tau N}\,\sigma}^2-C\epsilon_0$. The transported term has the squared norm $\norm{\kappa_1\sigma}^2\ge\norm{\bbone_{u\ge\tau N}\,\sigma}^2$. It remains to consider the inner product of the two terms of the first component. By \eqref{eq:lie-transport}, moving the cutoff to the other side turns it into the inner product of the sum with $\Psi^\dagger(\kappa_0\kappa_1\sigma)$, and we may replace $\kappa_0\sigma$ by $\Pi\kappa_0\sigma=\sum_m\wh\Phi_mc_m$ at the cost of $\epsilon_0$. In the frames of the tubes, $(\Psi^\dagger p)(y,u,\theta)=\ee^{-\ii M\theta}\,p(y,u+M,\theta)$, so the transport shifts $u$ by $M$ and lowers the frequency by $M$. Integrating over the circle therefore only pairs the mode $\wh\Phi_{m-M}$ of the sum with the transported mode $\wh\Phi_m$, and their product contributes
\[
\frac{\ee^{-(2u+M)/2}\,u^{(m-M)/2}\,(u+M)^{m/2}}{\sqrt{(m-M)!\;m!}}\ \kappa_1\bigl(\tfrac{u+M}{N}\bigr)\,\abs{c_m(y)}^2\ \ge0,
\]
integrated with a positive density. The real part of the inner product is thus bounded from below by $-C\epsilon_0$, and altogether $\norm{\mathrm{Spl}\,\sigma}^2\ge1-C\epsilon_0$.

We choose $\tau$, then $\delta$ and then $N_0$ such that $C\epsilon_0\le\tfrac18$ at all nodes with $N>N_0$, where $N_0$ also exceeds the thresholds of \cref{lem:lie-tube,lem:lie-restriction} and satisfies $\delta N_0\ge2$. Then $\norm{P_{\mathrm{out}}\,\mathrm{Spl}\,\sigma}\ge(1-\tfrac18)^{1/2}-\tfrac18\ge\tfrac12$. All thresholds and cutoffs can be taken rational.
\end{proof}

%----------------------------------------------------------------------
\subsection{One register for all cuts}\label{sec:lie-register}

The split relates spaces of sections over different submanifolds. For the circuit, we store all of them in the group register, as subspaces of the highest columns. This is possible because the restriction of a holomorphic section to a submanifold is a local average, which is a bounded operation, and because the projector onto a highest column is the bounded average \eqref{eq:lie-average}. As a consequence, a step of the recursion can be implemented without a circuit for the bases of its children.

For a node $(X,\lambda)$, let $R_X\colon\calV^\top_\lambda\to\calH_X(\lambda)$ be the restriction to $X$ of the section that corresponds to a function of the highest column by \cref{lem:lie-gap}(a). We call the orthogonal complement of its kernel,
\[
\calC_X(\lambda)=(\ker R_X)^\perp\subseteq\calV^\top_\lambda\subseteq L^2(G),
\]
the \emph{code} of the node. At the root, the code is the highest column. For a step of the recursion with the children $(X,\lambda_-)$ and $(D,\lambda-j\varpi_I)$, we consider the operator
\begin{equation}\label{eq:lie-Z}
\mathsf Z=\Bigl(R_{X,\lambda_-}^\dagger\oplus\bigoplus_{j=0}^{M-1}R_{D,\lambda-j\varpi_I}^\dagger\Bigr)\ \mathrm{Spl}\ R_{X,\lambda},
\end{equation}
which maps the group register to a group register and a register for the branch, and which we extend by zero to the orthogonal complement of the highest column. Here the restrictions are regarded as maps into all square integrable sections, so that their adjoints vanish on the orthogonal complement of the holomorphic sections.

\begin{lemma}[Codes]\label{lem:lie-codes}
Let $N_0$ be sufficiently large. At every node with $N>N_0$:
\begin{enumerate}[label=(\alph*)]
\item The map $R_X$ is a bijection from $\calC_X(\lambda)$ onto $\calH_X(\lambda)$ with singular values in $[\tfrac12,2]$.
\item Let $(y,\zeta)$ be holomorphic coordinates on $F$ in which $X=\{\zeta=0\}$ and the coordinates $\zeta\in\C^k$ are pulled back from the first level of the tower in the proof of \cref{lem:lie-tube}, and let $g(y,\zeta)$ be a lift to the group. Let $\omega$ be a fixed probability density on a small polydisc of $\C^k$ that is a product of radial densities with twice continuously differentiable square roots, for example a multiple of $\prod_i(1-\abs{t_i}^2/r^2)_+^8$, and let $\omega_N(\zeta)=N^k\omega(\sqrt N\zeta)$. Then for every holomorphic section $\sigma$ of $\calL_\lambda$ over $F$,
\begin{equation}\label{eq:lie-mean}
\sigma\bigl(g(y,0)\bigr)=\int\frac{\sigma\bigl(g(y,\zeta)\bigr)}{D^\lambda_{\top\top}\bigl(g(y,0)^{-1}g(y,\zeta)\bigr)}\;\omega_N(\zeta)\,\dd^{2k}\zeta ,
\end{equation}
and the denominator has modulus at least $\tfrac12$ on the support of $\omega_N$.
\item If $N>2N_0$, the operator $\mathsf Z$ has norm at most $12$, it vanishes on the orthogonal complement of $\calC_X(\lambda)$, and it maps $\calC_X(\lambda)$ bijectively onto the direct sum of the codes of the children, with singular values of at least $\tfrac18$. Its polar part $\mathsf V_{X,\lambda}$ is therefore a unitary from the code of the node onto the direct sum of the codes of its children.
\end{enumerate}
\end{lemma}
\begin{proof}
For (a), $R_X$ is the composition of the restrictions along the cuts \eqref{eq:lie-cuts}, of which there are at most $n_+$. By \cref{lem:lie-restriction}(c), each of them satisfies $RR^\dagger=I+O(N^{-1/2})$, and hence so does $R_X$.

For (b), the function $g\mapsto D^\lambda_{\top\top}(g_0^{-1}g)$ is the holomorphic section $\bra{\pi_\lambda(g_0)v_\lambda}\pi_\lambda(g)\ket{v_\lambda}$ of $\calL_\lambda$, and it is equal to one at $g=g_0$. The quotient in \eqref{eq:lie-mean} is thus a quotient of two holomorphic sections, which is a holomorphic function of $\zeta$ that does not depend on the lift, and whose value at $\zeta=0$ is the left-hand side. Since the density is radial in every coordinate, the mean value property of holomorphic functions on the polydisc gives \eqref{eq:lie-mean}. The denominator is the product of the $\lambda_i$-th powers of the overlaps of the unit vectors on the fundamental highest lines at the two points, each of which has modulus at least $1-C\abs{\zeta}^2$. Since $\lambda_i\le N$ and $\abs{\zeta}\le c/\sqrt N$ on the support, the claim follows for a small polydisc.

For (c), the three factors of \eqref{eq:lie-Z} have norms at most $2$, $3$ and $2$ by (a) and \cref{prop:lie-split}. On $\calC_X(\lambda)$, the restriction loses at most a factor of two by (a), the holomorphic part of the split at most a factor of two by \cref{prop:lie-split}, and the adjoints of the restrictions, which act on this holomorphic part and are bijections onto the codes of the children, at most another factor of two. The dimensions of the two sides agree by \eqref{eq:lie-count} with $k=M$.
\end{proof}

Note that the measure $\mu_{F,\lambda}$ is comparable to $\dd\mu_{X,\lambda}\,N^k\dd^{2k}\zeta$ near $X$ by \eqref{eq:lie-comparison}. In flat wavefunctions, the adjoint of the right-hand side of \eqref{eq:lie-mean} therefore appends the normalized state $\sqrt{\omega_N}$ in the variables $\zeta$ and multiplies by a bounded function. Together with \eqref{eq:lie-average}, the restrictions and their adjoints are therefore blocks of circuits with a constant normalization. The finite circuits will only approximate $\mathsf Z$ on the codes. The following lemma shows that this suffices to extract the polar part, provided that the approximation holds in both directions. Let $\varphi(Y)=\tfrac12(3Y-YY^\dagger Y)$ denote the map of the proof of \cref{lem:normalize}.

\begin{lemma}[Polar part from two-sided errors]\label{lem:lie-polar}
Let $\mathsf Z_0$ be a contraction between two Hilbert spaces with $\mathsf Z_0=Q'\mathsf Z_0Q$ for projectors $Q$ and $Q'$, whose singular values on the range of $Q$ are at least $c>0$, and let $\mathsf V$ be its polar part. Let $A$ be a contraction with $\norm{(A-\mathsf Z_0)\,Q}\le e$ and $\norm{Q'(A-\mathsf Z_0)}\le e$. Then for every $\eta\in(0,1)$ there is $k=O(\log(1/c)+\log\log(1/\eta))$ with
\[
\norm{(\varphi^k(A)-\mathsf V)\,Q}\le2\cdot3^k\,e+\tfrac12\eta^2,
\]
and the same holds for the adjoints on the range of $Q'$.
\end{lemma}
\begin{proof}
Let $Y=\mathsf Z_0+(I-Q')A(I-Q)$. Then $A-Y=(A-\mathsf Z_0)Q+Q'(A-\mathsf Z_0)(I-Q)$, so that $\norm{A-Y}\le2e$. The operator $Y$ is the direct sum of the two contractions $\mathsf Z_0$ and $(I-Q')A(I-Q)$, and $\varphi$ acts on the two summands separately. Moreover, $\varphi$ maps contractions to contractions, and for contractions $\norm{\varphi(Y_1)-\varphi(Y_2)}\le3\norm{Y_1-Y_2}$, which follows by writing the difference of the cubic terms as a sum of three terms. Hence $\norm{\varphi^k(A)-\varphi^k(Y)}\le2\cdot3^ke$, and $\varphi^k(Y)\,Q=\varphi^k(\mathsf Z_0)$. Finally, $\varphi^k$ acts on the singular values of $\mathsf Z_0$ as in the proof of \cref{lem:normalize}, where it is shown that they exceed $1-\eta^2/2$ after the stated number of steps.
\end{proof}

The projectors only enter the estimate, and the circuit never projects onto a code. Note that an approximation in one direction would not suffice: two blocks that agree on the range of $Q$ can have different polar parts there.

\begin{lemma}[A step on finite registers]\label{lem:lie-step}
There is a constant $\Lambda_0\ge12$ such that for every $\eta\in(0,\tfrac1{10})$ there is a circuit with $\poly(\log B,\log(1/\eta))$ gates, controlled on the description of a node with $2N_0<N\le B$, with the following property. Let $A_{\mathrm{fin}}$ be its successful block on the finite registers, let $J_{\mathrm{in}}$ and $J_{\mathrm{out}}$ be the cell codes of the group registers, and let $A=J_{\mathrm{out}}A_{\mathrm{fin}}J_{\mathrm{in}}^\dagger$. Then $A$ satisfies the assumptions of \cref{lem:lie-polar} for $\mathsf Z_0=\mathsf Z/\Lambda_0$, the projectors $Q$ and $Q'$ onto the code of the node and onto the direct sum of the codes of its children, and $e=\eta$.
\end{lemma}
\begin{proof}
We write $\mathsf Z$ as a product of blocks and implement each of them with a constant normalization. A loss that is polynomial in $B$ would invalidate the cost, so we describe the normalizations explicitly. For the errors, we show that all functions that occur are bounded by $\poly(B)$, and that their derivatives are bounded by $\poly(B/\eta)$ outside of small collars, in both directions. The remaining bookkeeping is that of \cref{app:finite}.

\emph{The blocks.} The first block is the projector \eqref{eq:lie-average}. We prepare an auxiliary group register in the state whose density is $\abs{D^\lambda_{\top\top}}$ times the Haar measure, normalized. By \cref{lem:lie-chart}, this is a product state in the root coordinates, in which the angles $\chi_j$ have the log-concave densities $2b_j\sin\chi\,\cos^{2b_j-1}\!\chi$ with $b_j=h_j+m_j/2$, and it is prepared by \cref{lem:logconcave}. We then apply the right translation by the element of the auxiliary register (\cref{lem:lie-ops}) and the phase $\ee^{-\ii\sum_k\lambda_k\theta_k}$, and unprepare the auxiliary register. The successful block is $P_\lambda$ divided by the total weight in \eqref{eq:lie-average}, which depends on $\lambda$ and which we attenuate to $2^{-n_+}P_\lambda$ by a rotation.

The second block passes to the section and restricts it. A function of right character $\lambda$ is a product of the character in the angles $\theta$ and a function of the remaining root coordinates, so removing the character, by the inverse of the circle transform of \cref{lem:circle}, leaves a function on the flag manifold, in the frame of the root coordinates. We change to the coordinates $(y,\zeta)$ of \cref{lem:lie-codes}(b). Here and below, a section over $X$ is stored in a bounded number of charts by its products with fixed cutoffs $b_i$ whose squares add up to one, so that the encoding is an isometry. The lift $g(y,\zeta)$ differs from the lift of the root coordinates by an element of the torus, and the function is multiplied by the character $\lambda$ of this element, a phase that we compute to $O(\log(B/\eta))$ bits. We then apply \eqref{eq:lie-mean}. Let $p_F$ and $p_X$ denote the densities of $\mu_{F,\lambda}$ and $\mu_{X,\lambda}$ in the coordinates $(y,\zeta)$ and $y$, and let $D_\lambda$ denote the denominator of \eqref{eq:lie-mean}, which is evaluated by repeated squaring in the fundamental representations. In the chart $i$, we multiply the flat wavefunction by
\[
\frac{b_i(y)}{D_\lambda(y,\zeta)}\,\Bigl(\frac{\omega_N(\zeta)\,p_X(y)}{p_F(y,\zeta)}\Bigr)^{1/2},
\]
which is bounded because $p_F$ is comparable to $N^kp_X$ and $\omega_N$ is at most a multiple of $N^k$, and unprepare the normalized state $\sqrt{\omega_N}$ in the variables $\zeta$, which is prepared from the uniform state on a box by a rejection with a constant probability of success. Applied to the flat wavefunction $\sqrt{p_F}\,\sigma$, this yields $b_i\sqrt{p_X}\int\omega_N\,\sigma/D_\lambda\,\dd^{2k}\zeta$, which is the flat wavefunction of the restriction in this chart. The adjoints of the restrictions are the adjoints of these two blocks at the weights of the children. Note that they are applied to the output of the split, which is not holomorphic. This is consistent with \eqref{eq:lie-Z}: by \eqref{eq:lie-mean}, the product of the two blocks is $R_X$ on the highest column and vanishes on its orthogonal complement, so that its adjoint is $R_X^\dagger$ on all square integrable sections.

The third block is $\mathrm{Spl}$. In the tube, we use charts of $D$ times the fibre, so that the angle $\theta$ runs over full circles, and on the rest of $X$ charts that are small compared with $\tau$. The maps $\psi_\lambda$ and $\Psi$ are changes of coordinates, together with the phases of the frames and of the parallel transport along the flow. Whether a point $x$ lies in the tube is decided from $\abs{s(x)}$, which is comparable to $\abs{w}$ by the proof of \cref{lem:lie-tube}: there is a constant $c>0$ such that the set $\abs{s}\le c$ lies in the tubes, and we choose $\tau$ so small that the supports of $\kappa_0$ and of $1-\kappa_1$ lie in the set $\abs{s}<c/2$. The test may decide either way for $c/2\le\abs{s}\le c$, so that it tolerates rounding: where it accepts, the inverse of $\psi_\lambda$ is evaluated, and where it rejects, $\kappa_0=0$ and $\kappa_1=1$. The maps are evaluated to $t$ bits in time polynomial in $t$ and $\log B$: the inverse of $\psi_\lambda$ by solving \eqref{eq:lie-ray} backwards from $v_1=s(x)$, the map $\psi_\lambda$ itself with a bisection for the positive number $b$ with $v=bw$, which solves $b\,(2\int_0^1t/c_q\,\dd t)^{1/2}=1$ and is of order one also at $w=0$, and $\Psi$ by the flow, in each case with a bounded number of Taylor steps of order $O(t+\log B)$. The Jacobians that \cref{lem:resampling} requires are obtained from the variational equations in the same way. This is possible because the vector fields and the phases divided by $N$ are analytic with bounds that are uniform in the weight, by the proof of \cref{lem:lie-tube}. In the coordinates of the tube of $\lambda$, we multiply the flat wavefunction by $\kappa_0(u/N)\,\mathfrak j_\lambda^{-1/2}$, which gives the function $\kappa_0\sigma$ in the measure of the model. A Fourier transform on the circle (\cref{lem:circle}) exposes the frequency $m$, and we reject all frequencies outside the range $0\le m\le m_*$. The inverse of the preparation of the radial state of $\wh\Phi_m$, whose density $\ee^{-u}u^m/m!$ is log-concave, then computes the coefficient $c_m$ in its successful block. Here the variable $u$ is restricted to $u\le u_1$ with $u_1=O(N+\log(1/\eta))$, beyond which these densities have a mass of at most $2^{m+1}\ee^{-u_1/2}\le\eta^2$. For $m<M$ we keep $m$ as the label of the branch, and multiply by the square root of the ratio of the measures $\mu_{D,\lambda-m\varpi_I}$ and $\mu_{D,\lambda}$. Otherwise we subtract $M$, prepare the mode $\wh\Phi_{m-M}$ in the tube of $\lambda_-$, and multiply by $\kappa_0((u+M)/N)\,\bigl(\mathfrak j_{\lambda_-}\,\dd\mu_{D,\lambda_-}/\dd\mu_{D,\lambda}\bigr)^{1/2}$. For the transported term, we multiply by $\kappa_1(u/N)$ and apply $\Psi^\dagger$, which preserves the measures. If $D$ is empty, the block is the multiplication by the phase of \cref{sec:lie-split}. The terms of \eqref{eq:lie-spl} and of the partitions of unity are added by a linear combination of a bounded number of circuits. All multipliers are bounded, all normalizations are constants that depend only on the group, or are attenuated to such constants, and $\Lambda_0$ is their product.

\emph{The errors.} We start with a unit vector of the code of the node or, in the reverse direction, of the direct sum of the codes of its children, and apply the exact blocks one after the other. We first claim that all functions that occur are bounded by $\poly(B)$ in their coordinates, and that the same holds for the first derivatives of the functions on the group and of the sections in regular coordinates. These bounds refer to the norm of the input and not to the norms of the intermediate functions, which can be small. For the input, this is the bound of \cref{sec:lie-roots}. Translations preserve the bounds, and so does the average \eqref{eq:lie-average}, whose total weight is bounded. The denominator of \eqref{eq:lie-mean} is a product of at most $N$-th powers of overlaps and is bounded from below, so that differentiating it costs a factor of $O(N)$. The state $\sqrt{\omega_N}$ and its derivatives are polynomially bounded by scaling, and for the maps of the tube the bounds follow from the proof of \cref{lem:lie-tube}. For the coefficients and the modes, we differentiate under the integral: the supports of the cutoffs have a volume of $O(N)$ in the variable $u$, there are at most $m_*+1$ retained modes, and in the regular coordinate $z=\sqrt u\,\ee^{\ii\theta}$ the modes \eqref{eq:lie-modes} satisfy $\lvert\wh\Phi_m\rvert\le1$ and $z\,\wh\Phi_m=\sqrt{m+1}\,\wh\Phi_{m+1}$, so that their first derivatives are $O(\sqrt{m+1})$. The adjoints of the blocks have the same kernels with the variables exchanged and the factors conjugated, so that the same bounds hold in the reverse direction.

The coordinates in which the circuits act are singular at $u=0$, where $\partial_u\wh\Phi_m=(\tfrac m{2u}-\tfrac12)\,\wh\Phi_m$ diverges, and at the boundary of the root coordinates. In the estimate for a single block, we therefore compare with tapered versions of its exact input and output, which vanish for $u<u_0$ and within the distance $\rho_0$ of the boundary of a root coordinate, with twice continuously differentiable transitions up to $2u_0$ and $2\rho_0$. By the model measure $\dd u$, and since the omitted region of the root coordinates has the measure $O(\rho_0^2)$ by \eqref{eq:lie-haar}, the tapers change the functions by at most $\poly(B)\,(\sqrt{u_0}+\rho_0)$ in norm for all blocks together, where every difference is counted for the exact and for the implemented block. This estimate only uses the bounds on the values, so we can choose $u_0$ and $\rho_0$ inverse polynomial in $B/\eta$ such that it is at most $\eta/4$. On the retained region, the first derivatives of the tapered flat wavefunctions and the inverses of the Jacobians are then bounded by $\poly(B,1/u_0,1/\rho_0)$. In particular, the tapered functions on the group are $S$-bounded for a number $S$ of this size. In the translation by the element of the auxiliary register, whose amplitudes we denote by $a_j$, the branches are $\abs{a_j}S$-bounded, as the controlled version of \cref{lem:lie-ops} requires, and replacing the element by the representative of its cell changes the result by $O(hS)$ in norm, where $h$ is the diameter of the cells.

Every change of coordinates is preceded by a cutoff of a partition of unity, and we follow it by a second cutoff that is equal to one on the image of the support of the first and is supported in the image of the chart. This does not change the block, and in the reverse direction, the change of coordinates then only acts on functions that are supported in the image of the chart. By \cref{lem:compose}(b), its error is that of the forward direction on the exact pullback, up to the projection loss of this pullback, which is bounded by \eqref{eq:poincare}. The Fourier analysis on the circle followed by the selection of the frequencies $0\le m\le m_*$ is the adjoint of the synthesis of these frequencies, so that it has the error of \cref{lem:circle} on all functions, also on those that are not bandlimited. In the same way, the inverse of the preparation of a radial state has the error of the preparation.

The widths $u_0$ and $\rho_0$ determine $S$. We then choose the errors of the blocks, the guard of \cref{lem:lie-ops} as a small power of $\eta/S$, and finally the meshes, all inverse polynomial in $B/\eta$. By \eqref{eq:poincare}, \cref{lem:lie-ops}, \cref{rem:resampling-k} and \cref{lem:coarsen}, the errors of the blocks on the tapered functions then add up to at most $3\eta/4$ in either direction. Writing the difference of two products of contractions as a telescoping sum, in which every implemented block acts on an exact intermediate function, we obtain $\norm{(A-\mathsf Z_0)f}\le\eta$ for the unit vectors $f$ of the code of the node, and in the same way $\lVert(A-\mathsf Z_0)^\dagger f'\rVert\le\eta$ for the unit vectors $f'$ of the direct sum of the codes of the children. These are the two assumptions of \cref{lem:lie-polar}. The sums over the branches and over the modes are carried out in superposition, so that their number only enters the number of qubits.
\end{proof}

\begin{proposition}[Highest columns]\label{prop:lie-column}
There are orthonormal bases $(e_{\lambda,a})_a$ of the spaces $V_\lambda$, for all dominant weights $\lambda$, with the following property. For every $B\ge1$ and $\xi\in(0,\tfrac1{10})$, there is a circuit with $\poly(\log B,\log(1/\xi))$ gates that implements the map $\ket{\lambda,a}\mapsto\ket\lambda\otimes f^\lambda_{a\top}$ on the labels of the band with clean error $\xi$, and that is generated by a classical algorithm in time $\poly(\log B,\log(1/\xi))$. The bases do not depend on $B$ and $\xi$.
\end{proposition}
\begin{proof}
\emph{The choices.} For the circuit to be generated by a classical algorithm, the fixed data have to be computable. We use models of the fundamental representations in which the generators act by matrices with algebraic entries, and choose the sections $s_I$ with algebraic coefficients, which is possible because the admissible sections form a dense open set. The manifolds $X$ are then algebraic, and we take their charts and the lifts to the group to be algebraic as well. The thresholds $\tau$, $\delta$ and $N_0$ are rational, and the cutoffs and the density $\omega$ are piecewise polynomials with rational coefficients, up to their normalization: the density is divided by its integral, and the cutoffs of the charts by the square root of the sum of their squares. All numbers that enter the circuits are then computed to $t$ bits in time polynomial in $t$ and $\log B$.

\emph{The basis.} There are finitely many leaves. The code of a leaf has a bounded dimension $d$. It is spanned by the left translates $t_x=f^\lambda_{\top\top}(x^{-1}\,\cdot\,)$ with $x\in X$, since the inner product of $t_x$ with a function of the highest column is the value of the corresponding section at $x$. These translates have unit norm. We choose points $x_1,\dots,x_d\in X$ with algebraic coordinates and fixed algebraic lifts to the group, whose translates are linearly independent, and let $\mathsf T\colon\C^d\to L^2(G)$ map the $i$-th basis vector to $t_{x_i}$. The basis of the leaf consists of the images of the basis vectors of $\C^d$ under the polar part of $\mathsf T$. By \cref{lem:lie-codes}(c), the unitaries $\mathsf V_{X,\lambda}$ then define an orthonormal basis of the code of every node, namely the preimages of the bases of its children, ordered with the child $(X,\lambda_-)$ first and the children on $D$ in the order of $j$. At the root, this is an orthonormal basis of the highest column, which we write as $f^\lambda_{a\top}$ with $0\le a<d_\lambda$. This defines the vectors $e_{\lambda,a}$, including their phases, since $e\mapsto\sqrt{d_\lambda}\bra e\pi_\lambda(\cdot)\ket{v_\lambda}$ is an antiunitary map from $V_\lambda$ onto the highest column. The construction only involves the fixed cuts, thresholds and bases of the leaves.

\emph{The index.} The dimension of the code of a node is $\dim\calH_X(\lambda)$, which is a signed sum of a bounded number of values of Weyl's formula (\cref{sec:lie-restriction}) and has $O(\log B)$ bits. By \eqref{eq:lie-count}, the basis vectors of the child $(X,\lambda_-)$ and of the first $k$ children on $D$ are the first
\[
\dim\calH_X(\lambda_-)+\dim\calH_X(\lambda)-\dim\calH_X(\lambda-k\varpi_I)
\]
basis vectors of the node. Given an index, a bisection on $k$ therefore finds its child, and subtracting the count of the preceding children gives the index within the child. Iterating along the path maps $\ket{\lambda,a}$ reversibly to $\lambda$, the sequence of the branches, padded to the depth of the recursion, and the index at a leaf.

\emph{The circuit.} We first prepare the basis vector of the leaf, coherently in its index. Controlled on the index $i$, we prepare the translate $t_{x_i}$ of the product state $f^\lambda_{\top\top}$ (\cref{lem:logconcave,lem:lie-ops}), and we project the register of the index onto its uniform superposition. The successful block is $\mathsf T/\sqrt d$, up to the errors of the preparations. Its singular values are bounded from below by a constant, since there are finitely many leaves, so that \cref{lem:normalize} yields the polar part of $\mathsf T$, which maps the index $i$ to the $i$-th basis vector. The errors are controlled as for the steps below, by \cref{lem:lie-polar} with $Q=I$. We then apply the inverses of the steps along the path, from the leaf to the root, each of which consumes the label of one branch, and where the description of each node is computed from $\lambda$ and the remaining labels. For a single step, we apply the circuit of \cref{lem:normalize} to the circuit of \cref{lem:lie-step}. Its successful block is $\varphi^k(A_{\mathrm{fin}})$, and $J_{\mathrm{out}}\varphi^k(A_{\mathrm{fin}})J_{\mathrm{in}}^\dagger=\varphi^k(A)$, because the codes are isometries. By \cref{lem:lie-polar} with $c=1/(8\Lambda_0)$, a number $k=O(\log\log(1/\eta'))$ of steps and the accuracy $\eta=\eta'^2/(4\cdot3^k)$ in \cref{lem:lie-step}, the operator $\varphi^k(A)$ and its adjoint are within $\eta'^2$ of $\mathsf V_{X,\lambda}$ and its adjoint on the codes. As at the end of the proof of \cref{lem:normalize}, the circuit and its inverse therefore act as $\mathsf V_{X,\lambda}$ and its adjoint on the codes with clean error $\sqrt2\,\eta'$. The number of calls is $3^k=\poly(\log(1/\eta'))$. With $\eta'$ a small multiple of $\xi/\log(B+2)$, the errors of the leaf and of the $O(\log(B+2))$ steps add up to at most $\xi$ by \cref{lem:compose}. All steps, the leaves and the resets of \cref{lem:lie-reset} are implemented on the same cell code of the group register, whose guard and meshes are chosen for the smallest of the errors that occur.
\end{proof}

%----------------------------------------------------------------------
\subsection{The grid and the proof for connected groups}\label{sec:lie-grid}

We define the grid as in \cref{sec:ud-grid}. Let $C=O(B)$ be an integer such that $\abs{\langle w,\alpha_j^\vee\rangle}+h_j-1\le C$ and $\abs{\langle w,\beta_k^\vee\rangle}\le C$ for all weights $w$ of the representations of the band and all $j$ and $k$. Let $M_G>C$ and $N_G>2C$ be the smallest such powers of two, and let $\chi_l$ and $\sigma_l$ denote the nodes \eqref{eq:grid} and the weights \eqref{eq:fejer} for $M_G$. An address $x=(l,v,z)\in\Z_{M_G}^{n_+}\times\Z_{N_G}^{n_+}\times\Z_{N_G}^{r}$ labels the point $g_x$ with the root coordinates
\begin{equation}\label{eq:lie-grid}
\chi_j=\chi_{l_j},\qquad\phi_j=\pi+\frac{2\pi v_j}{N_G},\qquad\theta_k=\frac{2\pi z_k}{N_G},
\end{equation}
and it carries the weight
\[
\nu_x=N_G^{-(n_++r)}\prod_{j=1}^{n_+}h_j\,\sigma_{l_j}\cos^{2(h_j-1)}\!\chi_{l_j}.
\]
The grid has $M_G^{n_+}N_G^{n_++r}=O(B^{\dim G})$ points.

\begin{lemma}[Exact grid]\label{lem:lie-grid}
\begin{enumerate}[label=(\alph*)]
\item For all $f,f'\in\calB_{G,B}$, we have $\sum_x\nu_x\,\ol{f(g_x)}\,f'(g_x)=\int_G\ol f\,f'\,\dd g$. Consequently,
\[
\mathrm{QFT}^\mu_{G,B}\ket{\lambda,a,b}=\sum_x\sqrt{\nu_x}\,f^\lambda_{ab}(g_x)\ket x
\]
is an isometry on $\calH_{G,B}$.
\item For every $\eta\in(0,\tfrac1{10})$, the map that sends a function $f\in\calB_{G,B}$ in the group register to its samples $\sum_x\sqrt{\nu_x}\,f(g_x)\ket x$ has a clean implementation with error $\eta$ and $\poly(\log B,\log(1/\eta))$ gates.
\end{enumerate}
\end{lemma}
\begin{proof}
We lift the functions to a product of copies of $SU(2)$ and a torus. Let
\[
\mathfrak m(g_1,\dots,g_{n_+},\theta)=\iota_{\alpha_{n_+}}(g_{n_+})\cdots\iota_{\alpha_1}(g_1)\,d(\theta)\qquad\text{for }g_j\in SU(2),\ \theta\in\T^r .
\]
In the Hopf coordinates \eqref{eq:hopf}, we have $g(\chi,\psi,\varphi)=K(\chi,\pi-\varphi-\psi)\,\operatorname{diag}(\ee^{\ii\psi},\ee^{-\ii\psi})$. Moving the diagonal factors of all $g_j$ to the right, where a factor $\exp(\ii\psi\,\alpha_j^\vee)$ changes the angle of each factor $i<j$ that it passes by $-\langle\alpha_i,\alpha_j^\vee\rangle\psi$, shows that $\mathfrak m$ maps the Hopf coordinates $(\chi_j,\psi_j,\varphi_j)$ and $\theta$ to the point with the root coordinates
\begin{equation}\label{eq:lie-shear}
\chi_i,\qquad\phi_i=\pi-\varphi_i-\psi_i-\sum_{j>i}\langle\alpha_i,\alpha_j^\vee\rangle\,\psi_j,\qquad\theta_k+\sum_jn_{jk}\,\psi_j,
\end{equation}
where $\alpha_j^\vee=\sum_kn_{jk}\beta_k^\vee$. All coefficients are integers. For fixed angles $\psi$, the map \eqref{eq:lie-shear} is thus a reflection of the angles $\varphi$ followed by a shift of the angles $(\varphi,\theta)$, which preserves the measure, and by \eqref{eq:lie-haar} and \eqref{eq:hopf},
\begin{equation}\label{eq:lie-lift}
\int_G\ol f\,f'\,\dd g=\int\ol{\wt f}\,\wt f'\,\dd g_1\cdots\dd g_{n_+}\frac{\dd\theta}{(2\pi)^r},\qquad\wt f=\prod_j\sqrt{h_j}\,(g_j)_{11}^{\,h_j-1}\cdot f\circ\mathfrak m .
\end{equation}
For $f\in\calB_{G,B}$, the function $\wt f$ is a combination of matrix coefficients of spin at most $C/2$ in each $g_j$, since $f\circ\mathfrak m$ restricts each representation of the band to the root subgroups and $(g_j)_{11}^{\,h_j-1}$ is a matrix coefficient of spin $(h_j-1)/2$, and it is a trigonometric polynomial of degree at most $C$ in each $\theta_k$. The product of the grids of \cref{sec:grid} with $M_G$ and $N_G$ and of cyclic grids of size $N_G$ is therefore an exact quadrature for the right-hand side of \eqref{eq:lie-lift} (\cref{prop:su2-exact}). At its points, the angles are $\psi_j=2\pi p_j/N_G$, $\varphi_j=2\pi\ell_j/N_G$ and $\theta_k=2\pi z_k/N_G$ with integers $p_j,\ell_j,z_k$, and \eqref{eq:lie-shear} maps them to points of the grid \eqref{eq:lie-grid}, where for fixed $p$ the map from $(\ell,z)$ to the address of the grid is a bijection. The weight of a point of the product grid is $N_G^{-r}\prod_j\sigma_{l_j}/N_G^2$, and $\abs{\wt f}^2$ contains the factor $\prod_jh_j\cos^{2(h_j-1)}\chi_j$. Summing over the $N_G^{n_+}$ values of $p$ therefore gives the weights $\nu_x$, which proves (a).

For (b), we follow the same steps on registers. We append the angles $\psi_j$ in uniform states and express the angles of the root coordinates through the angles $(\varphi,\theta)$ of the lift by \eqref{eq:lie-shear}. Controlled on the cell of $\psi$, this relabels the cells of the angles, up to a displacement of the order of the mesh, which includes the variation of $\psi$ within its cell, and whose error is proportional to the mesh by the bounds on the derivatives. Together with the phases $\ee^{\ii(h_j-1)\psi_j}$, we obtain the flat wavefunction of $\wt f$ in the product of the Hopf coordinates, up to its part in the guard, which has a small norm. In each factor $SU(2)$, the inverse of the circuit of \cref{prop:finite-synthesis} maps the angular code of a function of bandlimit $C$ to its labels, and the circuit of \cref{prop:finite-su2} maps the labels to the samples. For the angles $\theta_k$, we use the inverse of \cref{lem:circle} and a cyclic Fourier transform. The registers then hold the samples of $\wt f$ on the product grid. On the grid, the map \eqref{eq:lie-shear} is a permutation of the addresses, which we apply together with the inverse phases, after which the registers of the integers $p_j$ are in a uniform state and are unprepared. The inverses thus act on states that are close to their images, and the errors are those of \cref{lem:compose}(b), of the guard and of the displacement.
\end{proof}

\begin{proof}[Proof of \cref{thm:lie-fixed} for connected groups]
Let $G$ be simply connected and simple. By \cref{prop:lie-column} and \cref{lem:lie-reset}(c), with the product state $f^\lambda_{\top\top}$, there is a circuit that maps $\ket{\lambda,a,b}$ to the function $f^\lambda_{ab}$ in the group register, with a clean error of $O(\xi)$ on $\calH_{G,B}$. By \cref{lem:lie-grid}(b), we convert it to the samples on the grid. The composition implements the isometry $\mathrm{QFT}^\mu_{G,B}$ of \cref{lem:lie-grid}(a) with a clean error of $O(\xi+\eta)$, and its inverse acts on the image with the same error by \cref{lem:compose}(b). All parts use $\poly(\log B,\log(1/\eps))$ gates for $\xi$ and $\eta$ proportional to $\eps$ and are generated classically in this time, and the bases are those of \cref{prop:lie-column}.

A connected compact Lie group is a quotient $G=\wt G/Z_{\mathrm f}$ by a finite central subgroup, where $\wt G$ is the product of the identity component of the centre of $G$, which is a torus, and of the simply connected cover of the derived subgroup of $G$, which is a product of simply connected simple groups. The representations of $\wt G$ are labelled by the frequencies of the torus, which are integers of either sign, and by the labels of the simple factors, and the bandlimit bounds the absolute values of all of these integers by $B$. The transform over $\wt G$ is the tensor product of cyclic Fourier transforms and of the transforms of the factors, on the product of their grids. The irreducible representations of $G$ are those of $\wt G$ that are trivial on $Z_{\mathrm f}$, which is a condition on the labels, their matrix coefficients are the same functions, and the Haar measure of $\wt G$ projects to that of $G$. The transform over $G$ is therefore the restriction of the transform over $\wt G$ to these labels, on the images of the grid points, where different addresses may label the same point.
\end{proof}

%----------------------------------------------------------------------
\subsection{Disconnected groups}\label{sec:lie-components}

Finally, let $G$ be an arbitrary compact Lie group with the identity component $G_0$ and the finite group $\Gamma=G/G_0$ of components. Let $Z$ be the centre of $G_0$ and $Z^0$ its identity component, which is a torus. The representations of $G$ are obtained from those of $G_0$ by the theory of Clifford. We first reduce the components to a finite subgroup.

\begin{lemma}[Components]\label{lem:lie-components}
\begin{enumerate}[label=(\alph*)]
\item There is a finite subgroup $K\subseteq G$ that meets every component, such that $Z_K=K\cap G_0$ is central in $G_0$ and such that the conjugation by every element of $K$ preserves a maximal torus $T$ and a set of positive roots, and permutes a fixed choice of root vectors for the simple roots.
\item For $\kappa\in K$ and a dominant weight $\lambda$, there is a unique unitary $U_\kappa\colon V_\lambda\to V_{\kappa\lambda}$ with
\[
U_\kappa\,\pi_\lambda(\kappa^{-1}x\kappa)=\pi_{\kappa\lambda}(x)\,U_\kappa\quad\text{for all }x\in G_0,\qquad U_\kappa v_\lambda=v_{\kappa\lambda}.
\]
These unitaries satisfy $U_{\kappa\kappa'}=U_\kappa U_{\kappa'}$, and $U_\kappa=I$ for $\kappa\in Z_K$.
\item Let $K_\lambda$ be the stabilizer of $\lambda$ in $K$. The irreducible representations of $G$ are the representations that are induced from the representations
\[
x\kappa\longmapsto\pi_\lambda(x)\,U_\kappa\otimes\varsigma(\kappa),\qquad x\in G_0,\ \kappa\in K_\lambda,
\]
of $G_0K_\lambda$, where $\lambda$ runs over representatives of the orbits of $K$ on the dominant weights, say the smallest element of each orbit in the lexicographic order, and $\varsigma$ over the irreducible representations of $K_\lambda$ in which every $z\in Z_K$ acts as the scalar $z^\lambda$.
\end{enumerate}
\end{lemma}
\begin{proof}
For (a), every component contains an element whose conjugation preserves $T$ and the positive roots and permutes the root vectors: we compose an arbitrary element with an element of $G_0$ that conjugates the torus back, with a representative of the Weyl group, and with an element of the torus, which adjusts the phases of the images of the root vectors. This is possible because the simple roots are linearly independent. Two such elements of the same component differ by an element of $G_0$ whose conjugation preserves the torus and the positive roots, so that it lies in $T$, and which fixes the root vectors of the simple roots. Such an element is central. The representatives $g_\gamma$, $\gamma\in\Gamma$, therefore satisfy $g_\gamma g_{\gamma'}=c(\gamma,\gamma')\,g_{\gamma\gamma'}$ with $c(\gamma,\gamma')\in Z$. We write $Z$ additively. Associativity gives $\gamma\cdot c(\gamma',\gamma'')+c(\gamma,\gamma'\gamma'')=c(\gamma,\gamma')+c(\gamma\gamma',\gamma'')$, and summing over $\gamma''$ shows that
\[
n\,c(\gamma,\gamma')=b(\gamma)+\gamma\cdot b(\gamma')-b(\gamma\gamma'),\qquad n=\abs{\Gamma},\quad b(\gamma)=\sum_{\gamma''}c(\gamma,\gamma'') .
\]
Let $m$ be the exponent of the finite group $Z/Z^0$. Then $m\,b(\gamma)\in Z^0$, and since a torus is divisible, there are $a(\gamma)\in Z^0$ with $mn\,a(\gamma)=m\,b(\gamma)$. Multiplying $g_\gamma$ by the inverse of $a(\gamma)$ replaces $c$ by $c'(\gamma,\gamma')=c(\gamma,\gamma')-a(\gamma)-\gamma\cdot a(\gamma')+a(\gamma\gamma')$, and $mn\,c'=0$. The new representatives thus multiply up to elements of the finite group $Z_K$ of the elements of $Z$ whose order divides $mn$, which is invariant under all automorphisms, and $K=Z_K\cdot\{g_\gamma\}$ is a finite subgroup.

For (b), the representation $x\mapsto\pi_\lambda(\kappa^{-1}x\kappa)$ of $G_0$ is irreducible, and since the conjugation preserves the torus and the positive roots, $v_\lambda$ is a highest vector of weight $\kappa\lambda$ for it. This gives the intertwiner $U_\kappa$, which is unique once the image of the highest vector is fixed, and uniqueness implies the two identities.

For (c), the displayed map is well defined, because the two factorizations $x\kappa=(xz)(z^{-1}\kappa)$ give the same operator by the condition on $\varsigma$, and it is a representation by the relation of (b) with $\kappa\lambda=\lambda$. Conversely, the restriction of an irreducible representation of $G$ to $G_0$ contains the types of a single orbit of $K$, the subspace of the type $\lambda$ is a representation of $G_0K_\lambda$ of the form $V_\lambda\otimes\calM$ on which $\kappa$ acts as $U_\kappa\otimes\varsigma(\kappa)$, it is irreducible if and only if $\varsigma$ is, and the representation is induced from it~\cite{clifford1937representations}.
\end{proof}

The operators $U_\kappa$ are implemented in the bases of \cref{prop:lie-column}, although the cuts of the construction have no symmetry under $K$. Indeed, by (b) the functions of the highest row satisfy
\[
f^\lambda_{\top b}(\kappa^{-1}x\kappa)=\sum_c\bra{e_{\kappa\lambda,c}}U_\kappa\ket{e_{\lambda,b}}\,f^{\kappa\lambda}_{\top c}(x) .
\]
We therefore prepare $f^\lambda_{\top b}$ from the label $b$, apply the automorphism, and apply the inverse of the preparation for the type $\kappa\lambda$, which leaves the label register in the state $U_\kappa\ket b$. The automorphism preserves the identity component of the centre and the derived subgroup of $G_0$, so it lifts to the cover $\wt G$ of the identity component. There it is of a simple form: it acts on the angles of the torus by an integer matrix, it permutes the simple factors, and it maps each of them to its image by an isomorphism that maps the chosen root vectors of the simple roots to each other. It is therefore implemented by an integer linear map of the frequencies of the torus, a permutation of the registers of the simple factors, and \cref{lem:lie-ops}.

\begin{proof}[Proof of \cref{thm:lie-fixed}]
Let $\kappa_1,\kappa_2,\dots$ be representatives of the cosets of $K_\lambda$ in $K$. The induced representation of the type $(\lambda,\varsigma)$ has the dimension $[K:K_\lambda]\,d_\lambda\dim\varsigma$ and a basis that is labelled by a coset $i$, an index $a$ of $V_\lambda$ and an index $u$ of $\varsigma$. Its matrix entry between $(i,a,u)$ and $(j,b,v)$ at the point $x\kappa$ with $x\in G_0$ and $\kappa\in K$ vanishes unless $h=\kappa_i^{-1}\kappa\,\kappa_j$ lies in $K_\lambda$, in which case $\kappa_i^{-1}x\kappa\,\kappa_j=(\kappa_i^{-1}x\kappa_i)\,h$ and the entry is
\begin{equation}\label{eq:lie-induced}
\bra a\pi_\lambda(\kappa_i^{-1}x\kappa_i)\,U_h\ket b\;\varsigma(h)_{uv}=\bra{U_{\kappa_i}a}\pi_\mu(x)\ket{U_{\kappa_ih}\,b}\;\varsigma(h)_{uv},\qquad\mu=\kappa_i\lambda .
\end{equation}
The grid of $G$ consists of the points $g_x\kappa$ for the points $g_x$ of the grid of $G_0$ and $\kappa\in K$, with the weights $\nu_x/\abs{K}$. It is an exact quadrature, since the Haar measure of $G$ is the image of the product of the Haar measure of $G_0$ and the uniform measure on $K$, and since the functions $x\mapsto f(x\kappa)$ belong to the band of $G_0$. As for the quotients, different addresses may label the same point. Here the bandlimit of $G$ refers to the representatives $\lambda$, and the grid of $G_0$ is chosen for a bandlimit that contains their orbits, which is larger by a constant factor.

The circuit follows \eqref{eq:lie-induced}. We apply the Fourier transform of the finite group $K_\lambda$ to the labels $(\varsigma,u,v)$. It consumes the label $\varsigma$ together with $u$ and $v$, also if all representations $\varsigma$ are of dimension one, and yields $\sum_h(\dim\varsigma/\abs{K_\lambda})^{1/2}\varsigma(h)_{uv}\ket h$. This is a fixed unitary for each of the finitely many stabilizers, restricted to the representations $\varsigma$ that occur. We then replace the labels $(\lambda,i,j,h)$ by $(\mu,\kappa)=(\kappa_i\lambda,\kappa_ih\kappa_j^{-1})$, which is reversible, since $\mu$ determines $\lambda$ and $i$, and $\kappa$ then determines $j$ and $h$. Controlled on these labels, we apply the complex conjugate of $U_{\kappa_i}$ to the label $a$ and $U_{\kappa_ih}$ to the label $b$, and finally the transform over $G_0$ for the type $\mu$. The normalizations agree, because $[K:K_\lambda]\,d_\lambda\dim\varsigma/\abs{K}=d_\lambda\dim\varsigma/\abs{K_\lambda}$. All data of the finite groups are fixed, and the orbits and stabilizers are computed from the labels by integer arithmetic. The cost and the error are those of the connected case, up to constants. For a finite group, only the tables remain.
\end{proof}

\end{document}